\documentclass[aps,prx,reprint,amsmath,amssymb,nofootinbib,raggedbottom,floatfix,superscriptaddress]{revtex4-2}
\ifdefined\pdfminorversion\pdfminorversion=7\relax\fi
\usepackage[T1]{fontenc}
\usepackage{lmodern}
\usepackage{graphicx,booktabs,bm,amsthm}
\usepackage{xcolor}
\usepackage{microtype,placeins,needspace}
\definecolor{prxblue}{RGB}{24,78,136}
\usepackage[bookmarksnumbered=true,bookmarksdepth=2,pdfencoding=auto]{hyperref}
\hypersetup{
    colorlinks=true,
    linkcolor=prxblue,
    anchorcolor=prxblue,
    citecolor=prxblue,
    urlcolor=prxblue
}
\hypersetup{
    pdftitle={Multivariate Quantum Signal Processing on Commuting Hermitian Operators},
    pdfauthor={Chao Wang},
    pdfsubject={Multivariate quantum signal processing, norm-tight block encodings, query complexity, and polynomial synthesis}
}
\newtheorem{theorem}{Theorem}
\newtheorem{lemma}[theorem]{Lemma}
\newtheorem{proposition}[theorem]{Proposition}
\newtheorem{corollary}[theorem]{Corollary}
\newtheorem*{gatecost}{Corollary to Theorem~\ref{thm:slack}}
\theoremstyle{remark}

\newcommand{\norm}[1]{\left\lVert#1\right\rVert}
\providecommand{\ket}[1]{\lvert#1\rangle}
\providecommand{\bra}[1]{\langle#1\rvert}
\newcommand{\col}{\operatorname{col}}
\newcommand{\diag}{\operatorname{diag}}
\providecommand{\tr}{\operatorname{tr}}
\newcommand{\ii}{\mathrm{i}}
\newcommand{\ee}{\mathrm{e}}
\newcommand{\dd}{\mathrm{d}}
\newcommand{\SEL}{\operatorname{SELECT}}
\newcommand{\R}{\mathbb{R}}
\newcommand{\C}{\mathbb{C}}
\newcommand{\bx}{\mathbf{x}}
\newcommand{\casql}{Laboratory of Quantum Information, University of Science and Technology of China, Hefei, Anhui, 230026, China}
\newcommand{\casex}{Anhui Province Key Laboratory of Quantum Network, University of Science and Technology of China, Hefei 230026, China}
\newcommand{\aihf}{Institute of Artificial Intelligence, Hefei Comprehensive National Science Center, Hefei, Anhui, 230088, China}
\newcommand{\origin}{Origin Quantum Computing Technology (Hefei) Co., Ltd., Hefei, Anhui, 230026, China}

\begin{document}
\title{Multivariate Quantum Signal Processing on Commuting Hermitian Operators}
\author{Chao Wang}
\affiliation{\origin}
\author{Xi-Ning Zhuang}
\email{zxn@originqc.com}
\affiliation{\origin}
\affiliation{\casex}
\author{Menghan Dou}
\affiliation{\origin}
\author{Zhao-Yun Chen}
\email{chenzhaoyun@iai.ustc.edu.cn}
\affiliation{\aihf}
\author{Guo-Ping Guo}
\email{gpguo@ustc.edu.cn}
\affiliation{\casql}
\affiliation{\casex}
\affiliation{\aihf}
\affiliation{\origin}
\date{\today}

\begin{abstract}
Quantum signal processing (QSP) and quantum singular value transformation (QSVT) link polynomial degree directly to query complexity for functions of a single block-encoded operator, yet the corresponding landscape for multivariate polynomials of commuting Hermitian operators $H_1,\ldots,H_m$ with $\|H_j\|\le 1$ has remained open. Here we establish tight query complexity bounds, complete algebraic criteria, and compact circuits for implementing $p(H_1,\ldots,H_m)/C$, where $p$ is a complex polynomial of total degree at most $d$ and $M=\max_{\bx\in[-1,1]^m}|p(\bx)|>0$ is the optimal normalization scale. Under coherent indexed access to arbitrary exact block encodings of the $H_j$ and their inverses, we prove that exact synthesis at scale $C=2M$ has worst-case query complexity $\Theta(md)$ for all $d\ge 3$: every bounded polynomial is synthesized exactly in $\mathcal{O}(md)$ queries independent of its coefficient magnitudes, whereas sparse positive real polynomials with $\mathcal{O}(m)$ Chebyshev terms already require $\Omega(md)$ queries. Bounding the Chebyshev coefficient sum of $p/M$ by $K$ (for $d\ge 3$) reveals a sharp worst-case threshold at $K=2$: $d$ queries suffice for $1\le K\le 2$, whereas for $2<K\le 3$ and block error $0\le\epsilon\le 1/8$ the worst-case cost is $\Theta\bigl(d[1+\min\{m,\log_+((K-2)/\epsilon)\}]\bigr)$. At $\epsilon=0$, the worst-case cost thus jumps from $d$ to $\Theta(md)$ as $K$ crosses $2$. At the exact optimal scale $C=M$, finite-query exact implementation is equivalent to a weighted sum-of-squares certificate for $1-|p/M|^2$ on $[-1,1]^m$. Unlike single-variable QSP, exact optimal-scale circuits can fail to exist even for the elementary quadratic $1-(1-x)(1-y)/4$; at fixed $m,d\ge 2$, the worst-case query count scales as $\Theta_{m,d}\bigl((\epsilon+\delta)^{-1/4}\bigr)$ as error $\epsilon$ and scale slack $\delta$ vanish. We complement these laws with an exact finite-budget semidefinite synthesis test, elementary geometric tests for real quadratics and normal-matrix polynomials (a four-corner derivative test), and circuits attaining optimal normalization for complex linear combinations in at most five queries. As a physical application, we construct a four-query reflection circuit with five universal angles that encodes the normalized Hamiltonian $F$ of triangular-lattice spin-$1/2$ Ising and anisotropic spin-$1$ antiferromagnets at unit normalization. Alternating this reflection with the signal reflection encodes the exact Chebyshev moment operator $T_t(F)$ in $4t$ indexed queries, whose normalized trace can then be estimated via a Hadamard test or amplitude estimation, achieving an exponential normalization advantage over direct Pauli expansions and over bipartite expansions across color sublattices.
\end{abstract}
\maketitle
\raggedbottom
\allowdisplaybreaks[1]

\section{Introduction}\label{sec:intro}

Polynomial transformations of Hermitian operators form the backbone of modern quantum algorithms for Hamiltonian simulation, eigenstate filtering, linear system solving, and spectral density estimation~\cite{LC,Projectors,CKS,GSLW,Martyn,WaveKPM}. For a single Hermitian operator $H$ with $\|H\|\le 1$, quantum signal processing (QSP) and quantum singular value transformation (QSVT) reduce circuit synthesis directly to single-variable approximation theory: any real polynomial $p$ of degree $d$ and definite parity with $|p(x)|\le 1$ on $[-1,1]$ can be implemented exactly using $d$ queries to a block encoding of $H$ and its inverse~\cite{GSLW}.

Many physical and algorithmic problems, however, require transforming several commuting observables simultaneously. Lattice spin Hamiltonians are polynomials of commuting local spin operators across distinct sites; functions of a normal matrix $A$ are two-variable polynomials of its commuting Hermitian real and imaginary parts; and multi-parameter spectral filters depend jointly on mutually commuting conserved charges. Write $\mathbf{H}=(H_1,\ldots,H_m)$ for an $m$-tuple of pairwise commuting Hermitian operators with $\|H_j\|\le 1$ (Hermitian contractions). On any common eigenvector $\psi$ with joint eigenvalue vector $\bx=(x_1,\ldots,x_m)\in[-1,1]^m$ defined by $H_j\psi=x_j\psi$, a complex multivariate polynomial $p$ acts simply by scalar multiplication,
\begin{equation}
 p(\mathbf{H})\psi = p(\bx)\psi .
\end{equation}
Spectral properties of $p(\mathbf{H})$ therefore reduce to those of the scalar polynomial $p$ on the hypercube $B=[-1,1]^m$. Crucially, however, a quantum algorithm has no knowledge of the common eigenbasis. It receives black-box unitaries $U_j$ whose designated top-left blocks equal $H_j$, while the remaining blocks of each $U_j$ are arbitrary unitary completions that need neither be Hermitian nor commute with one another.

\subsection{The normalization bottleneck}\label{sec:intro-norm}

Because every submatrix of a unitary has operator norm at most one, implementing a scaled block $p(\mathbf{H})/C$ uniformly across all commuting Hermitian contractions requires the normalization factor $C$ (the subnormalization) to be at least the worst-case spectral norm,
\begin{equation}
 M = \sup_{\mathbf{H}}\|p(\mathbf{H})\|
   = \max_{\bx\in B}|p(\bx)| .
 \label{eq:cube}
\end{equation}
Here every joint spectrum lies in $B$, and the scalar choice $H_j=x_j I$ achieves every point $\bx\in B$. On a normalized input state $\psi$, the probability of post-selecting the encoded block is $\|p(\mathbf{H})\psi\|^2/C^2$. At fixed nonzero output norm $\|p(\mathbf{H})\psi\|>0$, the expected number of independent post-selection trials scales quadratically with $C$, whereas the number of block-encoding calls in standard amplitude amplification scales linearly with $C$~\cite{BHMT}. Following Ref.~\cite{WangNTOBE}, a block encoding whose scale stays within a constant factor of $M$ is called norm-tight; for example, $C=2M$ retains at least one quarter of the ideal success probability at scale $M$.

Standard linear combination of unitaries (LCU) techniques~\cite{ChildsWiebe,BCCKS,An} can synthesize any polynomial $p(\mathbf{H})$ in $d=\deg p$ queries by expanding $p$ in tensor products of Chebyshev polynomials, but their normalization equals the $\ell_1$-norm of the expansion coefficients rather than $M$. The gap between these two scales can be exponential. Consider the $2k$-variable polynomial
\begin{equation}
 p_k(\bx) = \prod_{\ell=1}^k (x_{2\ell-1}+\ii x_{2\ell}).
 \label{eq:intro-product}
\end{equation}
Expanding the product yields $2^k$ monomials of unit modulus, so direct LCU suffers subnormalization $2^k$. Without the commutation promise, this scale is unavoidable for the specified operator ordering: taking Pauli matrices $H_{2\ell-1}=X_\ell$ and $H_{2\ell}=Y_\ell$ on $k$ independent qubits yields $\|X_\ell+\ii Y_\ell\|=2$ on every factor and overall norm $2^k$. On commuting inputs, by contrast, each factor has modulus at most $\sqrt{2}$ on every joint eigenstate, so $M=2^{k/2}$ (attained at $H_j=I$). As we show in Sec.~\ref{sec:linear}, exploiting commutativity achieves the exact optimal scale $M=2^{k/2}$ in only $3k$ queries, boosting the post-selection probability by an exponential factor of $2^k$ for every nonzero output.

For general multivariate polynomials of $m$ commuting Hermitian contractions, we study the exact query complexity of norm-tight block encoding at constant-factor scale $C=2M$, at near-optimal scale $C=(1+\delta)M$, and at the exact optimal scale $C=M$.

\subsection{Summary of main results}\label{sec:intro-results}

\begin{table*}[t]
\caption{\label{tab:summary}Overview of our main circuit constructions, query complexity bounds, and exact decision criteria for $m$ commuting Hermitian operators with $\|H_j\|\le 1$ under coherent indexed oracle access. Here $f=p/M$ is normalized so that $\max_{\bx\in[-1,1]^m}|f(\bx)|=1$ with $\deg f\le d$, $\Lambda(f)$ denotes its Chebyshev coefficient $\ell_1$-norm, and $Q_\epsilon(h)$ denotes the minimum number of queries needed to implement $h(\mathbf{H})$ uniformly within block error $\epsilon$.}
\centering
\small
\renewcommand{\arraystretch}{1.22}
\begin{tabular*}{\textwidth}{@{\extracolsep{\fill}}p{0.27\textwidth}p{0.52\textwidth}p{0.17\textwidth}@{}}
\toprule
Problem / regime & Main result & Reference \tabularnewline
\midrule
\raggedright Complex linear sum $\sum_j c_j H_j$ & \raggedright $1$ or $2$ queries cannot beat LCU scale $\sum_j|c_j|$; optimal scale $M$ takes $\le 5$ queries (two nonzero terms: $1$ if $c_1/c_2\in\R$, else $3$) & \raggedright Prop.~\ref{thm:linear} (Sec.~\ref{sec:linear}) \tabularnewline
\raggedright Triangular spin-$1/2$ \& spin-$1$ models & \raggedright Exact unit-scale encoding of $F$ in $4$ queries ($5$ universal angles); exact $T_t(F)$ in $4t$ queries ($2t+2\le Q_0(T_t(F))\le 4t$) & \raggedright Prop.~\ref{thm:gr-triangle}, Sec.~\ref{sec:wave} \tabularnewline
\raggedright Planar graphs \& complete graphs $K_m$ & \raggedright Exact unit-scale circuit in $\le 10$ queries for any weighted planar graph; $K_m$ takes $2$ (even $m$) or $\Theta(m)$ (odd $m$) queries & \raggedright App.~\ref{app:graphs}, \ref{app:gr-planar} \tabularnewline
\raggedright Scale $2M$, exact ($d\ge 3$) & \raggedright Worst-case cost $\sup_{\deg f\le d} Q_0(f/2)=\Theta(md)$, with $\mathcal{O}(md)$ upper bound independent of coefficient size & \raggedright Thm.~\ref{thm:slack} (Sec.~\ref{sec:model}) \tabularnewline
\raggedright Scale $(1+\delta)M$, exact ($0<\delta\le 1$) & \raggedright $\mathcal{O}(md/\sqrt{\delta})$ queries universally, and $\mathcal{O}_{m,d}(\delta^{-1/4})$ at fixed $m,d$ & \raggedright Thm.~\ref{thm:slack} (Sec.~\ref{sec:model}) \tabularnewline
\raggedright Chebyshev sum $\Lambda(f)\le K$ ($d\ge 3$, $0\le\epsilon\le 1/8$) & \raggedright Worst-case cost at $2M$ is $d$ for $1\le K\le 2$, and $\Theta\bigl(d[1+\min\{m,\log_+((K-2)/\epsilon)\}]\bigr)$ for $2<K\le 3$ & \raggedright Thm.~\ref{thm:md-sharp} (Sec.~\ref{sec:coefficient}) \tabularnewline
\raggedright Exact optimal scale $M$ ($\epsilon\ge 0$) & \raggedright Exact finite circuit exists $\iff 1-|f|^2$ is a weighted sum of squares; minimum certificate order $D_\epsilon$ satisfies $D_\epsilon\le Q_\epsilon\le c\,mD_\epsilon$ & \raggedright Thm.~\ref{thm:main} (Sec.~\ref{sec:optimal}) \tabularnewline
\raggedright Approaching scale $M$ ($m,d\ge 2$, $0<\epsilon+\delta\le 1/4$) & \raggedright Exact circuits can fail at $d=2$; worst-case cost is $\Theta_{m,d}\bigl((\epsilon+\delta)^{-1/4}\bigr)$ (attained by $1-(1-x)(1-y)/4$) & \raggedright Thm.~\ref{thm:worst} (Sec.~\ref{sec:optimal}) \tabularnewline
\raggedright Real quadratics \& normal matrices & \raggedright Finite scale-$M$ tests: boundary gradient/Hessian test for real quadratics; $P'(z_0)\ne 0$ at maximizing corners for nonconstant $P(A)$ on rectangle $\mathcal{R}$ & \raggedright Thm.~\ref{thm:geometry}, Prop.~\ref{prop:rectangle} \tabularnewline
\raggedright Fixed query budget \& substitution & \raggedright Exact SDP test with gate extraction for any query sequence; exact $4n$-query degree-$4n$ bivariate circuits via $T_n$ substitution & \raggedright Thm.~\ref{thm:budget}, Cor.~\ref{cor:substitution} \tabularnewline
\bottomrule
\end{tabular*}
\end{table*}

We resolve the query complexity of multivariate QSP on commuting Hermitian contractions across both constant-factor and exact optimal normalizations, uncovering sharp algorithmic transitions, concrete compact circuits, and simple geometric obstructions absent in one variable. Table~\ref{tab:summary} highlights our main constructions, bounds, and decision criteria.

\emph{Compact optimal circuits and frustrated spin models (Secs.~\ref{sec:explicit} and~\ref{sec:apps}).} Before turning to worst-case complexity, it is striking how short exact optimal-scale circuits can be for structured targets. For any complex linear combination $\sum_j c_j H_j$, one or two queries cannot beat the standard LCU scale $\sum_j|c_j|$, yet five queries suffice to reach the exact optimum $M$ for any number of operators $m$, and three queries suffice for $m=2$ (being necessary whenever $M<|c_1|+|c_2|$; Proposition~\ref{thm:linear}). A reflection construction likewise yields a two-angle, four-query exact circuit for a family of bivariate quartics (Proposition~\ref{prop:quartic}) that composes with single-variable Chebyshev polynomials to give exact $4n$-query circuits of degree $4n$ (Corollary~\ref{cor:substitution}). Most concretely, for antiferromagnetic spin-$1/2$ Ising and anisotropic spin-$1$ models on a periodic triangular lattice, we build a four-query exact reflection circuit using only five universal angles that encodes the normalized lattice Hamiltonian $F$ at unit scale regardless of lattice size (Proposition~\ref{thm:gr-triangle}). Alternating this reflection with the signal reflection in a Chebyshev walk encodes the exact moment operator $T_t(F)$ in $4t$ indexed queries (within a factor of two of the uniform commuting-contraction lower bound), achieving an exponential normalization advantage in the corresponding size-order regimes over both direct Pauli expansions (Proposition~\ref{prop:spin-lcu}) and bipartite operator expansions across color sublattices. Extending this geometric view to weighted signed graphs yields a ten-query exact circuit for every planar graph and an even-odd dichotomy on complete graphs (Appendices~\ref{app:graphs} and~\ref{app:gr-planar}).

\emph{Worst-case $\Theta(md)$ complexity and a sharp threshold at $K=2$ (Sec.~\ref{sec:model}).} At constant-factor scale $C=2M$, we determine the exact worst-case query cost under coherent indexed oracle access $\SEL$ and $\SEL^\dagger$. Although $\SEL$ can query all $m$ inputs in superposition in a single call, exact synthesis of degree-$d$ polynomials costs $\Theta(md)$ queries in the worst case for every $d\ge 3$ (Theorem~\ref{thm:slack}). Every bounded complex polynomial can be implemented exactly in $\mathcal{O}(md)$ queries completely independent of its coefficient magnitudes, whereas even strictly positive real polynomials with only $\mathcal{O}(m)$ Chebyshev terms can require $\Omega(md)$ queries. Refining this bound for $d\ge 3$ by the Chebyshev coefficient sum $\Lambda(p/M)\le K$ reveals a sharp worst-case threshold at $K=2$ (Theorem~\ref{thm:md-sharp}): direct LCU achieves $d$ queries whenever $1\le K\le 2$, while for $2<K\le 3$ and error $0\le\epsilon\le 1/8$ the worst-case cost is $\Theta\bigl(d[1+\min\{m,\log_+((K-2)/\epsilon)\}]\bigr)$. At zero error, any excess $K-2>0$ triggers a discontinuous jump in the worst-case $m$-dependence from $d$ to $\Theta(md)$.

\emph{Exact optimal scale $C=M$ and degree-two breakdown (Sec.~\ref{sec:optimal}).} At the exact optimal scale $C=M$, a polynomial $g=p/M$ admits a finite-query exact circuit uniformly across all system sizes and unitary completions if and only if the unused probability $1-|g(\bx)|^2$ can be written as a weighted sum of squares on $B=[-1,1]^m$ (Theorem~\ref{thm:main}). The minimum order $D_\epsilon(f)$ of such a certificate pins down the optimal query count up to a factor of $m$: $D_\epsilon(f)\le Q_\epsilon(f)\le c\,m D_\epsilon(f)$ for a universal constant $c$, and explicit cubics on $m=3n$ variables show that a polynomial gap $\Omega(m^{1/12})$ genuinely occurs (Appendix~\ref{app:cubic}). Crucially, whereas every bounded single-variable polynomial admits an exact optimal-scale circuit, in two variables exact circuits can fail to exist even for the elementary quadratic $u(x,y)=1-(1-x)(1-y)/4$. At fixed $m,d\ge 2$, approaching unit normalization via either block error $\epsilon$ or scale slack $\delta$ yields a worst-case query complexity of $\Theta_{m,d}\bigl((\epsilon+\delta)^{-1/4}\bigr)$ as $\epsilon+\delta\to 0^+$ (Theorem~\ref{thm:worst}), attained by $u$. This delivers a nearly fourth-power speedup in precision over amplifying a single black-box scaled block $u/\alpha$, which requires $\Theta_\alpha\bigl(1/[\epsilon\log(1/\epsilon)]\bigr)$ calls (Appendix~\ref{app:amp}).

\emph{General synthesis, fixed-budget SDP testing, and elementary geometric tests (Secs.~\ref{sec:budget} and~\ref{sec:tests}).} We compile any degree-$r$ weighted sum-of-squares certificate into an exact $\mathcal{O}(mr)$-query circuit independent of coefficient magnitudes by combining a reflection lift, a smoothed Fourier grid, coherent side-space return under a shared retry budget, exact summation of stopped branches, and oblivious amplitude amplification (Sec.~\ref{sec:general-synthesis}). For compactly specified $p/M$, two nested Fourier windows give a polynomial gate bound at scale $2M$ (Appendix~\ref{app:windows}). For any fixed query-direction schedule $w\in\{+,-\}^q$, the set of uniformly reachable polynomials is the compact feasible projection of a finite semidefinite program (SDP) that directly outputs circuit gates (Theorem~\ref{thm:budget}). Finally, we provide two simple finite tests for exact scale-$M$ implementability: a boundary gradient and curvature test for all real quadratics (Theorem~\ref{thm:geometry}), and a four-corner derivative test for polynomials of a normal matrix whose spectrum lies in a rectangle (Proposition~\ref{prop:rectangle}). We also establish exponential separations in exact normalization between separate Hermitian-part access and packed single-block access, and between exact and approximate commutation.

\subsection{Relation to prior work}\label{sec:intro-related}

Single-variable QSP and QSVT admit efficient constructive factorizations into elementary rotations~\cite{Haah,Dong,GQSP,Lu}. For a single general contraction, however, the unit-disk norm limits the normalization gain of generalized QSP over monomial LCU to at most $\sqrt{d+1}$~\cite[Eq.~(S16)]{WangNTOBE}. Integral methods such as linear combination of Hamiltonian simulation address nonunitary dynamics directly~\cite{LCHS,LCHSplus,LowSomma}, while norm-tight block encoding for general matrix functions was recently framed in Ref.~\cite{WangNTOBE}. In our setting, the commutation promise together with separate Hermitian coordinate access sharply lowers the optimal scale $M$, unlocking exponential success-probability gains as in Eq.~\eqref{eq:intro-product}.

Multivariate QSP extends signal processing to multiple signal operators within one circuit~\cite{Rossi,Mori,Nemeth,MQSPpoly,MQSPalg,MQSPbo}. For commuting inputs, prior algorithms rely on multivariate Chebyshev expansions~\cite{BWS}, contour-integral or Fourier representations~\cite{JA}, or direct access to commuting unitaries~\cite{Jing}. Counting queries separately per oracle~\cite[Proposition~7]{Jing} behaves quite differently from coherent indexed selection: for example, $m^{-1}\sum_j T_d(H_j)$ requires only $d$ indexed calls even though every variable enters at degree $d$. Shen \emph{et al.}~\cite[Theorem~2.1 and Appendix~G]{Shen} study polynomial synthesis and fixed-query feasibility under forward-only access to a joint oracle, with normalization governed by the supremum over arbitrary tuples of contractions, while Gao and Ji~\cite{FQSP} analyze noncommuting reflections over free reflection tuples. In contrast, our model requires only that the encoded blocks $H_j$ commute, grants both forward and inverse indexed access, and demands uniformity across arbitrary unitary completions. For Eq.~\eqref{eq:intro-product}, the scalar choice $(1,-\ii)$ in each pair already gives $2^k$ on the complex domain, compared with $M=2^{k/2}$ on the real cube.

On the complexity-theoretic side, the polynomial method and semidefinite programming characterize quantum query algorithms through degree and Gram-matrix constraints~\cite{BBCMW,KLW,CB,BEG,BSS,Barnum,LeeMittal,Laneve,GL}. Low recently established a Gram-matrix characterization of multivariate QSP for fixed query sequences~\cite[Theorems~4.3 and~4.4]{Low}. By projecting out the unspecified unitary completions, we obtain a finite system of coefficient constraints valid uniformly across all system dimensions, and in the unrestricted-budget limit recover Putinar-type weighted sum-of-squares certificates~\cite{Putinar,Lasserre,Parrilo,Nie,BaldiSlot,OptSOS}. Our $\Omega(md)$ lower bound at $2M$ connects quantum block-encoding complexity to Grigoriev--Schoenebeck sum-of-squares lower bounds for 3-XOR parity constraints~\cite{GrigorievParity,Schoenebeck2008}, combined with root-of-unity Fourier averaging and constraint-subset interpolation.

\section{Access model and sharp bounds at twice optimal normalization}\label{sec:model}

\subsection{Block encodings, indexed access, and error metric}\label{sec:input}\label{sec:error}

Following standard convention~\cite[Definition~43]{GSLW}, an $(n+a)$-qubit unitary $U$ is an $(\alpha,a,\varepsilon)$-block encoding of an $n$-qubit operator $A$ (with $N=2^n$) if $\alpha>0$ and
\begin{equation}
 \left\|A-\alpha(\bra{0^a}\otimes I_N)U(\ket{0^a}\otimes I_N)\right\| \le \varepsilon,
 \label{eq:be-def}
\end{equation}
where $\|\cdot\|$ denotes the operator norm. Throughout this paper, the inputs are exact $(1,a,0)$-block encodings $U_1,\ldots,U_m$ of pairwise commuting Hermitian contractions $H_1,\ldots,H_m$,
\begin{equation}
 \begin{aligned}
 (\bra{0^a}\otimes I_N)U_j(\ket{0^a}\otimes I_N) &= H_j, \\
 H_j^\dagger = H_j, \qquad [H_i,H_j] &= 0 .
 \end{aligned}
 \label{eq:input-block}
\end{equation}
The entries of $U_j$ outside the $\ket{0^a}\bra{0^a}$ block are left completely unconstrained apart from unitarity; we refer to each valid choice of these entries as a \emph{unitary completion}. In particular, the $U_j$ need neither be Hermitian nor commute with one another. Padding shorter ancilla registers with idle qubits gives a common ancilla dimension $D_a=2^a$ (and our results extend verbatim to arbitrary finite-dimensional Hilbert spaces). General exact $(\alpha_j,a_j,0)$-block encodings of commuting Hermitian matrices $A_j$ reduce immediately to Eq.~\eqref{eq:input-block} by setting $H_j=A_j/\alpha_j$ and replacing $p(\bx)$ with $p(\alpha_1 x_1,\ldots,\alpha_m x_m)$, which preserves total degree and defines $M$ on the cube $B$.

The circuit accesses the $m$ oracles coherently via an index register using either
\begin{equation}
 \SEL = \ket{0}\bra{0}\otimes I + \sum_{j=1}^m \ket{j}\bra{j}\otimes U_j
 \label{eq:select}
\end{equation}
or its inverse $\SEL^\dagger$. Label $0$ acts as a coherent bypass, enabling branches to skip calls or mix query directions across two consecutive calls. Every query count reported in this work counts total applications of $\SEL$ and $\SEL^\dagger$ in this coherent ideal-gate model. At a specified scale, exact synthesis means zero block error. The scale need not be optimal.

For a nonzero complex polynomial $p$ of total degree $d$ with spectral maximum $M=\max_{\bx\in B}|p(\bx)|$, we define the normalized target
\begin{equation}
 f(\bx) = \frac{p(\bx)}{M}, \qquad \|f\|_{\infty,B} = \max_{\bx\in B}|f(\bx)| = 1,
 \label{eq:target}
\end{equation}
so that implementing $f(\mathbf{H})$ and $f(\mathbf{H})/2$ correspond to subnormalizations $M$ and $2M$, respectively. When only a certified upper bound $\widehat{M}\ge M$ is available, our constructive upper bounds and weighted sum-of-squares characterization apply directly to the rescaled target $p/\widehat{M}$, whereas optimal-scale obstructions and lower bounds at $M$ need not persist at $\widehat{M}>M$.

For any continuous function $f$ on $B$ (extended to commuting contractions by joint spectral calculus) and any error tolerance $\epsilon\ge 0$, we define $Q_\epsilon(f)$ as the smallest uniform query count that implements $f(\mathbf{H})$ within normalized block error $\epsilon$. Formally, $Q_\epsilon(f)\le q$ if for every system dimension $N$ and ancilla dimension $D_a\ge 2$, there exists a circuit $W(\mathbf{U})$ making at most $q$ calls to $\SEL$ and $\SEL^\dagger$, interleaved with input-independent unitaries acting on the system and any finite workspace, together with fixed ancilla-appending isometries $J_{\rm in}$ and $J_{\rm out}$, such that
\begin{equation}
 \sup_{\mathbf{U}} \left\| J_{\rm out}^\dagger W(\mathbf{U}) J_{\rm in} - f(\mathbf{H}) \right\| \le \epsilon .
 \label{eq:model-quantifiers}
\end{equation}
The supremum runs over all commuting Hermitian contraction tuples $\mathbf{H}$ and all unitary completions $\mathbf{U}=(U_1,\ldots,U_m)$. We set $Q_\epsilon(f)=\infty$ if no finite $q$ satisfies Eq.~\eqref{eq:model-quantifiers}. A circuit satisfying Eq.~\eqref{eq:model-quantifiers} for $p(\mathbf{H})/C$ yields a $(C,a_{\rm out},C\epsilon)$-block encoding of $p(\mathbf{H})$ in the sense of Eq.~\eqref{eq:be-def}, where $a_{\rm out}$ is the number of output ancillas.

\subsection{Universal exact synthesis and worst-case optimality at \texorpdfstring{$2M$}{2M}}\label{sec:twice-scale}

Allowing a factor-of-two subnormalization renders every multivariate polynomial exactly implementable, with worst-case query complexity governed jointly by the number of variables $m$ and the total degree $d$.

\begin{theorem}[Exact synthesis and worst-case cost at $2M$]\label{thm:slack}
Let $m,d\ge 1$. For every complex polynomial $f$ on $B=[-1,1]^m$ with $\deg f\le d$ and $\|f\|_{\infty,B}\le 1$,
\begin{equation}
 Q_0(f/2) = \mathcal{O}(md).
 \label{eq:twice}
\end{equation}
Moreover, for every $d\ge 3$ the worst-case query complexity is tight,
\begin{equation}
 \boxed{\displaystyle
 \sup_{\substack{\deg f\le d\\ \|f\|_{\infty,B}=1}} Q_0(f/2) = \Theta(md),}
 \label{eq:md-unrestricted}
\end{equation}
with the lower bound achieved by strictly positive real polynomials of degree exactly $d$ and $\mathcal{O}(m)$ Chebyshev terms. More generally, for any normalization slack $0<\delta\le 1$,
\begin{equation}
 Q_0\!\left(\frac{f}{1+\delta}\right) = \mathcal{O}\!\left(\frac{md}{\sqrt{\delta}}\right),
 \label{eq:slack}
\end{equation}
with all implied constants absolute. At fixed $m$ and $d$, the exact cost further improves to $Q_0\bigl(f/(1+\delta)\bigr)=\mathcal{O}_{m,d}(\delta^{-1/4})$.
\end{theorem}

Theorem~\ref{thm:slack} settles two opposing intuitions simultaneously. On the algorithmic side, Eq.~\eqref{eq:twice} shows that the query complexity of exact norm-tight synthesis never suffers from coefficient-sum blowup: even polynomials whose monomial or Chebyshev coefficients have exponentially large $\ell_1$-norm require only $\mathcal{O}(md)$ queries at scale $2M$. Our synthesis circuit (detailed in Sec.~\ref{sec:general-synthesis} and Appendix~\ref{app:synthesis}) achieves this by loading the corrected Fourier grid values of $f$, coherently returning side-space amplitudes to the signal subspace under a shared retry budget across all $m$ coordinates, and summing all stopped branches algebraically with zero error. On the complexity side, Eq.~\eqref{eq:md-unrestricted} shows that coherent superposition in $\SEL$ cannot eliminate the linear dependence on $m$ in general: some polynomials sparse in the Chebyshev basis require $\Omega(md)$ queries at scale $2M$.

\subsection{Sharp threshold in the Chebyshev coefficient sum and precision}\label{sec:coefficient}

To pinpoint the transition between the univariate-like $d$-query regime and the $\Theta(md)$ worst-case regime, expand $f=p/M$ in the tensor Chebyshev basis $T_k(\cos\theta)=\cos(k\theta)$,
\begin{equation}
 \begin{aligned}
 f(\bx) &= \sum_{|\alpha|\le d} c_\alpha \prod_{j=1}^m T_{\alpha_j}(x_j), \\
 \Lambda(f) &= \sum_{|\alpha|\le d} |c_\alpha|,
 \end{aligned}
 \label{eq:md-class}
\end{equation}
where $|\alpha|=\sum_{j=1}^m \alpha_j$. Each basis product $\prod_j T_{\alpha_j}(H_j)$ can be implemented in $|\alpha|\le d$ queries using fresh ancillas per factor and a shared alternating schedule of $\SEL$ and $\SEL^\dagger$ calls, padded by bypasses on label $0$ (Appendix~\ref{app:md-sharp}). Direct LCU over all terms therefore encodes $f(\mathbf{H})/\Lambda(f)$ exactly in $d$ queries. Whenever $\Lambda(f)\le 2$, a known single-qubit attenuation immediately yields $f(\mathbf{H})/2$ in $d$ queries.

To characterize the cost once $\Lambda(f)$ crosses this threshold, define the worst-case query complexity over bounded degree-$d$ polynomials with Chebyshev $\ell_1$-norm at most $K$:
\begin{equation}
 W_{m,d}(K,\epsilon) = \sup_{\substack{\deg f\le d,\ \|f\|_{\infty,B}=1 \\ \Lambda(f)\le K}} Q_\epsilon(f/2).
\end{equation}

\begin{theorem}[Sharp threshold in Chebyshev norm and precision]\label{thm:md-sharp}
Let $m\ge 1$, $d\ge 3$, and $0\le\epsilon\le 1/8$. If $1\le K\le 2$, then $W_{m,d}(K,\epsilon)=d$. If $2<K\le 3$, then
\begin{equation}
 W_{m,d}(K,\epsilon)
 = \Theta\!\left(d\left[1+\min\left\{m,\log_+\!\left(\frac{K-2}{\epsilon}\right)\right\}\right]\right),
 \label{eq:md-budget}
\end{equation}
where $\log_+ t = \max(0,\log t)$ (with $\log_+(t/0)=+\infty$ for $t>0$) and all implied constants are absolute. Furthermore, for each triple $(m,d,K)$ a single real polynomial simultaneously witnesses the lower bound across all tolerances $0\le\epsilon\le 1/8$.
\end{theorem}

For $d\ge 3$, Theorem~\ref{thm:md-sharp} exposes a sharp phase transition at $K=2$. At exact precision ($\epsilon=0$), any excess $\Delta=K-2>0$, no matter how tiny, triggers a discontinuous jump in the worst-case scaling with $m$ from $d$ to $\Theta(md)$ (which extends to all $K>3$ by monotonicity and Theorem~\ref{thm:slack}). Of course, Theorem~\ref{thm:md-sharp} characterizes the worst case over the class $\Lambda(f)\le K$: structured polynomials with exponentially large $\Lambda(f)$, such as Eq.~\eqref{eq:intro-product}, can still admit compact circuits.

At positive error $\epsilon>0$, the excess $\Delta=K-2$ smoothly controls the onset of the extra cost. When $\epsilon$ is comparable to $\Delta$, direct LCU already suffices up to error $\mathcal{O}(\Delta)$. For $\epsilon\ll \Delta$, we start from the $d$-query direct LCU encoding $A=f(\mathbf{H})/K$ and form the convex decomposition
\begin{equation}
 \frac{f(\mathbf{H})}{2} = (1-\tau)A + \tau\,\frac{3f(\mathbf{H})}{4}, \qquad
 \tau = \frac{2(K-2)}{3K-4}.
\end{equation}
Because the amplified branch carries weight $\tau\le K-2$ and has operator norm at most $3/4$ (strictly bounded away from unity), it suffices to implement $\frac{3}{4}f(\mathbf{H})$ to accuracy $\mathcal{O}\bigl(\epsilon/(K-2)\bigr)$ using uniform singular value amplification~\cite[Theorem~30]{GSLW}. This requires $\mathcal{O}\bigl(1+\log_+((K-2)/\epsilon)\bigr)$ calls to the $d$-query block encoding of $A$, and switching to the exact $\mathcal{O}(md)$ algorithm of Theorem~\ref{thm:slack} whenever $\log_+((K-2)/\epsilon)\gtrsim m$ yields the upper bound in Eq.~\eqref{eq:md-budget}.

\subsection{Proof architecture of the \texorpdfstring{$\Omega(md)$}{Omega(md)} and precision lower bounds}\label{sec:hard-family}

\begin{figure*}[t]
\centering
\includegraphics[page=1,width=.98\textwidth]{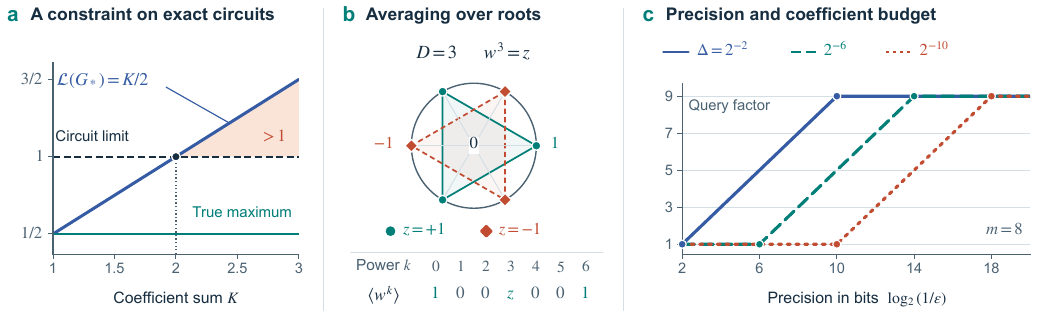}
\caption{\label{fig:sharp}Mechanism of the $\Omega(md)$ lower bound and the threshold at $K=2$.
(a) For the hard polynomial in Eq.~\eqref{eq:hard-family}, the restricted target $G_*$ takes maximum value $1/2$ on the Boolean cube, whereas the degree-$R$ pseudoexpectation $\mathcal{L}$ assigns $\mathcal{L}(G_*)=K/2$, exceeding the circuit sum-of-squares ceiling of $1$ whenever $K>2$ and $2q\le RD$.
(b) Averaging over the $D$ roots of $w^D=z$ (shown for $D=3$) annihilates all frequency classes not divisible by $D$ while leaving $T_D(\cos\theta)=z$ invariant.
(c) Scaling of $1+\min\{m,\max(0,\log_2(\Delta/\epsilon))\}$ for $m=8$ and excess $\Delta=K-2$, matching $W_{m,d}(K,\epsilon)/d$ up to absolute constants. Smaller $\Delta$ shifts the logarithmic growth regime to proportionally smaller errors $\epsilon$.}
\end{figure*}

Ordinary polynomial-degree arguments yield only an $\Omega(d)$ lower bound, regardless of $m$. To establish the tight factor of $m$ and the exact logarithmic precision trade-off in Theorem~\ref{thm:md-sharp}, we combine three ingredients: unitary sum-of-squares constraints on planar-rotation inputs, Grigoriev--Schoenebeck pseudoexpectations for random 3-XOR constraints, and root-of-unity frequency projection.

First, restrict to scalar inputs $H_i=x_i I$ with $x_i=\cos\theta_i$ and choose the valid unitary completions to be planar rotations through $\theta_i$, parametrized by $w_i=\ee^{\ii\theta_i}$. Each query shifts the frequency of a term by at most $\pm 1$ in a single coordinate, so every matrix entry of a $q$-query circuit $W(w)$ is a Laurent polynomial $\sum_k c_k w^k$ supported on $\|k\|_1=\sum_i |k_i|\le q$. Beyond degree, unitarity imposes a sum-of-squares identity on the selected amplitude $g(w)=u^\dagger W(w)v$ between fixed unit vectors $v$ and $u$:
\begin{equation}
 1 - \operatorname{Re} g(w) = \tfrac{1}{2}\|W(w)v - u\|_2^2 .
\end{equation}
The right-hand side is a sum of squared moduli of Laurent polynomials, all obeying the same frequency bound $\|k\|_1\le q$.

Second, set $n=m-1$ (for sufficiently large $n$; small $m$ is covered by the $\Omega(d)$ bound) and introduce a random 3-XOR cubic on Boolean signs $z\in\{-1,1\}^n$,
\begin{equation}
 \Phi(z) = \frac{1}{L}\sum_{j=1}^L \sigma_j \prod_{i\in E_j} z_i, \qquad \sigma_j\in\{-1,1\},
\end{equation}
over $L=\mathcal{O}(n)$ triples $E_j$ of distinct indices. By expansion of random 3-uniform hypergraphs~\cite{GrigorievParity,Schoenebeck2008}, there exists a choice of triples and signs such that the true maximum on the Boolean cube is small, $M_0=\max_{z\in\{-1,1\}^n}|\Phi(z)|\le 1/16$, yet there exists a linear functional $\mathcal{L}$ (a \emph{pseudoexpectation}, mimicking an average over nonexistent satisfying assignments) satisfying
\begin{equation}
 \mathcal{L}(1) = \mathcal{L}(\Phi) = 1, \qquad
 \mathcal{L}(|h|^2) \ge 0 \quad (\deg h \le R)
\end{equation}
for $R=\Omega(n)$. Although $\Phi$ is nowhere larger than $1/16$ on real sign assignments, $\mathcal{L}$ behaves as if every parity clause were simultaneously satisfied and remains positive on all squares of degree up to $R$.

Third, we lift $\Phi$ to the continuous hypercube $B$ at total degree $d$. For $1\le K\le 3$, set $D=\lfloor d/3\rfloor$, $b=(K-1)/(1-M_0)$, and $a=1-bM_0$, and define
\begin{equation}
 f(\bx) = a - \tfrac{1}{3} + \tfrac{1}{3}T_d(x_m)
          + b\,\Phi\bigl(T_D(x_1),\ldots,T_D(x_n)\bigr).
 \label{eq:hard-family}
\end{equation}
One readily checks that $\deg f=d$, $\max_B f = a+bM_0 = 1$, $\min_B f \ge 1/15 > 0$, and $\Lambda(f)=a+b=K$ (Appendix~\ref{app:md-sharp}). Varying $x_m$ alone already forces $q\ge d$ for any $\epsilon\le 1/8$.

To capture the dependence on $m$ when $K>2$, fix $x_m=1$ and, for each sign vector $z\in\{-1,1\}^n$, average independently and uniformly over the $D$ roots $w_i=\ee^{\ii\theta_i}$ of $w_i^D=z_i$ [Fig.~\ref{fig:sharp}(b)]. Since $T_D(\cos\theta_i)=\cos(D\theta_i)=z_i$, the target $f(\bx)/2$ is constant under this average with value $G_*(z)=(a+b\Phi(z))/2$. Let $G(z)$ denote the averaged real part of the circuit amplitude $g(w)$. Within each squared amplitude $|{\sum_k c_k w^k}|^2$, cross terms between frequencies in distinct residue classes modulo $D$ average to zero; factoring out one representative monomial from each surviving residue class leaves a Boolean polynomial in $z$ of degree at most $\lfloor 2q/D\rfloor$. Consequently, $1-G(z)$ is a sum of squares of Boolean polynomials of degree at most $2q/D$.

Whenever $2q/D\le R$, positivity of $\mathcal{L}$ enforces $\mathcal{L}(1-G)\ge 0$, i.e., $\mathcal{L}(G)\le 1$. By contrast, $\mathcal{L}(G_*)=(a+b\mathcal{L}(\Phi))/2=K/2>1$ whenever $K>2$ [Fig.~\ref{fig:sharp}(a)]. At zero error ($G=G_*$), this immediately yields a contradiction, forcing $q>RD/2=\Omega(md)$. At positive error $\epsilon>0$, we bound $|\mathcal{L}(G-G_*)|$ by expressing $\mathcal{L}$ via polynomial interpolation over uniform averages on satisfiable $j$-clause subsets ($0\le j\le 4R$). Because $G-G_*$ has Boolean degree at most $q/D$, this interpolation yields
\begin{equation}
 \frac{K-2}{2} \le \mathcal{L}(G_*-G) \le \epsilon\,\exp\!\bigl(\mathcal{O}(q/d)\bigr),
\end{equation}
which implies $q=\Omega\bigl(d\log_+((K-2)/\epsilon)\bigr)$ whenever $2q/D\le R$ [Fig.~\ref{fig:sharp}(c)]. Full details, together with an explicit randomized hypergraph construction whose maximizing vertex is known with high probability, are given in Appendix~\ref{app:md-sharp}.

\section{Exact implementation at the optimal scale}\label{sec:optimal}

At subnormalization $2M$, every target eigenvalue has modulus at most $1/2$, leaving ample amplitude slack in the auxiliary subspace. At the optimal scale $M$, by contrast, the circuit must output unit amplitude at every maximizing point $\bx\in B$ where $|p(\bx)|=M$, forcing all orthogonal ancilla components to vanish simultaneously there. In several variables, these boundary zeros impose rigid algebraic constraints that can render exact finite-query implementation impossible.

\subsection{Weighted sum-of-squares characterization}\label{sec:sos-char}

Fix a common unit eigenvector $\psi$ of $\mathbf{H}$ with eigenvalues $\bx$, and let $J\psi=\ket{0^a}\otimes\psi$ and $P=JJ^\dagger$ denote the ancilla-embedding isometry and zero-ancilla projector, respectively. By Eq.~\eqref{eq:input-block}, every input unitary decomposes orthogonally as
\begin{equation}
 U_j J\psi = x_j J\psi + (I-P)U_j J\psi .
\end{equation}
Since $U_j$ is unitary, the side-space component $(I-P)U_j J\psi$ always has squared norm $1-x_j^2$, independently of the unitary completion, even though its direction inside the $(D_a-1)N$-dimensional orthogonal complement of $P$ is unknown to the circuit.

This conservation of squared norm motivates the following polynomial identity for a proposed polynomial response $g(\bx)$:
\begin{equation}
 \boxed{1 - |g(\bx)|^2 = \|b_0(\bx)\|_2^2
        + \sum_{j=1}^m (1-x_j^2)\|b_j(\bx)\|_2^2 .}
 \label{eq:certificate}
\end{equation}
Here $b_0$ and $b_1,\ldots,b_m$ are finite columns of complex polynomials in $\bx$, with $\|b_0\|_2^2$ denoting the sum of squared moduli of the entries of $b_0$. Physically, $\|b_0\|_2^2$ accounts for residual probability residing in extra zero-ancilla output labels, whereas each weighted term $(1-x_j^2)\|b_j\|_2^2$ accounts for probability routed into the orthogonal subspace $(I-P)U_j J\psi$ of oracle $j$. We call Eq.~\eqref{eq:certificate} a \emph{weighted sum-of-squares (SOS) certificate}. Its order $r$ bounds the polynomial degrees of all output amplitudes,
\begin{equation}
 \deg g,\ \deg b_0 \le r, \qquad \deg b_j \le r-1 \quad (1\le j\le m),
 \label{eq:order-def}
\end{equation}
with $\deg 0=-\infty$ and each factor $1-x_j^2$ contributing two to the total squared-norm degree. Let $\mathcal{Q}_r$ denote the set of polynomials representable as the right-hand side of Eq.~\eqref{eq:certificate} under Eq.~\eqref{eq:order-def}, and let $\mathcal{Q}=\bigcup_{r\ge 0}\mathcal{Q}_r$ (known in real algebraic geometry as a Putinar quadratic module).

\begin{theorem}[Algebraic characterization at optimal normalization]\label{thm:main}
A finite-query uniform circuit implements $p(\mathbf{H})/M$ exactly for all commuting Hermitian contractions and all unitary completions if and only if $g=p/M$ satisfies Eq.~\eqref{eq:certificate} at some finite order. Writing $r$ for the smallest such order,
\begin{equation}
 d \le r \le Q_0(p/M) \le c\,mr,
 \label{eq:exact-main}
\end{equation}
where $c$ is a universal constant and the certificate polynomials $b_0,\ldots,b_m$ yield an explicit circuit.

More generally, for any continuous function $f$ on $B$ and any tolerance $\epsilon\ge 0$, define the minimum certificate order
\begin{equation}
 D_\epsilon(f) = \min\left\{ r :
 \begin{array}{l}
  \exists\,g,\ \deg g \le r,\\
  \|g-f\|_{\infty,B} \le \epsilon,\\
  1-|g|^2 \in \mathcal{Q}_r
 \end{array}\right\},
 \label{eq:order}
\end{equation}
with $\min\varnothing=\infty$. Then
\begin{equation}
 D_\epsilon(f) \le Q_\epsilon(f) \le c\,m D_\epsilon(f).
 \label{eq:main}
\end{equation}
\end{theorem}

Theorem~\ref{thm:main} establishes an exact equivalence between uniform quantum query complexity and real-algebraic certificate order up to a factor of $m$. Necessity holds even for circuits that apply arbitrary gates to the system register between queries, because uniformity over system sizes and completions forces any valid circuit to agree on average with a canonical polynomial recurrence (Sec.~\ref{sec:fixed} and Appendix~\ref{app:budget}). Sufficiency requires preparing all rows of the certificate coherently with intact relative phases and amplifying the resulting isometry (Sec.~\ref{sec:general-synthesis} and Appendix~\ref{app:main}).

\subsection{Univariate contrast and separation of degree, certificate order, and query count}\label{sec:degree-vs-order}

In a single variable ($m=1$), polynomial degree completely determines the certificate order and determines the query complexity up to a constant factor. For every complex polynomial $g$ of degree $d$ with $|g(x)|\le 1$ on $[-1,1]$, classical univariate factorization (the Fej\'er--Riesz theorem~\cite{FejerRiesz}) guarantees real polynomials $a,b$ with $\deg a\le d$ and $\deg b\le d-1$ satisfying
\begin{equation}
 1 - |g(x)|^2 = a(x)^2 + (1-x^2)b(x)^2,
\end{equation}
so $D_0(g)=d$ unconditionally. Moreover, because coherent bypasses accommodate mixed parity, every real univariate contraction satisfies $Q_0(g)=d$, whereas for complex coefficients the query count obeys $d\le Q_0(g)\le 3d$ (Proposition~\ref{prop:angles}, Appendix~\ref{app:angles}).

In $m\ge 2$ variables, by contrast, all three quantities in the chain
\begin{equation}
 d \le D_0(f) \le Q_0(f)
\end{equation}
can separate dramatically:
\begin{enumerate}
 \item \emph{Certificate order versus query count at $d=1$.} For $p(x,y)=x+\ii y$, we have $M=\sqrt{2}$ and the order-$1$ identity
 \begin{equation}
  1 - \left|\frac{x+\ii y}{\sqrt{2}}\right|^2 = \frac{1-x^2}{2} + \frac{1-y^2}{2},
  \label{eq:two-example}
 \end{equation}
 so $d=D_0(p/\sqrt{2})=1$. Nevertheless, as shown in Sec.~\ref{sec:linear}, the exact query count is $Q_0(p/\sqrt{2})=3$: while Eq.~\eqref{eq:certificate} fixes the required output norms, a circuit must also route those amplitudes coherently into the target subspace.
 \item \emph{Unbounded gap between degree and certificate order at fixed $m$ and $d$.} For $0<t\le 1$, consider the real degree-$4$ bivariate family
 \begin{equation}
  p_t(x,y) = 1 - \frac{2\bigl[1-(1-x^2)(1-y^2)\bigr]}{1+t},
 \end{equation}
 which satisfies $\|p_t\|_{\infty,B}=1$. Although every $p_t$ is finitely implementable at optimal normalization, both its certificate order $D_0(p_t)$ and its exact query count $Q_0(p_t)$ diverge as $\Theta(t^{-1/4})$ as $t\to 0^+$ (Theorem~\ref{thm:quartic}, Appendix~\ref{app:quartic}).
 \item \emph{Dimension-dependent gap between certificate order and query count.} The factor of $m$ relating $D_\epsilon(f)$ and $Q_\epsilon(f)$ in Eq.~\eqref{eq:main} cannot be dropped in general. In Appendix~\ref{app:cubic} (Theorem~\ref{thm:cubic}), we construct explicit real cubic polynomials $F_n$ on $m=3n$ variables (for every odd prime $n$) with $\|F_n\|_{\infty,B}=1$ and fixed certificate order $D_0(F_n)=3$, whose query complexity nevertheless grows polynomially with dimension: $Q_\epsilon(F_n)=\Omega(m^{1/12})$ for all $\epsilon\le n^{-1/2}$.
\end{enumerate}

\subsection{Exact obstructions and worst-case \texorpdfstring{$(\epsilon+\delta)^{-1/4}$}{(epsilon+delta)\textasciicircum(-1/4)} scaling}\label{sec:approach-opt}

The breakdown of exact optimal-scale QSP occurs already at degree two in two variables. Compare the complementary real quadratics
\begin{equation}
 b(x,y) = \frac{(1-x)(1-y)}{4}, \qquad u(x,y) = 1 - b(x,y),
 \label{eq:opening}
\end{equation}
both mapping $[-1,1]^2$ onto $[0,1]$ with optimal scale $M=1$. Because $b$ factors into two univariate contractions $(1-x)/2$ and $(1-y)/2$, it is implemented exactly in $Q_0(b)=2$ queries. Writing $u=(3+x+y-xy)/4$ gives $\Lambda(u)=3/2$, so at scale $2M$ direct LCU likewise achieves $Q_0(u/2)=2$. At unit scale $M=1$, however, $u$ attains its maximum along the two intersecting boundary edges $x=1$ and $y=1$, which violates the weighted-SOS condition Eq.~\eqref{eq:certificate} at every finite order (Sec.~\ref{sec:boundary}). Consequently, $Q_0(u)=\infty$.

Approaching the optimal scale by relaxing either the block error ($\epsilon>0$) or the normalization ($\delta>0$) yields a sharp worst-case quartic-root scaling law at fixed dimension and degree.

\begin{theorem}[Precision and slack scaling at fixed $m,d$]\label{thm:worst}
Fix $m,d\ge 2$. For all $\epsilon,\delta\ge 0$ satisfying $0<\epsilon+\delta\le 1/4$,
\begin{equation}
 \sup_{\substack{\deg f\le d\\ \|f\|_{\infty,B}\le 1}}
 Q_\epsilon\!\left(\frac{f}{1+\delta}\right)
 = \Theta_{m,d}\!\left((\epsilon+\delta)^{-1/4}\right).
 \label{eq:fixed-worst}
\end{equation}
The same asymptotic scaling is attained by the single bivariate quadratic $u$ in Eq.~\eqref{eq:opening} with absolute implied constants.
\end{theorem}

For the upper bound, set $\rho=\epsilon+\delta$. An exact circuit for $f/(1+\rho)$ already approximates $f/(1+\delta)$ within block error $\epsilon$, and degree bounds for weighted sum-of-squares decompositions on the hypercube~\cite{OptSOS} yield $\mathcal{O}_{m,d}(\rho^{-1/4})$ queries (Appendix~\ref{app:main}).

The lower bound has a transparent explanation based on two successive square roots (proved in Appendix~\ref{sec:precision}). Any $q$-query approximation $g$ to $u$ within error $\rho$ yields a weighted polynomial column $V(x,y)=\col\bigl(a,\sqrt{1-x^2}\,c,\sqrt{1-y^2}\,e\bigr)$ (with polynomial blocks $a,c,e$ of degrees at most $q,q-1,q-1$) whose squared norm $H=1-\operatorname{Re}g=\|V\|^2$ is a polynomial approximating $b(x,y)$ within $\rho$. Because $b$ vanishes along $x=1$ and $y=1$, taking the first square root forces $\|V\|=\mathcal{O}(\sqrt{\rho})$ on both edges, whereas along the diagonal $x=y=t$ we have $\|V(t,t)\|\approx (1-t)/2$. Subtracting the edge values produces $D(t)=V(t,t)-V(1,t)-V(t,1)+V(1,1)$, so that $R(t)=4\|D(t)\|^2/(1-t)^2$ extends to a real polynomial of degree at most $2q-2$ satisfying $R(1)=0$ while staying close to $1$ on $[-1,1-h]$ with $h=\Theta(\sqrt{\rho})$. Extrapolating a bounded polynomial from $[-1,1-h]$ across the gap of width $h$ to $t=1$ introduces the second square root via Chebyshev growth, forcing $q=\Omega(h^{-1/2})=\Omega(\rho^{-1/4})$.

Crucially, this $\Theta(\epsilon^{-1/4})$ scaling relies on direct access to the commuting constituents $H_1$ and $H_2$. If instead a circuit is given black-box access only to a pre-scaled block encoding of $u(H_1,H_2)/\alpha$ for a fixed $\alpha>1$, then recovering $u$ to accuracy $\epsilon$ requires $\Theta_\alpha\bigl(1/[\epsilon\log(1/\epsilon)]\bigr)$ calls (Theorem~\ref{thm:amp}, Appendix~\ref{app:amp}). Direct access to the commuting coordinates thus delivers a nearly fourth-power speedup in precision over black-box amplification of a scaled output block.

\section{Circuit synthesis and fixed-budget semidefinite testing}\label{sec:budget}

We now show how to compile weighted sum-of-squares certificates into concrete quantum circuits, beginning with an illustrative two-variable circuit before describing the general $\mathcal{O}(mr)$ synthesis algorithm and the exact fixed-query SDP characterization.

\subsection{Three-query optimal synthesis of a complex sum}\label{sec:synthesis}

Consider the basic factor $(H_1+\ii H_2)/\sqrt{2}$ from Eq.~\eqref{eq:intro-product}. Define the side-space operators
\begin{equation}
 G_j = (I-P)U_j J, \qquad G_j^\dagger G_j = I - H_j^2,
 \label{eq:unused}
\end{equation}
where $G_j^\dagger G_j = J^\dagger U_j^\dagger(I-JJ^\dagger)U_j J = I - H_j^2$ fixes the norm of $G_j\psi$ for every joint eigenstate $\psi$, regardless of the unknown unitary completion. Guided by the order-$1$ certificate in Eq.~\eqref{eq:two-example}, we adjoin $G_1$ and $G_2$ on orthogonal output labels to assemble the operator column
\begin{equation}
 V = \frac{1}{\sqrt{2}}
     \begin{pmatrix} H_1+\ii H_2 \\ G_1 \\ G_2 \end{pmatrix}.
 \label{eq:small-column}
\end{equation}
Because the three rows occupy orthogonal label subspaces and $[H_1,H_2]=0$ cancels the cross term $\ii[H_1,H_2]$ in $(H_1-\ii H_2)(H_1+\ii H_2)$, the column is an exact isometry:
\begin{equation}
 2V^\dagger V = H_1^2 + H_2^2 + (I-H_1^2) + (I-H_2^2) = 2I.
\end{equation}
No inner products between the unknown directions $G_1\psi$ and $G_2\psi$ ever appear.

\begin{figure}[tbp]
\centering
\includegraphics[page=2,width=\columnwidth]{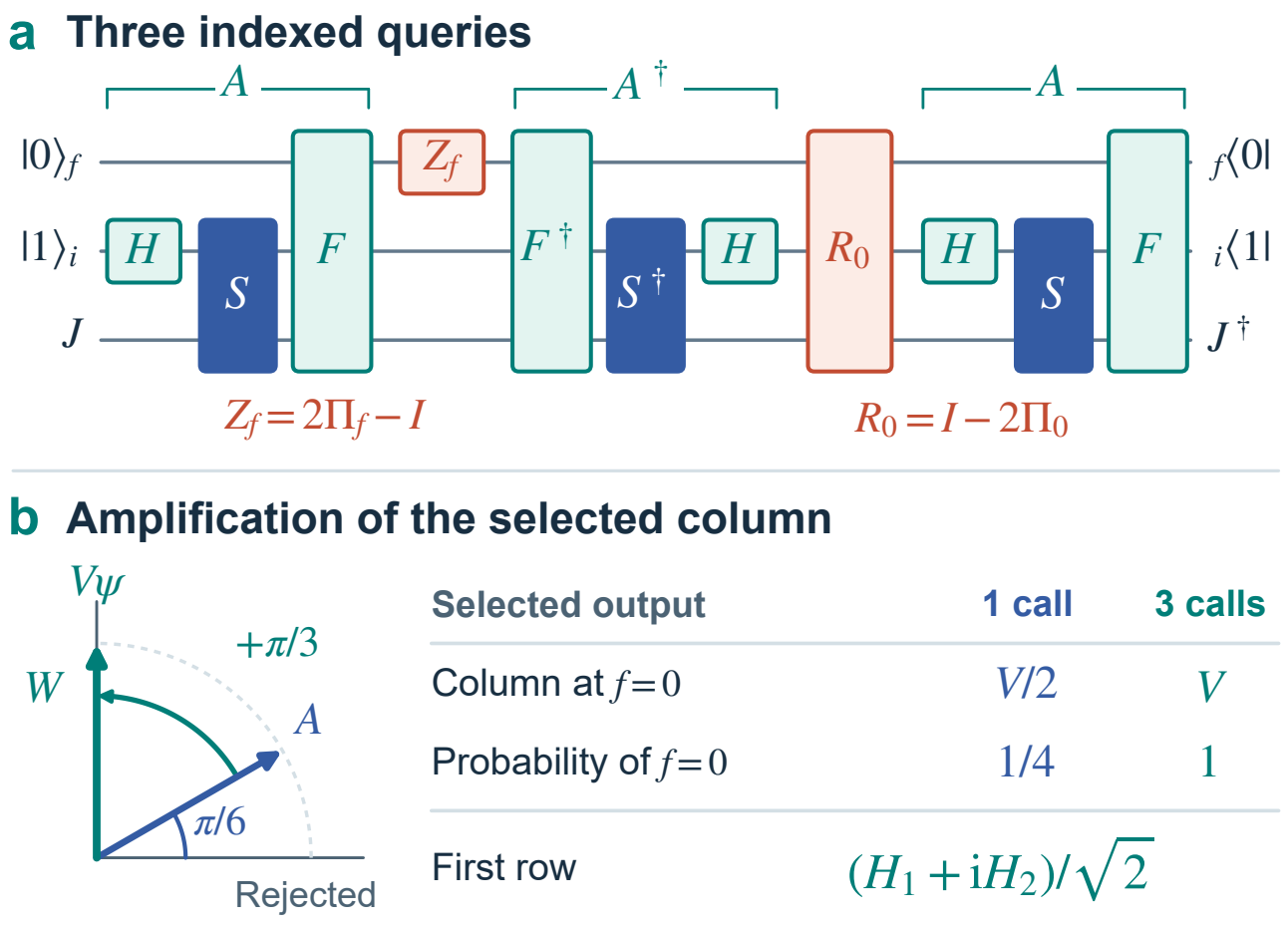}
\caption{\label{fig:sum}Three-query optimal circuit for $(H_1+\ii H_2)/\sqrt{2}$. (a) Time runs left to right: $H$ is the Hadamard gate on index labels $\{1,2\}$, $S=\diag(U_1,U_2)$, and $F$ implements the flag contraction of Table~\ref{tab:column}. Here $\Pi_f$ projects onto flag $f=0$, and $\Pi_0$ projects onto the initial input subspace. (b) For every unit input $\psi$, the one-query preparation $A$ produces a state at angle $\pi/6$ from the rejected subspace; a single round of reflections triples this angle to $\pi/2$, recovering the full isometry $V\psi$.}
\end{figure}

A single indexed query prepares $V/2$ coherently. Starting in the index state $(\ket{1}+\ket{2})/\sqrt{2}$, we apply $\SEL$ followed by a known flag unitary $F$ controlled on the zero-ancilla projector $P$. On $P$, $F$ linearly combines labels $1$ and $2$ with weights $(1,\ii)/2$ into label $1$ with flag $f=0$; on $I-P$, $F$ preserves both labels and attenuates each by $1/2$ into flag $f=0$ (Table~\ref{tab:column}; explicit dilation in Appendix~\ref{app:linear}). Writing $A$ for this one-query preparation, $\Pi_f$ for the flag-zero projector, and $\Pi_0$ for the initial subspace projector (flag $0$, index $1$, and zero input ancillas), the full circuit is
\begin{equation}
 W = A(I-2\Pi_0)A^\dagger(2\Pi_f-I)A .
 \label{eq:sum-full}
\end{equation}
Because $V$ is an isometry, every nonzero singular value of $\Pi_f A \Pi_0$ equals exactly $1/2$, placing every input state at the uniform angle $\arcsin(1/2)=\pi/6$ from the rejected subspace [Fig.~\ref{fig:sum}(b)]. One round of oblivious amplitude amplification~\cite{BHMT,BCCKS,GSLW} triples this angle to $\pi/2$, implementing $V$ exactly in three queries with direction sequence $(+,-,+)$. Post-selecting the first row yields $(H_1+\ii H_2)/\sqrt{2}$. Amplifying the entire isometric column $V$ rather than the target row alone is essential, because the singular values of $(H_1+\ii H_2)/\sqrt{2}$ vary continuously across $[0,1]$.

\begin{table}[tbp]
\caption{\label{tab:column}Selected output amplitudes of the one-query preparation $A$ in Fig.~\ref{fig:sum}, written as operators on the system state (suppressing the common embedding $J$ in the first row).}
\centering
\small
\setlength{\tabcolsep}{4pt}
\begin{tabular}{@{}lll@{}}
\toprule
Output sector & After $\SEL$ & After flag $F$ \\
\midrule
Zero ancillas ($P$) & $(H_1,H_2)/\sqrt{2}$ & $(H_1+\ii H_2)/(2\sqrt{2})$ \\
Other ($I-P$), label 1 & $G_1/\sqrt{2}$ & $G_1/(2\sqrt{2})$ \\
Other ($I-P$), label 2 & $G_2/\sqrt{2}$ & $G_2/(2\sqrt{2})$ \\
\bottomrule
\end{tabular}
\end{table}

\subsection{General synthesis from a weighted SOS certificate}\label{sec:general-synthesis}

Given a target polynomial $g$ and a candidate order $r\ge 1$, testing for an order-$r$ certificate reduces to a finite semidefinite program. Let $z_r(\bx)$ be the column of all monomials of total degree at most $r$, of length $\binom{m+r}{r}$. Matching polynomial coefficients in
\begin{equation}
 1 - |g(\bx)|^2 = z_r^\dagger X_0 z_r + \sum_{j=1}^m (1-x_j^2)\,z_{r-1}^\dagger X_j z_{r-1}
\end{equation}
with $X_0,\ldots,X_m\succeq 0$ imposes linear constraints on positive semidefinite matrices (as in Lasserre's sum-of-squares hierarchy~\cite{Lasserre}). Any Cholesky or spectral factorization $X_j=B_j^\dagger B_j$ yields the certificate columns $b_0=B_0 z_r$ and $b_j=B_j z_{r-1}$ ($j\ge 1$), with entries $b_{jk}$. Placing the corresponding operator rows on orthogonal output labels,
\begin{equation}
 \Psi = \col\!\Bigl(g(\mathbf{H}),\, b_0(\mathbf{H}),\, \bigl(G_j b_{jk}(\mathbf{H})\bigr)_{j,k}\Bigr),
 \label{eq:rows}
\end{equation}
produces an exact isometry $\Psi^\dagger\Psi=I$. Crucially, in the last group each polynomial $b_{jk}(\mathbf{H})$ acts \emph{before} $G_j$: all polynomial factors preserve the joint eigenstate $\psi$, so $G_j$ enters $\Psi^\dagger\Psi$ solely through $G_j^\dagger G_j=I-H_j^2$.

Synthesizing $\Psi$ in $\mathcal{O}(mr)$ queries independently of the polynomial coefficient magnitudes proceeds in five stages (proved in full in Appendices~\ref{app:construction} and~\ref{app:synthesis}):
\begin{enumerate}
 \item \emph{Hermitian reflection lift.} Using one auxiliary qubit initialized and selected in $\ket{+}$, lift each $U_j$ to the Hermitian reflection
 \begin{equation}
  R_j = \begin{pmatrix} 0 & U_j \\ U_j^\dagger & 0 \end{pmatrix},
 \end{equation}
 which preserves the encoded block $H_j$, costs at most two indexed queries, and replaces $G_j$ in Eq.~\eqref{eq:rows} by the orthogonal reflection defect with the same squared-norm identity $I-H_j^2$.
 \item \emph{Radial rescaling and smoothed Fourier grid.} Shrinking each coordinate by $1/\cosh(1/(4r))$ and writing $\cos\theta_j = x_j/\cosh(1/(4r))$ keeps $\sin\theta_j\ge 1/(8r)$ bounded away from zero throughout $B$, while Chebyshev ray extrapolation bounds the pointwise norm of the rescaled column by $\cosh(1/4)$. Extending single-variable angle-free Fourier interpolation~\cite{Alase}, we convolve with a smooth frequency window of Euclidean radius $\mathcal{O}(r\sqrt{m})$ and invert this smoothing operator explicitly on all target frequencies of $\ell_1$-norm at most $r$. This produces an exact finite-grid quadrature identity whose loaded grid vectors have norm strictly below $\sqrt{2}$, completely eliminating any dependence on the coefficient $\ell_1$-norm.
 \item \emph{Coherent return with a shared retry budget.} Applying quantum walks on variable $i$ before moving to variable $j$ risks leaving amplitude in the unknown orthogonal subspace of $R_i$. Superposing walk lengths $1,\ldots,16r$ returns that amplitude coherently to the signal space with failure probability at most $3/4$ per attempt. Rather than budgeting retries independently per coordinate (which would cost $\mathcal{O}(m^2 r)$ queries), all $m$ coordinates share a single total retry budget $b=32m$.
 \item \emph{Exact summation of stopped histories.} Truncating at $b=32m$ failures would normally leave an exponentially small error. Instead, we partition all histories reaching the $b$th failure (total failure count at least $b$) by their per-coordinate failure counts upon stopping, factor out the exponentially small stopping weight, and evaluate the exact closed-form geometric series of all remaining histories using bounded single-variable polynomial channels. Because the total weight of all correction branches is below $\sqrt{2}\,24^{-m}$, combining the main and correction branches keeps the total query count at $\mathcal{O}(mr)$ with strictly zero block error.
 \item \emph{Exact amplification.} The combined circuit prepares $\Psi/3$ (and, in the scalar version without $G_j$ rows, prepares $f(\mathbf{H})/2$ directly, proving Eq.~\eqref{eq:twice}). Attenuating $\Psi/3$ to $\sin(\pi/10)\,\Psi$ and applying two rounds of oblivious amplitude amplification multiplies the angle by five to $\pi/2$, recovering $\Psi$ exactly in $\mathcal{O}(mr)$ queries and establishing Theorem~\ref{thm:main}.
\end{enumerate}

To obtain the $\mathcal{O}(md/\sqrt{\delta})$ bound of Eq.~\eqref{eq:slack} for $0<\delta<1$, set $L=\lceil 1/\sqrt{\delta}\rceil$ and pair $f$ with a degree-$2Ld$ polynomial approximation to $\sqrt{1-|f|^2}$ so that their squared norms sum within $L^{-2}$ of unity. Two amplification rounds produce an exact polynomial $g$ of degree $\mathcal{O}(Ld)$ whose residual $f-g$ satisfies $\|f-g\|_{\infty,B}\le 1/(2L^2)$. Synthesizing the contraction $2L^2(f-g)$ in $\mathcal{O}(mLd)$ queries by Eq.~\eqref{eq:twice} yields the exact block $L^2(f-g)$, and combining $g$, $L^2(f-g)$, and a zero block with nonnegative weights gives
\begin{equation}
 \frac{g + L^{-2}\bigl[L^2(f-g)\bigr] + (\delta - L^{-2})\,0}{1+\delta} = \frac{f}{1+\delta},
\end{equation}
canceling the residual with zero block error (Appendix~\ref{app:syn-slack}).

\emph{Gate complexity at $2M$.} The smooth window in step 2 uses $\mathcal{O}(d\sqrt m)$ grid points per coordinate. For the scalar target, one can instead prepare and select uniform frequency states on two nested integer $\ell_1$ balls of radii $4md$ and $4md+d$. Every frequency of the rescaled grid function shifts the inner ball into the outer one. All Fourier coefficients therefore acquire the same factor, which can be removed by a single rescaling. This lets the circuit evaluate $f$ directly at the address in the grid register, without storing a table of multivariate grid values.

\begin{gatecost}[Exact synthesis for compact inputs]
Suppose $f=p/M$ of degree at most $d\ge1$ is supplied as a product of affine matrices of description length $S$ as in Appendix~\ref{app:compact}. Then $f(\mathbf H)/2$ can be implemented exactly with $\mathcal{O}(md)$ indexed queries and a number of ideal gates and work qubits polynomial in $m,d,S$ and the oracle register size.
\end{gatecost}

This includes sparse Chebyshev expansions with efficiently specified normalized coefficients and the finite matrix representation of Ref.~\cite[Eq.~(2.10)]{Shen}. Appendix~\ref{app:windows} proves the result by correcting the finite arithmetic exactly and extends it to rational $0<\delta\le1$ with the query bound of Eq.~\eqref{eq:slack}. Computing $M$ is a separate problem.

\subsection{Exact fixed-budget semidefinite test and gate extraction}\label{sec:fixed}

Theorem~\ref{thm:main} settles finite-query implementability up to a factor of $m$. To determine the exact minimum query budget $q$ and extract optimal gates for a prescribed direction sequence $w\in\{+,-\}^q$ of calls to $\SEL$ and $\SEL^\dagger$ (with input labels free to enter in superposition), we track the exact evolution of polynomial amplitudes across each call.

On a joint eigenstate $\psi$ with $s_j=\sqrt{1-x_j^2}>0$, define the unit side vectors $\eta_{j,+}=(I-P)U_j J\psi/s_j$ and $\eta_{j,-}=(I-P)U_j^\dagger J\psi/s_j$. Applying $U_j$ to $U_j^\dagger J\psi=x_j J\psi+s_j\eta_{j,-}$ yields $U_j\eta_{j,-}=s_j J\psi - x_j\eta_{j,+}$. Thus a forward query on oracle $j$ mixes the central component $a\,J\psi$ and incoming side component $s_j b\,\eta_{j,-}$ into central and outgoing side amplitudes obeying the polynomial update
\begin{equation}
 \begin{pmatrix} a \\ b \end{pmatrix}
 \longmapsto
 \begin{pmatrix} x_j a + (1-x_j^2)b \\ a - x_j b \end{pmatrix},
 \label{eq:body-update}
\end{equation}
while an inverse query exchanges the roles of $\eta_{j,-}$ and $\eta_{j,+}$ with the identical coefficient matrix. At $s_j=0$ only the central component persists, so Eq.~\eqref{eq:body-update} applies uniformly for all $x_j\in[-1,1]$ and all ancilla dimensions. Every step preserves $|a|^2+(1-x_j^2)|b|^2$, and after $q$ calls the central amplitudes have degree at most $q$ while the side coefficients after factoring out $s_j$ have degree at most $q-1$, directly recovering the certificate Eq.~\eqref{eq:certificate}.

Expanding each amplitude column in the monomial basis $z_t(\bx)$ as $Az_t$, two successive amplitude arrays $A$ and $B$ are connected by an input-independent unitary on padded workspace labels if and only if their Gram matrices coincide: $A^\dagger A = B^\dagger B$. Because Eq.~\eqref{eq:body-update} acts linearly on the monomial coefficients, tracking the Gram matrices of the central and side groups across all $q$ layers yields a finite system of linear matrix inequalities whose projection onto the final output polynomial defines the reachable set $\mathcal{P}_w$ (Appendix~\ref{app:budget}).

\begin{theorem}[Exact fixed-schedule SDP characterization]\label{thm:budget}
For every $q\ge 0$ and direction word $w\in\{+,-\}^q$, the set $\mathcal{P}_w$ is a compact projection of a finite system of linear matrix inequalities and consists precisely of the polynomials uniformly implementable by circuits with schedule $w$. For any continuous $f$ on $B$, the minimum uniform error at schedule $w$ is
\begin{equation}
 E_w(f) = \min_{g\in\mathcal{P}_w} \|f-g\|_{\infty,B}.
 \label{eq:budget}
\end{equation}
\end{theorem}

Any feasible SDP solution for a polynomial $g\in\mathcal{P}_w$ compiles directly into quantum gates: factoring each layer's Gram matrix defines an explicit isometry $Av\mapsto Bv$, which extends to a unitary decomposable into elementary two-level rotations (Appendix~\ref{sec:gates}).

Crucially, the converse direction of Theorem~\ref{thm:budget} rules out any advantage from general circuits that swap the system state into workspace and probe the oracles with arbitrary ancilla states. By hiding the common eigenvector and side directions in independent Haar-random subspaces in dimension $N$ with $D_a\ge 2q+1$, we show that the averaged output amplitude of any $q$-query circuit differs from a polynomial in $\mathcal{P}_w$ by at most $2q^2/N$, independently of workspace dimension (Appendix~\ref{app:budget}); taking $N\to\infty$ and invoking compactness of $\mathcal{P}_w$ establishes Eq.~\eqref{eq:budget}. Moreover, the same hardness persists even when each input block encoding has only a single ancilla qubit ($D_a=2$): for $q\ge 1$ and $N\ge 1+2mq$, the finite-dimensional error gap is bounded by $4q^3/(N-1)$ (Theorem~\ref{thm:onebit}, Appendix~\ref{app:budget}).

Defining the optimal $q$-query error $E_q(f)=\min_{|w|=q}E_w(f)$ and the minimum exact $q$-query normalization $\nu_q(p)=\inf\{C>0 : Q_0(p/C)\le q\}$, we obtain a tight finite-budget framework; for instance, $p=x+\ii y$ satisfies $\nu_1(p)=\nu_2(p)=2$ and $\nu_3(p)=\sqrt{2}$ (Sec.~\ref{sec:linear}).

\section{Geometric decision criteria and input-model separations}\label{sec:tests}

While the semidefinite hierarchy of Sec.~\ref{sec:general-synthesis} certifies implementability whenever a finite order $r$ is feasible, infeasibility at level $r$ rules out only orders up to $r$ and cannot alone prove $Q_0(f)=\infty$. For two broad and practically important classes, real quadratic polynomials and univariate polynomials of a normal matrix, we overcome this barrier with complete, finite geometric tests evaluated directly at the maximizing points of $|f|$.

\subsection{Complete geometric criterion for real quadratics}\label{sec:boundary}

For a real polynomial $f$ mapping $B$ into $[-1,1]$, define the two nonnegative endpoint gaps $h=1-f$ and $h=1+f$. The identities
\begin{equation}
 1\pm f = \tfrac{1}{2}\bigl[(1\pm f)^2 + 1 - f^2\bigr]
 \label{eq:gap-identity}
\end{equation}
and $1-f^2 = \frac{1}{2}(1-f)(1+f)^2 + \frac{1}{2}(1+f)(1-f)^2$ show that $1-f^2\in\mathcal{Q}$ holds if and only if both gaps $1-f$ and $1+f$ lie in $\mathcal{Q}$. When $\deg f\le 2$, both gaps are themselves quadratic, allowing a complete characterization via a local-to-global theorem for weighted sum-of-squares decompositions (Scheiderer's principle~\cite{Sch,Le}).

\begin{figure*}[tb]
\centering
\includegraphics[page=3,width=.98\textwidth]{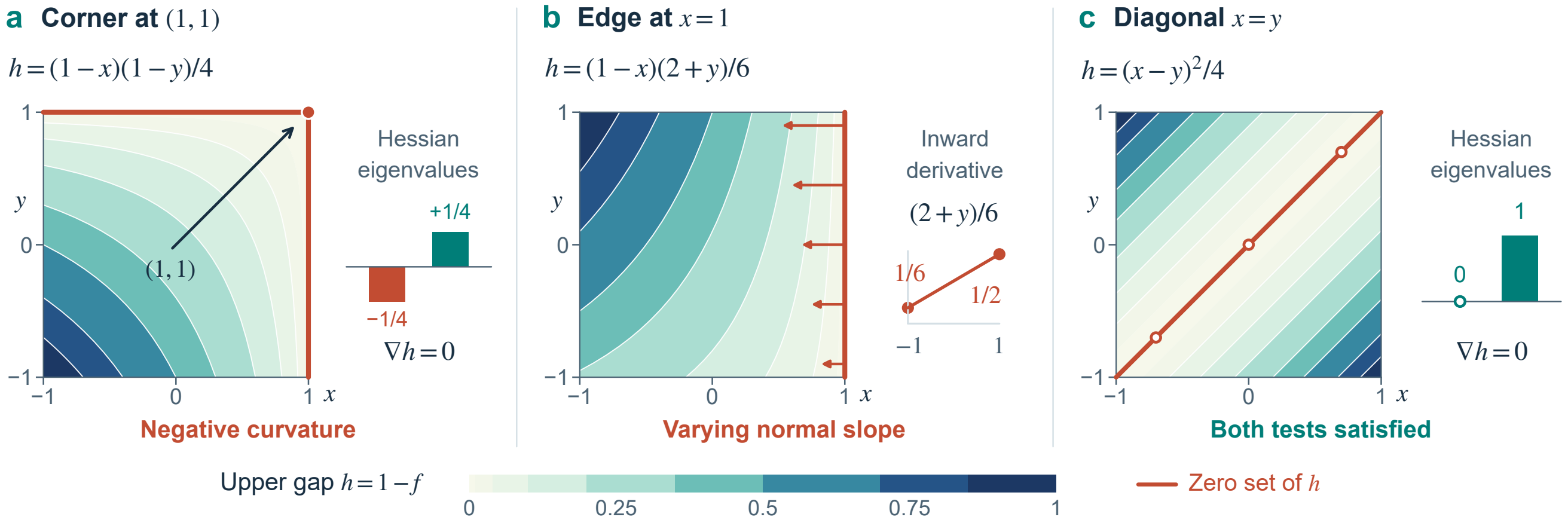}
\caption{\label{fig:geometry}Geometric tests for exact optimal-scale implementability on the zero set (red) of $h=1-f$ over $[-1,1]^2$.
(a) For $f=u=1-(1-x)(1-y)/4$, the full gradient of $h=1-f$ vanishes at $(1,1)$ while $\nabla^2 h$ is indefinite, violating condition~1 of Theorem~\ref{thm:geometry}.
(b) For $f=v=1-(1-x)(2+y)/6$, the pointwise restricted Hessian of $h$ passes everywhere, but the inward slope $(2+y)/6$ varies along the zero edge $x=1$ (arrows), violating condition~2.
(c) For $f=1-(x-y)^2/4$, the gradient of $h=1-f$ vanishes identically along the zero diagonal and $\nabla^2 h$ is positive semidefinite, passing both criteria and admitting an exact circuit.}
\end{figure*}

\begin{theorem}[Geometric criterion for real quadratics]\label{thm:geometry}
Let $f$ be a real polynomial on $B=[-1,1]^m$ with $\deg f\le 2$ and $\|f\|_{\infty,B}\le 1$. Then $Q_0(f)<\infty$ if and only if both endpoint gaps $h=1-f$ and $h=1+f$ satisfy:
\begin{enumerate}
 \item \emph{Point condition:} At every zero $z\in B$ of $h$, letting $I=\{i : \partial_i h(z)=0\}$, the principal Hessian submatrix $(\nabla^2 h)_{I,I}$ is positive semidefinite.
 \item \emph{Segment condition:} Along every nontrivial line segment of zeros of $h$ contained in $B$, the full gradient $\nabla h$ is constant.
\end{enumerate}
\end{theorem}

Both conditions have direct geometric meaning. For $u$ in Eq.~\eqref{eq:opening}, writing inward corner coordinates $x'=1-x$ and $y'=1-y$ gives $1-u=x'y'/4$. By Eq.~\eqref{eq:gap-identity}, any certificate in Eq.~\eqref{eq:certificate} for $1-u^2$ induces a weighted-SOS representation in $\mathcal{Q}$ for $1-u=x'y'/4$. Vanishing constant and linear terms at $(x',y')=(0,0)$ force both unweighted and weighted square factors to vanish at the origin; because the weights $x'(2-x')$ and $y'(2-y')$ contribute an additional linear factor, all weighted terms start at degree three. The quadratic part $x'y'/4$ must therefore be a sum of squares of linear forms on all of $\R^2$, which is impossible because $x'y'$ changes sign outside the positive quadrant [Fig.~\ref{fig:geometry}(a)].

The segment condition captures a global obstruction along boundary faces. For $v(x,y)=1-(1-x)(2+y)/6$, the gap $h=1-v$ vanishes on the edge $x=1$, where the pointwise restricted Hessian passes trivially, yet the inward derivative $(2+y)/6$ varies along the edge [Fig.~\ref{fig:geometry}(b)]. Because an SOS representation fixes the sign of $\partial_x h$ along the entire affine extension of the edge $x=1$, a nonconstant affine slope is ruled out. By contrast, for $f=1-(x-y)^2/4$ the gap $h=1-f=(x-y)^2/4$ has constant zero gradient along its zero diagonal and a positive semidefinite Hessian $\nabla^2 h$ [Fig.~\ref{fig:geometry}(c)]; more generally, every convex or concave quadratic bounded by $1$ on $B$ passes both conditions. Appendix~\ref{app:geometry} proves Theorem~\ref{thm:geometry} and gives a finite algorithm to check both conditions on $B$.

\subsection{Four-corner criterion for polynomials of a normal matrix}\label{sec:rectangle}

A matrix $A$ is normal if and only if its Hermitian real and imaginary parts $(A+A^\dagger)/2$ and $(A-A^\dagger)/(2\ii)$ commute. Suppose we have separate block encodings of these centered, rescaled Hermitian parts, so that
\begin{equation}
 A = z_c I + s H_1 + \ii t H_2, \qquad
 \mathcal{R} = z_c + [-s,s] + \ii[-t,t]
\end{equation}
for known center $z_c\in\C$ and half-widths $s,t>0$. Any single-variable complex polynomial $P(z)$ then defines a bivariate polynomial $p(x,y)=P(z_c+sx+\ii ty)$ on $[-1,1]^2$ with optimal normalization $M=\max_{z\in\mathcal{R}}|P(z)|$. Remarkably, checking whether $P(A)/M$ admits an exact finite-query circuit reduces to evaluating the derivative $P'$ at just the four corners of $\mathcal{R}$.

\begin{proposition}[Four-corner criterion for normal matrices]\label{prop:rectangle}
For any nonconstant complex polynomial $P$, a finite exact circuit for $P(A)/M$ exists if and only if every corner $z_0$ of the rectangle $\mathcal{R}$ obeys
\begin{equation}
 |P(z_0)| = M \quad\Longrightarrow\quad P'(z_0)\ne 0 .
 \label{eq:corner}
\end{equation}
Whenever Eq.~\eqref{eq:corner} fails, the query complexity at fixed $P$ and $\mathcal{R}$ satisfies, as $\epsilon+\delta\to 0^+$,
\begin{equation}
 Q_\epsilon\!\left(\frac{p}{(1+\delta)M}\right)
 = \Theta_{P,\mathcal{R}}\!\left((\epsilon+\delta)^{-1/4}\right).
\end{equation}
\end{proposition}

By the maximum modulus principle, $|P|$ attains its maximum $M$ only at finitely many points on the boundary of $\mathcal{R}$, which are easily found by maximizing the single-variable real polynomial $|P|^2$ along each of the four edges. The necessity of Eq.~\eqref{eq:corner} follows from a clean angle comparison. Expanding $P(z_0+w)=P(z_0)+a w^k+\mathcal{O}(|w|^{k+1})$ ($a\ne 0$, $k\ge 1$) at a boundary maximum $z_0$, the leading term of $1-|P(z_0+w)/M|^2$ is proportional to $\operatorname{Re}\bigl(-\overline{P(z_0)}\,a w^k\bigr)$, which remains nonnegative over a sector of angular width at most $\pi/k$. Because the inward directions span angle $\pi$ along an open edge and $\pi/2$ at a corner, $k=1$ holds automatically on every open edge, and $k=2$ ($P'(z_0)=0$) can occur only at a corner. At a stationary corner, the quadratic term vanishes along both incident edges and reduces to $\lambda x'y'$ in inward corner coordinates, reproducing the exact obstruction of $u$. Conversely, when $P'(z_0)\ne 0$ at every maximizing corner, every boundary maximum has a positive inward first derivative, guaranteeing local sum-of-squares expansions at every maximum and hence a global certificate by Scheiderer's local-to-global principle (Appendix~\ref{app:rectangle}, which also exhibits an explicit cubic attaining this stationary-corner obstruction).

\subsection{Exponential separation by input access model}\label{sec:access-sep}

The optimal exact normalization depends strongly on whether commuting coordinates are supplied separately or packed into a single block encoding. Consider the normal-matrix transport polynomial of Ref.~\cite{WangNTOBE},
\begin{equation}
 A = \frac{1}{2}\!\left(I - \frac{H_1+\ii H_2}{\sqrt{2}}\right),
 \qquad P(z) = (1-2z)^d,
 \label{eq:transport}
\end{equation}
whose class spectral norm is $M=1$. Given separate block encodings of $H_1$ and $H_2$, the three-query circuit of Sec.~\ref{sec:synthesis} encodes $I-2A=(H_1+\ii H_2)/\sqrt{2}$ at unit scale, so chaining $d$ copies with fresh ancillas implements $P(A)$ exactly at optimal normalization $M=1$ in $3d$ queries.

Suppose instead that a circuit receives only an arbitrary unit-normalized block encoding of $A$ (together with controlled and inverse calls). As proved in Appendix~\ref{app:packed}, the smallest exact normalization achievable by \emph{any} finite-query circuit jumps exponentially to $3^d$ (attained by $d$-fold LCU). Because the promised eigenvalue square of $A$ contains a real interval of scalar contractions $x=\cos\theta$, exact agreement of a trigonometric-polynomial circuit amplitude with $(1-2\cos\theta)^d/C$ on that interval forces identity for all real $\theta$ by analytic continuation; evaluating at $\theta=\pi$ then forces $3^d/C\le 1$. (Allowing nonzero block error $\epsilon>0$ breaks this exact continuation barrier and permits constant normalization $4$ using numerical-range information~\cite[Theorem~3]{WangNTOBE}.) This contrast highlights how separately exposed Hermitian coordinates unlock exact norm-tight synthesis impossible from a single packed oracle.

\section{Compact optimal circuits and compositional reuse}\label{sec:explicit}

Although worst-case multivariate synthesis scales as $\Theta(md)$, polynomials possessing algebraic or phase structure often admit remarkably short exact circuits at optimal normalization $M$. We exhibit two general constructions and a compositional substitution rule that lift low-degree optimal circuits to arbitrarily high degrees.

\subsection{Complex linear combinations}\label{sec:linear}

Consider $A=\sum_{j=1}^m c_j H_j$ with nonzero complex coefficient vector $c=(c_1,\ldots,c_m)$, corresponding to $p_c(\bx)=\sum_{j=1}^m c_j x_j$. Omitting zero coefficients, standard one-query LCU prepares amplitudes $\sqrt{|c_j|/\sum_k |c_k|}$, queries $\SEL$, applies the phase $c_j/|c_j|$, and uncomputes the preparation, yielding subnormalization $\sum_j |c_j|$~\cite{ChildsWiebe,GSLW}. For real coefficients, choosing $x_j=\operatorname{sgn}(c_j)$ shows this is already optimal.

\begin{figure}[tb]
\centering
\includegraphics[page=4,width=\columnwidth]{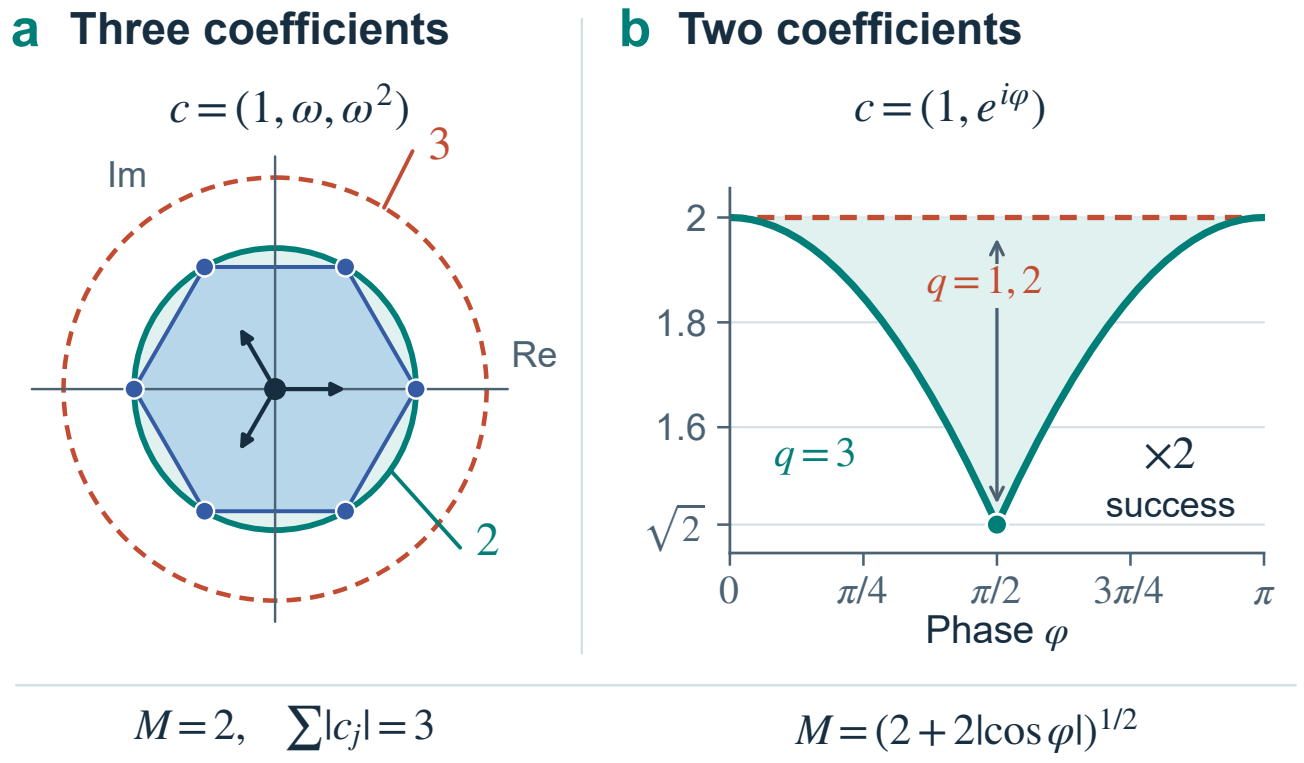}
\caption{\label{fig:linear}Optimal subnormalization for complex linear combinations. (a) For $c=(1,\omega,\omega^2)$ with $\omega=\ee^{2\pi\ii/3}$, the eight sign combinations form the origin and the six vertices of a hexagon of radius $M=2$, whereas one- and two-query circuits cannot beat the LCU scale $3$. (b) For $c=(1,\ee^{\ii\varphi})$, a third query reduces the scale from $2$ to $M=\sqrt{2+2|\cos\varphi|}$, doubling the post-selection probability at $\varphi=\pi/2$.}
\end{figure}

For complex coefficients, real signs $x_j=\pm 1$ can only reverse each phasor $c_j$ in the complex plane rather than aligning all phases simultaneously. By convexity, the spectral maximum occurs at a vertex of $B$,
\begin{equation}
 M = \max_{\sigma\in\{-1,1\}^m} \left|\sum_{j=1}^m c_j \sigma_j\right|,
 \label{eq:lin-radius}
\end{equation}
which can be computed directly by sorting the at most $2m$ phase angles where $\operatorname{Re}(\ee^{-\ii\theta}c_j)$ changes sign (Appendix~\ref{app:linear}). For example, $c=(1,\omega,\omega^2)$ with $\omega=\ee^{2\pi\ii/3}$ produces six vertices of a regular hexagon of radius $M=2$ (and the origin), strictly below the LCU scale $\sum_j|c_j|=3$ [Fig.~\ref{fig:linear}(a)].

\begin{proposition}[Optimal normalization for complex linear combinations]\label{thm:linear}
The minimum exact normalization $\nu_q(p_c)$ achievable with at most $q$ indexed queries obeys
\begin{equation}
 \begin{aligned}
  \nu_1(p_c) = \nu_2(p_c) &= \sum_{j=1}^m |c_j|, \\
  \nu_q(p_c) &= M \qquad (q\ge 5).
 \end{aligned}
 \label{eq:lin-values}
\end{equation}
Whenever $M<\sum_j|c_j|$, achieving optimal normalization requires between three and five queries. For two nonzero coefficients $c_1,c_2$, the minimum query count at scale $M$ is one if $c_1/c_2\in\R$ and three otherwise.
\end{proposition}

The two-query barrier has an elementary explanation. Restricting to Hermitian reflection inputs $U_j=I\otimes H_j$ in dimension two, the odd part $L_{\rm odd}(\mathbf{H})=\frac{1}{2}[L(\mathbf{H})-L(-\mathbf{H})]$ of any two-query circuit block isolates the linear terms (one signal and one bypass) and remains a contraction on \emph{arbitrary} noncommuting reflection tuples. Correctness on commuting inputs fixes $L_{\rm odd}(\mathbf{H})=\nu^{-1}\sum_j c_j H_j$; evaluating on planar Pauli reflections whose off-diagonal phases cancel $\arg c_j$ immediately forces $\nu\ge\sum_j|c_j|$ (Appendix~\ref{app:linear}).

For two nonzero coefficients, setting $\rho=|\operatorname{Re}(\bar{c}_1 c_2)|$, choosing $s\in\{-1,1\}$ with $s\rho=\operatorname{Re}(\bar{c}_1 c_2)$, and setting $u_j=\sqrt{|c_j|^2+\rho}$ gives $M^2=|c_1|^2+|c_2|^2+2\rho=u_1^2+u_2^2$. Generalizing Eq.~\eqref{eq:small-column} to the weighted column $\Psi=M^{-1}\col\bigl(A,\sqrt{\rho}\,(H_1-sH_2),u_1G_1,u_2G_2\bigr)$ cancels the cross term in $A^\dagger A$ and forms an exact isometry, giving an exact three-query circuit [Fig.~\ref{fig:linear}(b)].

For $m\ge 3$, homogeneous linear completions no longer suffice (for the hexagon $c=(1,\omega,\omega^2)$, linear completions stall at scale $3/\sqrt{2}>2$). Instead, decomposing $c/M$ into extreme points (semicircle chords) and constructing a quadratic isometric completion via a triple-coupling distribution prepares $\Psi/2$ in two queries. One round of oblivious amplification nominally uses six calls, but because the target row bypasses the final layer, omitting that call achieves $A/M$ exactly in five queries with schedule $(-,+,-,+,-)$ (Appendix~\ref{app:linear}).

While averaging projections over angles bounds the single-sum gain by $M\ge (2/\pi)\sum_j|c_j|$, composing optimal factors compounds the advantage exponentially: applying the three-query block sequentially to each pair in Eq.~\eqref{eq:intro-product} with fresh flags yields the exact optimal scale $M=2^{k/2}$ in $3k$ queries, boosting success probability by $2^k$ over direct LCU.

\subsection{Two-angle four-query circuit for bivariate quartics}\label{sec:bivariate}

A second compact design mechanism converts a bounded event probability $h(\bx)$ into a return amplitude $1-2h(\bx)$ via a single reflection. Consider the degree-$4$ bivariate family
\begin{equation}
 F_{a,b}(x,y) = 1 - 2(1-x^2)(ax+by)^2,
 \label{eq:bi-family}
\end{equation}
with real parameters $a,b$. Interference between the two queries produces the exterior amplitude $-(I-P)U_x^\dagger J(aX+bY)$, even when $aX+bY$ alone is not a contraction. Its squared norm on a joint eigenstate is $h=(1-x^2)(ax+by)^2$ independently of the unitary completions.

\begin{proposition}[Two-angle four-query quartic circuit]\label{prop:quartic}
For any real $(a,b)\ne(0,0)$ such that $|F_{a,b}|\le 1$ on $[-1,1]^2$, the exact query complexity is $Q_0(F_{a,b})=4$, achieved by a reflection circuit with two rotation angles.
\end{proposition}

\begin{figure*}[tb]
\centering
\includegraphics[page=5,width=.98\textwidth]{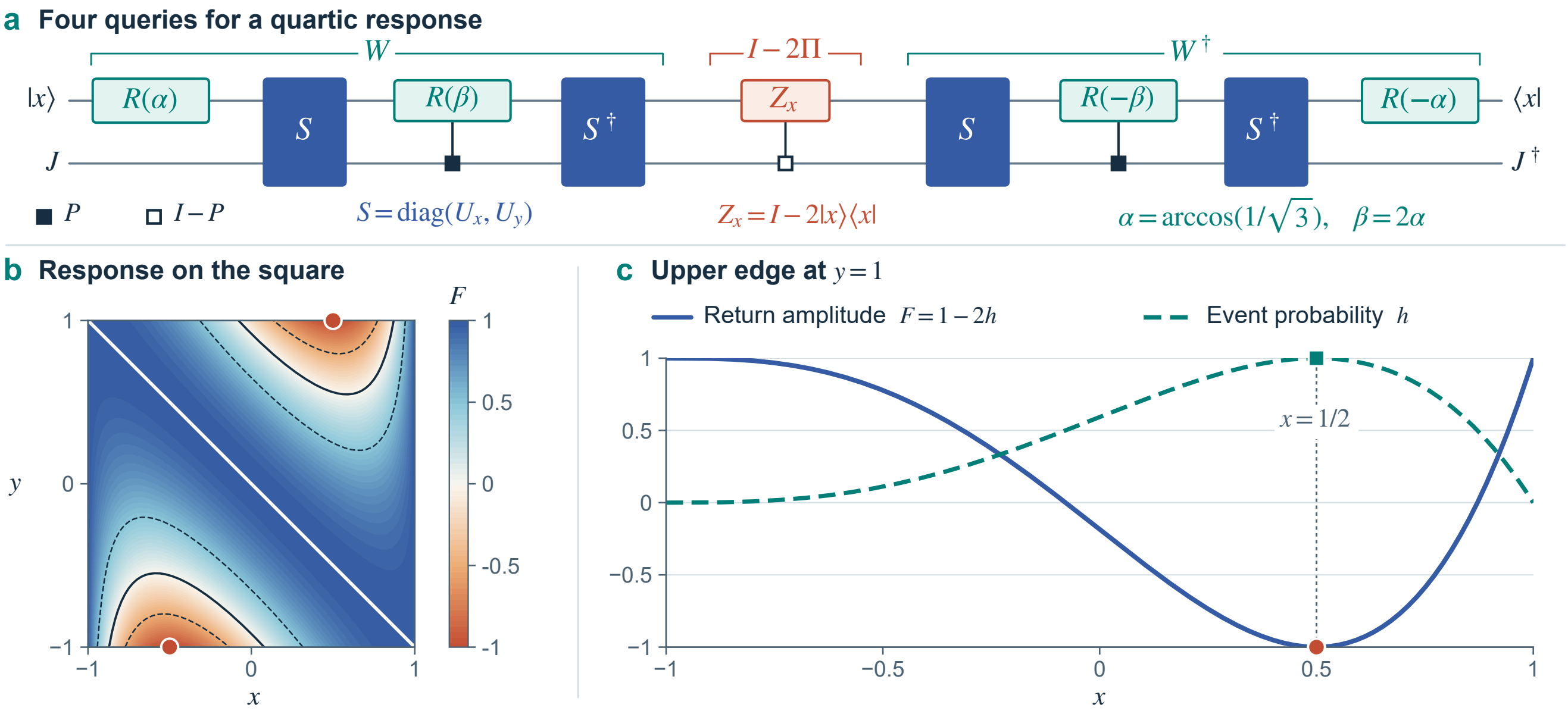}
\caption{\label{fig:bivariate}Two-angle, four-query exact circuit for $F_{a,b}$ at $a=b=4/(3\sqrt{3})$. (a) Circuit diagram: filled and open squares control on $P$ and $I-P$, respectively, and the central reflection negates the label-$x$ component outside $P$. (b) Contour map of Eq.~\eqref{eq:bi-target} on $[-1,1]^2$: $F=1$ along $x=-y$ and $x=\pm 1$, solid contours mark $F=0$, dashed contours mark $F=\pm 1/2$, and dots locate the minima $F=-1$. (c) Slice along $y=1$, where the event probability $h$ reaches $1$ at $x=1/2$, driving the return amplitude to $-1$.}
\end{figure*}

Writing $X=H_1$, $Y=H_2$, $S=\diag(U_x,U_y)$ on label states $\{\ket{x},\ket{y}\}$, and $R(\theta)=R_y(2\theta)$, define the two-query preparation [Fig.~\ref{fig:bivariate}(a)]
\begin{equation}
 W = S^\dagger\bigl[R(\beta)\otimes P + I\otimes(I-P)\bigr]S\bigl(R(\alpha)\otimes I\bigr),
 \label{eq:prep-bi}
\end{equation}
with rotation angles satisfying
\begin{equation}
 a = \cos\alpha(1-\cos\beta), \qquad b = \sin\alpha\sin\beta .
 \label{eq:bi-angles}
\end{equation}
Acting on $\ket{x}\otimes J$, the component on label $x$ immediately prior to $S^\dagger$ is $\cos\alpha\,U_x J - J(aX+bY)$. Applying $U_x^\dagger$ returns the first term completely into the signal subspace $P$, isolating $-(I-P)U_x^\dagger J(aX+bY)$ in the exterior sector $\Pi=\ket{x}\bra{x}\otimes(I-P)$. By Eq.~\eqref{eq:unused}, the squared norm of this sector equals $(1-x^2)(ax+by)^2=h$, so the four-query reflection $W^\dagger(I-2\Pi)W$ implements $F_{a,b}(X,Y)$ exactly, matching the degree-$4$ lower bound. For $ab\ne 0$, setting $z=1-\cos\beta$ converts Eq.~\eqref{eq:bi-angles} into the cubic
\begin{equation}
 a^2(2-z) + b^2 z = z^2(2-z),
 \label{eq:bi-root}
\end{equation}
which always possesses a root $z\in(0,2)$ whenever $|F_{a,b}|\le 1$ on $[-1,1]^2$, directly determining $\beta$ and $\alpha$ (Appendix~\ref{app:bivariate}, together with the boundary cases $a=0$ and $b=0$).

At $a=b=4/(3\sqrt{3})$, Eq.~\eqref{eq:bi-family} specializes to
\begin{equation}
 F(x,y) = 1 - \frac{32}{27}(1-x^2)(x+y)^2,
 \label{eq:bi-target}
\end{equation}
with $\alpha=\arccos(1/\sqrt{3})$ and $\beta=2\alpha$ [Fig.~\ref{fig:bivariate}(b,c)]. Notably, $|a|+|b|=8/(3\sqrt{3})>1$, so direct LCU would necessarily subnormalize $ax+by$; encoding the composite event $(1-x^2)(ax+by)^2$ avoids any attenuation and attains $F=-1$ at $\pm(1/2,1)$.

\subsection{Compositional reuse via polynomial substitution}\label{sec:substitution}

Because our circuits tolerate arbitrary unitary completions, replacing each input oracle $U_j$ by an inner univariate QSP block encoding of $g_j(H_j)$ preserves exactness and multiplies query counts cleanly (proved in Appendix~\ref{app:substitution}).

\begin{corollary}[Univariate polynomial substitution]\label{cor:substitution}
Let $g_1,\ldots,g_m$ be real polynomials of degree at most $n\ge 1$ mapping $[-1,1]$ into $[-1,1]$, and set $\mathbf{g}(\bx)=(g_1(x_1),\ldots,g_m(x_m))$. For every continuous function $f$ on $B$ and every $\epsilon\ge 0$,
\begin{equation}
 Q_\epsilon(f\circ\mathbf{g}) \le n\,Q_\epsilon(f).
 \label{eq:substitution}
\end{equation}
If every $g_j$ maps $[-1,1]$ onto $[-1,1]$, then $\|f\circ\mathbf{g}\|_{\infty,B}=\|f\|_{\infty,B}$. In particular, for every $F_{a,b}$ in Proposition~\ref{prop:quartic} and every integer $n\ge 1$,
\begin{equation}
 \boxed{Q_0\bigl(F_{a,b}(T_n(x),T_n(y))\bigr) = 4n.}
 \label{eq:cheb-exact}
\end{equation}
\end{corollary}

Substituting $g_1=g_2=T_n$ into Eq.~\eqref{eq:bi-target} produces the degree-$4n$ polynomial
\begin{equation}
 1 - \frac{32}{27}\bigl[1-T_n(x)^2\bigr]\bigl[T_n(x)+T_n(y)\bigr]^2
 \label{eq:high-family}
\end{equation}
using the exact same two outer angles $\alpha,\beta$ and $4n$ queries, matching its total-degree lower bound. Likewise, combining Corollary~\ref{cor:substitution} with Proposition~\ref{thm:linear} encodes $\sum_{j=1}^m c_j T_n(H_j)/M$ at optimal normalization in at most $5n$ queries for any number of inputs $m$.

\section{Application: Spectral moments of frustrated spin lattices}\label{sec:apps}

We now demonstrate how norm-tight multivariate QSP unlocks compact, optimal-scale quantum circuits for physically relevant many-body Hamiltonians, focusing on the density of states of frustrated spin lattices. In the kernel polynomial method~\cite{WaveKPM}, one rescales a Hamiltonian spectrum to $[-1,1]$ and evaluates Chebyshev moments $\tr[T_t(F)]/N$. Here achieving exact unit normalization ($C=M=1$) is essential: if a circuit instead provides only a halved block $F/2$, iterating the Chebyshev recurrence produces $T_2(F/2)=F^2/2-I$ rather than $T_2(F)=2F^2-I$, a distortion that cannot be repaired by scalar rescaling.

\subsection{Triangular antiferromagnet and local frustration geometry}\label{sec:graphs}

Consider the antiferromagnetic Ising model on a periodic $n$-site triangular lattice (where $n$ denotes the number of lattice sites throughout this section, with both periodic dimensions divisible by $3$)~\cite{GraphWannier},
\begin{equation}
 \mathcal{H}_{\rm Ising} = J_{\rm ex}\sum_{\langle i,j\rangle} Z_i Z_j, \qquad J_{\rm ex}>0,
 \label{eq:tri-ising}
\end{equation}
where $Z_i$ is Pauli $Z$ at site $i$ and each bond is counted once. The rule $(u,v)\mapsto (u-v)\bmod 3$ yields a global three-coloring in which every elementary triangular face $T$ contains one site of each color.

Geometric frustration fixes both spectral endpoints directly from a single triangle. On one face $T$, at most two bonds can link antiparallel Ising spins, so the bond sum takes values $-1$ (frustrated ground face) or $+3$ (ferromagnetic face). The quadratic face polynomial
\begin{equation}
 f_T(\bx) = 1 - \frac{1}{4}\sum_{\{i,j\}\subset T}(x_i-x_j)^2
 \label{eq:tri-face}
\end{equation}
maps these two extremes onto $-1$ and $+1$, respectively, and lies in $[-1,1]$ throughout $B$ by convexity of the sum of squares. Because the periodic lattice has $2n$ faces and $3n$ bonds with each bond shared by two faces, averaging Eq.~\eqref{eq:tri-face} over all faces and substituting commuting Hermitian contractions $H_i$ yields
\begin{equation}
 F(\mathbf{H}) = I - \frac{1}{4n}\sum_{\langle i,j\rangle}(H_i-H_j)^2 .
 \label{eq:tri-lattice}
\end{equation}
For spin-$1/2$ Ising spins ($H_i=Z_i$), Eq.~\eqref{eq:tri-lattice} reduces to $F(\mathbf{Z})=\mathcal{H}_{\rm Ising}/(2nJ_{\rm ex}) - I/2$, whose discrete spectrum has minimum $-1$ and maximum $+1$ (attaining $-1$ when one color class is set to $-1$ and two to $+1$, and $+1$ when all spins align).

Remarkably, evaluating the identical polynomial Eq.~\eqref{eq:tri-lattice} on spin-$1$ operators $H_i=S_i^z$ (with eigenvalues $\{-1,0,+1\}$) captures a second physical model without altering the circuit. Because $H_i^2$ projects onto the $S_i^z=\pm 1$ levels and each site has six neighbors, expanding Eq.~\eqref{eq:tri-lattice} gives $F=I+\mathcal{H}_1/(2nJ_{\rm ex})$, where
\begin{equation}
 \mathcal{H}_1 = J_{\rm ex}\sum_{\langle i,j\rangle} H_i H_j - 3J_{\rm ex}\sum_i H_i^2
 \label{eq:tri-spin-one}
\end{equation}
is the triangular-lattice spin-$1$ Ising antiferromagnet with single-ion anisotropy~\cite{WaveSpinOne}. Both spectral endpoints $\pm 1$ remain realized, while intermediate states such as $(1,0,-1)$ evaluate to $f_T=-1/2$, distinguishing Eq.~\eqref{eq:tri-lattice} genuinely from any Boolean simplification that invokes $H_i^2=I$.

Because $F$ is concave, Theorem~\ref{thm:geometry} immediately guarantees a finite exact circuit at unit normalization. Exploiting the triangular decomposition pins down the exact query complexity and optimal error profile (proved in Appendix~\ref{app:gr-tri}).

\begin{proposition}[Optimal complexity for weighted triangular faces]\label{thm:gr-triangle}
Let $F=\sum_T \omega_T f_T$ be any convex combination ($\omega_T\ge 0$, $\sum_T\omega_T=1$) of face polynomials over triples $T$ of distinct sites. Then $F(\mathbf{H})$ admits an exact block encoding at unit normalization using four indexed queries. Whenever the sites admit a three-coloring such that every face contains all three colors, the exact uniform error profile for $q$ queries is
\begin{equation}
 \begin{array}{c|ccc}
  q & 0,1 & 2,3 & \ge 4 \\ \hline
  E_q(F) & 1 & 1/5 & 0 .
 \end{array}
 \label{eq:tri-error}
\end{equation}
\end{proposition}

\subsection{Four-query universal reflection circuit and graph-geometry extensions}\label{sec:tri-circuit}

\begin{figure*}[tb]
\centering
\includegraphics[page=6,width=.98\textwidth]{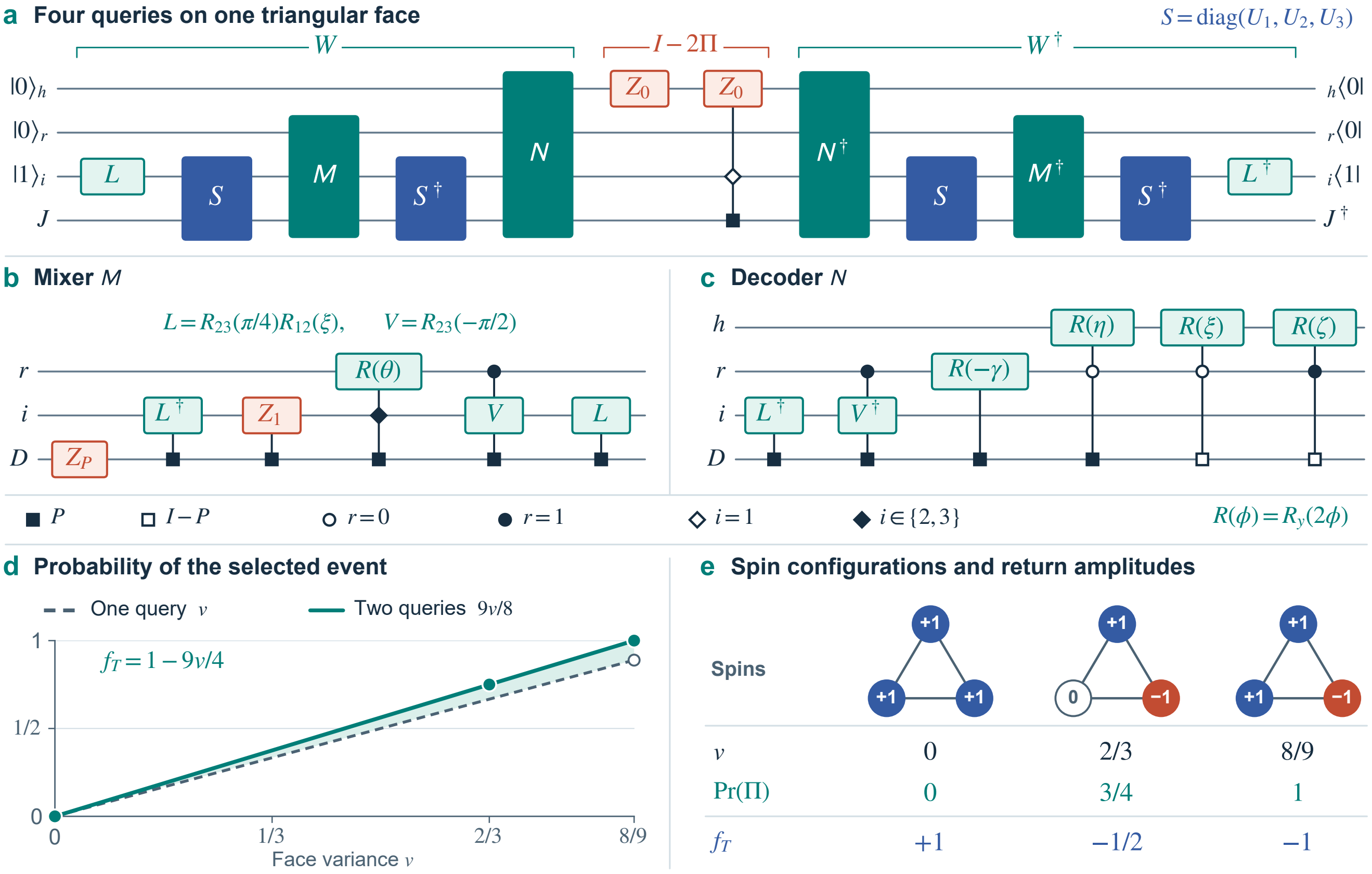}
\caption{\label{fig:triangle}Four-query exact reflection circuit for a triangular face. (a) Vertex label $i\in\{1,2,3\}$ selects the corresponding oracle acting on register $D$ (system plus input ancillas); the two $Z_0$ gates implement the reflection $I-2\Pi$. (b),(c) Gate decompositions of the mixer $\mathsf{M}$ and decoder $\mathsf{N}$ using the five universal angles of Table~\ref{tab:tri-angles}, with $Z_j=I-2\ket{j}\bra{j}$ and $Z_P=2P-I$. (d) A second query in $W$ boosts the variance event probability from $v$ to the exact target $9v/8$. (e) Representative spin triples corresponding to the marked points in (d) and their exact return amplitudes $1-2\Pr(\Pi)$.}
\end{figure*}

To implement a single triangular face $f_T$ via reflection, write the face mean and variance on a joint eigenstate as $\bar{x}=(x_1+x_2+x_3)/3$ and $v=\frac{1}{3}\sum_{i=1}^3(x_i-\bar{x})^2$. Since $\sum_{i<j}(x_i-x_j)^2=9v$, achieving return amplitude $f_T=1-9v/4$ requires preparing a coherent event of probability $9v/8$.

A single query on the uniform vertex superposition already yields variance probability $v$ on the two modes orthogonal to the uniform vector inside $P$, falling short of $9v/8$ by $v/8$ [Fig.~\ref{fig:triangle}(d)]. A second query bridges this exact gap while preserving zero probability on every constant triple. Introducing a vertex register $i$ (initialized in $\ket{1}$) and two qubits $r,h$ (initialized in $\ket{0}$ for two amplitude rows and a reflection flag), we define the orthogonal vertex-basis transform $L=R_{23}(\pi/4)R_{12}(\xi)$ (whose first column is the uniform vector) and the plane rotation $V=R_{23}(-\pi/2)$, where $R_{ij}(\phi)$ applies $R_y(2\phi)$ on vertex states $\{i,j\}$:
\begin{equation}
 L = R_{23}(\pi/4)R_{12}(\xi), \qquad V = R_{23}(-\pi/2).
 \label{eq:tri-basis}
\end{equation}
The two-query state preparation and event projector [Fig.~\ref{fig:triangle}(a--c)] are
\begin{equation}
 \begin{aligned}
  W &= \mathsf{N}\,S^\dagger\,\mathsf{M}\,S\,L, \\
  \Pi &= (\ket{0}\bra{0})_h\bigl[I - (\ket{1}\bra{1})_i P\bigr],
 \end{aligned}
 \label{eq:tri-ops}
\end{equation}
where $S=\diag(U_1,U_2,U_3)$. After $SL$, the mixer $\mathsf{M}$ flips the sign of the uniform mode inside $P$, splits the two perpendicular modes between rows $r=0,1$ by angle $\theta$ (rotating row $1$ by $V$ in the $L$ basis), and negates $I-P$ while preserving each vertex index so that $S^\dagger$ returns each unknown side vector cleanly on its own port. After $S^\dagger$, the discarded uniform mode in row $0$ has amplitude $-1+(1+\cos\theta)v$; requiring it to vanish at the frustrated maximum $v=8/9$ uniquely fixes $\cos\theta=1/8$. The decoder $\mathsf{N}$ then aligns the two rows and sets the flag angles $\gamma,\eta,\xi,\zeta$ listed in Table~\ref{tab:tri-angles} so that $\Pr(\Pi)=9v/8$ identically across the cube (Appendix~\ref{app:gr-tri}). The reflection $W^\dagger(I-2\Pi)W$ therefore encodes $f_T$ exactly in four queries with sequence $(+,-,+,-)$.

\begin{table}[tb]
\caption{\label{tab:tri-angles}Five universal rotation angles for the four-query triangular-face circuit of Fig.~\ref{fig:triangle}, independent of lattice size and spin magnitude.}
\centering
\small
\setlength{\tabcolsep}{3pt}
\renewcommand{\arraystretch}{1.24}
\begin{tabular*}{\linewidth}{@{\extracolsep{\fill}}llr@{}}
\toprule
Gate role & Plane angle $\phi$ & $2\phi$ (rad) \\
\midrule
$L$ and $h$ on $I-P,\,r=0$ & $\xi = \arccos(1/\sqrt{3})$ & $1.91063$ \\
Row mixing in $\mathsf{M}$ & $\theta = \arccos(1/8)$ & $2.89094$ \\
Row alignment in $\mathsf{N}$ & $-\gamma = -\arctan(1/\sqrt{7})$ & $-0.72273$ \\
$h$ on $P,\,r=0$ & $\eta = \arccos\sqrt{3/7}$ & $1.71414$ \\
$h$ on $I-P,\,r=1$ & $\zeta = \arccos\sqrt{5/7}$ & $1.12789$ \\
\bottomrule
\end{tabular*}
\end{table}

Extending from one triangle to the entire lattice requires no extra oracle queries: prepare a coherent face superposition $\sum_T\sqrt{\omega_T}\ket{T}$, reversibly compute the site index of vertex $i$ on face $T$ at each of the four calls, and unprepare the face register. Because the face states are orthogonal, the resulting reflection $V_F$ encodes $F(\mathbf{H})=\sum_T\omega_T f_T(\mathbf{H})$ exactly at unit normalization using the same four queries and five universal angles regardless of lattice size $n$ or spin value (while the auxiliary uniform face preparation and coordinate lookup use only $\mathcal{O}(\log n)$ depth on a periodic lattice).

This connection between frustration geometry and exact query complexity extends broadly to general signed graph energies $f_G=1-2E_G/R_G$ [Eq.~\eqref{eq:gr-signed}]. As we prove in Appendices~\ref{app:graphs} and~\ref{app:gr-planar}, two striking structural laws emerge:
\begin{itemize}
 \item \emph{Universal constant query bound on planar graphs (Theorem~\ref{thm:gr-structure}).} Using Guenin's signed-minor characterization of weakly bipartite graphs~\cite{GraphGuenin,Guenin}, any weighted signed planar graph decomposes into a convex mixture of single bonds and frustrated cycles, yielding an exact optimal-scale circuit using at most \emph{ten} indexed queries, completely independent of system size and edge weights.
 \item \emph{Even-odd parity dichotomy on complete graphs (Theorem~\ref{thm:gr-complete}).} For the all-to-all antiferromagnet on $K_m$, even $m$ allows zero total spin and admits an exact two-query circuit ($Q_0(f_{K_m})=2$), whereas odd $m$ introduces global frustration that drives the exact complexity to linear growth, $m+1\le Q_0(f_{K_m})\le 6(m+1)$, via a degree-bounded linear functional (pseudoexpectation) on the middle spin layer (Fig.~\ref{fig:graphs}).
\end{itemize}

\subsection{Qubitized Chebyshev walk for spectral moments}\label{sec:wave}\label{thm:wave}

Let $s_1,\ldots,s_N$ denote the eigenvalues of $F$ counted with multiplicity. The $t$th Chebyshev moment of the normalized density of states is $\langle G_t\rangle = N^{-1}\tr(G_t) = N^{-1}\sum_{\ell=1}^N T_t(s_\ell)$, where $G_t=T_t(F)$. Because Sec.~\ref{sec:tri-circuit} supplies an exact reflection $V_F$ encoding $F$ at unit normalization, letting $J_0$ append its initial ancillas and setting the signal reflection $R=2J_0J_0^\dagger-I$ immediately generates the exact Chebyshev walk~\cite{Projectors,GSLW},
\begin{equation}
 J_0^\dagger (R V_F)^t J_0 = T_t(F),
 \label{eq:wave-walk}
\end{equation}
without resetting ancillas between steps. Alternating $V_F$ with $R$ therefore yields an exact block encoding of the moment operator $G_t=T_t(F)$ in $4t$ indexed queries while reusing the same five angles. For every three-colorable collection of weighted faces, this achieves near-optimal scaling within our uniform commuting-contraction model with arbitrary unitary completions for all $t\ge 1$ and $0\le\epsilon<1$:
\begin{equation}
 2t \le Q_\epsilon(G_t) \le 4t, \qquad Q_0(G_t) \ge 2t+2 .
 \label{eq:wave-bounds}
\end{equation}
Assigning continuous inputs $(x,x,-x)$ to the three color classes collapses every face to $1-2x^2$ and $G_t$ to $(-1)^t T_{2t}(x)$, whose $2t+1$ alternating extrema force $Q_\epsilon(G_t)\ge 2t$ via Theorem~\ref{thm:budget}; analyzing all three face coordinates via a parity-halving induction strengthens the exact bound to $2t+2$ (Appendix~\ref{app:gr-moments}). These lower bounds apply to our uniform commuting-contraction access model rather than to a fixed known Pauli spin lattice alone.

\begin{figure}[tbp]
\centering
\includegraphics[page=7,width=\columnwidth]{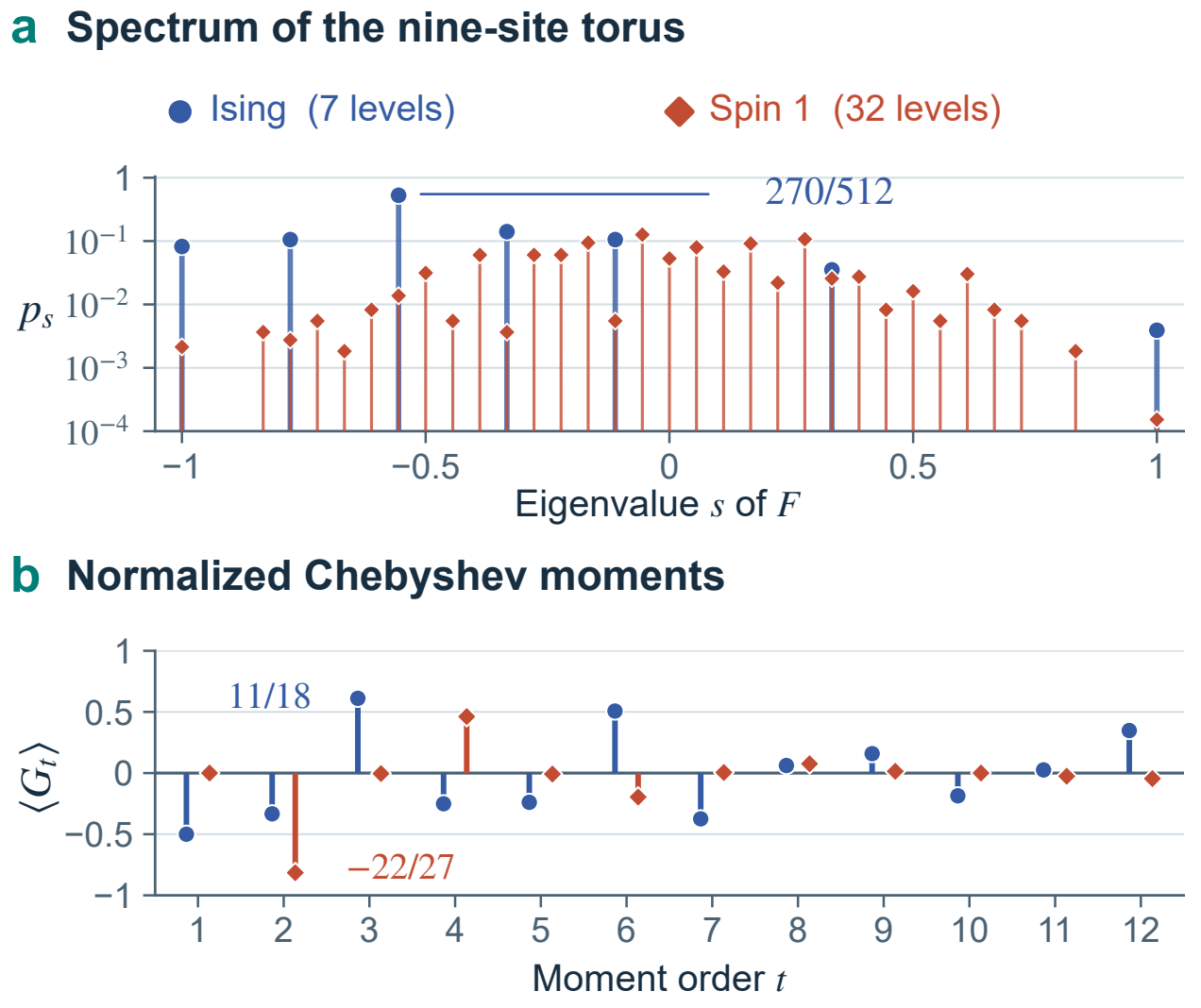}
\caption{\label{fig:small-torus}Exact spectral densities and Chebyshev moments on a periodic $3\times 3$ triangular lattice. (a) Normalized spectral weights $p_s$ (multiplicity divided by Hilbert-space dimension) for the spin-$1/2$ Ising ($7$ levels, main peak at $s=-5/9$) and spin-$1$ anisotropic ($32$ levels, peak at $s=-1/18$) models. (b) Infinite-temperature moments $\langle G_t\rangle=\sum_s p_s T_t(s)$, plotted with slight horizontal offsets at integer orders $t$.}
\end{figure}

To estimate the scalar infinite-temperature trace moment $\langle G_t\rangle$ to additive error $\varepsilon$ with constant success probability, one prepares the maximally entangled state $\ket{\Omega}=N^{-1/2}\sum_{\ell=1}^N\ket{\ell,\ell}$ across the system and a reference register, so that $\bra{\Omega}(G_t\otimes I)\ket{\Omega}=\langle G_t\rangle$ is extracted in $\mathcal{O}(t/\varepsilon^2)$ indexed queries via independent controlled Hadamard tests, or in $\mathcal{O}(t/\varepsilon)$ indexed queries via standard quantum amplitude estimation given coherent controlled access and inverses~\cite{WaveRall}. For the uniform periodic lattice, the exact first two moments evaluate to (Appendix~\ref{app:gr-moments})
\begin{equation}
 \renewcommand{\arraystretch}{1.25}
 \begin{array}{c|cc}
  H_i & \langle T_1(F)\rangle & \langle T_2(F)\rangle \\ \hline
  Z_i & -1/2 & -1/2 + 3/(2n) \\
  S_i^z & 0 & -1 + 5/(3n)
 \end{array}
 \label{eq:spin-moments}
\end{equation}
over the physical spaces of dimensions $2^n$ and $3^n$, respectively. Figure~\ref{fig:small-torus} illustrates the full spectral weights and first moments on a $3\times 3$ periodic torus, where the Ising model concentrates over half its spectral weight at $s=-5/9$ while the spin-$1$ spectrum shifts its peak to $s=-1/18$, both accessed by the identical circuit angles.

\subsection{Exponential normalization advantage over Pauli and bipartite expansions}\label{sec:spin-lcu}\label{sec:spin-groups}

\begin{figure*}[tp]
\centering
\includegraphics[page=8,width=.98\textwidth]{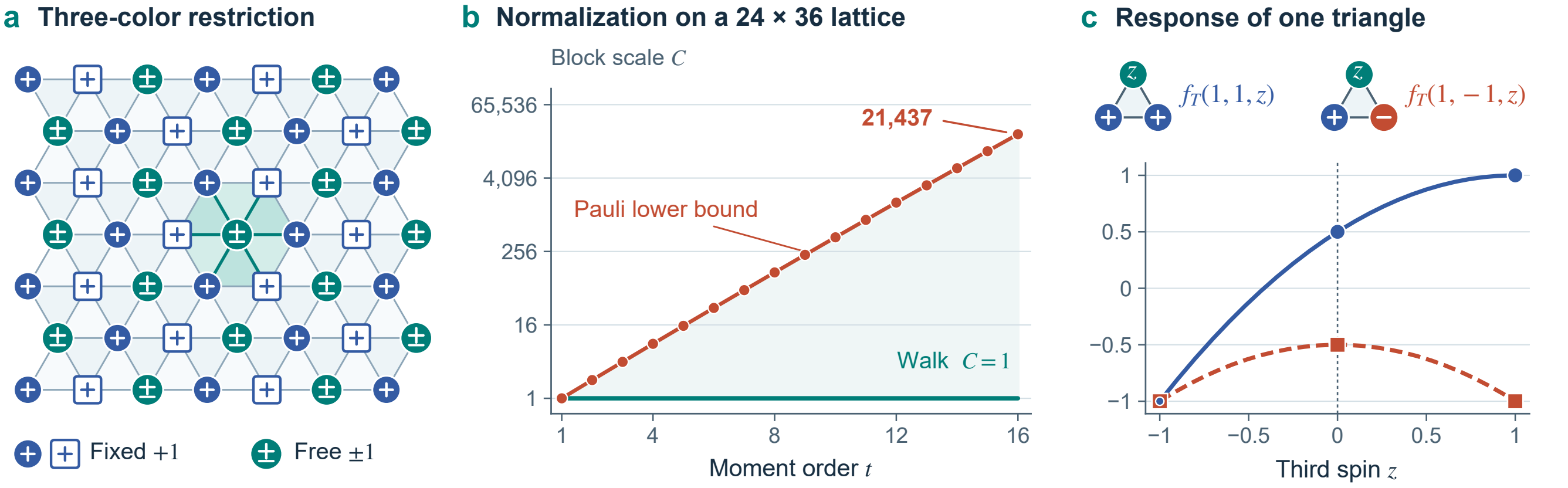}
\caption{\label{fig:spin-cost}Exponential normalization advantage of the four-query walk over direct Pauli expansions.
(a) Fixing two color sublattices (blue circles and squares) to $+1$ leaves $N_c=n/3$ independent free spins; each free spin $z$ determines the six shaded surrounding faces.
(b) On a $24\times 36$ periodic lattice ($N_c=288$), the direct-Pauli lower bound of Eq.~\eqref{eq:spin-lcu} exceeds $2.1\times 10^4$ at $t=16$, whereas the walk maintains exact unit normalization ($C=1$) in $64$ queries.
(c) Continuous face responses $f_T(1,1,z)=1-(1-z)^2/2$ (solid) and $f_T(1,-1,z)=-(1+z^2)/2$ (dashed) with spin-$1$ eigenvalues marked.}
\end{figure*}

Whereas the qubitized walk Eq.~\eqref{eq:wave-walk} maintains exact unit normalization $C=1$ for every moment order $t$, expanding $G_t=T_t(F)$ directly in Pauli strings or in tensor products of bounded single-site real spin functions suffers exponential subnormalization blowup for $n/3\ge t^2$, even after exploiting every Pauli simplification $Z_i^2=I$ and collecting identical strings.

\begin{proposition}[Exponential Pauli-LCU lower bound]\label{prop:spin-lcu}
On the uniform periodic Ising triangular lattice, let $G_t=\sum_j c_j P_j$ be any expansion in Pauli strings $P_j$ with complex coefficients. For $N_c=n/3\ge t^2$ and integer $t\ge 1$,
\begin{equation}
 \sum_j |c_j|
 \ge 2^{t-1}\frac{t!\binom{N_c}{t}}{N_c^t}
 \ge 2^{t-2}.
 \label{eq:spin-lcu}
\end{equation}
The identical lower bound holds for arbitrary expansions in tensor products of single-site real spin functions bounded by $1$ in modulus.
\end{proposition}

Fixing two color sublattices to $+1$ leaves $N_c=n/3$ free spins, reducing $F$ to their mean $\bar{z}$ [Fig.~\ref{fig:spin-cost}(a)]. Applying high-degree Boolean Fourier growth~\cite{IyerFourier} to $T_t(\bar{z})$, the $\binom{N_c}{t}$ products of $t$ distinct free spins arise solely from the leading monomial $2^{t-1}\bar{z}^t$ and cannot cancel with repeated-spin terms, yielding Eq.~\eqref{eq:spin-lcu} (Appendix~\ref{app:gr-pauli}). On a $24\times 36$ lattice ($N_c=288$), the direct Pauli normalization exceeds $21\,436$ already at $t=16$, compared with $C=1$ in $64$ queries for the walk [Fig.~\ref{fig:spin-cost}(b)]. Moreover, this exponential blowup is robust against approximation: for $N_c\ge 2\pi^2 t^2$ and $t\ge 5$, either class of expansions in Proposition~\ref{prop:spin-lcu} approximating $G_t$ within operator error $1/4$ still requires exponential $\ell_1$-norm [Eq.~\eqref{eq:spin-robust}]. When the spin operators are restricted strictly to known Pauli matrices ($Z_i^2=I$), each face reduces to a Boolean diagonal unitary $f_T(\mathbf{Z})=Z_i Z_j Z_k\,\mathrm{CZ}_{ij}\mathrm{CZ}_{jk}\mathrm{CZ}_{ki}$, a local-frustration simplification related to patch routing~\cite{Patch} and exact Boolean query algorithms~\cite{MJM,AIN}. Our four-query circuit achieves the same unit normalization across the entire continuous cube $[-1,1]^n$, arbitrary completions, and higher-spin realizations such as spin-$1$, where no Boolean phase gate reproduces Eq.~\eqref{eq:tri-face} [Fig.~\ref{fig:spin-cost}(c)].

Even vastly more expressive decompositions that allow arbitrary multi-spin interactions inside two complementary lattice regions suffer an exponential barrier. Partition the sites into color class $0$ and its complement (colors $1$ and $2$), and consider any single bipartite expansion $\sum_j c_j A_j\otimes B_j$ with $\|A_j\|,\|B_j\|\le 1$, where each factor may act jointly across its entire group. Consider a periodic lattice with both dimensions divisible by $6$ and $n=36s$, where $s$ is a positive multiple of $24$, and choose $t$ to be the multiple of four nearest to $\pi n/2$. Any bipartite expansion approximating $G_t$ to operator error $\eta<1$ must obey (Appendix~\ref{app:spin-split})
\begin{equation}
 \sum_j |c_j| \ge \left(1 - \eta - \frac{1}{4\sqrt{s}}\right) 2^{s/2}.
 \label{eq:split-bound}
\end{equation}
Because $t=\Theta(s)$ in this distinct parameter regime ($t\approx\pi n/2$), the normalization grows exponentially in $t$ for every fixed $\eta<1$, whereas the walk couples both groups coherently at every step and maintains unit normalization in $4t$ queries. Projecting each site onto the $F$-invariant subspace $S_i^z=\pm 1$ extends both Eq.~\eqref{eq:spin-lcu} (for tensor products of bounded single-site real spin functions) and Eq.~\eqref{eq:split-bound} (for the color-class bipartition) directly to the spin-$1$ model Eq.~\eqref{eq:tri-spin-one}.

\section{Discussion and outlook}\label{sec:outlook}

Our results reveal how two competing principles govern multivariate quantum signal processing on commuting Hermitian operators. Spectrally, commutativity collapses operator norms onto the scalar hypercube $B=[-1,1]^m$, making $M=\max_{\bx\in B}|p(\bx)|$ the universal scale limit. Circuit-theoretically, however, arbitrary unitary completions force every query to split amplitude into unknown orthogonal subspaces that must be coherently recombined across variables. Reconciling these two constraints produces both the universal $\mathcal{O}(md)$ exact synthesis algorithm at scale $2M$ and the exact weighted sum-of-squares characterization at optimal scale $M$, alongside sharp phase transitions, geometric obstructions, and compact circuits for frustrated spin models.

\subsection{Structured inputs, preprocessing, and gate complexity}\label{sec:outlook-gates}

A central lesson of Theorems~\ref{thm:slack} and~\ref{thm:md-sharp} is that sparsity in the Chebyshev basis neither prevents worst-case $\Theta(md)$ hardness nor precludes short optimal circuits: the hard family in Eq.~\eqref{eq:hard-family} at $K=3$ has only $\mathcal{O}(m)$ Chebyshev terms yet requires $\Theta(md)$ exact queries at scale $2M$, whereas Eq.~\eqref{eq:intro-product} contains $2^k$ terms yet requires only $3k$ queries at optimal scale. Query complexity is governed instead by algebraic sum-of-squares structure and proximity to the spectral norm boundary.

From a practical resource-estimation perspective, two complementary costs merit attention alongside query complexity. First, computing the exact maximum $M$ on the hypercube is NP-hard in general (encompassing Max-Cut on arbitrary graphs~\cite{GraphBarahona}). Whenever only a certified upper bound $\widehat{M}\ge M$ is known, our synthesis algorithms apply directly at scale $2\widehat{M}$, retaining a fraction $(M/(2\widehat{M}))^2$ of the ideal success probability at scale $M$ (or $(M/\widehat{M})^2$ relative to scale $2M$). For the triangular lattice, local frustration and a three-coloring yield $M$ analytically. Second, the nested windows of Appendix~\ref{app:windows} use $\mathcal{O}(md)$ grid points per coordinate in place of $\mathcal{O}(d\sqrt m)$, but avoid frequency-dependent corrections. The polynomial gate bound for compact inputs leaves open the design of low-depth circuits matching Theorem~\ref{thm:slack}.

\subsection{Beyond exact commutation}\label{sec:outlook-noncomm}

The algebraic mechanism underlying our circuits depends specifically on which operator relations simplify $f(\mathbf{H})^\dagger f(\mathbf{H})$. For Hermitian contractions $A$ and $B$, the cross term in $(A+\ii B)^\dagger(A+\ii B)$ is $\ii[A,B]$, whereas in $(A+B)^\dagger(A+B)$ it is the anticommutator $\{A,B\}$. Consequently, if $A$ and $B$ \emph{anticommute}, then $\|A+B\|\le\sqrt{2}$ (attained by Pauli $X,Y$), and using the flag dilation of Appendix~\ref{app:linear} with selected row $(1,1)/2$ in place of $(1,\ii)/2$ yields an exact three-query optimal block encoding of $(A+B)/\sqrt{2}$, because the column in Eq.~\eqref{eq:small-column} remains an exact isometry.

Relaxing exact commutation to a small commutator norm behaves quite differently at zero error. For the ordered product $p_k(\mathbf{H})$ in Eq.~\eqref{eq:intro-product} under the promise $\|[H_i,H_j]\|\le\eta$ ($0<\eta<2$), the worst-case spectral norm over all admissible tuples is $C_\star=(2+\eta)^{k/2}$, yet analytic continuation along planar rotations forces every finite-query \emph{exact} circuit to suffer subnormalization at least $2^k$ (Appendix~\ref{app:near-commute}), an exponential gap $(4/(2+\eta))^{k/2}$ for every fixed $\eta\in(0,2)$. For this family and $0<\eta<2$, a finite circuit at scale $C_\star$ therefore requires nonzero block error.

\subsection{Open problems}\label{sec:outlook-open}

Our framework points to four concrete open questions for future work:
\begin{enumerate}
 \item \emph{Fixed-error scaling without a coefficient bound.} For $d\ge 3$, Theorem~\ref{thm:md-sharp} establishes $W_{m,d}(K,\epsilon)=\Theta(d)$ at fixed $0<\epsilon\le 1/8$ whenever $1\le K\le 3$, while Theorem~\ref{thm:slack} gives $\mathcal{O}(md)$ unconditionally. Determining the tight worst-case dependence on $m$ of $\sup_{\deg f\le d,\,\|f\|_{\infty,B}=1} Q_\epsilon(f/2)$ at fixed $0<\epsilon<1/2$ with unrestricted $\Lambda(f)$ remains open.
 \item \emph{Tight gap between certificate order and query count.} Theorem~\ref{thm:main} gives $Q_0(f)/D_0(f)=\mathcal{O}(m)$ for $0<D_0(f)<\infty$, while our cubic family in Theorem~\ref{thm:cubic} achieves $\Omega(m^{1/12})$. Closing the gap between $\Omega(m^{1/12})$ and $\mathcal{O}(m)$, and determining whether a dimension-dependent separation persists at fixed positive error, is an intriguing algebraic-complexity problem.
 \item \emph{Approximate synthesis for nearly commuting operators.} For $p_k(\mathbf{H})$ under $\|[H_i,H_j]\|\le\eta$, determine the optimal query complexity of approximating $p_k/(\gamma C_\star)$ to error $\epsilon>0$ at fixed $\gamma>1$ as $k$ grows and $\eta\to 0$.
 \item \emph{Ancilla-constrained finite-dimensional bounds.} Sharpen the $N$-dependence in Theorem~\ref{thm:onebit} for single-ancilla block encodings and develop hardware-efficient gate compilations for multivariate certificates arising from physical Hamiltonians.
\end{enumerate}

\section*{AI Use Disclosure}

The author conceived the central arguments, developed the
underlying ideas, and established the research direction of
this work. Under the author's direction, GPT-6 (OpenAI)
assisted with the detailed mathematical derivations and the
preparation of figures. Gemini-4 (Google) was used for
language editing and manuscript formatting. The author
independently reviewed and verified the mathematical
derivations, checked the figures against the analytical
results, and assumes full responsibility for the scientific
content, accuracy, and integrity of this work.

\onecolumngrid
\vspace*{16pt}
\phantomsection\label{refslist}
\addcontentsline{toc}{section}{\protect\numberline{}\refname}
\centerline{\large\bfseries\MakeUppercase{\refname}}
\vspace{12pt}
\twocolumngrid
\renewcommand{\bibsection}{}
\setlength{\bibsep}{2pt plus .5pt minus .3pt}
\renewcommand{\bibfont}{\small\interlinepenalty=10000\relax}
\bibliography{references}


\onecolumngrid
\clearpage
\appendix
\allowdisplaybreaks[1]

\phantomsection
\section*{Guide to the proofs}
These appendices provide complete proofs of all complexity bounds, algebraic characterizations, and explicit circuit constructions reported in the main text. For the matching $\Theta(md)$ bounds at constant-factor scale $2M$, Appendix~\ref{app:synthesis} constructs the $\mathcal{O}(md)$-query algorithm and Appendix~\ref{app:md-sharp} establishes the $\Omega(md)$ lower bound together with the sharp Chebyshev-norm threshold at $K=2$ and the precision scaling of Theorem~\ref{thm:md-sharp}. For exact implementation at the optimal scale $M$, Appendix~\ref{app:main} assembles both directions of the weighted sum-of-squares characterization (Theorem~\ref{thm:main}).

\newcommand{\proofentry}[2]{\ref{#1}&\hyperref[#1]{#2}&\pageref{#1}\\}
\begin{center}
\begin{tabular*}{.98\linewidth}{@{\extracolsep{\fill}}llr@{}}
\toprule
Section & Derivation & Page\\
\midrule
\multicolumn{3}{l}{\textbf{A. Circuit synthesis and gate extraction}}\\
\proofentry{app:main}{Optimal normalization and the bound for fixed dimension and degree}
\proofentry{app:recurrence}{One query on the signal and its orthogonal complement}
\proofentry{sec:gates}{From polynomial coefficients to gates}
\proofentry{app:budget}{The semidefinite constraints and the converse for arbitrary gates}
\proofentry{app:construction}{Preparing all output amplitudes with a common scale}
\proofentry{app:synthesis}{Fourier reconstruction, coherent return, and exact summation}
\proofentry{app:syn-slack}{Recovering the target at a normalization above the optimum}
\proofentry{app:angles}{One-variable factorization and rotation angles}
\proofentry{app:linear}{The three-query sum and optimal normalization for complex coefficients}
\proofentry{app:bivariate}{The quartic circuit identity and the two rotation angles}
\proofentry{app:substitution}{Composing polynomial transformations}
\midrule
\multicolumn{3}{l}{\textbf{B. Certificates and query lower bounds}}\\
\proofentry{app:md-sharp}{Worst-case query bounds, the coefficient threshold, and interpolation}
\proofentry{sec:precision}{Optimal precision dependence for a quadratic on the square}
\proofentry{app:quartic}{Quadratic and quartic families with increasing certificate order}
\proofentry{app:geometry}{The two geometric conditions for a real quadratic}
\proofentry{app:rectangle}{Maximum modulus on a rectangle and the corner criterion}
\proofentry{app:packed}{Exact normalization with one input block or bounded commutators}
\proofentry{app:cubic}{Increasing query cost at certificate order three}
\proofentry{app:amp}{Amplifying a single scaled input block}
\proofentry{app:library}{Access to a family of functions of the target}
\midrule
\multicolumn{3}{l}{\textbf{C. Spin energies and lattice circuits}}\\
\proofentry{app:graphs}{Signed graph energies and the role of parity on a complete graph}
\proofentry{app:gr-tri}{The four-query triangle circuit and its optimality}
\proofentry{app:gr-moments}{Spectral transformations and trace moments}
\proofentry{app:gr-pauli}{Exact and approximate expansions in Pauli strings}
\proofentry{app:gr-planar}{Weighted planar graphs}
\proofentry{app:spin-split}{Lower bounds for a sum of products across two groups of spins}
\midrule
\multicolumn{3}{l}{\textbf{D. Nested Fourier windows and exact gate complexity}}\\
\proofentry{app:window-pair}{Two frequency states and a common normalization factor}
\proofentry{app:compact}{Exact circuits for compact scalar inputs}
\bottomrule
\end{tabular*}
\end{center}

For explicit circuits, Appendix~\ref{app:linear} gives the flag gate for the three-query sum. Appendix~\ref{app:bivariate} derives the two rotations for a quartic. Appendix~\ref{app:gr-tri} derives the gates on one face of the triangular lattice.
\clearpage

\section{Circuit synthesis and gate extraction}\label{app:circuits}

\subsection{Proof of Theorem~\ref{thm:main} and normalization bounds}\label{app:main}

Theorem~\ref{thm:main} connects two descriptions of a computation. A circuit specifies an order in which to use the inputs. A polynomial identity specifies only the desired amplitudes at the end. The two directions of the proof require different constructions. Table~\ref{tab:proof-route} lists their starting points.

\begin{table}[htbp]
\caption{\label{tab:proof-route}Steps of the proof and the information needed at each step. A query schedule specifies the directions of all calls. The input index can still be in superposition.}
\centering
\begin{tabular}{@{}p{.24\linewidth}@{\qquad}p{.50\linewidth}@{\qquad}p{.17\linewidth}@{}}
\toprule
Given & Conclusion & Derivation\\
\midrule
A schedule of $q$ calls & After $t$ calls the signal amplitudes have degree at most $t$. The sum of all outcome probabilities is one. & Appendix~\ref{app:recurrence}\\
An arbitrary uniform circuit & A circuit using these updates achieves the same error bound. Its known gates follow from a finite matrix factorization. & Appendix~\ref{app:budget}\\
A certificate of order $r$ & Its entries form a column that preserves every input norm. & Appendix~\ref{app:construction}\\
This column & Fourier reconstruction and two rounds of amplitude amplification implement the column in $\mathcal{O}(mr)$ calls. & Appendix~\ref{app:synthesis}\\
A polynomial bounded by one & A correction polynomial gives exact synthesis at any specified normalization $1+\delta$ for $0<\delta\le1$. & Appendix~\ref{app:syn-slack}\\
\bottomrule
\end{tabular}
\end{table}

\begin{proof}
Suppose a family of circuits makes at most $q$ calls and has block error at most $\epsilon$ for every allowed input size and every unitary completion. Theorem~\ref{thm:budget}, proved independently in Appendix~\ref{app:budget}, yields a single polynomial $g$ with $\|g-f\|_{\infty,B}\le\epsilon$. This step permits the circuit to change with the size of the input registers.

In the recurrence of Appendix~\ref{app:recurrence}, rotate the final labels so that the first amplitude in the zero-ancilla subspace is $g$. Denote the other amplitudes there by $b_0$. For input $i$, combine the two lists $\ell_{i,+}$ and $\ell_{i,-}$ into one column $b_i$. Conservation of probability in Eq.~\eqref{eq:invariant} gives
\[
 1=|g|^2+\|b_0\|_2^2+\sum_{i=1}^m(1-x_i^2)\|b_i\|_2^2.
\]
After $q$ calls, $g$ and $b_0$ have degree at most $q$, and each $b_i$ with $i\ge1$ has degree at most $q-1$. Hence $D_\epsilon(f)\le q$.

Conversely, suppose $r=D_\epsilon(f)<\infty$ and choose $g,b_0,\ldots,b_m$ witnessing this minimum. For $r=0$, the constant $g$ has modulus at most one. Preparing the state $g\ket0+\sqrt{1-|g|^2}\ket1$ suffices. For $r>0$, Lemma~\ref{lem:syn-constant} constructs one third of the column in Eq.~\eqref{eq:syn-column}. By the certificate, the full column is an isometry. Two rounds of amplitude amplification, with the initial amplitude chosen in Appendix~\ref{app:synthesis}, implement this isometry exactly using $\mathcal{O}(mr)$ queries. Its first block is $g(\mathbf H)$.

To pass from the scalar estimate to the matrix error, choose a common orthonormal eigenbasis $\{\psi_j\}_{j=1}^N$ and write $\lambda_j$ for the tuple of eigenvalues on $\psi_j$. In this basis the difference acts on $\psi_j$ by multiplication by $g(\lambda_j)-f(\lambda_j)$. Consequently
\[
 \|g(\mathbf H)-f(\mathbf H)\|
 =\max_{\lambda\in\operatorname{spec}(\mathbf H)}
   |g(\lambda)-f(\lambda)|\le\epsilon ,
\]
where $\operatorname{spec}(\mathbf H)=\{\lambda_j:1\le j\le N\}\subset B$. Thus every finite certificate gives a finite algorithm. The first part rules out finite algorithms when $D_\epsilon(f)=\infty$. At zero error, $g=f$ throughout the cube, so for $f=p/M$ its degree is exactly $d$. This also proves $d\le D_0(p/M)$.
\end{proof}

For $m=1$, the real Fej\'er--Riesz factorization \cite{FejerRiesz} gives $1-|g(x)|^2=a(x)^2+(1-x^2)b(x)^2$ with $\deg a\le d$ and $\deg b\le d-1$ for any contraction $g$ of degree $d$. Thus $D_0(g)=d$ for a nonzero univariate contraction. Appendix~\ref{app:angles} gives the factorization and the rotations for Proposition~\ref{prop:angles}.

\subsubsection{Normalization above the spectral maximum}
Appendix~\ref{app:syn-slack} proves Eq.~\eqref{eq:slack} of Theorem~\ref{thm:slack}. Appendix~\ref{app:md-sharp} proves the matching worst-case lower bound in Eq.~\eqref{eq:md-unrestricted}. A separate argument explains why some finite certificate always exists once the normalization is increased. For $\nu>M$ in Eq.~\eqref{eq:cube}, $\nu^2-|p|^2\ge\nu^2-M^2>0$ everywhere on $B$. The quadratic module generated by the $1-x_i^2$ contains $m-\|\bx\|^2$ because this is their sum. This is the boundedness condition in Putinar's theorem \cite{Putinar}, which therefore gives a weighted sum of squares for $\nu^2-|p|^2$. Dividing each polynomial inside a square by $\nu$ gives Eq.~\eqref{eq:certificate} for $g=p/\nu$. For the estimate at fixed dimension and degree in Theorem~\ref{thm:slack}, fix $m,d$ and let $f$ be any polynomial of degree at most $d$ bounded by one on $B$. The polynomial $1-|f|^2$ has degree at most $2d$ and takes values in $[0,1]$. Ref.~\cite[Theorem~2.10]{OptSOS} bounds the order of a certificate for this polynomial after a positive constant shift. Indeed,
\[
 1-\left|\frac{f}{1+\delta}\right|^2
 =\frac{1-|f|^2+2\delta+\delta^2}{(1+\delta)^2}.
\]
The shift $2\delta+\delta^2$ lies between $2\delta$ and $3\delta$ for $0<\delta\le1$. The cited result thus yields order $\mathcal{O}_{m,d}(\delta^{-1/4})$ for sufficiently small $\delta>0$. A larger shift only adds a nonnegative constant to the numerator. Theorem~\ref{thm:main} therefore gives $\mathcal{O}_{m,d}(\delta^{-1/4})$ queries for $0<\delta\le1$. The rescaled block is exact in both bounds.

\subsection{Feasibility at a fixed query schedule}\label{app:recurrence}

An exact block encoding fixes only the matrix obtained when the input and output ancillas are zero. In this appendix we abbreviate the operation of appending $a$ zero ancillas by $J=\ket{0^a}\otimes I_N$ and the test for their joint zero state by
\[
 P=JJ^\dagger=\ket{0^a}\!\bra{0^a}\otimes I_N .
\]
For example, with two ancilla qubits, $P$ selects $\ket{00}$ and $I-P$ contains all three other basis states, each tensored with the full system. The update below uses the full complement of $P$.

Let $\psi$ be a common unit eigenvector with eigenvalues $x_i$. Put $s_i=\sqrt{1-x_i^2}$ and write $U_i^+=U_i$, $U_i^-=U_i^\dagger$. Hermiticity of $H_i$ gives $J^\dagger U_i^\sigma J=H_i$ for either sign $\sigma$. It follows that
\[
 PU_i^\sigma J\psi=x_iJ\psi,\qquad
 \|(I-P)U_i^\sigma J\psi\|^2=1-x_i^2 .
\]
Whenever this second component is nonzero, denote its unit direction by
\begin{equation}
 \eta_{i,\sigma}=\frac{(I-P)U_i^\sigma J\psi}{s_i},\qquad s_i>0.
 \label{eq:eta}
\end{equation}
For the return step, insert $I-P$ in the definition of the vector with the opposite sign. Since $U_i^\sigma U_i^{-\sigma}=I$,
\[
 s_i U_i^\sigma\eta_{i,-\sigma}
 =U_i^\sigma(I-P)U_i^{-\sigma}J\psi
 =J\psi-x_i U_i^\sigma J\psi .
\]
Substituting the decomposition of $U_i^\sigma J\psi$ into the last expression and using $1-x_i^2=s_i^2$ gives the two rules
\begin{align}
 U_i^\sigma J\psi &= x_i J\psi+s_i\eta_{i,\sigma},\\
 U_i^\sigma\eta_{i,-\sigma}&=s_iJ\psi-x_i\eta_{i,\sigma}.
 \label{eq:return}
\end{align}
We call $J\psi$ the signal direction and $\eta_{i,\sigma}$ a side direction. The pair \emph{entering} this call contains $\eta_{i,-\sigma}$, while the pair \emph{leaving} it contains $\eta_{i,\sigma}$. These two vectors can differ. This explains why the two-dimensional calculation works for any number of ancillas and why the query direction matters.

For a fixed input $i$ and sign $\sigma$, the inner products of the components outside the zero state are determined by
\[
 J^\dagger U_i^{-\sigma}(I-P)U_i^\sigma J
 = J^\dagger J-(J^\dagger U_i^{-\sigma}J)(J^\dagger U_i^\sigma J)
 =I-H_i^2 .
\] On an orthonormal joint eigenbasis this proves orthonormality of the defined $\eta_{i,\sigma}$ within a single port and direction. Distinct ports or directions have separate labels, so their physical vectors may overlap.

To track several calls, keep extra labels for the different terms with the same physical vector. We collect the amplitudes on $J\psi$ into a polynomial column $c$, and those on $\eta_{i,\sigma}$ into $s_i\ell_{i,\sigma}$, where $\ell_{i,\sigma}$ is polynomial. In particular, a state in this description has the form
\[
 \sum_k c_k\ket{0,k}\otimes J\psi
 +\sum_{i,\sigma,k} s_i(\ell_{i,\sigma})_k\ket{i,\sigma,k}\otimes\eta_{i,\sigma}.
\]
Terms with $s_i=0$ are omitted. The labels in this display are mutually orthogonal and separate from the $a$ input ancillas. Start with $c=1$ and all $\ell=0$. Before a call, known isometries on the labels split off matching subvectors $a_i$ from $c$ and $d_i$ from $\ell_{i,-\sigma}$. They act independently within each group. Retain the remaining entries and update each selected pair by
\begin{equation}
 \begin{pmatrix}a_i\\ s_i d_i\end{pmatrix}
 \longmapsto
 \begin{pmatrix}x_i a_i+(1-x_i^2)d_i\\ s_i(a_i-x_i d_i)\end{pmatrix}.
 \label{eq:update}
\end{equation}
The matrix of this update on the displayed pair is $\left(\begin{smallmatrix}x_i&s_i\\s_i&-x_i\end{smallmatrix}\right)$. The first component joins $c$ and the second joins $s_i\ell_{i,\sigma}$. All ports can use the same indexed query. The signal projection $P$ distinguishes the two inputs, so a controlled permutation can give them identical index and copy labels before the call. At $s_i=0$ there is no side amplitude. All routing is independent of $\psi$.

For instance, the first forward call on $i$ produces the pair $(x_i,s_i)$. An immediate inverse call on both entries gives $(x_i^2+s_i^2,0)=(1,0)$. If instead the signal entry is set aside, the inverse call acts on $(0,s_i)$ and returns $s_i^2=1-x_i^2$ to the signal space. The two alternatives differ only in the routing of the first entry.

For a direction sequence $w\in\{+,-\}^q$, let $\mathcal P_w$ consist of the scalar polynomials obtained by reading a unit direction in the final $c$, allowing an extra zero entry. After $t$ calls, $\deg c\le t$ and $\deg\ell_{i,\sigma}\le t-1$. Indeed, the input $d_i$ to the $t$th call has degree at most $t-2$, so the quadratic factor in Eq.~\eqref{eq:update} is allowed. The invariant
\begin{equation}
 \|c\|_2^2+\sum_{i,\sigma}(1-x_i^2)\|\ell_{i,\sigma}\|_2^2=1
 \label{eq:invariant}
\end{equation}
implies an order-$q$ certificate for every such readout.

\begin{figure}[htbp]
\centering
\includegraphics[page=9,width=.95\textwidth]{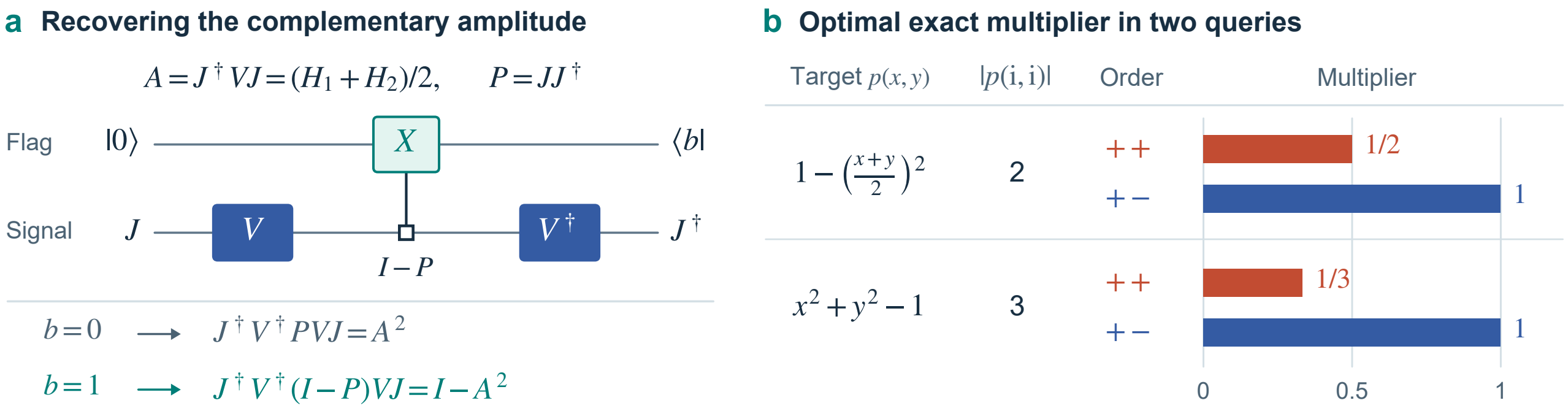}
\caption{\label{fig:budget}Query direction and exact normalization. (a) The mean encoding $V$ has signal projection $P=JJ^\dagger$. The open square flips the flag on $I-P$. Reading $b=1$ after the inverse call selects the block $I-A^2$. (b) Largest constant multiplying each target for two forward calls $(++)$ or a forward and an inverse call $(+-)$. The value at $(\ii,\ii)$ gives a tight upper bound $1/|p(\ii,\ii)|$ in the forward case.}
\end{figure}

A general circuit may store its input elsewhere and probe an oracle with a known state. Appendix~\ref{app:budget} handles this possibility by hiding the signal and all return directions in random subspaces. For these inputs in dimension $N$ with at least $2q+1$ ancilla labels, the scalar amplitude averaged over the random subspaces differs from the amplitude of the recurrence by at most $2q^2/N$. The estimate is uniform in the workspace dimension. The proof also gives
\begin{equation}
 \begin{gathered}
 E_q(f)=\min_{w\in\{+,-\}^q} E_w(f),\\
 Q_\epsilon(f)\le q\ \Longleftrightarrow\ E_q(f)\le\epsilon .
 \end{gathered}
 \label{eq:attainment}
\end{equation}
In particular, the infimum in Eq.~\eqref{eq:budget} is always attained, including at zero error. For a fixed polynomial target, testing exact membership in $\mathcal{P}_w$ reduces directly to a finite semidefinite program; when nonzero error is allowed or $f$ is a general continuous target, Eq.~\eqref{eq:budget} couples the semidefinite characterization of $\mathcal{P}_w$ with the uniform polynomial approximation constraint $\|f-g\|_{\infty,B}\le\epsilon$ on $B$.

\subsubsection{A single ancilla qubit in each input block encoding}
The obstruction to exact synthesis persists even with a single ancilla qubit per input oracle. Write $E_q^{(N,2)}$ and $Q_\epsilon^{(N,2)}$ for the error and query cost when the system has dimension $N$ and each oracle uses one ancilla qubit. The second argument in $(N,2)$ is the ancilla \emph{dimension} $D_a=2^a=2$. The circuit can still use arbitrary finite workspace.

\begin{theorem}[Finite-dimensional comparison]\label{thm:onebit}
For $q\ge1$ and $N\ge1+2mq$,
\begin{equation}
 0\le E_q^{\vphantom{(N,2)}}(f)-E_q^{(N,2)}(f)
 \le \frac{4q^3}{N-1}.
 \label{eq:onebit}
\end{equation}
For $u$ in Eq.~\eqref{eq:opening} and $0\le\epsilon\le1/4$,
\begin{equation}
 Q_\epsilon^{(N,2)}(u)=
 \Omega\!\left(\min\{\epsilon^{-1/4},N^{1/7}\}\right),
 \label{eq:finite-u}
\end{equation}
with $\epsilon^{-1/4}=\infty$ at zero error.
\end{theorem}

The comparison hides distinct return directions in orthogonal system states behind the same physical ancilla state, using a two-sided error bound to control the average discrepancy per query when replacing hidden states by explicit virtual labels (Appendix~\ref{app:budget}). Taking $N\to\infty$ at fixed $q$ recovers the uniform error $E_q(f)$; sharpening the finite-dimensional scaling exponent in Eq.~\eqref{eq:finite-u} is left for future work.

\subsubsection{Access to a specified reflection}
Keep the same one-qubit registers but supply the specific reflections
\[
 U_i=\begin{pmatrix}
 H_i&\sqrt{I-H_i^2}\\
 \sqrt{I-H_i^2}&-H_i
 \end{pmatrix}.
\]
Now $u$ has an exact four-query circuit. Run a coherent Hadamard test for each oracle with separate flags and separate oracle ancillas. On a joint eigenvector, the minus branch is
\[
 \frac{I-U_i}{2}\ket0\psi
 =\frac{(1-x_i)\ket0-\sqrt{1-x_i^2}\ket1}{2}\otimes\psi .
\]
Its probability is $[(1-x_i)^2+1-x_i^2]/4=(1-x_i)/2$. The system factor remains $\psi$ on this branch, so we may apply the second test on the same system. Thus both minus outcomes occur with probability $b$. Requiring in addition a one on an independent qubit prepared in $\ket{+}$ halves this probability. Flip the phase of this event and uncompute. The return amplitude is $1-2(b/2)=u$. In a general block encoding the vector outside the zero state can have a different system component. The multiplication of these two probabilities then has no such justification.

\subsection{Extracting gates from coefficient matrices}
\label{sec:gates}
For a fixed target polynomial $g$, one can first look for a certificate. To do so, write $z_r$ for the column of all monomials of degree at most $r$, of length $\binom{m+r}{r}$. For $r\ge1$ and fixed $g$ of degree at most $r$, seek $X_i\succeq0$ by matching coefficients in
\begin{equation}
 \begin{aligned}
 1-|g|^2={}&z_r^\dagger X_0z_r\\
 &+\sum_i(1-x_i^2)z_{r-1}^\dagger X_i z_{r-1}.
 \end{aligned}
\end{equation}
A Cholesky or spectral factorization $X_i=B_i^\dagger B_i$ yields $b_0=B_0 z_r$ and $b_i=B_i z_{r-1}$ for $i\ge 1$ in Eq.~\eqref{eq:certificate}. Infeasibility at level $r$ rules out all certificates of order at most $r$, motivating the direct geometric decision criteria developed in Sec.~\ref{sec:tests}.

To synthesize gates for a prescribed schedule $w$, we maintain a separate Gram matrix at every layer~\cite{BSS,Barnum,Laneve,GL}. For an amplitude column $u=Az_t$, this Gram matrix $A^\dagger A$ encodes the two-argument kernel $u(\bx)^\dagger u(\mathbf{y})$, whereas matching only the diagonal $u(\bx)^\dagger u(\bx)$ would discard relative phase information required to determine the intervening gates.

Table~\ref{tab:algorithm} summarizes the gate-extraction algorithm. In step~3, equality of Gram matrices $A^\dagger A=B^\dagger B$ guarantees that the map $Av\mapsto Bv$ is an isometry, which extends to a unitary decomposable into two-level rotations and diagonal phases. As shown in Appendix~\ref{app:budget}, $\mathcal{O}\bigl(m\binom{m+q}{q}\bigr)$ workspace labels suffice per layer. Exhaustively searching all direction schedules at budget $q$ tests at most $2^q$ words. A numerical solution certifies exact synthesis only after the equalities and positive semidefinite constraints have been verified exactly.

\par\medskip
\noindent\begin{minipage}{\columnwidth}
\makeatletter\def\@captype{table}\makeatother
\caption{\label{tab:algorithm}Gate extraction for an exact polynomial $g$ at a fixed direction sequence $w$. The input to the classical calculation consists of the coefficients of $g$ and the signs of the $q$ queries.}
\centering
\small

\begin{tabular}{@{}p{0.055\linewidth}p{0.89\linewidth}@{}}
\toprule
1 & Initialize the central Gram matrix to $(1)$ and every side matrix to zero. Use the monomials of degree at most $t$ after call $t$.\\
2 & For each call in $w$, impose the split and update constraints starting at Eq.~\eqref{eq:gram-split}. Impose the final row $g$ by Eq.~\eqref{eq:terminalSDP}. Solve the joint feasibility problem.\\
3 & Factor each positive semidefinite matrix. For two coefficient arrays with equal Gram matrix, extend the map $Av\mapsto Bv$ to a unitary on padded labels.\\
4 & Apply those unitaries, route each selected pair through Eq.~\eqref{eq:update}, and bypass the unused labels. Rotate the final central column so that its first row is $g$.\\
\bottomrule
\end{tabular}
\end{minipage}
\par\medskip

Figure~\ref{fig:budget} illustrates the effect of query direction. For $A=(H_1+H_2)/2$, one call to a block encoding $V$ of $A$ and one to $V^\dagger$ suffice to recover $I-A^2$. A flag selects the part outside the signal space before the second call. Its return amplitude is the entire missing squared norm of $A$. With forward calls alone, the second input of Eq.~\eqref{eq:update} stays zero. The reachable polynomials then extend to contractions on the complex unit polydisk. As proved in Appendix~\ref{app:budget}, the smallest normalization factor for this polynomial with forward calls alone is two for any budget of at least two. With normalization fixed at one, even arbitrarily many forward calls leave an error of at least $1/8$.

\subsection{Fixed schedules and the uniform limit}\label{app:budget}

We prove Theorem~\ref{thm:budget} in two directions. First, we establish an exact equivalence between canonical circuits following the recurrence Eq.~\eqref{eq:update} and the finite system of linear matrix inequalities on layer Gram matrices, showing that the reachable polynomial set $\mathcal{P}_w$ is compact and yields explicit gates. Second, we prove the converse for \emph{arbitrary} uniform circuits (which may swap the system state into workspace and probe the oracles on arbitrary input states) by hiding the common eigenvector and side directions in Haar-random subspaces and proving that the averaged output amplitude converges to $\mathcal{P}_w$ at rate $\mathcal{O}(q^2/N)$ uniformly in the workspace dimension.

\subsubsection{Routing a pair of amplitudes}

A permutation on the $P$ sector sends each selected central slot to a fresh pair $(i,j)$ of index and copy labels. A separate permutation on $I-P$ sends the matching opposite-direction slot to that same pair. These two contributions are orthogonal because of the sector. All other slots use the bypass index with distinct workspace labels. After the call the two sectors are separated again, using the new direction for the side slot. The injections of occupied labels extend to permutations by padding. At $s_i=0$ the side amplitude is zero before and after, so the physical update needs no division by $s_i$. The construction acts simultaneously on every joint eigenspace and hence on arbitrary superpositions.

Every split is an isometry on the label register. For each selected pair the norm identity is
\[
 \big\|x_i a_i+(1-x_i^2)d_i\big\|_2^2+(1-x_i^2)\big\|a_i-x_i d_i\big\|_2^2
 =\|a_i\|_2^2+(1-x_i^2)\|d_i\|_2^2 .
\]
This proves Eq.~\eqref{eq:invariant} by induction. After a unitary rotation of the central labels, the selected polynomial is the first entry of $c$. The rest of $c$ gives $b_0$ in Eq.~\eqref{eq:certificate}. Stacking $\ell_{i,+}$ and $\ell_{i,-}$ gives $b_i$ for each $i\ge1$.

\subsubsection{A finite set of constraints on the coefficient matrices}
For a polynomial column $u=Az_t$ write $[u]=A^\dagger A$. This matrix determines $u(x)^\dagger u(y)$ with the arguments kept independent. If $A^\dagger A=B^\dagger B$, the prescription $Av\mapsto Bv$ is well defined because $\|Av\|=\|Bv\|$ for every $v$. Polarization makes it an isometry between the two column spans. Conversely any such isometry preserves the Gram matrix. Padding both label spaces to the same dimension extends the map to a unitary. It is essential here to match coefficients in the two \emph{independent} arguments. For example, the columns $(1,t^2)^{\mathsf T}$ and $(1-t^2,\sqrt{2}t)^{\mathsf T}$ have equal squared norms $1+t^4$ for all real $t$. Yet the inner products between their values at $t=0$ and $t=1$ are $1$ and $0$, respectively. No fixed unitary maps the first column to the second for all $t$.

More explicitly, $z_t(\bx)$ lists the monomials of total degree at most $t$ in a fixed order. Write $A_\alpha$ for the column of $A$ at the monomial $\bx^\alpha$. The coefficient of $\bx^\alpha\mathbf y^\beta$ in $u(\bx)^\dagger u(\mathbf y)$ is precisely $A_\alpha^\dagger A_\beta$. At $\mathbf y=\bx$ all pairs with the same $\alpha+\beta$ are added. Keeping the arguments distinct retains the individual inner products needed to choose the gate.

Use $C=[c]$ and $L_{i,\sigma}=[\ell_{i,\sigma}]$, initially $C=(1)$ and $L=0$. At the $t$th update the incoming bases are $z_{t-1}$ for the center and $z_{t-2}$ for the side groups. Take $z_{-1}$ empty, so the first query has no side input. Write $a_i=F_i z_{t-1}$ and $d_i=G_i z_{t-2}$, where $F_i,G_i$ in this step denote coefficient matrices on the label spaces. Their joint Gram matrix is
\[
 Z_i=\begin{bmatrix}F_i&G_i\end{bmatrix}^{\!\dagger}\begin{bmatrix}F_i&G_i\end{bmatrix}=\begin{pmatrix}A_i&B_i\\ B_i^\dagger&D_i\end{pmatrix}\succeq0 .
\]
Here $A_i$ records how much of the signal column is used, and $D_i$ does the same for the incoming side column. The cross block $B_i$ records which amplitudes are paired. In particular it retains the relative phases that determine interference in Eq.~\eqref{eq:update}.

Let $\iota$ embed a Gram matrix in the next larger monomial basis by zeros. The real coefficient maps $M_i,N_i$ are defined by
\[
 M_i z_t=\binom{x_i z_{t-1}}{(1-x_i^2)z_{t-2}},\qquad
 N_i z_{t-1}=\binom{z_{t-1}}{-x_i z_{t-2}} .
\]
Each of these maps is fixed before any matrix is optimized. For instance, multiplying a monomial $\bx^\beta$ by $1-x_i^2$ places a $+1$ at exponent $\beta$ and a $-1$ at exponent $\beta+2e_i$, where $e_i$ is the $i$th coordinate vector. Thus the expressions below are linear in the unknown Gram matrices. A prime denotes the state after the query of sign $\sigma$.
\begin{align}
 C-\sum_iA_i&\succeq0,\qquad L_{i,-\sigma}-D_i\succeq0,\label{eq:gram-split}\\
 C'&=\iota\left(C-\sum_i A_i\right)+\sum_i M_i^\dagger Z_i M_i,\\
 L'_{i,-\sigma}&=\iota(L_{i,-\sigma}-D_i),\\
 L'_{i,\sigma}&=\iota(L_{i,\sigma})+N_i^\dagger Z_i N_i .
\end{align}
After $q$ queries denote the central Gram matrix by $C_q$. To select $g=b z_q$ with coefficient row $b$, impose
\begin{equation}
 \begin{pmatrix}1&b\\ b^\dagger&C_q\end{pmatrix}\succeq0.
 \label{eq:terminalSDP}
\end{equation}
The Schur complement $C_q-b^\dagger b$ is the Gram matrix of the unused central entries. To check the transition equations, expand the two updated polynomials,
\[
 \begin{aligned}
 x_i a_i+(1-x_i^2)d_i &= [F_i\ G_i] M_i z_t,\\
 a_i-x_i d_i &= [F_i\ G_i] N_i z_{t-1}.
 \end{aligned}
\]
Distinct routed slots contribute orthogonal labels, so their Gram matrices add. For example, the first term of $C'$ carries the unused signal amplitudes. The second term collects all signal amplitudes produced by the current call. Similarly, the $-\sigma$ group loses the selected entries, while the $\sigma$ group receives the newly created ones.

As a small check, for one call the side input basis is empty. In the basis $z_1=(1,x_1,\ldots,x_m)^{\mathsf T}$ the signal Gram matrix is
\[
 C_1=\diag\!\left(1-\sum_i A_i,A_1,\ldots,A_m\right),
 \qquad A_i\ge0,\quad \sum_i A_i\le1 .
\]
The entries are the probabilities assigned to the skip branch and to the $m$ indices before the call. A linear readout $b_0+\sum_i b_i x_i$ then obeys $\sum_{i=0}^m |b_i|\le1$. Indeed, writing $p_i=(C_1)_{ii}$ with indices starting at zero, Eq.~\eqref{eq:terminalSDP} forces $b_i=0$ when $p_i=0$ and $\sum_{p_i>0}|b_i|^2/p_i\le1$ by rescaling the positive diagonal entries to one. Cauchy--Schwarz gives the claim. Conversely, for $s=\sum_i |b_i|>0$ take $p_i=|b_i|/s$, for which the same sum is $s^2$. If $s=0$ any distribution works. This recovers the usual one-query linear combination rule directly from the matrix test.

\subsubsection{Extracting gates and attaining the optimum}

For sufficiency factor each $Z_i=[F_i\ G_i]^\dagger[F_i\ G_i]$. Stack the $F_i$ and a factor of the unused central difference. Their Gram matrix is $C$, so the preceding isometry implements exactly this split of the current central vector. For each opposite side group the analogous stack consists of $G_i$ and a factor of $L_{i,-\sigma}-D_i$. The central and side isometries may be chosen independently. Their matching slot bases already realize the cross block $B_i=F_i^\dagger G_i$. Apply Eq.~\eqref{eq:update} and induct. The final central isometry has first row polynomial $b z_q$ and remaining rows given by a factor of $C_q-b^\dagger b$. All choices depend only on the feasible matrices. Each Gram factor needs no more rows than its number of columns, and each group may be compressed to its coefficient span after the update. Thus $\mathcal{O}(m\binom{m+q}{q})$ scalar slots per layer suffice. Complex Hermitian constraints are ordinary real semidefinite constraints because, for $X=X^\dagger$,
\[
 X\succeq0\quad\Longleftrightarrow\quad
 \begin{pmatrix}\operatorname{Re}X&-\operatorname{Im}X\\
                 \operatorname{Im}X&\operatorname{Re}X\end{pmatrix}\succeq0 .
\]

To show that the optimum is attained, we also need a bound on the feasible matrices. Integrate Eq.~\eqref{eq:invariant} over $B$. The moment matrices of the monomial bases for weights $1$ and $1-x_i^2$ are positive definite since these weights are positive on the interior. For example, for the normalized cube measure $\dd\mu$ and a weight $\rho$, write $M_\rho=\int_B z z^\dagger\rho\,\dd\mu$. Indeed, for every nonzero coefficient vector $v$, the polynomial $v^\dagger z$ is nonzero on some open subset of the interior, so that $v^\dagger M_\rho v=\int_B|v^\dagger z|^2\rho\,\dd\mu>0$. For the corresponding state Gram matrix $X$,
\[
 1\ge\tr(M_\rho X)\ge
   \lambda_{\min}(M_\rho)\tr X .
\]
This applies at every step with its own basis and weight, since each feasible transition is realizable. Empty groups require no estimate. The split inequalities bound the diagonal blocks of $Z_i$, and its $2\times2$ minors bound every off-diagonal entry. The terminal inequality bounds the readout coefficients. The full feasible set is therefore closed and bounded in finite dimension. Its projection onto polynomial readouts is compact for the uniform norm on $B$, since polynomial evaluation on the cube is continuous in the coefficients.

\subsubsection{Testing an arbitrary circuit on random eigenvectors}

It remains to justify why the above constraints suffice to test all uniform circuits. On a known eigenvector, an arbitrary circuit could use the freedom to rotate system states before each query. We choose inputs for which the common eigenvector is random and each excursion outside the zero state points in another random direction. For a fixed number of calls, the advantage of acting on these unknown directions vanishes as $N$ grows. We prove this by comparing \emph{averaged amplitudes}. The method allows the same hidden vectors to be reused at successive calls.

Take $q\ge1$ and choose $a$ such that $D_a=2^a\ge 2q+1$, as the uniform guarantee permits. We name $2q+1$ distinct computational basis states of the ancillas by $0,\pm1,\ldots,\pm q$, using label $0$ for $\ket{0^a}$. Choose independent Haar unit vectors $v_0,v_{i,r}$ in $\C^N$ for $1\le i\le m$ and $r=\pm1,\ldots,\pm q$. For port $i$ put $e_0=\ket0v_0$ and $e_{i,r}=\ket r v_{i,r}$. Define $U_i$ by
\[
 \begin{aligned}
 U_i e_0 &=x_i e_0+s_i e_{i,1},&
 U_i e_{i,-1}&=s_i e_0-x_i e_{i,1},\\
 U_i e_{i,r}&=e_{i,r+1} \quad ( -q\le r\le-2\text{ or }1\le r<q),&
 U_i e_{i,q}&=e_{i,-q}.
 \end{aligned}
\]
Act as the identity on the orthogonal complement of this chain. The chain vectors are orthonormal by their ancilla labels. The first line is an orthogonal map between two pairs, and the second bijects the remaining basis vectors with the remaining outputs. Thus $U_i$ is unitary for every sample, including the endpoints $x_i=\pm1$. The designated blocks are
\[
 H_i=I+(x_i-1)v_0v_0^\dagger .
\]
They commute and have joint eigenvalues $\bx$ on the common vector $v_0$. Using this vector both as input and as readout, the desired amplitude is $f(\bx)$.

For example, when $q=2$ the positive and negative levels are $1,2$ and $-1,-2$. A second forward call on $e_{i,1}$ sends it to $e_{i,2}$. An inverse call instead sends it to $s_i e_0-x_i e_{i,-1}$. An explicit level label in the next construction lets us track these two possibilities even when the circuit changes the physical ancillas.

\subsubsection{A comparison circuit with explicit labels}
Construct a deterministic circuit on a larger space. Replace the system by a label $\xi\in\{0\}\cup\{(i,r):1\le i\le m,\ 1\le |r|\le q\}$ and two $N$-dimensional registers. Replace each system vector $v_\xi$ above by $\ket{\xi}\Omega$, where $\Omega=N^{-1/2}\sum_j\ket j\ket j$, leaving all physical ancillary labels unchanged. The known gates operate on the first system register and their original workspace. They leave the extra label and second system register unchanged. The comparison input and readout both use label $0$ and $\Omega$ with their respective fixed ancilla states. The new oracles act on the chains with the substituted vectors. They depend on $\bx$ but contain no Haar variables.

To identify the recurrence, group label $0$ as the central space and the other labels by $i$ and the sign of $r$. All physical ancillas, the two system registers and the absolute level are copy coordinates inside these groups. Known gates preserve the groups. Before call $t$ only levels $|r|\le t-1$ can be occupied, by induction from the center. Thus no wraparound can occur. At index $i$ and direction $\sigma$, extract from the central group the chain coordinate at level $0$ and from the opposite group the coordinate at $-\sigma$, identifying signs with $\pm1$. The extraction leaves the same spectator space on both coordinates, and acts by a known basis change inside each group. The query mixes exactly these two coordinates by Eq.~\eqref{eq:update}, outputting them at levels $0$ and $\sigma$. All other occupied coordinates either shift within their group or remain fixed. Their images are orthogonal to the two new slots. In particular the part orthogonal to $\Omega$ on a used physical label stays orthogonal to that chain coordinate. This induction gives a permitted polynomial update even for gates that permute physical ancillas. The final comparison amplitude is one $g_N\in\mathcal P_w$ for the whole cube. Its known gates and each extraction basis are independent of $\bx$, even if the physical gates depend on $N$.

\subsubsection{The error from replacing one query}
To compare the two amplitudes we need a map that sends the comparison input and readout to the physical ones and commutes with the known gates. Since those gates may act on the first system register, the map uses the second register to insert the random vector. Define
\[
 \mathcal{M}\ket{\xi}\ket j\ket k=\sqrt N(v_{\xi})_k\ket j,\qquad \mathcal{M}(\ket{\xi}\otimes\Omega)=v_{\xi},
\]
acting trivially on all other registers. It intertwines every known gate. Since the $v_{\xi}$ are independent and isotropic,
\[
 \mathbb E\,\langle \mathcal{M}(\xi,j,k),\mathcal{M}(\xi',j',k')\rangle
 =N\delta_{jj'}\,\mathbb E\,\overline{(v_{\xi})_k}(v_{\xi'})_{k'}
 =\delta_{\xi\xi'}\delta_{jj'}\delta_{kk'} ,
\]
where $\mathcal{M}(\xi,j,k)$ denotes the image of the corresponding basis vector. Thus $\mathbb E \mathcal{M}^\dagger \mathcal{M}=I$, although the map can have norm greater than one for an individual sample.

At one query let $P_0$ and $P_1$ extract the physical and comparison chain coordinates in each queried branch. These maps are the adjoints of the embeddings of the corresponding orthonormal chains, tensored with the spectator identity. Omit bypassed branches. Write the query and its comparison as
\[
 U=I+P_0^\dagger\Delta P_0,\qquad
 U'=I+P_1^\dagger\Delta P_1,
\]
where $\Delta$ is the chain action minus the identity, so $\|\Delta\|\le2$. The map sends each comparison chain vector to its physical counterpart, so $\mathcal{M}P_1^\dagger=P_0^\dagger$. The reverse extraction need not commute with this map. Set $R=P_0\mathcal{M}-P_1$. Expanding the two query expressions and using the identity on chain vectors gives the first of the following relations. The remaining two describe the mean and variance of the extraction error.
\begin{equation}
 U\mathcal{M}-\mathcal{M}U'=P_0^\dagger\Delta R,\qquad \mathbb E R=0,\qquad
 \mathbb E\|Rz\|^2\le\|z\|^2/N .
 \label{eq:averagedmap}
\end{equation}
Here $z$ is deterministic. To verify the variance bound, fix a queried label and a physical ancilla value extracting vector $v_b$. For this row the coefficient on label $\xi$ and register values $j,k$ is
\[
 \sqrt N\,\overline{(v_b)_j}(v_{\xi})_k-\frac{\delta_{\xi b}\delta_{jk}}{\sqrt N}.
\]
Its mean vanishes, since $\mathbb E\bar v_j v_k=\delta_{jk}/N$. Independent phases eliminate cross terms between distinct $\xi$. On each $\xi\ne b$ block independence gives covariance $I/N$. On $\xi=b$ the centered covariance in the two system registers is
\[
 \frac{I-|\Omega\rangle\langle\Omega|}{N+1}.
\]
Indeed, let $\mathrm{SWAP}$ exchange the two tensor factors. For a Haar unit vector $v$, the second tensor moment has trace one and is unitarily invariant on the symmetric subspace, so
\[
 \mathbb E\!\left[(vv^\dagger)^{\otimes2}\right]=\frac{I+\mathrm{SWAP}}{N(N+1)}.
\]
In the computational basis $\mathrm{SWAP}=\sum_{j,k}\ket j\bra k\otimes\ket k\bra j$. Transposing the first factor gives $\sum_{j,k}\ket{k,k}\bra{j,j}=N|\Omega\rangle\langle\Omega|$. Taking this partial transpose of the moment formula, multiplying by $N$, and subtracting the outer product of the mean gives
\[
 \frac{I+N|\Omega\rangle\langle\Omega|}{N+1}-|\Omega\rangle\langle\Omega|
 =\frac{I-|\Omega\rangle\langle\Omega|}{N+1}\preceq I/N .
\]
Different extracted rows use orthogonal physical index and ancilla labels, so their domain norm bounds sum without any factor of $m$ or $q$. Tensoring with an arbitrary spectator identity preserves the inequality. Replacing the chain by its inverse changes only $\Delta$, with the same norm bound.

\subsubsection{Adding the errors over the circuit}

Let $e'$ be the comparison readout vector and $e=\mathcal{M}e'$ its physical version. Write $W=B_q U_q B_{q-1}\cdots U_1 B_0$ for the physical circuit, with known gates $B_t$ and indexed queries $U_t$ in their prescribed directions. In this display the subscript counts calls, independently of the input index. Use primes for the comparison circuit. For an initial state $y'$ in the comparison space, put $z_t=B'_{t-1}U'_{t-1}\cdots U'_1B'_0y'$ for the state just before call $t$, so that $z_1=B'_0 y'$. Put $D_t=B_qU_q\cdots U_{t+1}B_t$, with $D_q=B_q$. Successively replacing the first $t$ calls gives the identity
\[
 W\mathcal M y'-\mathcal M W'y'
 =\sum_{t=1}^q D_t(U_t\mathcal M-\mathcal M U_t')z_t .
\]
The terms with known gates cancel in pairs because $B_t\mathcal M=\mathcal M B'_t$. In this formula $y'$ is the unit input state of the comparison circuit, so its physical counterpart is $\mathcal M y'$. At the end $\mathbb E\langle \mathcal{M}e',\mathcal{M}Y'\rangle=\langle e',Y'\rangle$ for the deterministic final state $Y'=W'y'$. A query contributes a term of the form
$\langle b,P_0^\dagger\Delta Rz\rangle$,
where $z=z_t$ is deterministic with unit norm, and $b=D_t^\dagger e$ is obtained by running the physical suffix backwards from $e$. The state $b$ and the error $Rz$ depend on the very same random vectors. We therefore compare the suffix as well. For a suffix of $l$ queries, its comparison state $b'$ satisfies
\[
 (\mathbb E\|b-\mathcal{M}b'\|^2)^{1/2}\le 2l/\sqrt N
\]
by telescoping in reverse. In fact the norm of a backward comparison state is one. At a backward query the discrepancy gains at most $2/\sqrt N$ in mean square norm by Eq.~\eqref{eq:averagedmap}, and a known unitary preserves the norm. Starting with $e=\mathcal{M}e'$ proves the bound by the triangle inequality. This bound and Cauchy--Schwarz give
\[
 \left|\mathbb E\langle b-\mathcal{M}b',P_0^\dagger\Delta Rz\rangle\right|
 \le\frac{2l}{\sqrt N}\frac{2}{\sqrt N}=\frac{4l}{N}.
\]
For the remaining term write
\[
 \mathbb E\langle \mathcal{M}b',P_0^\dagger\Delta Rz\rangle
 =\langle P_1 b',\Delta(\mathbb E R)z\rangle
  +\mathbb E\langle R b',\Delta Rz\rangle .
\]
The first summand vanishes because $b'$ and $z$ are deterministic and $\mathbb E R=0$. In the second summand, Cauchy--Schwarz bounds the modulus by
\[
 2(\mathbb E\|R b'\|^2)^{1/2}(\mathbb E\|Rz\|^2)^{1/2}\le 2/N
\]
by Eq.~\eqref{eq:averagedmap}. This calculation uses no independence between the forward and backward errors. Summing over the query positions bounds the difference between the averaged and comparison amplitudes by
\[
 \sum_{l=0}^{q-1}\frac{4l+2}{N}=\frac{2q^2}{N}.
\]
In particular the estimate is independent of the directions, the legal input $\bx$ and the workspace. If the original circuit has worst-case block error $\epsilon$ in dimension $N$ at this ancilla size, then its physical scalar amplitude on $v_0$ has error at most $\epsilon$ for every sample. Taking expectations and applying the preceding bound yields
\begin{equation}
 \|g_N-f\|_{\infty,B}\le\epsilon+2q^2/N .
 \label{eq:comparison-uniform}
\end{equation}
The extra $2q^2/N$ disappears only in the next limiting argument. Below we derive a separate bound for a fixed input ancilla dimension of two.

\subsubsection{Passing to a uniform limit}
Fix a uniform family of error at most $\epsilon$ and pad with skipped calls to length $q$. Fix $D_a\ge 2q+1$ and let $N=2^n$ tend to infinity. Among the finitely many words, one $w$ occurs on an infinite subsequence. Compactness of $\mathcal P_w$ gives a further subsequence converging in coefficient norm and therefore uniformly on $B$. Its limit $g\in\mathcal P_w$ has $\|g-f\|_{\infty,B}\le\epsilon$ by Eq.~\eqref{eq:comparison-uniform}. For a prescribed schedule this is the same word throughout. Conversely the slot construction realizes any such $g$ for every dimension and every legal ancilla size, with error bounded by the scalar uniform norm. A minimum exists on each nonempty compact $\mathcal P_w$ and the union is finite. More explicitly, if only an infimum $E$ is known, take a family of error at most $E+\eta$ for each $\eta>0$. The argument gives a minimum over the compact polynomial sets bounded by $E+\eta$ for every $\eta>0$, hence by $E$. The reverse inequality follows by implementing a minimizing polynomial. This proves Eqs.~\eqref{eq:budget} and \eqref{eq:attainment}, including attainment at zero error. For $q=0$ any fixed scalar compression of an input-independent block gives a constant of modulus at most one, and every such constant is attainable. This completes the proof.

\subsubsection{The bound with one ancilla qubit}
We prove Theorem~\ref{thm:onebit}. Fix $q\ge1$ and $N\ge1+2mq$.
Choose the vectors $v_0,v_{i,r}$ as distinct columns of a single Haar-distributed
unitary on $\C^N$. Keep the same chain action for each port, with
\[
 e_0=\ket0 v_0,\qquad e_{i,r}=\ket1 v_{i,r}\quad(1\le |r|\le q).
\]
Orthogonality of the columns makes each chain orthonormal. The signal block
remains $H_i=I+(x_i-1)v_0v_0^\dagger$. All nonzero levels now use the
same physical ancilla state. In the comparison circuit the extra label
$(i,r)$ still records the port, sign, and absolute level $|r|$. Known
gates leave this virtual label unchanged. Thus only the chain operations
can advance the level, and the comparison circuit still produces a polynomial
$g_N\in\mathcal P_w$ at the prescribed schedule.

The map $\mathcal{M}$ still satisfies $\mathbb E \mathcal{M}^\dagger \mathcal{M}=I$ and
$\mathcal{M}P_1^\dagger=P_0^\dagger$ by the second moments of the columns and the
definition of the comparison vectors, respectively. We bound the variance
of $R=P_0\mathcal{M}-P_1$ for these correlated vectors. Fix the row that extracts
$v_b$ and suppress the spectator registers. On virtual label $\xi$, the
adjoint of that row is
\[
 w_{\xi}=\sqrt N\,v_b\otimes\overline{v_{\xi}}-\delta_{\xi b}\Omega .
\]
Each $w_{\xi}$ has mean zero. Right multiplication of a Haar unitary by a
diagonal unitary leaves its distribution invariant, so
$\mathbb E w_{\xi}w_{\xi'}^\dagger=0$ when $\xi\ne \xi'$. For $\xi=b$ the fourth
moment computed above gives covariance $(I-\ket{\Omega}\bra{\Omega})/(N+1)$.
For $\xi\ne b$ the conditional distribution of $v_{\xi}$ given $v_b$ is uniform
on the unit sphere of $v_b^\perp$. Hence
\[
 \mathbb E w_{\xi}w_{\xi}^\dagger
 =\frac{N}{N-1}\,\mathbb E\!\left[
   v_bv_b^\dagger\otimes
   \bigl(I-\overline{v_b}v_b^{\mathsf T}\bigr)\right]
 \preceq\frac{I}{N-1}.
\]
Thus each row has mean-square bound $1/(N-1)$ on its input sector.
At each queried index, one row uses $\ket0$ and $2q$ rows share $\ket1$.
The indices are orthogonal. Summing the squared row norms, also after
tensoring with the spectator identity, gives
\[
 \mathbb E R=0,\qquad
 \mathbb E\|Rz\|^2\le \kappa\|z\|^2,\qquad
 \kappa=\frac{2q}{N-1}.
\]
In the two-sided comparison a suffix of length $l$ now contributes at
most $(4l+2)\kappa$. Summing over $0\le l<q$ bounds the difference of
the averaged and comparison amplitudes by $2q^2\kappa=4q^3/(N-1)$.
For a circuit of worst-case error $\epsilon$ on these inputs this yields
$\|g_N-f\|_{\infty,B}\le\epsilon+4q^3/(N-1)$. The polynomial $g_N$
is realizable in every dimension by the slot construction. Taking the
infimum over the original circuits and using the uniform algorithm for
the opposite inequality proves
\[
 E_q(f)-\frac{4q^3}{N-1}\le E_q^{(N,2)}(f)\le E_q(f).
\]
For $q=0$ the two errors coincide since scalar input blocks $H_i=x_i I$
are allowed. For fixed $q$ the gap thus vanishes as $N$ grows. The same
argument works at any fixed input ancilla dimension at least two by
extending the chains by the identity.

For the target $u$ in Eq.~\eqref{eq:opening}, the lower bound in
Eq.~\eqref{eq:complement} of Appendix~\ref{sec:precision}
implies $E_q(u)\ge c/q^4$ for an absolute $c>0$ and $q\ge1$. Indeed,
apply the query lower bound at the attained error when this error is at
most $1/4$, and decrease $c$ to cover larger errors. A circuit with
$0\le\epsilon\le1/4$ needs at least one query because $u$ takes both
values zero and one. For $N\ge1+4q$ it must satisfy
\[
 \frac{c}{q^4}\le\epsilon+\frac{4q^3}{N-1}.
\]
At least one term on the right is at least $c/(2q^4)$, giving
$q=\Omega(\min\{\epsilon^{-1/4},N^{1/7}\})$ with $\epsilon^{-1/4}=\infty$
at zero error. For $N<1+4q$ the same bound follows directly from
$q>(N-1)/4$ and $q\ge1$. \hfill$\square$

\subsubsection{Circuits with forward queries alone}
Here we derive both examples in Fig.~\ref{fig:budget} in the uniform model. Let $p=1-((x+y)/2)^2$. Write $V$ for the encoding of $(H_1+H_2)/2$ and $P$ for its enlarged success projection. Let $X$ be the Pauli bit flip on a fresh flag. Conjugate $P\otimes I+(I-P)\otimes X$ by $V$ acting on the original registers. Its flag matrix element from $\ket0$ to $\ket1$ is $V^\dagger(I-P)V$, with signal block $I-[(H_1+H_2)/2]^2$. This gives $p$ with schedule $+,-$ as shown in Fig.~\ref{fig:budget}(a). For comparison, every forward-only schedule starts with the negative side columns equal to zero, and a forward call can populate only the positive side columns. Hence the second input of Eq.~\eqref{eq:update} is always zero. The central vector evolves by known contractions and multiplication by individual coordinates. Each central step remains a contraction when the real $x_j$ are replaced by independent complex numbers of modulus at most one. Since equality on the real cube identifies all coefficients, this extension agrees with the prescribed polynomial wherever it is evaluated. Evaluating at $x=y=\ii$ therefore gives $\nu_q^{(+)}(p)\ge2$, where the superscript restricts all queries to the forward direction. An equal-weight difference of the identity and the squared mean attains this value in two forward calls.

In fact no finite forward-only schedule has error below $1/8$. For any polynomial $g$ in the forward-only class with $\|g-p\|_{\infty,B}\le\epsilon$, average $g(z,z)$ with $g(-z,-z)$ and symmetrize the coefficients by conjugation. Explicitly, put $k(z)=[g(z,z)+g(-z,-z)]/2$ and $h(z^2)=[k(z)+\overline{k(\bar z)}]/2$. Only even powers survive, and each $w$ in the unit disk has a square root $z$ in that disk. Thus $h(w)$ has real coefficients and is bounded in modulus by one. For real $0\le t\le1$ the substitutions $z=\pm\sqrt t$ give $|h(t)-(1-t)|\le\epsilon$. In particular, $a=h(0)\ge1-\epsilon$ and $h(1/2)\le1/2+\epsilon$. If $|a|<1$, Schwarz's lemma applied to $(a-h)/(1-ah)$ yields
\[
 h(1/2)\ge\frac{a-1/2}{1-a/2}\ge1-3\epsilon .
\]
The last inequality follows from $1-(a-1/2)/(1-a/2)=3(1-a)/(2-a)\le3\epsilon$. We may assume $\epsilon<1$ since the claimed lower bound is automatic otherwise. If $|a|=1$, then $a=1$ and $h$ is constant by the maximum modulus principle. In either case $1-3\epsilon\le1/2+\epsilon$, so $\epsilon\ge1/8$.

The second target in Fig.~\ref{fig:budget}(b) is $x^2+y^2-1$. Its value at $(\ii,\ii)$ forces the forward-only normalization to be at least three, attained by monomial LCU. With a forward and an inverse call, query the uniform index superposition and reflect on the successful block before uncomputing. The success projection, with the index retained, has compression $(H_1^2+H_2^2)/2$. The reflection with sign $+1$ on success and $-1$ elsewhere gives the target. Both targets attain modulus one on the cube, so no greater multiplier than one is possible.

\subsection{Reflection lift and Fourier representation}\label{app:construction}

The entries of a certificate give the output amplitudes as functions of the joint eigenvalues. The circuit must also route the corresponding amplitudes through a sequence of oracle calls. The issue is already visible on a common eigenvector $\psi$ with $H_i\psi=x_i\psi$. A query at port $i$ can produce a vector of length $\sqrt{1-x_i^2}$ outside the signal space. Its direction depends on the unknown completion of $U_i$. Applying a second port to this vector need not probe the eigenvalue of that port on $\psi$.

The certificate identifies the vectors that can remain in the output. In our construction we return the others coherently to the signal space before using the next port, with a common query budget for all ports. An algebraic correction accounts exactly for every history that exceeds the budget.

We begin by turning an arbitrary input unitary into a reflection, using the construction underlying qubitization \cite{Projectors}. With one extra qubit, set
\begin{equation}
 R_i=\begin{pmatrix}0&U_i\\ U_i^\dagger&0\end{pmatrix},
 \qquad J_+=\ket{+}\otimes J.
\end{equation}
Here $\ket{+}=(\ket0+\ket1)/\sqrt2$. Put $P_+=J_+J_+^\dagger$. First, $R_i^\dagger=R_i$ and $R_i^2=I$ by unitarity of $U_i$. The block selected by the new signal state is
\[
 J_+^\dagger R_iJ_+
 =\tfrac12 J^\dagger(U_i+U_i^\dagger)J
 =\tfrac12(H_i+H_i^\dagger)=H_i .
\]
To implement it, apply $U_i^\dagger$ on the $\ket0$ branch and $U_i$ on the $\ket1$ branch, then flip the extra qubit. Each controlled call uses the skip index on the other branch. This accounts for two indexed queries, one in each direction, for any size of the original ancilla. In this construction $G_i$ refers to the unused output of the lifted reflection,
\begin{equation}
 G_i=(I-P_+)R_iJ_+,\qquad G_i^\dagger G_i=I-H_i^2 .
 \label{eq:syn-defect}
\end{equation}
Let $g,b_0,b_i$ obey Eq.~\eqref{eq:certificate} at order $r$. Stack the rows on distinct output labels, using $\col$ for vertical concatenation,
\begin{equation}
 \Psi=\col\bigl(g(\mathbf H),\,b_0(\mathbf H),\,
               (G_i b_{ik}(\mathbf H))_{i,k}\bigr).
 \label{eq:syn-column}
\end{equation}
Here $k$ indexes the entries of $b_i$. The first two groups of rows are understood to include $J_+$ on their outputs. For each $i$ the squared norm contribution is determined by $G_i^\dagger G_i=J_+^\dagger R_i(I-P_+)R_iJ_+=I-H_i^2$. Consequently
\[
 \begin{aligned}
 \Psi^\dagger\Psi
 &=g(\mathbf H)^\dagger g(\mathbf H)
   +\sum_k b_{0k}(\mathbf H)^\dagger b_{0k}(\mathbf H)\\
 &\quad+\sum_{i,k} b_{ik}(\mathbf H)^\dagger(I-H_i^2)b_{ik}(\mathbf H)
 =I .
 \end{aligned}
\]
The last equality follows by applying Eq.~\eqref{eq:certificate} on every joint eigenvector. In particular, this equality does not involve any cross terms $G_i^\dagger G_j$ for $i\ne j$. The order of the operators in the last group matters. We apply $G_i$ only after all the commuting polynomial factors.

\begin{lemma}[Synthesis at constant normalization]\label{lem:syn-constant}
For $r\ge1$, the column $\Psi/3$ is a selected block of a circuit using $\mathcal{O}(mr)$ indexed queries. Separately, any complex polynomial $f$ of degree at most $r$ with $\sup_{\bx\in B}|f(\bx)|\le1$ admits an exact block $f(\mathbf H)/2$ at the same asymptotic cost, without a certificate. The implied constants are absolute.
\end{lemma}

\begin{figure}[htbp]
\centering
\includegraphics[page=10,width=.95\textwidth]{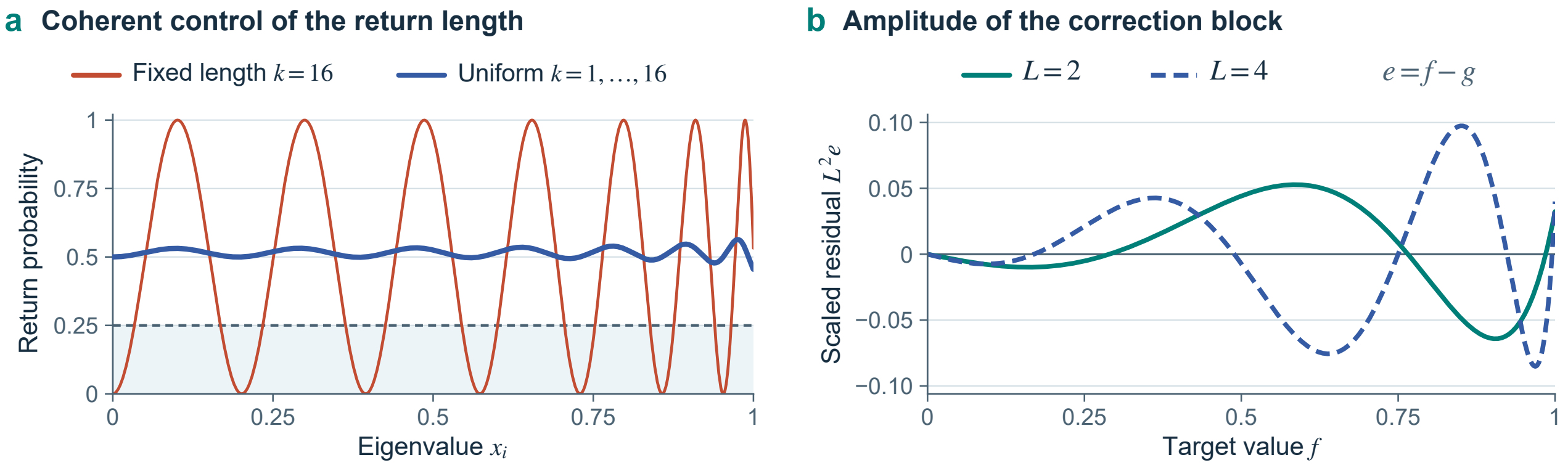}
\caption{\label{fig:synthesis}Return and correction in exact synthesis. (a) Conditional return probability from the side direction for $r=1$ and $R=16$. A fixed walk gives $\sin^2(R\theta_i)$, which vanishes at several eigenvalues. A uniform superposition of lengths gives $1-\lambda_i\ge1/4$ by Eq.~\eqref{eq:syn-lambda} (dashed line). Both probabilities are even in $x_i$. (b) Signed amplitude $L^2 e$ of the correction block for $0\le f\le1$, with $e=f[1-h(f^2+p_L(f)^2)]$. Equation~\eqref{eq:syn-residual-bound} bounds its modulus by $1/2$ for every allowed target. Weight $L^{-2}\le\delta$ restores the full residual $e=f-g$.}
\end{figure}

\subsubsection{From a polynomial to a finite Fourier sum}
Appendix~\ref{app:synthesis} proves Lemma~\ref{lem:syn-constant}. The construction uses a Fourier representation in $m$ angular variables. Put $\alpha=1/\cosh(1/(4r))$ and $y_i=\alpha x_i=\cos\theta_i$. On an angular grid, set $u_i=\cos\phi_i/\alpha$ and evaluate the known column
\begin{equation}
 F_\alpha(\bm\phi)=
 \col\bigl(g(\mathbf u),b_0(\mathbf u),
                 (\sin\phi_i\,b_i(\mathbf u))_i\bigr).
 \label{eq:syn-grid-function}
\end{equation}
For the scalar assertion, use $F_\alpha(\bm\phi)=f(\mathbf u)$ alone. Every row has Fourier support in $\|\mathbf p\|_1\le r$. To see the frequency bound, expand $\cos\phi_i=(\ee^{\ii\phi_i}+\ee^{-\ii\phi_i})/2$. A monomial of total degree $d'$ contributes only frequencies $\mathbf p$ with $\sum_i|p_i|\le d'$. The factor $\sin\phi_i$ can add one, and the accompanying polynomial $b_i$ has degree at most $r-1$. Each row is even in every angle, except possibly for a single odd coordinate. These parities hold regardless of the parity of the original polynomial in $x_i$.

At $\bm\phi=\bm\theta$ we have $\mathbf u=\bx$. All even rows are now exactly the desired scalar amplitudes. An odd row has value $\sin\theta_i\,b_{ik}(\bx)$. Our task in this row is to replace the scalar factor $\sin\theta_i$ by the vector $G_i\psi$, while preserving all the other polynomial factors. This step restores the direction specific to the given block encoding.

The rescaling by $\alpha$ keeps $\sin\theta_i$ at least $1/(8r)$ on the entire spectrum. On the grid, it entails a small extrapolation outside $B$. Extrapolation along a single ray through $\mathbf u$ bounds the column norm by $\cosh(1/4)$ independently of the number of coordinates. A finite Fourier window then converts the grid data into a sum over pairs of frequencies $\mathbf j,\mathbf l$. We invert the smoothing due to the window on the full target frequency space before loading the data. This step gives an exact reconstruction. Appendix~\ref{app:windows} gives a second choice of windows for which the inversion reduces to a common rescaling. The smooth window used here has Euclidean radius $\mathcal{O}(r\sqrt m)$, so $\sum_i|j_i|$ and $\sum_i|l_i|$ are both $\mathcal{O}(mr)$.

We use the following trigonometric identity in the return construction,
\begin{equation}
 \begin{aligned}
 \cos((j-l)\theta)
  &=\cos(j\theta)\cos(l\theta)\\
  &\quad+\sin(j\theta)\sin(l\theta).
 \end{aligned}
 \label{eq:syn-even}
\end{equation}

The two panels of Fig.~\ref{fig:synthesis} give the return and correction estimates used below.

\subsection{Synthesis from a certificate}\label{app:synthesis}

We first establish Lemma~\ref{lem:syn-constant}. The argument applies to the whole column of Eq.~\eqref{eq:syn-grid-function} and to the single even row $f(\mathbf u)$. Both constructions use the same normalization on the Fourier grid. The scalar case needs only the even rows and therefore has a smaller final normalization. Throughout the proof, a block with scale $s$ for an operator $T$ means a selected block equal to $T/s$. The selected input and output subspaces are specified by known ancillary labels or projections. Work registers can be padded to give common subspaces for a coherent linear combination.

The construction has three parts. First we replace evaluations of the polynomial by a finite sum over angles, with coefficients small enough for state preparation. Next we generate the required trigonometric factors from the input block encodings. At each change of input, the system must return to its original eigenstate. Finally we stop after a fixed number of return attempts and evaluate the entire omitted sum by separate polynomial circuits. This last step makes the query count finite while preserving the exact polynomial.

\subsubsection{Controlling the grid values outside the cube}
Write $\alpha=1/\cosh(1/(4r))$, and let $T_n$ be the Chebyshev polynomial of the first kind. For a polynomial $p$ of degree at most $n$ bounded in modulus by one on $[-1,1]$,
\begin{equation}
 |p(s)|\le T_n(s)\qquad(s\ge1).
 \label{eq:syn-extrap}
\end{equation}
For $n\ge1$ and $s>1$ use the decreasing sequence of nodes $u_j=\cos(j\pi/n)$, $0\le j\le n$. In the Lagrange polynomial $\ell_j(s)=\prod_{k\ne j}(s-u_k)/(u_j-u_k)$ exactly $j$ factors have negative denominator. Thus $\ell_j(s)$ has sign $(-1)^j=T_n(u_j)$. Interpolating both $p$ and $T_n$ gives
\[
 |p(s)|=\left|\sum_j p(u_j)\ell_j(s)\right|
 \le\sum_j|\ell_j(s)|=\sum_j T_n(u_j)\ell_j(s)=T_n(s).
\]
This argument applies to complex $p$ and extends to $s=1$ by continuity. The case $n=0$ is immediate.

Fix $\mathbf v=\cos\bm\phi$ componentwise. In the column case consider the following polynomial of one real variable, with the sine factors held fixed,
\begin{equation}
 V_{\bm\phi}(s)=
 \col\bigl(g(s\mathbf v),b_0(s\mathbf v),
                 (\sin\phi_i\,b_i(s\mathbf v))_i\bigr).
 \label{eq:syn-ray}
\end{equation}
It has degree at most $r$. For $|s|\le1$ we have $\sin^2\phi_i=1-v_i^2\le1-s^2v_i^2$, so Eq.~\eqref{eq:certificate} at $s\mathbf v$ gives $\|V_{\bm\phi}(s)\|_2\le1$. The same bound holds for the scalar choice $V_{\bm\phi}(s)=f(s\mathbf v)$. Apply Eq.~\eqref{eq:syn-extrap} to each unit scalar projection of the column, then take the supremum over those projections. With the Euclidean norm at each point this gives
\begin{equation}
 \|F_\alpha(\bm\phi)\|_2=\|V_{\bm\phi}(1/\alpha)\|_2
 \le T_r(1/\alpha)=\cosh(1/4).
 \label{eq:syn-col-ext}
\end{equation}
The bound is independent of the number of rows. The argument used only the inequality $|g|^2+\|b_0\|_2^2+\sum_i(1-x_i^2)\|b_i\|_2^2\le1$ on the cube.

\subsubsection{A finite frequency window}

The Fourier coefficients of $F_\alpha$ can have a large sum of absolute values. Instead of assigning a separate linear-combination weight to each coefficient, we prepare a normalized superposition of frequencies before and after loading the grid values. This produces a weighted average of nearby values of the function. We will undo the averaging by adjusting the known values loaded on the grid. The key estimate is that this adjustment increases their norm by at most a factor of $4/3$.

Use the uniform probability measure $\dd\mu=\dd^m\bm\phi/(2\pi)^m$ on the $m$-torus with representatives in $[-\pi,\pi]^m$. Choose
\begin{equation}
 \sigma=\frac{1}{16r},\qquad D=\left\lceil64\pi r\sqrt m\right\rceil,\qquad
 \Lambda=\{\mathbf j\in\mathbb Z^m:\|\mathbf j\|_2\le D\}.
 \label{eq:syn-window-parameters}
\end{equation}
Let $w(\phi)=\cos(\pi\phi/(2\sigma))$ for $|\phi|\le\sigma$ and zero otherwise, extended periodically. Project $w_m(\bm\phi)=\prod_i w(\phi_i)$ onto the Fourier modes in $\Lambda$, and normalize that projection in $L^2(\dd\mu)$ to obtain
\begin{equation}
 A(\bm\phi)=\sum_{\mathbf j\in\Lambda}a_{\mathbf j}
 \ee^{\ii\mathbf j\cdot\bm\phi},\qquad \sum_{\mathbf j}a_{\mathbf j}^2=1 .
\end{equation}
The coefficients are real and invariant under independent sign changes of the coordinates. We set $a_{\mathbf j}=0$ outside $\Lambda$. The one-dimensional window vanishes continuously at the ends of its support. Its squared derivative norm divided by its squared norm equals $(\pi/(2\sigma))^2$, since the integrals of the squared sine and cosine over its support are equal. Applying Parseval's identity to each partial derivative yields
\[
 \sum_{\mathbf j\in\mathbb Z^m}\|\mathbf j\|_2^2|\widehat w_m(\mathbf j)|^2
 =\sum_{i=1}^m\|\partial_i w_m\|_2^2
 =m\left(\frac{\pi}{2\sigma}\right)^2\|w_m\|_2^2 .
\]
Every omitted term has $\|\mathbf j\|_2^2>D^2$. Dividing by $D^2$ and substituting $\sigma=1/(16r)$ and $D\ge 64\pi r\sqrt{m}$ therefore gives
\begin{equation}
 \sum_{\mathbf j\notin\Lambda}|\widehat w_m(\mathbf j)|^2
 \le \frac{m}{D^2}\left(\frac{\pi}{2\sigma}\right)^2\|w_m\|_2^2
 = \frac{64\pi^2 r^2 m}{D^2}\|w_m\|_2^2
 \le\frac{\|w_m\|_2^2}{64}.
\end{equation}
Outside $\|\bm\phi\|_\infty\le\sigma$ the projected window is the projection error, since $w_m$ vanishes there. The discarded squared norm is at most $1/64$ of the original, while the retained squared norm is at least $63/64$ of it. The normalized mass of $|A|^2$ outside the cube is therefore at most $(1/64)/(63/64)=1/63$.

On vector trigonometric polynomials with frequencies $\|\mathbf p\|_1\le r$, define
\begin{equation}
 (\mathcal A V)(\bm\theta)=\int |A(\bm\phi)|^2
                  V(\bm\theta+\bm\phi)\,\dd\mu(\bm\phi).
\end{equation}
Equip this space with $\|V\|_\infty=\sup_{\bm\theta}\|V(\bm\theta)\|_2$. We claim that $\|I-\mathcal A\|_{\infty\to\infty}<1/4$. To see this, restrict a scalar projection of $V$ onto any unit vector to a line $\bm\theta+t\mathbf k$ with $\mathbf k\in\mathbb Z^m$. Its trigonometric degree is at most $n=r\|\mathbf k\|_\infty$. For complex $t$, its modulus is bounded by $\|V\|_\infty \ee^{n|\operatorname{Im} t|}$. This follows by applying the maximum modulus principle to the Laurent polynomial in $z=\ee^{\ii t}$ multiplied by $z^n$ inside the disk and using $1/z$ for the exterior. For $n>0$, Cauchy's estimate on a circle of radius $1/n$ bounds the derivative on the real line by $\ee n\|V\|_\infty$. For a rational direction $\mathbf k/h$ with $h$ a positive integer, divide this derivative bound by $h$. The resulting bound $\ee r\|\mathbf k/h\|_\infty\|V\|_\infty$ extends to all real directions by continuity. Integrate the directional derivative from $\bm\theta$ to $\bm\theta+\bm\phi$, then take the supremum over unit projections. Combining this with the triangle inequality gives
\begin{equation}
 \|V(\bm\theta+\bm\phi)-V(\bm\theta)\|_2
 \le \min\{2,\ee r\|\bm\phi\|_\infty\}\|V\|_\infty .
\end{equation}
Integrate this bound against $|A|^2$. The inner cube contributes at most $\ee r\sigma\|V\|_\infty$, and its complement contributes at most $2\|V\|_\infty/63$. Since $\ee r\sigma+2/63<1/4$, we obtain the claimed bound.

The operator $\mathcal A$ preserves the frequency space and all coordinate parities. Each mode $\ee^{\ii\mathbf p\cdot\bm\theta}$ is an eigenfunction with real eigenvalue $\sum_{\mathbf l}a_{\mathbf l}a_{\mathbf l+\mathbf p}$. The distance bound from the identity puts every such eigenvalue above $3/4$ for $\|\mathbf p\|_1\le r$. To control the norm after inversion, use
\[
 \mathcal A^{-1}=\sum_{s=0}^\infty(I-\mathcal A)^s,\qquad
 \|\mathcal A^{-1}\|_{\infty\to\infty}
 \le\sum_{s=0}^\infty(1/4)^s=4/3 .
\]
The series supplies a bound only. The actual inversion uses a finite list of numbers. We compute $\widetilde F_\alpha=\mathcal A^{-1}F_\alpha$ by dividing the Fourier coefficients by the corresponding eigenvalues. Combining this with Eq.~\eqref{eq:syn-col-ext} gives
\begin{equation}
 \|\widetilde F_\alpha\|_\infty
 \le \frac43\cosh(1/4)
 \le \frac43 \sum_{n\ge0}32^{-n}
 =\frac{128}{93}<\sqrt2.
 \label{eq:syn-grid-scale}
\end{equation}
Indeed $(2n)!\ge2^n$ in the power series for $\cosh(1/4)$. For either construction, load the known column $\widetilde F_\alpha(\bm\phi)/\sqrt2$ on the selected output labels, with the remaining amplitude in an orthogonal subspace. This is a unit vector for each grid label, so a known controlled unitary suffices.

\subsubsection{An exact sum on a finite grid}
Take $N_g=2D+r+1$ equispaced points on each circle and let $\mathbb E_{\bm\phi}$ denote the uniform average on this product grid. The integrand defining $\mathcal A\widetilde F_\alpha$ has degree at most $2D+r$ in each coordinate. Translating the window and using exact grid quadrature gives
\begin{equation}
 F_\alpha(\bm\theta)
 =\sum_{\mathbf j,\mathbf l\in\Lambda}a_{\mathbf j}a_{\mathbf l}\,
 \ee^{-\ii(\mathbf j-\mathbf l)\cdot\bm\theta}
 \mathbb E_{\bm\phi}\!\left[\ee^{\ii(\mathbf j-\mathbf l)\cdot\bm\phi}
                      \widetilde F_\alpha(\bm\phi)\right].
 \label{eq:syn-grid}
\end{equation}
In the integral, shifting $\bm\phi$ to the argument of $\widetilde F_\alpha$ leaves the kernel $|A(\bm\phi-\bm\theta)|^2$. Expanding this kernel gives the two frequency indices. For an integer $h$,
\[
 N_g^{-1}\sum_{s=0}^{N_g-1}\ee^{2\pi\ii hs/N_g}=
 \begin{cases}1&N_g\text{ divides }h,\\ 0&\text{otherwise}.\end{cases}
\]
Every frequency of the integrand in any coordinate satisfies $|h|\le2D+r<N_g$. The grid average therefore retains exactly the constant coefficient, just as continuous integration does, proving Eq.~\eqref{eq:syn-grid} with zero discretization error.

Prepare the frequency amplitudes $a_{\mathbf l}$, apply the discrete Fourier transform with entries $N_g^{-m/2}\ee^{-\ii\mathbf l\cdot\bm\phi}$, load the column, apply the inverse transform, and project onto the frequency state with amplitudes $a_{\mathbf j}$. The transform and its inverse act on the same register, so their two factors of $N_g^{-m/2}$ produce the normalized grid average. Frequencies in $\Lambda$ are distinct modulo $N_g$; after the inverse transform, mark $\mathbf j\notin\Lambda$ as unselected so that subsequent operations act only on frequencies in $\Lambda$. At this stage the coefficient joining $\mathbf l$ to $\mathbf j$ on the selected rows, before the initial and final frequency weights, is
\[
 \frac1{\sqrt2\, N_g^m}\sum_{\bm\phi}
 \ee^{\ii\mathbf j\cdot\bm\phi}\widetilde F_\alpha(\bm\phi)
 \ee^{-\ii\mathbf l\cdot\bm\phi}.
\]
The factor $1/\sqrt2$ is the loading scale of the column, and the only missing factor in Eq.~\eqref{eq:syn-grid} is the eigenvalue-dependent phase, which we implement below by exploiting the even and odd rows. While the product grid contains $N_g^m$ points, this construction establishes an exact $\mathcal{O}(mr)$ bound on indexed query complexity that is entirely independent of the polynomial coefficient magnitudes.

\subsubsection{Even and odd rows}
Write $y=\alpha x=\cos\theta$, $\Delta=1-y^2$ for the coordinate being considered. For any integer $j$ use the real polynomials
\begin{equation}
 T_j(y)=\cos(j\theta),\qquad
 S_j(y)=\frac{\sin(j\theta)}{\sin\theta}.
\end{equation}
We extend the Chebyshev convention to negative indices by $T_{-j}=T_j$. We have $S_0=0$ and $S_{-j}=-S_j$. For $j>0$, $S_j=U_{j-1}$ is the Chebyshev polynomial of the second kind. Thus $T_j$ has degree $|j|$, and $S_j$ has degree $|j|-1$ for $j\ne0$. We suppress $y$ in the formulas below. In each even coordinate, changing the signs of $j,l,\phi$ simultaneously leaves the grid weight in Eq.~\eqref{eq:syn-grid} invariant. Averaging over this change permits us to replace the phase factor for that coordinate by
\begin{equation}
 K_{jl}=T_jT_l+\Delta S_jS_l=\cos((j-l)\theta).
 \label{eq:syn-even-kernel}
\end{equation}
In the single odd coordinate $i$, the same averaging retains $-\ii\sin((j-l)\theta_i)$. To see which operator must replace this factor, first fix a joint eigenvector $\psi$. For a row with angular value $\sin\theta_i\,b_{ik}(\bx)$, divide the entire grid identity by the nonzero scalar $\sin\theta_i$ and multiply by $G_i\psi$. The left side becomes $G_i b_{ik}(\mathbf H)\psi$. The corresponding factor on the right is $-\ii G_i S_{j-l}$. This is an identity used in the proof and involves no division gate. We may equivalently implement
\begin{equation}
 K^{\rm o}_{jl}=-2\ii G_i S_j T_l .
 \label{eq:syn-odd-kernel}
\end{equation}
Indeed, the change $(\mathbf j,\mathbf l)\mapsto(-\mathbf l,-\mathbf j)$ preserves the grid weight and all even kernels. Averaging Eq.~\eqref{eq:syn-odd-kernel} with its transform gives $-\ii G_i(S_jT_l-S_lT_j)=-\ii G_i S_{j-l}$. This exchange uses the entire frequency vectors. Exchanging one coordinate alone need not preserve the frequency ball. All scalar formulas are applied on a joint eigenspace before the final multiplication by $G_i$. We require this symmetry of the sum only after all corrections have been added.

\subsubsection{Single-variable transformations}

We give details to fix the query convention for complex polynomials with mixed parity. Let $W_i=R_i(2P_+-I)$. Then
\begin{equation}
 \tfrac12(W_i+W_i^\dagger)J_+=J_+H_i,\qquad
 \tfrac12(W_i-W_i^\dagger)J_+=G_i .
 \label{eq:syn-walk}
\end{equation}
Any Laurent polynomial $L$ supported on $[-n,n]$ with $|L(z)|\le1$ on the unit circle can be implemented as a block $L(W_i)$ using at most $6n$ indexed queries. We recall the polynomial factorization underlying generalized quantum signal processing \cite{GQSP,Haah}. Let $p(z)=z^n L(z)$. The nonnegative Laurent polynomial $1-|p|^2$ on the circle has a spectral factor $b$ of degree at most $2n$ by the Fej\'er--Riesz theorem \cite{FejerRiesz}. For completeness, if its actual highest frequency is $h$, multiply it by $z^h$ to obtain a polynomial with reciprocal conjugate root pairs off the circle and roots of even multiplicity on the circle. Choose one root of each pair and half of each circle multiplicity, then fix the modulus of the prefactor at a point of positive value. The identically zero case uses $b=0$.

Write $v(z)=\col(p(z),b(z))=\sum_{a=0}^k v_a z^a$. If $k>0$, the unit-norm identity on the circle implies $v_k^\dagger v_0=0$. Indeed, $v_k^\dagger v_0$ is the coefficient of $z^{-k}$ in $v(z)^\dagger v(z)=1$ on the unit circle. With $E$ the orthogonal projection onto $v_k$, the column $(I-E+z^{-1}E)v(z)$ has no $z^k$ term because $(I-E)v_k=0$. It has no $z^{-1}$ term because $Ev_0=0$. The remaining terms form a polynomial of degree at most $k-1$, with unit norm on the circle since $I-E+z^{-1}E$ is unitary there. Reversing this procedure uses a constant state preparation and at most $2n$ factors $I-E+zE$. Substituting $W_i$ for $z$ costs one controlled walk per factor. Taking the first row and multiplying by $W_i^{-n}$ gives $L(W_i)$. Each walk or inverse costs at most two indexed queries. Thus the polynomial part costs at most $2(2n)$ calls and the shift by $-n$ costs at most $2n$, giving $6n$ in total.

In particular, use $L(z)=p_0((z+z^{-1})/2)$ for any ordinary polynomial $p_0$ bounded by one on $[-1,1]$. The first identity in Eq.~\eqref{eq:syn-walk} implies by induction that $L(W_i)J_+=J_+p_0(H_i)$. The selected output is therefore in the signal space again. For the odd output use
\begin{equation}
 L_j(z)=\frac{z-z^{-1}}2\,
 S_j\!\left(\alpha\,\frac{z+z^{-1}}2\right).
\end{equation}
For $j=0$ use a zero block. Otherwise this Laurent polynomial has bandwidth at most $|j|$, and
\[
 |L_j(\ee^{\ii t})|\le
 \frac{|\sin t|}{\sqrt{1-\alpha^2\cos^2t}}\le1 .
\]
The circuit factors $L_j$ as a whole, since $S_j$ alone need not be a contraction.
To evaluate its action algebraically, apply Eq.~\eqref{eq:syn-walk} to the two factors in turn,
\[
 L_j(W_i)J_+
 =\frac{W_i-W_i^\dagger}{2}\,J_+ S_j(\alpha H_i)
 =G_i S_j(\alpha H_i).
\]
Thus the output part $-2\ii G_i S_j$ of Eq.~\eqref{eq:syn-odd-kernel} has scale two. This choice leaves the original $G_i$ in the output even though the reconstruction uses the rescaled angle.

\subsubsection{Coherent return to the signal space}

Using a new input after a walk on $i$ requires some care. The signal part of the state still contains $\psi$ and can immediately enter the next walk. Its orthogonal part depends on the unspecified blocks of $U_i$. We use further walks on the same input to return that part to $\psi$. We record each outcome in a separate register so that the operation remains unitary. The following rescaling keeps the probability of returning bounded away from zero even at $x_i=\pm1$.

Introduce an extra qubit and a rescaled reflection
\begin{equation}
 R'_i=
 \begin{pmatrix}
 \alpha R_i&\sqrt{1-\alpha^2}\,I\\
 \sqrt{1-\alpha^2}\,I&-\alpha R_i
 \end{pmatrix}.
\end{equation}
Multiply the known qubit reflection with first row $(\alpha,\sqrt{1-\alpha^2})$ on the left by $\diag(R_i,I)$ and on the right by $\diag(I,R_i)$. The result is $R'_i$ since $R_i^2=I$. Put $J'=\ket{0}\otimes J_+$ and $P'=J'J'^\dagger$. Each step of $W'_i=R'_i(2P'-I)$ or its inverse thus uses a constant number of queries. On a common unit eigenvector $\psi$ set $y_i=\alpha x_i$ and $\Delta=1-y_i^2$. Then
\begin{equation}
 \eta_i=\frac{(I-P')R'_i J'\psi}{\sqrt{\Delta}},\qquad
 \sqrt{\Delta}=\sqrt{1-\alpha^2x_i^2}
 \ge\tanh\!\left(\frac{1}{4r}\right)\ge\frac{1}{8r}.
\end{equation}
The final inequality follows from $\sinh t\ge t$ and $\cosh t\le2$ for $0\le t\le1/4$. In the orthonormal pair $(J'\psi,\eta_i)$, the walk is a real rotation by $\theta_i=\arccos(\alpha x_i)$. Indeed $R'_iJ'\psi=y_iJ'\psi+\sqrt{\Delta}\eta_i$ and $(R'_i)^2=I$ give the matrices
\[
 R'_i=\begin{pmatrix}y_i&\sqrt\Delta\\ \sqrt\Delta&-y_i\end{pmatrix},\qquad
 W'_i=\begin{pmatrix}\cos\theta_i&-\sin\theta_i\\
                       \sin\theta_i& \cos\theta_i\end{pmatrix}
\]
on this plane. The corresponding pairs for an orthonormal joint eigenbasis are mutually orthogonal for fixed $i$, by $J'^\dagger R'_iJ'=\alpha H_i$. This description does not require a known basis for the complement of $P'$.

For an input frequency $l$, run $(W'_i)^l$, using the inverse if $l<0$. Record the projection $P'$ coherently, keeping the outcome as a label. The signal component is $T_l J'\psi$, called the direct branch, and the other component is $\sqrt{\Delta}S_l\eta_i$. On the latter, prepare a uniform superposition of $k=1,\ldots,R$ with $R=16r$ and run
\begin{equation}
 (W'_i)^k\eta_i=-\sin(k\theta_i)J'\psi+\cos(k\theta_i)\eta_i .
\end{equation}
Record $P'$ again. On failure, the state in the signal register is still proportional to $\eta_i$, so the same procedure can be used with a fresh register. Keep all choices $k$ and all outcome labels. The mean squared coefficient on failure is the polynomial
\begin{align}
 \lambda_i(x_i)
 &=\frac1R\sum_{k=1}^R T_k(\alpha x_i)^2
 =\frac12+\frac1{2R}\sum_{k=1}^R\cos(2k\theta_i)
 \nonumber\\
 &\le\frac12+\frac{1}{2R\sqrt{\Delta}}\le\frac34 .
 \label{eq:syn-lambda}
\end{align}
Indeed $|\sum_{k=1}^R \ee^{2\ii k\theta_i}|=|\sin(R\theta_i)|/\sin\theta_i\le1/\sqrt{\Delta}$ and $R\sqrt{\Delta}\ge2$. In particular, $0\le\lambda_i\le3/4$ on $[-1,1]$ and $\deg\lambda_i\le2R$. Only the walks controlled by the random-length register $k$ count as attempts. Because distinct $k$ values have orthogonal labels, the squared norms add with weights $1/R$. Thus the probability of needing at least $t$ more attempts after entering the side direction is $\lambda_i^{t-1}$ for $t\ge1$. This statement describes the branch weights of a coherent circuit. No intermediate measurement is required.

A completed history at this coordinate is either the direct label or a list $(k_1,\ldots,k_{t+1})$ recording $t$ failed attempts and one success. Its amplitude on $J'\psi$ is $T_l$ in the direct case and
\begin{equation}
 -\sqrt{\Delta}\,S_l R^{-(t+1)/2}
 \sin(k_{t+1}\theta_i)\prod_{a=1}^t\cos(k_a\theta_i)
 \label{eq:syn-history-amplitude}
\end{equation}
in the other case. The direct label has count zero and is distinct from the one-element lists. Use the same labels for the output frequency $j$. The inner product between returned columns pairs equal lists. The two minus signs cancel, and the sum over each $k_a$ gives $\lambda_i$ for a failure and $1-\lambda_i$ for the final success. For instance, the contribution of lists with one attempt and immediate success is
\[
 \Delta S_j S_l\,\frac1R\sum_{k=1}^R\sin^2(k\theta_i)
 = \Delta S_j S_l(1-\lambda_i).
\]
With one preceding failure, the extra register gives the independent sum $R^{-1}\sum_k\cos^2(k\theta_i)=\lambda_i$. For general $t$ the full overlap at count $t$ is
\begin{equation}
 K_{jl}^{[t]}=\mathbf 1_{\{t=0\}} T_jT_l+
      \Delta S_jS_l(1-\lambda_i)\lambda_i^t,\qquad
 \sum_{t\ge0}K_{jl}^{[t]}=K_{jl}.
 \label{eq:syn-history}
\end{equation}
In the odd coordinate only the direct label contributes. Its count is zero. The one-element lists with no failures remain orthogonal to it.

\subsubsection{A common bound on the number of failed attempts}

The infinite sum in Eq.~\eqref{eq:syn-history} is an algebraic identity. A circuit with a fixed query count needs a stopping rule and a way of adding back exactly what the rule omits. We first implement the terms below a common threshold for the \emph{total} number of failures over all $m$ coordinates.

Let $b=32m$ be the failure count at which a branch stops. Visit coordinates in order on the input side. Continue to the next coordinate only on the direct branch or after a successful return. Mark a branch unselected as soon as its $b$th failure occurs. Completed histories have the original signal state $J'\psi$ with a scalar amplitude and a record of the choices and outcomes for each coordinate. Consequently these amplitudes multiply on each joint eigenspace even when the unknown completions have no relation to one another.

Let $A_{\mathbf l}$ be the selected map for this preparation, from the system to the space of completed histories and the signal register. Do this before the first Fourier transform of Eq.~\eqref{eq:syn-grid}. Between transforms load the grid column at scale $\sqrt2$, leaving all history and signal registers untouched. For each fully even row, after the inverse transform take the adjoint of the preparation at $\mathbf j$, retaining its initial subspace. The resulting system map for this pair of frequencies, apart from the known grid and frequency weights, is $A_{\mathbf j}^\dagger A_{\mathbf l}$. The output histories on a joint eigenvector $\psi$ carry $J'\psi$, so this product is diagonal in the joint eigenbasis. Its eigenvalue is
\begin{equation}
 \sum_{t_1+\cdots+t_m<b}
          \prod_{i=1}^m K_{j_i l_i}^{[t_i]},
 \qquad t_i\ge0 .
 \label{eq:syn-within}
\end{equation}
Indeed, for a fixed count vector, the allowed lists form a Cartesian product over coordinates. Only the sum of the counts affects acceptance. The expression therefore factors by Eq.~\eqref{eq:syn-history}. The projection onto completed input histories is essential. Copy the outcome of that projection coherently into a fresh flag before the grid operation and keep the flag through the final selection. Otherwise an unfinished input history could overlap an unfinished output history in the inverse circuit.

For a row odd in coordinate $i$, project its input record at $i$ onto the direct label and remove that known label. Denote this partial inner product by $D_i$, and write $A_{\mathbf l}^{\setminus i}$ for the preparation on the remaining ordered list with the same budget $b$. On a joint eigenvector,
\[
 D_i A_{\mathbf l}\psi=T_{l_i}(\alpha x_i) A_{\mathbf l}^{\setminus i}\psi .
\]
The direct record involved no return choices and no failures. Thus deleting it preserves the admissible histories on every other coordinate. Apply $(A_{\mathbf j}^{\setminus i})^\dagger$ and select its initial subspace. Only then apply the primitive for $-\ii G_i S_{j_i}(\alpha H_i)$. Replacing $J'$ by $J_+$ at this interface just removes the known extra zero qubit. This realizes Eq.~\eqref{eq:syn-within} with the odd kernel in place of its even counterpart and with scale two. For a certified column attenuate each fully even row by $1/2$ to give the same scale to all rows. This gives scale $2\sqrt2$ for the column. The scalar construction has no odd rows, so it needs only the grid scale $\sqrt2$.

On either side there are at most $b$ failed attempts and at most one successful return per coordinate, including on a stopped branch. Their combined length is at most $(b+m)R$. The initial frequency walks have total length at most $\sqrt m D$ by Cauchy--Schwarz. Each $W'_i$ step uses at most four indexed queries. Including the final odd transformation and using the scheduling below gives the bound
\begin{equation}
 8\big(\sqrt m D+(b+m)R\big)+6D=\mathcal{O}(mr)
 \label{eq:syn-return-cost}
\end{equation}
for the contribution in Eq.~\eqref{eq:syn-within}.

\subsubsection{Exact summation of the remaining histories}

Expand the product of the series in Eq.~\eqref{eq:syn-history}. The missing histories are partitioned by the numbers $\mathbf t=(t_1,\ldots,t_m)$ of failures at each coordinate \emph{up to and including} the $b$th failure. Thus $\sum_i t_i=b$, and $h=\max\{i:t_i>0\}$ is the coordinate where the budget is reached. Earlier coordinates have finished. Later ones have yet to begin. Extract the common polynomial
\begin{equation}
 \prod_{i=1}^m\lambda_i^{t_i}
 = (3/4)^b\prod_{i=1}^m (4\lambda_i/3)^{t_i}.
 \label{eq:syn-common}
\end{equation}
For each even coordinate, the remaining factor is
\begin{equation}
 \begin{cases}
 \mathbf 1_{\{t_i=0\}} T_j T_l+
     \Delta S_j S_l(1-\lambda_i) & i<h,\\
 \Delta S_j S_l & i=h,\\
 T_j T_l+\Delta S_j S_l & i>h ,
 \end{cases}
 \label{eq:syn-leftover}
\end{equation}
where $j=j_i$ and $l=l_i$. At $h$ the possible total failure counts are all $u\ge t_h$. Their weights sum to $\sum_{u\ge t_h}(1-\lambda_h)\lambda_h^u=\lambda_h^{t_h}$. For an odd coordinate with $t_i=0$, replace the corresponding factor by $K_{jl}^{\rm o}$. If the odd coordinate has $t_i>0$, that entire row vanishes in this group. All the geometric series converge absolutely and uniformly by Eq.~\eqref{eq:syn-lambda}. This partition introduces no truncation error.

For clarity, consider two even coordinates and temporarily put the stopping count at two. A pair $(u_1,u_2)$ of final failure counts belongs to the omitted sum precisely when $u_1+u_2\ge2$. There are three disjoint cases,
\[
 \begin{array}{ccl}
 \text{counts at the stop} & \text{stopping coordinate} & \text{allowed final counts} \\
 (2,0)&1&u_1\ge2,\quad u_2\ge0,\\
 (1,1)&2&u_1=1,\quad u_2\ge1,\\
 (0,2)&2&u_1=0,\quad u_2\ge2 .
 \end{array}
\]
In the middle case the first coordinate has already succeeded, contributing a factor $1-\lambda_1$. Summing over $u_2\ge1$ gives $\lambda_2$ with no additional success factor. Removing $\lambda_1\lambda_2$ leaves the first and second lines of Eq.~\eqref{eq:syn-leftover} for coordinates one and two, respectively. The actual choice $b=32m$ allows the sum of all correction weights to be small.

We next give a polynomial decomposition of Eq.~\eqref{eq:syn-leftover}. We will also use the following estimate when reducing the normalization of the scalar construction.

\begin{lemma}[Squared error of a cosine sum]\label{lem:syn-cosine}
For each integer $L\ge1$ the even polynomial
\begin{equation}
 p_L(u)=\frac{2}{\pi}-\frac4\pi
          \sum_{k=1}^L\frac{T_{2k}(u)}{4k^2-1}
 \label{eq:syn-cosine}
\end{equation}
satisfies $\sup_{|u|\le1}|1-u^2-p_L(u)^2|\le L^{-2}$.
\end{lemma}

\begin{proof}
On $[0,\pi]$ we have $|\sin\theta|=\sin\theta$. Its average is $2/\pi$, and the odd cosine coefficients vanish by reflection around $\pi/2$. For $k\ge1$ the product-to-sum formula gives
\[
 \frac2\pi\int_0^\pi\sin\theta\cos(2k\theta)\,\dd\theta
 =\frac2\pi\left(\frac{1}{2k+1}-\frac{1}{2k-1}\right)
 =-\frac4{\pi(4k^2-1)} .
\]
The resulting Fourier series converges absolutely and has the partial sums in Eq.~\eqref{eq:syn-cosine} for $u=\cos\theta$. Write $e_L=|\sin\theta|-p_L(\cos\theta)$. Telescoping the coefficients via
$2/(4k^2-1)=1/(2k-1)-1/(2k+1)$ gives $|e_L|\le2/[\pi(2L+1)]$. The sum of $\ee^{2\ii k\theta}$ over any consecutive interval of integers has modulus at most $1/|\sin\theta|$ when the denominator is nonzero. To see how cancellation improves the tail, put $a_k=(4k^2-1)^{-1}$ and $B_j=\sum_{k=L+1}^j \ee^{2\ii k\theta}$. For $n>L$ we have
\[
 \sum_{k=L+1}^n a_k \ee^{2\ii k\theta}
 =a_n B_n+\sum_{k=L+1}^{n-1}(a_k-a_{k+1})B_k .
\]
All coefficients on the right are nonnegative and sum to $a_{L+1}$. Bounding the partial sums, taking real parts and sending $n$ to infinity gives
\begin{equation}
 |\sin\theta|\,|e_L|\le\frac4{\pi[4(L+1)^2-1]} .
\end{equation}
The inequality also holds at the endpoints by continuity. Thus
\[
 |1-u^2-p_L(u)^2|\le2|\sin\theta|\,|e_L|+|e_L|^2
 \le (2/\pi+1/\pi^2)L^{-2}<3/(4L^2).
\]
\end{proof}

\subsubsection{Implementing each correction with bounded polynomials}

A direct factorization $\Delta S_j S_l=(\sqrt{\Delta}S_j)(\sqrt{\Delta}S_l)$ would introduce nonpolynomial factors, while $S_j$ alone can be large. Lemma~\ref{lem:syn-cosine} gives a polynomial replacement for the square root. We keep its error as a second product to preserve equality.

For the correction groups take $L=8r$, set $p=p_L(y)$ and $\rho=\Delta-p^2$. We have $|\rho|\le L^{-2}$ and $|S_j|\le1/\sqrt{\Delta}\le L$ at every allowed $x$. The following two products recover the full kernel contribution,
\begin{equation}
 \Delta S_jS_l=(pS_j)(pS_l)+(L\rho S_j)(S_l/L) .
 \label{eq:syn-channel}
\end{equation}
The first pair has individual moduli at most $\sqrt2$, since $p^2S_j^2\le\Delta S_j^2+L^{-2}S_j^2\le2$. Both factors in the second pair have modulus at most one. The residual $\rho$ is implemented as part of the second product.

Use three orthogonal channel labels at each coordinate. The input column has entries $(T_l,pS_l,S_l/L)$ and the even output row has entries $(T_j,pS_j,L\rho S_j)$. At $i<h$ include $\mathbf 1_{\{t_i=0\}}$ on the first output channel and $1-\lambda_i$ on the last two. At $i=h$ set the first output channel to zero. These choices realize Eq.~\eqref{eq:syn-leftover}. For an odd coordinate use the output row $(-2\ii G_i S_j,0,0)$ when $t_i=0$ and the zero row otherwise. The input column is the same for every grid row, as required before the grid has been loaded. For example, at $i<h$ with $t_i>0$ the inner product between the input column and even output row gives
\[
 (1-\lambda_i)\big[(pS_j)(pS_l)+(L\rho S_j)(S_l/L)\big]
 =(1-\lambda_i)\Delta S_jS_l .
\]
For $t_i=0$ one adds $T_jT_l$. These are exactly the two possibilities in the first line of Eq.~\eqref{eq:syn-leftover}.

Denote the three inputs by $v_a$ and the three output entries by $w_a$, $a=1,2,3$. The input and even output bounds are $c=(1,\sqrt2,1)$, and the odd output bounds are $(2,0,0)$. Write $d$ for the appropriate output bounds. Prepare the channel label in amplitudes $c_a/2$ and apply the selected input block $v_a/c_a$. Carry this label unchanged through the grid transforms. Once the output row is known, apply $w_a/d_a$ and undo the preparation with amplitudes $d_a/2$. For $d_a=0$ use an arbitrary fixed contraction in the branch, which receives zero overlap. Per coordinate the selected map is exactly
\[
 \sum_{a:d_a>0}\frac{d_a}{2}\frac{w_a}{d_a}
                    \frac{v_a}{c_a}\frac{c_a}{2}
 =\frac14\sum_a w_a v_a .
\]
All factors $(4\lambda_i/3)^{t_i}$ of Eq.~\eqref{eq:syn-common} are contractions on the physical interval $|x_i|\le1$ and may be applied before the input channels. Implement successive selected blocks with fresh flags so that excluded components cannot reenter the selected output. Apply all even output operations before the single odd one. Only known operations on labels follow $G_i$.

Each group therefore has scale $\sqrt2\,4^m(3/4)^b$ for its contribution to the original sum. The factor $(3/4)^b$ enters through the linear-combination weight, with no inverse power of it in the individual polynomial blocks. The common factors have summed degrees at most $2R\sum_i t_i=2Rb$. The input channel at coordinate $i$ has degree at most $2L+|l_i|$ in $x_i$. The even output degree is at most $4L+|j_i|+2R$, allowing for $\rho$ and the additional multiplier $1-\lambda_i$. An odd output has Laurent bandwidth at most $|j_i|$. The single-variable primitives therefore give a total cost per group of at most
\begin{equation}
 6\big(2Rb+6mL+2mR+2D\sqrt m\big)=\mathcal{O}(mr)
 \label{eq:syn-correction-cost}
\end{equation}
indexed queries, using $D\sqrt m$ separately on each side of the grid. These bounds apply directly to the finite polynomials in Eq.~\eqref{eq:syn-leftover}, even though that formula includes histories of unbounded length.

\subsubsection{Reversible scheduling}

Equations~\eqref{eq:syn-return-cost} and \eqref{eq:syn-correction-cost} use the maximum \emph{total} walk length over branches, evaluated separately before and after the grid transforms. Padding every coordinate to its own maximum frequency $D$ would cost $mD$. We give details of a reversible schedule that avoids this cost. In particular, an auxiliary record of the elapsed time could change the overlap in Eq.~\eqref{eq:syn-within} if it were left in the output.

Fix a stage producing a returned column. Its controls initially specify the frequency and the ordered list of coordinates. Use a register for each coordinate, with a direct label, a distinct label for entering the return procedure, and space for at most $b+1$ choices and their outcomes. Blank fields have a separate code. Append a choice by preparing a uniform state in a fresh field. Append an outcome by coherently copying the result of $P'$ into a fresh field, with no change of phase. Each new operation of this type is controlled by the previously filled fields. A stopped branch has a record ending at the $b$th failure. The records have no fields indexed by elapsed walk time.

Unroll a fixed number of walk slots, using the bound on the stage length. Between slots, advance each branch through the known operations up to its next walk step or termination. This can be done reversibly by retaining temporary copies of the successive control states. Indeed the possible prefixes form a finite tree. The children of a choice or outcome differ in a fresh orthogonal field, and the other transitions are deterministic on the controls. The only operations applied to the signal while making these records are the prescribed walks and the coherent projection tests. Zero-length frequency walks consume no slot.

Within one slot, compute the requested index and route the indicated work register to the common query location by a controlled permutation. For $R_i$ the two off-diagonal blocks are implemented by a controlled $U_i$ and a controlled $U_i^\dagger$ on disjoint label values, followed by a bit flip. Thus either $W_i$ or $W_i^\dagger$ uses a common forward and inverse pair, with the known reflection inserted on the appropriate side. A step of $W'_i$ or its inverse uses two such pairs. Idle branches choose the skip port. Reverse the routing and erase the temporary port index using the retained control, independently of the oracle output.

At the end of the stage, its initial controls and the completed or stopped record determine the whole sequence of control states. Replay that deterministic computation on the recorded choices and outcomes, erase the temporary copies by subtraction, and reverse the replay. This step neither re-queries the oracles nor erases the choice and outcome registers. In particular, two different frequencies that produce the same history have identical history labels and no additional timing information before the Fourier transform. The output overlap uses the adjoint of this clean preparation, including the version with one coordinate removed. For the correction groups, the schedule is determined directly by the frequency, channel, group and, on the output side, row labels. Shorter circuits can thus be padded to the bound in Eq.~\eqref{eq:syn-correction-cost} without a record of return attempts.

\subsubsection{Combining all contributions and counting queries}

Each correction group is specified by a list of $m$ nonnegative integers with sum $b$. Placing $m-1$ dividers among $b$ identical objects gives all such lists. The number of groups is $\binom{b+m-1}{m-1}\le\binom{33m}{m}\le(33\ee)^m$, using $b=32m$. The sum of the required scales over these groups is at most
\begin{equation}
 (33\ee)^m\sqrt2\,4^m(3/4)^{32m}
 = \sqrt2\,\big[132\ee(3/4)^{32}\big]^m
 < \sqrt2\,24^{-m}.
\end{equation}
The last inequality follows from $\ee<3$ and $24\cdot396\cdot3^{32}<4^{32}$.

In detail, for blocks $T_s/c_s$ with $c_s>0$ prepare a label $s$ with amplitude $\sqrt{c_s/c}$ where $c\ge\sum_s c_s$. Use the remaining weight for a zero block. Apply the controlled circuits and undo the label preparation. Selecting the original label gives $\sum_s T_s/c$. Align the selected outputs by known permutations of work registers and row labels before undoing the preparation. All occurrences of an odd row have the same output embedding and the same $G_i$, so the sum is an operator identity also for those rows. The grid transform is performed separately in each controlled circuit, and the same schedule of forward and inverse pairs can serve every correction group. Even running the main and correction stages on disjoint sets of query slots costs only the sum of Eqs.~\eqref{eq:syn-return-cost} and \eqref{eq:syn-correction-cost}.

For the column, the contribution below the stopping budget has scale $2\sqrt2$. For the scalar it has scale $\sqrt2$. Adding the correction groups to each gives the bounds
\begin{equation}
 \sqrt2(2+24^{-m})<3,\qquad \sqrt2(1+24^{-m})<2,\qquad m\ge1.
\end{equation}
Pad with a zero block to scale three or two, respectively. Only the inequality form of the certificate was needed for the column construction. Thus a contractive column of the same form can also be encoded at scale three.

To make uniformity of the constant explicit, substitute $b=32m$, $R=16r$, $L=8r$ and $D\sqrt m\le(64\pi+1)mr<203mr$ into Eqs.~\eqref{eq:syn-return-cost} and \eqref{eq:syn-correction-cost}. The two bounds in units of $mr$ are at most
\begin{align*}
 8(203+33\cdot16)+6\cdot203&=7066,\\
 6(2\cdot16\cdot32+6\cdot8+2\cdot16+2\cdot203)&=9060 .
\end{align*}
Even reserving a further factor of two for direction padding, $C_0=33000$ suffices for both parts of Lemma~\ref{lem:syn-constant}, since $2(7066+9060)<C_0$. The five uses of the preparation unitary or its inverse in Sec.~\ref{sec:general-synthesis} therefore yield an explicit absolute constant $c=5C_0$ in Theorem~\ref{thm:main}, without attempting to optimize numerical prefactors.

\subsubsection{Amplifying the isometry}
Attenuate $\Psi/3$ by the known factor $3\sin(\pi/10)=3(\sqrt5-1)/4<1$, using a spare flag. The selected column now has the same singular value $\sin(\pi/10)$ for every input. To check the phase and the action on superpositions, write $Y$ for the entire prepared isometry, $\Pi$ for the success projection and $\vartheta=\pi/10$. With the natural embedding of $\Psi$ we have
\[
 Y=\sin\vartheta\,\Psi+\cos\vartheta\,Z,\qquad
 Z=(I-\Pi)Y/\cos\vartheta,\qquad Z^\dagger Z=I.
\]
The two isometries have orthogonal ranges. For every unit input $\psi$, the plane with basis $(\Psi\psi,Z\psi)$ is invariant under both $2\Pi-I$ and $I-2YY^\dagger$. In this basis the ordered product satisfies
\[
 (I-2YY^\dagger)(2\Pi-I)
 \begin{pmatrix}\sin a\\\cos a\end{pmatrix}
 =
 \begin{pmatrix}
 \cos(2\vartheta)&\sin(2\vartheta)\\
 -\sin(2\vartheta)&\cos(2\vartheta)
 \end{pmatrix}
 \begin{pmatrix}\sin a\\\cos a\end{pmatrix}
 =
 \begin{pmatrix}\sin(a+2\vartheta)\\\cos(a+2\vartheta)\end{pmatrix}.
\]
Two iterations therefore return $\Psi\psi$ with phase one since $5\vartheta=\pi/2$ \cite{BHMT,BCCKS,GSLW}. If $A$ is the unitary preparation and $\Pi_{\rm in}$ is the projection onto the prescribed initial ancillas, then $YY^\dagger=A\Pi_{\rm in}A^\dagger$. The reflection $I-2YY^\dagger=A(I-2\Pi_{\rm in})A^\dagger$ therefore uses the preparation, its inverse and a known input reflection. Thus the circuit uses the preparation unitary three times, counting the initial preparation, and its inverse twice. Each of the five operations costs at most $C_0mr$ indexed queries. Reading the first row gives $g(\mathbf H)$.

For $r=D_\epsilon(f)$ finite and positive, the joint spectral theorem bounds the resulting operator error by $\|g-f\|_{\infty,B}\le\epsilon$. A constant contraction needs no oracle calls. This proves the upper bound of Theorem~\ref{thm:main}. When $\epsilon=0$, the output block has zero error, including at points of the joint spectrum where $|g|=1$.

\subsection{Exact correction at normalization \texorpdfstring{$1+\delta$}{1+delta}}
\label{app:syn-slack}

We now prove Eq.~\eqref{eq:slack} of Theorem~\ref{thm:slack}. We first construct a second row whose inclusion makes the column norm close to one. Two rounds of amplification then produce a polynomial close to $f$. We will compute the difference as another polynomial and add it back exactly. The allowed change of normalization pays for this last linear combination.

Let $f$ be a complex polynomial of degree at most $d\ge1$, with $\|f\|_{\infty,B}\le1$. For $\delta=1$ the scalar part of Lemma~\ref{lem:syn-constant} suffices. Fix $0<\delta<1$ and set $L=\lceil 1/\sqrt\delta\rceil$, so $L\ge2$. Using Lemma~\ref{lem:syn-cosine}, define
\begin{equation}
 u(\bx)=p_L\bigl(|f(\bx)|\bigr),
 \qquad S=|f|^2+u^2 .
 \label{eq:syn-slack-u}
\end{equation}
Although $|f|$ need not be polynomial, $p_L$ is even of degree $2L$. Writing $p_L(t)=\sum_{j=0}^L c_j t^{2j}$ gives $u=\sum_j c_j(f\overline f)^j$ on real arguments. Its total degree in the original variables is at most $2Ld$. In particular
\begin{equation}
 |S-1|\le L^{-2}\le1/4,\qquad 3/4\le S\le5/4,\qquad |u|\le\sqrt5/2 .
\end{equation}

\subsubsection{Two rounds of amplification}
The scalar part of Lemma~\ref{lem:syn-constant} applies to $f$ and $2u/\sqrt5$. It gives the blocks $f/2$ and $u/\sqrt5$ in the joint functional calculus. Prepare the two branch labels with amplitudes $2/3$ and $\sqrt5/3$ and retain them as orthogonal outputs. This gives the column
\[
 \begin{pmatrix}(2/3)(f/2)\\ (\sqrt5/3)(u/\sqrt5)\end{pmatrix}
 =\frac13\begin{pmatrix}f\\u\end{pmatrix}.
\]
Use the same attenuation $3a$ as in Appendix~\ref{app:synthesis}, where $a=\sin(\pi/10)$. The selected column on a joint eigenvector now has norm $a\sqrt S$, which lies strictly between zero and one.

The images of distinct members of an orthonormal joint eigenbasis under the selected column are orthogonal. Unitarity gives the same property for the complementary column by subtraction of inner products. The preceding two-reflection argument therefore applies on mutually orthogonal planes, with initial angle $\arcsin(a\sqrt S)$ on each plane. The normalized selected direction has first coordinate $f/\sqrt S$. After two iterations the selected amplitude along this direction is $\sin(5\arcsin(a\sqrt S))$. Hence the first output row is $f h(S)$, with
\begin{equation}
 h(s)=\frac{\sin(5\arcsin(a\sqrt s))}{\sqrt s}
     =5a-20a^3s+16a^5s^2 .
 \label{eq:syn-slack-h}
\end{equation}
Here the expansion follows by substituting $z=a\sqrt s$ in $\sin(5\arcsin z)=5z-20z^3+16z^5$. In particular $h(1)=1$ because $5\arcsin a=\pi/2$. On $3/4\le s\le5/4$ the derivative has a fixed sign. Since $a=(\sqrt5-1)/4<5/16$, we have
\[
 0<-h'(s)=4a^3(5-8a^2s)\le20a^3<2/3 .
\]

\subsubsection{Adding the residual}
Write $g=fh(S)$ for the amplified block. The residual polynomial $e=f-g=f(1-h(S))$ has degree at most $(8L+1)d$ because $\deg S\le4Ld$. The proof of Lemma~\ref{lem:syn-cosine} gives the more precise bound $|S-1|\le (2/\pi+1/\pi^2)/L^2$. The mean value theorem and $\|f\|_{\infty,B}\le1$ now give
\begin{equation}
 \|e\|_{\infty,B}\le\frac23\left(\frac2\pi+\frac1{\pi^2}\right)\frac1{L^2}<\frac1{2L^2}.
 \label{eq:syn-residual-bound}
\end{equation}
Thus $2L^2 e$ is a contraction. Applying the scalar construction to it returns the block $L^2 e$. We require a coefficient $L^{-2}$ for this block to contribute precisely $e$. Since $L\ge1/\sqrt\delta$, the three LCU weights $1$, $1/L^2$ and $\delta-1/L^2$ are nonnegative and sum to $1+\delta$. Combining the amplified block, the residual block and zero gives
\begin{equation}
 \frac{f h(S)+L^{-2}(L^2 e)+(\delta-L^{-2})\,0}{1+\delta}
 =\frac{f h(S)+e}{1+\delta}
 =\frac{f}{1+\delta}.
\end{equation}
The deviation of $S$ from one contributes no output error. Each of the five preparation or inverse calls uses at most $C_0md(1+2L)$ indexed queries by serial scheduling of the two branches. The residual requires one additional polynomial synthesis. The overall bound is therefore
\begin{equation}
 C_0md\,[5(1+2L)+(8L+1)]=C_0md(18L+6)=\mathcal{O}(md/\sqrt{\delta}) .
\end{equation}
For degree zero the known scalar block needs no oracle call.

\subsubsection{Recovering an exact polynomial}
The distinction between a change of normalization and a block error can be made quantitative. Suppose $f$ is a polynomial of degree $d$ with $\|f\|_{\infty,B}\le1$ and $q=Q_\epsilon(f)<\infty$. For $\epsilon>0$ we have
\begin{equation}
 \begin{aligned}
 Q_{2\epsilon/(1+2\epsilon)}(f)
 &\le Q_0\bigl(f/(1+2\epsilon)\bigr)\\
 &\le q+C_0m\max\{q,d\},
 \end{aligned}
 \label{eq:exact-transfer}
\end{equation}
where $C_0$ is the scalar synthesis constant in Lemma~\ref{lem:syn-constant}. The first inequality follows from the norm bound. For the second, Theorem~\ref{thm:budget} supplies a single $g$ realized \emph{exactly} in $q$ queries, with $\deg g\le q$ and $\|f-g\|_\infty\le\epsilon$. Apply scalar synthesis to $(f-g)/\epsilon$, using a known gate if it is constant. With a fresh flag, combine the resulting block and $g$ by LCU in the proportions $2\epsilon$ and $1$. The selected block is
\[
 \frac{2\epsilon}{1+2\epsilon}\frac{f-g}{2\epsilon}
       +\frac{1}{1+2\epsilon}g
 =\frac{f}{1+2\epsilon}.
\]
Concatenating the controlled schedules proves the bound even when their directions differ. This constructive conversion requires only the polynomial $g$ guaranteed by Theorem~\ref{thm:budget}, without evaluating the error of an arbitrary unknown circuit directly.

\subsection{Extracting rotations for one effective signal}\label{app:angles}

When all dependence on the inputs is through one real linear combination, a shorter synthesis is possible. The calculation works backwards from the coefficients of the desired polynomial. We first complete the target to a column of unit norm. Each step then uses its leading coefficients to choose a rotation and remove one degree. Reading the steps in reverse gives the circuit. The coherent skip in Eq.~\eqref{eq:select} accommodates both parities in the same sequence.

\begin{proposition}[One effective signal]\label{prop:angles}
Let $t=\sum_i w_i x_i$ with real $w_i$ and $0<\sum_i|w_i|\le1$. Let $p\ne0$ have degree $d\ge0$ and satisfy $|p|\le1$ on $[-1,1]$. If $p$ has real coefficients, then $Q_0(p(t))=d$, including for mixed parity. For complex coefficients, $d\le Q_0(p(t))\le3d$.
\end{proposition}

The zero polynomial requires no query. A signed LCU~\cite{ChildsWiebe,GSLW} with weights $|w_i|$ and an extra zero block of weight $1-\sum_i|w_i|$ gives a one-query unitary $V$ encoding the effective signal. In detail, prepare an index state with amplitudes $\sqrt{|w_i|}$ and a skip amplitude $\sqrt{1-\sum_i|w_i|}$. Apply the indexed unitary and a phase $\operatorname{sgn}(w_i)$ on each occupied input branch. On the skip branch flip a fresh zero flag. Undo the index preparation. Selecting the initial index and the zero flag gives $\sum_i |w_i|\operatorname{sgn}(w_i)H_i=\sum_i w_i H_i$. The flag removes the skip contribution. Write $J$ and $P$ locally for the signal embedding and projection of $V$, including its label register. Controlled applications of $V$ and $V^\dagger$ each cost one indexed query because the skip port is available. The case $d=0$ needs only a known gate.

\subsubsection{Completing the polynomial}
Apply scalar Fej\'er--Riesz factorization \cite{FejerRiesz} to the nonnegative trigonometric polynomial
\[
 R(\ee^{\ii\theta})=1-|p(\cos\theta)|^2 .
\]
It is real and even, including for complex $p$. If $R$ vanishes identically, take $a=b=0$. Otherwise let $r\le2d$ be its largest frequency. Then $z^r R(z)$ has real coefficients, nonzero constant term and roots paired by reciprocal and complex conjugation. Every unit-circle root has even multiplicity by nonnegativity. The roots inside the disk and half the multiplicity of each boundary root form a conjugation-invariant multiset of size $r$. They determine a real polynomial $B$ of degree $r$. The Laurent polynomials $R(z)$ and $B(z)B(z^{-1})$ agree up to a positive factor by matching their roots and evaluating at any point of strict positivity. Absorb the square root of that factor into $B$.

The frequencies of $\ee^{-\ii d\theta}B(\ee^{\ii\theta})$ now lie between $-d$ and $d$. Let $\beta_k$ be the real coefficient of $\ee^{\ii k\theta}$ in this expression, taking absent coefficients to be zero. With $t=\cos\theta$, the two required real polynomials are obtained directly as
\[
 a(t)=\beta_0+\sum_{k=1}^{d}(\beta_k+\beta_{-k})T_k(t),\qquad
 b(t)=\sum_{k=1}^{d}(\beta_k-\beta_{-k})U_{k-1}(t).
\]
Here $T_k(\cos\theta)=\cos(k\theta)$ and $\sin\theta\,U_{k-1}(\cos\theta)=\sin(k\theta)$. In this formula $U_{k-1}$ denotes a Chebyshev polynomial of the second kind. Thus
\[
 \ee^{-\ii d\theta}B(\ee^{\ii\theta})
 =a(\cos\theta)+\ii\sin\theta\,b(\cos\theta),\qquad
 \deg a\le d,\qquad \deg b\le d-1
\]
with real $a,b$. Taking squared moduli gives the polynomial identity
\[
 1-|p(t)|^2=a(t)^2+(1-t^2)b(t)^2 .
\]

\subsubsection{Removing one degree}
For real $p$ put $c=(p,a)^{\mathsf T}$. The identity to be preserved is
\[
 \|c(t)\|_2^2+(1-t^2)b(t)^2=1 .
\]
Choose a real unit direction $n$ among the central labels. Pair $u=n^{\mathsf T}c$ with the unused amplitude $\sqrt{1-t^2}\,b$ and skip the orthogonal component. The coefficient update of Eq.~\eqref{eq:update} is the involution
\[
 \begin{pmatrix}u'\\ b'\end{pmatrix}
 =\begin{pmatrix}t&1-t^2\\ 1&-t\end{pmatrix}
 \begin{pmatrix}u\\ b\end{pmatrix},\qquad
 \begin{pmatrix}t&1-t^2\\ 1&-t\end{pmatrix}^{\!2}=I .
\]
In a sequence alternating $V$ and $V^\dagger$ each unused amplitude is in the direction required by the next call.

Suppose $\deg c=r>0$ and write subscripts for coefficients, using $b_{-1}=0$. The leading term in $\|c\|^2$ must cancel that in $-t^2b^2$, so $\deg b=r-1$. The coefficients of $t^{2r}$ and $t^{2r-1}$ in the norm identity give
\[
 \|c_r\|^2=b_{r-1}^2,\qquad
 c_r^{\mathsf T}c_{r-1}=b_{r-1}b_{r-2}.
\]
Taking $n=c_r/b_{r-1}$ gives a unit vector with
$n^{\mathsf T}c_r=b_{r-1}$ and $n^{\mathsf T}c_{r-1}=b_{r-2}$.
Both leading terms of $u-tb$ therefore cancel. This gives
\[
 \deg b'\le r-2,\qquad u'=tb'+b,\qquad
 c'=nu'+(I-nn^{\mathsf T})c,\qquad \deg c'\le r-1 .
\]
To verify these bounds directly, write $u=n^{\mathsf T}c$. The coefficients of $t^r$ and $t^{r-1}$ in $u-tb$ equal $n^{\mathsf T}c_r-b_{r-1}$ and $n^{\mathsf T}c_{r-1}-b_{r-2}$, respectively. Both vanish. Thus $tb'+b$ has degree at most $r-1$, and the perpendicular component has the same bound because $(I-nn^{\mathsf T})c_r=0$. The step preserves the norm identity because
\[
 (u')^2+(1-t^2)(b')^2=u^2+(1-t^2)b^2 .
\]
For $r=1$ the bound on $b'$ forces $b'=0$. In general after at most $d$ steps we reach a constant unit vector with $b=0$.

\subsubsection{Recovering rotations}

Suppose the final constant vector from the recursion is $(\cos\beta_{\rm in},\sin\beta_{\rm in})^{\mathsf T}$. Start by preparing it with a rotation $R_y(2\beta_{\rm in})$. Store the successive directions obtained during the classical calculation and use them in the reverse order, from the last degree removed up to the initial degree $d$. Each step is its own inverse on the coefficient pair. Choosing the calls in the order $V,V^\dagger,V,\ldots$ ensures that the input side vector at every step is the output side vector from the preceding step. For two central labels, put $\beta=\operatorname{atan2}(n_2,n_1)$ and let $R(\beta)$ be the real plane rotation through $\beta$. On $P$ apply $R(-\beta)$ before the call and $R(\beta)$ after it. The first rotation puts $n^{\mathsf T}c$ on label zero, leaving the perpendicular component on label one. Query on label zero and skip on label one. On $I-P$ leave the label fixed at the active port. This pairing of the two amplitudes implements the involution with one query, while the perpendicular central component skips. At $t=\pm1$ the side amplitude vanishes, and the identities still hold because no gate divides by $\sqrt{1-t^2}$. In the convention $R_y(\theta)=\ee^{-\ii\theta Y/2}$ with $Y$ the Pauli matrix, the gate is
\[
 R(\beta)=\begin{pmatrix}\cos\beta&-\sin\beta\\ \sin\beta&\cos\beta\end{pmatrix}
 =R_y(2\beta).
\]

\subsubsection{Complex targets}
For complex $p$ use $c=(\operatorname{Re}p,\operatorname{Im}p,a)^{\mathsf T}$ in the same real recursion, using an orthogonal change of basis of three labels to select $n$. Apply the known contraction
\[
 \tfrac12\begin{pmatrix}1&\ii&0\\0&0&1\end{pmatrix}
\]
on the central labels. Its rows are orthogonal and have lengths $1/\sqrt2$ and $1/2$, so a unitary dilation with a fresh flag suffices. Attenuate the side amplitude by $1/2$ on a separate label. The selected column has central entries $p/2,a/2$ and squared norm $1/4$ on every joint eigenvector. Its Gram matrix is $I/4$ because the unused directions for the single effective signal are orthogonal across distinct basis vectors. Writing $T$ for this column, one round of oblivious amplification as in Eq.~\eqref{eq:lin-amplify} gives
\[
 3T-4TT^\dagger T=2T,\qquad T^\dagger T=I/4 .
\]
Here $TT^\dagger T=T(T^\dagger T)=T/4$, so every selected row doubles with the same phase. The first row is $p(t)$, and one preparation, its inverse and a second preparation cost at most $3d$ indexed queries.

Finally, $\sum_i|w_i|>0$ ensures that $p(t)$ has total degree $d$ as a polynomial in $\bx$. The lower bound follows from Theorem~\ref{thm:main}.

\subsubsection{Example with both parities}
\begin{figure}[htbp]
\centering
\includegraphics[page=11,width=.95\textwidth]{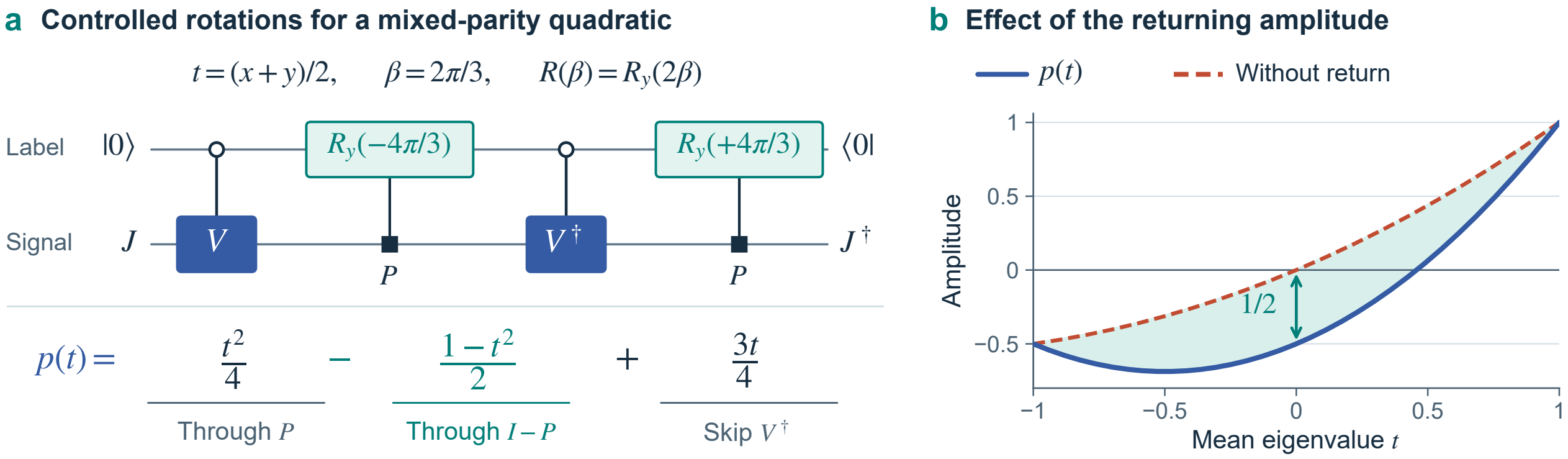}
\caption{\label{fig:angles}Two queries for the quadratic in Eq.~\eqref{eq:angles}. (a) Open circles activate the mean encoding $V$ and its inverse on label zero. Filled squares activate the label rotations on the signal space $P=JJ^\dagger$. The three terms below the circuit give the amplitudes of the paths contributing to the selected block. (b) Omitting the component returned by $V^\dagger$ increases the amplitude by $(1-t^2)/2$ (shaded area). The difference reaches $1/2$ at $t=0$.}
\end{figure}

For example, take $t=(x+y)/2$ and
\begin{equation}
 \begin{aligned}
 p(t)&=\frac{3t^2+3t-2}{4},\qquad b(t)=-\frac32t,\\
 a(t)&=\frac{\sqrt3}{4}(2+t-3t^2).
 \end{aligned}
 \label{eq:angles}
\end{equation}
Then $\|c\|^2+(1-t^2)b^2=1$ identically. At degree two the direction is $n^{(2)}=(-1/2,\sqrt3/2)^{\mathsf T}$, giving $(n^{(2)})^{\mathsf T}c=1-3t^2/2$. The reduced column is $c'=(t,0)^{\mathsf T}$ with $b'=1$. At degree one the direction is $n^{(1)}=(1,0)^{\mathsf T}$. Pairing $u=t$ with $b'=1$ yields $t^2+(1-t^2)=1$ in the first slot and $t-t=0$ in the side slot. The initial labels therefore need no rotation. The two directions specify $\beta^{(1)}=0$ and $\beta^{(2)}=2\pi/3$. The rotation $R(\beta)$ in the diagram uses the angle of the real plane, which is half of the corresponding $R_y$ gate angle. In chronological order we call $V$ on label zero, rotate by $R_y(-4\pi/3)$ on the signal subspace, call $V^\dagger$ on label zero, and undo that rotation on the same subspace. Figure~\ref{fig:angles} shows the resulting circuit. With $A=(H_1+H_2)/2$ and $\gamma=\cos(2\pi/3)=-1/2$, its three contributions are
\[
 \gamma^2 A^2+\gamma(I-A^2)+(1-\gamma^2)A=p(A).
\]
After the first call the central amplitude is $A$. The rotation sends $\gamma A$ to the active label and $-\sin(2\pi/3)A$ to the skip label. The inverse call returns $\gamma A^2+I-A^2$ to the active signal component. Undoing the rotation multiplies that component by $\gamma$ and adds $\sin^2(2\pi/3)A$ from the skip label. Substituting $\gamma=-1/2$ gives the coefficients $3/4$, $3/4$, and $-1/2$ for $A^2$, $A$, and $I$, respectively.

\subsection{Five queries for a complex linear combination}
\label{app:linear}

For a real linear combination, preparing the absolute coefficients and attaching their signs already gives the smallest normalization. For complex coefficients the same preparation may lose amplitude. The proof of Proposition~\ref{thm:linear} starts by showing that a second query cannot improve on this preparation. We then construct an isometry whose first row is the desired block. For two coefficients the other rows are linear in the signals and one round of amplification costs three queries. With more coefficients we use quadratic rows, prepare half the isometry in two queries, and remove one call from the six needed for amplification. All the coefficients used to design the gates are determined before the input matrices are supplied.

\subsubsection{A flag unitary for the three-query example}

We first give the gate $F$ in Fig.~\ref{fig:sum}. On the two labels define the contractions
\[
 K_0=\frac12\begin{pmatrix}1&\ii\\0&0\end{pmatrix},
 \qquad K_1=\frac12 I_2 .
\]
The two values of the flag give the block rows and columns of the following unitary, for any contraction $K$,
\[
 D(K)=
 \begin{pmatrix} K & \sqrt{I-KK^\dagger}\\
 \sqrt{I-K^\dagger K} & -K^\dagger\end{pmatrix}.
\]
The diagonal blocks of $D(K)D(K)^\dagger$ are identities. The off-diagonal blocks vanish since $K\sqrt{I-K^\dagger K}=\sqrt{I-KK^\dagger}\,K$, as follows by writing the singular value decomposition of $K$. Set
\[
 F=D(K_0)\otimes P+D(K_1)\otimes(I-P).
\]
Only the zero test on the input ancillas depends on the size of the input registers. The matrices $D(K_0)$ and $D(K_1)$ are known four-dimensional gates. The success component from $K_0$ has index $1$, whereas the two components from $K_1$ are distinguished by the index and are orthogonal to the zero-ancilla output. This gives the three rows of Table~\ref{tab:column}.

Let $J_0$ append flag zero, index $1$, and zero input ancillas, so $\Pi_0=J_0J_0^\dagger$. Write $T=\Pi_f A J_0$, where $A$ denotes the preparation in Fig.~\ref{fig:sum} in this calculation. Under the three row labels, $T=V/2$. Hence $T^\dagger T=I/4$. To follow the reflections in Eq.~\eqref{eq:sum-full}, use $A^\dagger A=I$ and $\Pi_f^2=\Pi_f$ to obtain
\begin{align*}
 J_0^\dagger A^\dagger(2\Pi_f-I)AJ_0&=2T^\dagger T-I,\\
 \Pi_f WJ_0&=T-2T(2T^\dagger T-I)\\
           &=3T-4TT^\dagger T=2T .
\end{align*}
Since $2T=V$ and $J_0^\dagger\Pi_f=J_0^\dagger$, selecting the first row gives the operator identity $J_0^\dagger WJ_0=(H_1+\ii H_2)/\sqrt2$. It holds for every unitary completion of the two input blocks.

\subsubsection{Computing the optimal scale}
To compute $M$, write $|z|=\max_\theta\operatorname{Re}(\ee^{-\ii\theta}z)$ and interchange the maxima over $\theta$ and the signs in Eq.~\eqref{eq:lin-radius}. At fixed $\theta$ choose the sign of each term to make its real part nonnegative. This gives
\begin{equation}
 M=\max_\theta\sum_j|\operatorname{Re}(\ee^{-\ii\theta}c_j)|
   \ \ge\ \frac{2}{\pi}\sum_j|c_j|.
 \label{eq:lin-projection}
\end{equation}
Each nonzero coefficient has two sign changes during a full turn. Sort these angles and maximize a single sinusoid on each intervening arc, including the endpoints. The inequality follows because the mean absolute projection of $c_j$ is $|c_j|(2\pi)^{-1}\int_0^{2\pi}|\cos\theta|\,\dd\theta=2|c_j|/\pi$. Figure~\ref{fig:linear} gives two examples.

\subsubsection{Optimal normalization with one or two queries}
The usual LCU upper bound follows directly from the query model. Prepare the index with amplitudes $\sqrt{|c_j|/\sum_k|c_k|}$ and apply $\SEL$ once. Multiply label $j$ by the known phase $c_j/|c_j|$ when $c_j\ne0$, and undo the preparation. Selecting the original index state and compressing by $J$ gives $A/\sum_j|c_j|$. A zero coefficient needs no amplitude.

For the lower bound we use two facts separately. Correctness on commuting inputs determines the part of the circuit that changes sign when all matrices are negated. Unitarity bounds the norm of this part on any input, even one outside the promise.

Restrict the system to dimension two and take $U_j=I\otimes H_j$
with $H_j$ Hermitian reflections. Write $L(\mathbf H)$ for the block
output by a circuit with at most two queries. Its entries have degree
at most two in the real and imaginary parts of the matrix entries.
The odd part
\[
 L_{\rm odd}(\mathbf H)=
 \tfrac12\big[L(\mathbf H)-L(-\mathbf H)\big]
\]
is linear over the reals in the tuple of matrix entries. In the circuit expansion a skip contributes degree zero, and each forward or inverse signal contributes degree one. Simultaneous reversal thus leaves exactly the terms containing a single signal in the odd part. Moreover $\|L_{\rm odd}\|\le1$ on \emph{all} reflection tuples by the triangle inequality, since the output block of each circuit in the difference is a contraction even outside the promise.

Write this linear map as $L_{\rm odd}(\mathbf H)=\sum_j\Phi_j(H_j)$. If the circuit encodes $A/\nu$ on commuting tuples then its odd part also equals $A/\nu$ on these tuples. For any reflection $H$, take $H_j=H$ and set every other input to $I$. Repeat with $H_j=-H$. Both tests are legal, and half the difference of their odd parts gives $\Phi_j(H)=c_j H/\nu$. We have therefore determined every summand separately. In particular, on arbitrary tuples of reflections,
\[
 L_{\rm odd}(\mathbf H)=\frac{1}{\nu}\sum_j c_jH_j,\qquad
 \left\|\sum_j c_jH_j\right\|\le\nu .
\]
Now choose the generally noncommuting reflections
\begin{equation}
 H_j=\begin{pmatrix}0&\ee^{-\ii\arg c_j}\\\ee^{\ii\arg c_j}&0\end{pmatrix}
 \label{eq:lin-test}
\end{equation}
with arbitrary phase for a zero coefficient. The upper right entry of
$L_{\rm odd}$ is $\sum_j|c_j|/\nu$. This proves the lower bound in
Eq.~\eqref{eq:lin-values} using correctness only on promised inputs.

\subsubsection{Three queries for two nonzero coefficients}
Suppose $c_1$ and $c_2$ are the only nonzero entries. For a system vector $\psi$, the map $J$ appends the $a$ ancillas in $\ket{0^a}$, and $P=JJ^\dagger$ tests whether all these ancillas are zero. Set $G_j=(I-P)U_jJ$ and $\rho=|\operatorname{Re}(\bar c_1 c_2)|$. Choose $s\in\{-1,1\}$ with $s\rho=\operatorname{Re}(\bar c_1 c_2)$ and set $u_j=\sqrt{|c_j|^2+\rho}$, so that $M^2=u_1^2+u_2^2$. Using commutativity and $G_j^\dagger G_j=I-H_j^2$ gives
\begin{equation}
 M^2 I-A^\dagger A
 =\sum_{j=1}^2 u_j^2G_j^\dagger G_j+\rho(H_1-sH_2)^2.
 \label{eq:lin-two-defect}
\end{equation}

To see how these weights arise, first evaluate $|c_1x_1+c_2x_2|^2$ at the four corners, choosing $x_1x_2=s$ to maximize the cross term. The corresponding matrix expansion gives
\[
 A^\dagger A=|c_1|^2 H_1^2+|c_2|^2 H_2^2+2s\rho H_1H_2,\qquad
 M^2=|c_1|^2+|c_2|^2+2\rho=u_1^2+u_2^2.
\]
Subtracting the first expression from $M^2I$ gives Eq.~\eqref{eq:lin-two-defect}. We now use coherent LCU for several rows, as in Ref.~\cite[Lemma~1]{CleveWang}. The squared norms on the right-hand side account for the exact probability missing from the target. Placing each term on a distinct output label turns the identity into an isometry
\[
 \Psi=\frac{1}{M}\col\big(A,\sqrt{\rho}(H_1-sH_2),u_1G_1,u_2G_2\big),\qquad
 \Psi^\dagger\Psi=I .
\]
Prepare the two labels with amplitudes $u_j/M$ and query once. On the
$P$ subspace combine the labels with the known matrix
\begin{equation}
 C=\begin{pmatrix}
 c_1/u_1& c_2/u_2\\
 \sqrt{\rho}/u_1&-s\sqrt{\rho}/u_2
 \end{pmatrix}.
 \label{eq:lin-two-map}
\end{equation}
Both columns of $C$ have Euclidean norm one, so its operator norm is at most its Frobenius norm $\sqrt2$. With a new flag, encode the contraction $C/2$ on $P$ and $I/2$ on $I-P$ by Eq.~\eqref{eq:lin-dilation}. Omitting the common embedding $J$ on $P$, the selected rows are
\[
 \frac1{2M}C\begin{pmatrix}u_1H_1\\u_2H_2\end{pmatrix}
 =\frac1{2M}\begin{pmatrix}A\\\sqrt{\rho}(H_1-sH_2)\end{pmatrix},
 \qquad
 \frac1{2M}\begin{pmatrix}u_1G_1\\u_2G_2\end{pmatrix}.
\]
Thus the selected column $T=\Psi/2$ obeys $T^\dagger T=I/4$. One round of oblivious amplitude amplification~\cite{BerrySparse,BCCKS} replaces $T$ by $3T-4TT^\dagger T=\Psi$ as proved in Eq.~\eqref{eq:lin-amplify} below. The first row is $A/M$, and the preparation, its inverse, and the repeated preparation cost three calls in the order $(+,-,+)$, which is minimal whenever $M<|c_1|+|c_2|$ (at equality, the one-query LCU already attains $M$).

\subsubsection{The limits of a linear completion}
Consider a column with first row $A/\nu$, further homogeneous linear signal rows, and a copy of each $G_j$ with weight $\sqrt{D_{jj}}/\nu$. The squared norm of this column on a joint eigenvector equals one precisely when the constant and quadratic coefficients match. To see this, stack the additional rows into $B$ before division by $\nu$. On a joint eigenvector with eigenvalues $\bx$, the sum of the squared lengths before division is
\[
 |c\bx|^2+\|B\bx\|^2+\sum_jD_{jj}(1-x_j^2)
 =\tr D+\bx^{\mathsf T}
   \big[\operatorname{Re}(c^\dagger c+B^\dagger B)-D\big]\bx .
\]
This must equal $\nu^2$ for all $\bx$ in the cube. The real Gram matrix of the additional linear rows must therefore be $D-\operatorname{Re}(c^\dagger c)$. Splitting complex rows into real and imaginary parts and factoring this matrix shows that such a completion exists if and only if
\begin{equation}
 D\ \text{diagonal},\qquad D\succeq\operatorname{Re}(c^\dagger c),
 \qquad \tr D=\nu^2 .
 \label{eq:lin-diagonal}
\end{equation}
For $c=(1,\omega,\omega^2)$, $\omega=\ee^{2\pi\ii/3}$, the real Gram matrix of $c$ has diagonal entries $1$ and off-diagonal entries $-1/2$. Permutation averaging preserves feasibility and trace, so one can take $D$ proportional to the identity. The largest eigenvalue $3/2$ then gives the minimum $\nu=3/\sqrt2$ for this family of columns, whereas the sign sums have magnitudes $0$ and $2$.

This example rules out only the proposed form of the extra rows. To reach $M$ in general, we allow them to depend quadratically on the signals. We first reduce the coefficients to extreme points of a convex set. This will let us replace a problem with $m$ inputs by a weighted sum of identities involving just three inputs at a time.

\subsubsection{Reduction to chords of a semicircle}
Regard the complex rows in
\begin{equation}
 \{b\in\C^m:\ |b\sigma|\le1
              \text{ for all }\sigma\in\{-1,1\}^m\}
 \label{eq:lin-coeff-set}
\end{equation}
as a real convex set, with $\sigma$ a column. This set contains $c/M$
and is compact since $\mathbb E_\sigma|b\sigma|^2=\sum_j|b_j|^2$
for independent uniform signs. Call $\sigma$ active at $b$ if
$|b\sigma|=1$.

An extreme row is one that cannot be the midpoint of two different feasible rows. The extreme-operator criterion of Ref.~\cite[Theorem~2.3]{Sain} in this setting says
that $b$ is extreme precisely when the active signs span $\R^m$.
For completeness, if they fail to span, choose a nonzero real row $v$
orthogonal to all of them. Both $b+tv$ and $b-tv$ are feasible for
sufficiently small $t>0$. Conversely, if $b$ is the midpoint of two
feasible rows, strict convexity of the disk forces their values at
each active sign to coincide. A spanning set determines the row.

If the target row is a convex combination of extreme rows, one can prepare their weights coherently, run their circuits in parallel under label control, and undo the preparation. This preserves the query count when the circuits have the same directions at each step. We next show that $c/M$ is a convex combination of at most $m+1$ extreme rows. At any feasible row $b$ whose active signs fail to span, choose $v$ as above and follow $b+tv$ to its last feasible point for $t\ge0$. Compactness gives a finite endpoint. The strict slack of the finitely many inactive constraints gives positive travel. The old active values stay fixed, and at least one new sign $\sigma$ becomes active with $v\sigma\ne0$. Thus the dimension of the active span increases. Repeating this step gives an extreme point $e$ agreeing with $b$ on every sign active at $b$.

If $b$ is already extreme, stop. Otherwise, move from $b$ in the direction $b-e$ to the last feasible point $b'$. For some $t>0$,
\[
 b'=b+t(b-e),\qquad b=\frac{t}{1+t}e+\frac{1}{1+t}b'.
\]
The displacement annihilates the active span at $b$, so the same endpoint argument gives a strictly larger active span at $b'$. Continue only on this residual row. There can be at most $m$ increases along the residual sequence. Adding the last extreme row proves the bound.

Fix an extreme row and delete its zero entries to obtain a row
$z$ of length $n$. The active signs still span after projection onto
these coordinates. If $v=z\sigma$ has modulus one, flipping coordinate
$j$ gives $|v-2\sigma_jz_j|\le1$, whence
\begin{equation}
 \operatorname{Re}(\bar v\,\sigma_j z_j)\ge |z_j|^2>0 .
 \label{eq:lin-support}
\end{equation}
Thus $\sigma$ uniquely maximizes the projection in direction $v$.
If the $z_j$ have $h$ distinct directions modulo $\pi$, rotating a
support direction through a half turn gives $h$ antipodal pairs of
uniquely maximizing signs. Indeed, one group changes sign at each of
the $h$ distinct perpendicular directions. Spanning requires at least
$n$ such pairs to be active. Hence $h=n$ and every vertex of the
polygon $\sum_j[-z_j,z_j]$ lies on the unit circle.

Choose signs of the $z_j$ to put their arguments in one half-open
interval of length $\pi$, then sort them in increasing order. These
operations are undone on the inputs by permuting labels and multiplying
the corresponding oracles by signs. As the support direction turns,
the path from $-\sum_jz_j$ to $\sum_jz_j$ traverses the edges
$2z_1,\ldots,2z_n$ in this order. Its vertices run counterclockwise
between antipodal points of the circle. Thus there exist $|\xi|=1$ and $0=t_0<t_1<\cdots<t_n=1$ such that
\begin{equation}
 z_j=\frac{\xi}{2}
       \big(\ee^{\ii\pi t_j}-\ee^{\ii\pi t_{j-1}}\big).
 \label{eq:lin-chords}
\end{equation}
Here $\xi=-\sum_j z_j$ is the starting vertex. For a single nonzero entry take $t_1=1$ and $\xi=-z_1$, which gives the same formula without a polygonal argument. Define the real
column $r$ by $r_j=t_j-t_{j-1}$. In particular $r_j>0$,
$\sum_jr_j=1$, and $|z_j|=\sin(\pi r_j/2)$.

\subsubsection{A common distribution for two quadratic forms}
For each $T=(i,j,k)$ with $1\le i\le j\le k\le n$ set
\begin{equation}
 q_T(\bx)=x_ix_j+x_jx_k-x_ix_k,\qquad
 u_T(\bx)=x_ix_j+x_jx_k+x_ix_k .
 \label{eq:lin-triple-forms}
\end{equation}
Each occurrence of an index has its own slot, including when two or
three indices agree.

The two forms differ by the sign of the term joining the first and last slots. We need $q_T$ to reproduce the squared target amplitude, and $u_T$ to combine products of two different weights $1-x_i^2$ and $1-x_j^2$ into a single square. The same probabilities must work for both requirements.

\begin{lemma}[Triple weights]\label{lem:lin-weights}
For the row $z$ of Eq.~\eqref{eq:lin-chords} and interval lengths $r_j=t_j-t_{j-1}$, there are nonnegative
$\lambda_T$ summing to one such that, for every $\bx\in\R^n$,
\begin{equation}
 \sum_T\lambda_T q_T(\bx)=|z\bx|^2,\qquad
 \sum_T\lambda_T u_T(\bx)=3(r^{\mathsf T}\bx)^2 .
 \label{eq:lin-moments}
\end{equation}
\end{lemma}

\begin{proof}
Think of each index $j$ as an interval of length $r_j$ in $[0,1)$. A triple will be obtained by placing three points on a circle and reading off the intervals that contain them. The uniform placement of one point makes the labels have weights $r_j$. The dependence between the points must reproduce the phases in the chord formula. For that purpose use the probability density
\begin{equation}
 g(t)=1+\frac{\pi^2}{12}\cos(\pi t),\qquad 0\le t\le1.
 \label{eq:lin-density}
\end{equation}
It is decreasing and has minimum $1-\pi^2/12>0$. Integration gives
\[
 \int_0^1 g(t)\,\dd t=1,\qquad
 \int_0^1 t\,g(t)\,\dd t=\frac12+\frac{\pi^2}{12}\frac{-2}{\pi^2}=\frac13.
\]
Theorem~2.4 of Wang and Wang \cite{WangWang} applies to decreasing densities on $[0,1]$ of mean at least $1/3$ for three copies, including equality. It gives a coupling of three spacings $D_1,D_2,D_3$ with marginal density $g$ and constant sum. Taking expectations shows that this sum is one. The spacings need not be independent.

On a circle of circumference one, choose a uniform starting point
independently of the spacings and take successive steps of lengths
$D_1,D_2,D_3$. The third step returns to the starting point.
Cut the circle at zero and sort the three points. A point in
$[t_{j-1},t_j)$ receives label $j$. Let $\lambda_T$ be the probability
of the resulting ordered triple.

Write $w(t)=x_j$ on $[t_{j-1},t_j)$. Conditional on all spacings,
each directed edge has a uniform starting point. For $0\le s<t<1$ and
$u=t-s$, the expected edge densities from $s$ to $t$ and from $t$ to
$s$ are therefore $3g(u)$ and $3g(1-u)$, respectively. The edge
crossing the cut joins the largest point to the smallest. This is
exactly the edge carrying a minus sign in $q_T$. Almost surely all spacings are positive, so precisely one edge crosses the cut. The labels may repeat, but sorting the points before assigning their labels retains the three edge contributions with multiplicity. For each directed edge the map from its uniform starting point and spacing to its two endpoints has Jacobian one on either side of the cut. The expected signed
sum and unsigned sum are consequently
\begin{align}
 \sum_T\lambda_T q_T(\bx)
 &=3\int_{s<t} [g(u)-g(1-u)] w(s)w(t)\,\dd s\,\dd t \nonumber\\
 &=\frac{\pi^2}{4}\left|\int_0^1\ee^{\ii\pi t}w(t)\,\dd t\right|^2
 = |z\bx|^2 , \label{eq:lin-signed}\\
 \sum_T\lambda_T u_T(\bx)
 &=3\int_{s<t} [g(u)+g(1-u)] w(s)w(t)\,\dd s\,\dd t \nonumber\\
 &=3\left(\int_0^1 w(t)\,\dd t\right)^2
 =3(r^{\mathsf T}\bx)^2 . \label{eq:lin-unsigned}
\end{align}
Indeed $g(u)-g(1-u)=(\pi^2/6)\cos(\pi u)$, while $g(u)+g(1-u)=2$. In each integral the resulting integrand is symmetric, so integration over $s<t$ contributes half of the integral on the unit square. For the signed sum, the cosine integral on the square equals the squared modulus of the Fourier integral in Eq.~\eqref{eq:lin-signed}. By Eq.~\eqref{eq:lin-chords},
\[
 \int_0^1 \ee^{\ii\pi t} w(t)\,\dd t
 =\sum_j x_j \frac{\ee^{\ii\pi t_j}-\ee^{\ii\pi t_{j-1}}}{\ii\pi}
 =\frac{2z\bx}{\ii\pi\xi}.
\]
\end{proof}

The coupling proves existence. To find gate parameters one solves a finite problem. Equating the coefficients in Eq.~\eqref{eq:lin-moments} gives
a feasible linear program with $\binom{n+2}{3}$ nonnegative variables
and at most $n(n+1)$ equations. Normalization follows by evaluating at
$\bx=\mathbf 1$. A basic feasible solution needs at most $n(n+1)$
nonzero weights.

For the three-phase example of Sec.~\ref{sec:linear}, take
$z=(1,-\omega^2,\omega)/2$ and inputs $(H_1,-H_3,H_2)$.
Then $r_j=1/3$. Give each triple with all indices equal weight $1/24$,
each with exactly two equal weight $5/48$, and $(1,2,3)$ weight $1/4$.
For $q_T$, the repeated triples contribute $1/24+2(5/48)=1/4$ to
each diagonal coefficient. The distinct triple gives all three
cross terms, with signs $+,+,-$. For $u_T$, each diagonal coefficient
is $3/24+2(5/48)=1/3$, and each cross coefficient is
$1/4+4(5/48)=2/3$. This verifies both moments. The diagonal terms require
repeated indices.

\subsubsection{A quadratic completion of the target row}
Let $E_T\bx=(x_i,x_j,x_k)^{\mathsf T}$ and define
\begin{equation}
 L=\begin{pmatrix}0&1&-1\\1&0&1\\-1&1&0\end{pmatrix},
 \qquad h_T=LE_T\bx,\qquad S_T=1-q_T(\bx).
 \label{eq:lin-triple-map}
\end{equation}
Let $T_\ell$ denote the index in slot $\ell$ and put $p_j=1-x_j^2$.
For example, if $T=(i,j,k)$, then $h_T=(x_j-x_k,x_i+x_k,x_j-x_i)^{\mathsf T}$. These are the three derivatives of the form on the slots, taken before identifying any equal indices. The key identity on three slots is
\begin{equation}
 4 S_T=S_T^2+
 \sum_{\ell=1}^3 p_{T_\ell}(h_T)_\ell^2+u_T(\mathbf p).
 \label{eq:lin-slot}
\end{equation}
To verify the identity, first regard the three slots as distinct formal variables. From $L^2=2I-L$ and $\bx^{\mathsf T}E_T^{\mathsf T}LE_T\bx=2q_T$ we obtain the first equality below. The other two follow by expansion, with $\bx^2$ denoting entrywise squaring.
\[
 \begin{aligned}
 \|h_T\|^2 &=2\|E_T\bx\|^2-2q_T,\\
 \sum_{\ell=1}^3 x_{T_\ell}^2(h_T)_\ell^2 &=q_T^2+u_T(\bx^2),\\
 u_T(\mathbf p)&=3-2\|E_T\bx\|^2+u_T(\bx^2).
 \end{aligned}
\]
Subtracting the second line from the first and adding the third gives $3-2q_T-q_T^2$. Adding $(1-q_T)^2$ proves Eq.~\eqref{eq:lin-slot}. Identifying any two or three variables preserves the polynomial identity, so repeated indices are covered.

We now average Eq.~\eqref{eq:lin-slot} over the triples. Applying the first identity of Lemma~\ref{lem:lin-weights} to $\bx$ and the second to $\mathbf p$ gives
\begin{equation}
 1-|z\bx|^2 =
 \frac14\sum_T\lambda_T
 \left[S_T^2+\sum_{\ell=1}^3 p_{T_\ell}(h_T)_\ell^2\right]
 +\frac34(r^{\mathsf T}\mathbf p)^2 .
 \label{eq:lin-global}
\end{equation}
In particular, the products of defects have combined into the square
of one polynomial.

We continue to use $H_j,U_j$ for the reordered inputs with the
appropriate signs. Put $F=\sum_j z_jH_j$ and write
\begin{equation}
 G_j=(I-P)U_jJ,\qquad G_j^-=(I-P)U_j^\dagger J.
 \label{eq:lin-unselected}
\end{equation}
Both maps have Gram matrix $I-H_j^2$. Evaluate $S_T,h_T$ on the commuting inputs and stack the following rows in orthogonal labels. The embedding $J$ is understood for system-valued rows.
\begin{equation}
 \Psi=\begin{pmatrix}
 F\\[1mm]
 \displaystyle\frac{\sqrt3}{2}\sum_j r_j(I-H_j^2)\\[1mm]
 \big(\sqrt{\lambda_T} S_T/2\big)_T\\[1mm]
 \big(\sqrt{\lambda_T}G_{T_\ell}(h_T)_\ell/2\big)_{T,\ell}
 \end{pmatrix}.
 \label{eq:lin-column}
\end{equation}
Equation~\eqref{eq:lin-global} applied in a common eigenbasis gives
$\Psi^\dagger\Psi=I$. In the last rows $G_{T_\ell}$ acts last, so it
appears in the Gram matrix only through $G_{T_\ell}^\dagger G_{T_\ell}$.
The proof needs no commutation involving these maps.

\subsubsection{Preparing half of the isometry in two queries}

The first call produces $H_j$ and the part of $U_j^\dagger J$ outside the signal subspace. The second call will act on a linear combination of those outputs. In particular, applying $U_j$ to $Jh-\tfrac23U_j^\dagger J$ produces the term $-2I/3$ in its selected block. Summing over three slots gives the constant $-2I$ needed to obtain $I-q_T(\mathbf H)$. This explains the shift by $2/3$ in the matrix below.
Write $D=\diag(r)$ and $R=\operatorname{Re}(z^\dagger z)$.
Introduce two known rectangular matrices $C_s$ and $C_f$ for the signal space and its orthogonal complement, respectively. Stack the indicated three-row blocks over $T$.
\begin{equation}
 C_s=\begin{pmatrix}
 z\\[1mm]
 \big(\frac{\sqrt{\lambda_T}}{2}(L-\frac23 I)E_T\big)_T
 \end{pmatrix},\qquad
 C_f=\begin{pmatrix}
 \big(-\frac{\sqrt{\lambda_T}}{3} E_T\big)_T\\[1mm]
 \frac{\sqrt3}{2}D^{1/2}
 \end{pmatrix}.
 \label{eq:lin-combiners}
\end{equation}
In their output label spaces the triple slots coincide. The first row
of $C_s$ has a separate target label, and the last $n$ rows of $C_f$
have their own labels. Unused entries are padded by zeros.

To implement these matrices with a flag, we first bound their norms after correcting for the amplitudes of the initial label state.
Differentiating the second identity of Eq.~\eqref{eq:lin-moments} at
$\bx=\mathbf 1$ gives twice the expected multiplicity of index $j$ on the left and $6r_j$ on the right. The expected multiplicity is therefore $3r_j$. The first identity uses
$2q_T=\bx^{\mathsf T}E_T^{\mathsf T} LE_T\bx$. Hence
\begin{equation}
 \sum_T\lambda_T E_T^{\mathsf T}E_T=3D,\qquad
 \sum_T\lambda_T E_T^{\mathsf T} LE_T=2R .
 \label{eq:lin-matrix-moments}
\end{equation}
The symmetric matrix $L$ has spectrum in $\{1,-2\}$ since $L^2=2I-L$. In particular, $L\preceq I$ and the two moment identities give $2R\preceq3D$. Also $2R-z^\dagger z=\overline{z^\dagger z}\succeq0$. Substituting $(L-\tfrac23 I)^2=\tfrac{22}{9}I-\tfrac73L$ gives
\begin{align}
 C_s^\dagger C_s
 &=z^\dagger z+\tfrac14\sum_T\lambda_T E_T^{\mathsf T}(L-\tfrac23 I)^2E_T
 =z^\dagger z+\tfrac{11}{6}D-\tfrac76 R
 \preceq \tfrac{11}{6}D+\tfrac56 R
 \preceq\tfrac{37}{12}D, \nonumber\\
 C_f^\dagger C_f&=\tfrac19\sum_T\lambda_T E_T^{\mathsf T}E_T+\tfrac34D=\tfrac{13}{12}D .
 \label{eq:lin-contraction}
\end{align}
Both bounds are at most $4D$. Each retained $r_j$ is positive, so conjugation by $D^{-1/2}/2$ proves that $C_sD^{-1/2}/2$ and $C_fD^{-1/2}/2$ are contractions, even for arbitrarily small individual weights.

Every known contraction $K$ used here may be padded to a square
matrix and implemented with a flag by the unitary
\begin{equation}
 \begin{pmatrix}
 K & (I-KK^\dagger)^{1/2}\\
 (I-K^\dagger K)^{1/2} & -K^\dagger
 \end{pmatrix}.
 \label{eq:lin-dilation}
\end{equation}
Indeed, in the input and output singular vector bases each singular value $s$ contributes a real two-dimensional block with rows $(s,\sqrt{1-s^2})$ and $(\sqrt{1-s^2},-s)$. These rows are orthonormal. All square roots
in this circuit are taken on known auxiliary matrices.

We can now describe the two queries. Let $V_1$ prepare $\sum_j\sqrt{r_j}\ket j$ and call $\SEL^\dagger$. In branch $j$ the map on the input is $\sqrt{r_j}(JH_j+G_j^-)$. Complete $V_1$ by applying the flagged implementation of $C_sD^{-1/2}/2$ on $P$ and that of $C_fD^{-1/2}/2$ on $I-P$. The two matrices share some output labels, but their physical output sectors are orthogonal. Their direct sum is therefore a contraction. The factors $D^{-1/2}$ cancel the preparation weights.

On the selected flag the target row is already $F/2$. For the remaining rows omit the common factor $1/2$ temporarily. With $j=T_\ell$ and $h=(h_T)_\ell$ evaluated on the commuting matrices, the row on slot $(T,\ell)$ is
\[
 \frac{\sqrt{\lambda_T}}{2}\big[J(h-\tfrac23 H_j)-\tfrac23G_j^-\big]
 =\frac{\sqrt{\lambda_T}}{2}\big[Jh-\tfrac23 U_j^\dagger J\big].
\]
The last $n$ labels carry $\sqrt{3r_j}\,G_j^-/2$. The second stage leaves the first flag unchanged, so rejected amplitudes cannot reenter the selected column.

For the second query, let $V_2$ use one forward call. Route the target row to the skip label and each other row to its specified index $j$. After the query, undo this routing. In each triple slot, $U_jU_j^\dagger=I$ gives
\begin{equation}
 \frac{\sqrt{\lambda_T}}{2}U_j\big[Jh-\tfrac23 U_j^\dagger J\big]
 =\frac{\sqrt{\lambda_T}}{2}\big[J(H_jh-\tfrac23 I)+G_jh\big].
 \label{eq:lin-second-query}
\end{equation}
On $P$ combine the three slots for $T$ with the row $(-1/2,-1/2,-1/2)$. Its norm is $\sqrt3/2$. The result, omitting the embedding $J$, is
\[
 -\frac{\sqrt{\lambda_T}}{4}\left[\sum_{\ell=1}^3H_{T_\ell}(h_T)_\ell-2I\right]
 =\frac{\sqrt{\lambda_T}}2\big[I-q_T(\mathbf H)\big]=\frac{\sqrt{\lambda_T}}2 S_T .
\]
On $I-P$ retain the three slots separately. Among the last $n$ labels keep only the $P$ component. Here $J^\dagger U_jG_j^-=I-H_j^2$, so combining with the unit row $(\sqrt{r_j})_j$ gives $\sqrt3\sum_j r_j(I-H_j^2)/2$.

Implement these contractions on disjoint subspaces with a fresh flag. They can all be completed within the orthogonal complement of the target label. On the target, take the identity with the flag in its successful state. Restoring the common factor $1/2$ gives exactly $\Psi/2$ on the selected outputs of $W=V_2V_1$.

\subsubsection{Amplification and removal of the last query}
Use the embeddings $J_{\rm in},J_{\rm out}$ of Sec.~\ref{sec:model}, with $J_{\rm out}$ placing the system in the target label with both flags successful and the routing registers reset. Let $\Pi$ be the projection onto all designated output labels and sectors of Eq.~\eqref{eq:lin-column} with both flags successful. It is known even though the image of $\Psi$ within its range depends on the inputs. Identifying $\Psi$ with its embedding in this range gives
\begin{equation}
 T=\Pi WJ_{\rm in}=\Psi/2,\qquad T^\dagger T=I/4,\qquad J_{\rm out}^\dagger T=F/2.
 \label{eq:lin-selected}
\end{equation}
Apply one round of amplification using the known reflections $R_{\rm in}=I-2J_{\rm in}J_{\rm in}^\dagger$ and $R_{\rm out}=2\Pi-I$. Since $J_{\rm in}^\dagger W^\dagger R_{\rm out} WJ_{\rm in}=2T^\dagger T-I$, the six-query circuit $W_6=W R_{\rm in} W^\dagger R_{\rm out} W$ obeys
\begin{equation}
 \Pi W_6 J_{\rm in}
 =T-2T(2T^\dagger T-I)
 =3T-4TT^\dagger T=2T=\Psi .
 \label{eq:lin-amplify}
\end{equation}
The same calculation holds for the one-query preparation in the two-coefficient case. In both cases the amplified column is an isometry, so its orthogonal complement carries no residual amplitude.

The final application of $V_2$ can be omitted for the target row. Our choice of the skip label and the identity extension gives $V_2J_{\rm out}=J_{\rm out}$. By unitarity $V_2^\dagger J_{\rm out}=J_{\rm out}$ as well, hence $J_{\rm out}^\dagger V_2=J_{\rm out}^\dagger$ on \emph{every} state, including any state produced by the intervening reflections. It follows that
\begin{equation}
 W_5=V_1R_{\rm in}W^\dagger R_{\rm out}W,\qquad
 J_{\rm out}^\dagger W_5 J_{\rm in}
 =J_{\rm out}^\dagger W_6 J_{\rm in}=F .
 \label{eq:lin-five}
\end{equation}
Reading Eq.~\eqref{eq:lin-five} from right to left, the circuit applies $W$, then $R_{\rm out}$, then $W^\dagger$, then $R_{\rm in}$, and finally $V_1$. Both $W$ and $W^\dagger=V_1^\dagger V_2^\dagger$ use the query directions $(-,+)$ in time order. Thus $W_5$ uses $(-,+,-,+,-)$.

Finally, let $c/M=\sum_a p_a z^{(a)}$ be the extreme-row decomposition
in the original coordinates. Prepare a label with amplitudes
$\sqrt{p_a}$, apply the five-query circuits controlled by that label,
and undo its preparation. In each layer all branches use the same
direction. Reversible routing computes the original index from the
label and slot, attaches its known sign, and uncomputes the index.
Thus one joint query suffices per layer. The resulting block is
$\sum_a p_a\sum_j z^{(a)}_jH_j=A/M$, completing the proof.

\subsection{Recovering two angles for a bivariate quartic}\label{app:bivariate}

The circuit of Sec.~\ref{sec:bivariate} works by converting a probability to a return amplitude. If the state after $W$ is $\phi$, then its overlap with the state after changing the sign on the range of $\Pi$ is $1-2\|\Pi\phi\|^2$. We compute this probability first. We then show that every bounded polynomial in the family admits real angles.
Let $X=J^\dagger U_xJ$ and $Y=J^\dagger U_yJ$ be commuting Hermitian contractions. Choose the basis order $\ket{x},\ket{y}$ for the label. Starting with the embedding $\ket{x}\otimes J$, the first rotation and query produce the column
\[
 \begin{pmatrix}\cos\alpha\,U_xJ\\ \sin\alpha\,U_yJ\end{pmatrix}.
\]
Each entry of this column maps the system to the full space of the block encoding. The entries can have components along many different ancilla states. Only the component with every signal ancilla equal to zero undergoes the next rotation. Since $PU_xJ=JX$ and $PU_yJ=JY$, the first entry becomes
\[
 \cos\alpha\,U_xJ
 +J\big[(\cos\beta-1)\cos\alpha\,X-\sin\beta\sin\alpha\,Y\big]
 =\cos\alpha\,U_xJ-J(aX+bY)
\]
with $a,b$ as in Eq.~\eqref{eq:bi-angles}. Applying $U_x^\dagger$ returns the first term entirely to the signal subspace. Thus the part selected by $\Pi$ is $\ket{x}\otimes K$, where
\[
 K=-(I-P)U_x^\dagger J(aX+bY).
\]
In particular, the state outside the selected block can depend on the completion of $X$. Its squared norm is determined by
\[
 J^\dagger U_x(I-P)U_x^\dagger J
 =J^\dagger U_x U_x^\dagger J-(J^\dagger U_xJ)(J^\dagger U_x^\dagger J)
 =I-X^2 .
\]
The second equality uses $X=X^\dagger$. The required output is therefore
\begin{align}
 (\bra{x}\otimes J^\dagger)W^\dagger(I-2\Pi)W(\ket{x}\otimes J)
 &=I-2K^\dagger K \nonumber\\
 &=I-2(aX+bY)(I-X^2)(aX+bY) \nonumber\\
 &=F_{a,b}(X,Y).
 \label{eq:bi-block}
\end{align}
Only the last equality uses commutativity. No choice of the other blocks of $U_x$ or $U_y$ enters this calculation. Both $W$ and $W^\dagger$ use a forward query followed by an inverse query. The reflection is known. Every nonconstant member of this family has degree four, so Theorem~\ref{thm:main} gives the matching lower bound.

It remains to obtain $\alpha,\beta$ from the real polynomial coefficients $a,b$. Suppose first that $ab\ne0$. At fixed $|x|=s$ the largest value of $|ax+by|$ on the square is $|a|s+|b|$. Hence the norm constraint is equivalent to
\[
 \max_{0\le s\le1}(1-s^2)(|a|s+|b|)^2\le1 .
\]
The derivative is $2(|a|s+|b|)(|a|-2|a|s^2-|b|s)$, so the maximum occurs at
\[
 t=\frac{2|a|}{\sqrt{b^2+8a^2}+|b|},\qquad 0<t<1/\sqrt2,\qquad |a|(1-2t^2)=|b|t.
\]
Choose $0<\beta<\pi$ and write $z=1-\cos\beta$. Then $\sin\beta=\sqrt{z(2-z)}$ and Eq.~\eqref{eq:bi-angles} fixes $\cos\alpha=a/z$ and $\sin\alpha=b/\sqrt{z(2-z)}$. These are the coordinates of a point on the unit circle precisely when
\[
 h(z)=\frac{a^2}{z^2}+\frac{b^2}{z(2-z)}=1,\qquad 0<z<2.
\]
Clearing denominators gives Eq.~\eqref{eq:bi-root}. The function $h$ diverges at both endpoints and is strictly convex, since $1/[z(2-z)]=(1/z+1/(2-z))/2$. To relate this equation to the maximum over $s$, differentiate to find
\[
 h'(z)=\frac{2}{z^3}\left[-a^2+\frac{b^2 z(z-1)}{(2-z)^2}\right].
\]
At $z_0=1/(1-t^2)\in(1,2)$ we have $z_0(z_0-1)/(2-z_0)^2=t^2/(1-2t^2)^2$. Also $|a|t+|b|=|a|(1-t^2)/t$. Substitution gives
\[
 h'(z_0)=0,\qquad h(z_0)=(1-t^2)(|a|t+|b|)^2\le1.
\]
Consequently there is exactly one root in $[z_0,2)$, including the double root at equality. The angle prescription in Sec.~\ref{sec:bivariate} restores the signs of both coefficients because $(a/z,b/\sin\beta)$ is a unit vector. When $a=0$, the maximum of $(1-x^2)b^2 y^2$ is $b^2$. Thus $|b|\le1$ and we can take $\alpha=\pi/2$ and $\beta=\arcsin b$. When $b=0$, the maximum of $a^2x^2(1-x^2)$ is $a^2/4$. Here $|a|\le2$ and we can take $\beta=\pi$ and $\alpha=\arccos(a/2)$. When both coefficients vanish, the target is the identity and no call is needed.

For the example in Eq.~\eqref{eq:bi-target}, $t=1/2$ and $h(z_0)=1$. The corresponding two angles obey $\cos\alpha=1/\sqrt3$ and $\cos\beta=-1/3=\cos(2\alpha)$.

\subsection{Proof of the substitution rule}\label{app:substitution}

\begin{proof}[Proof of Corollary~\ref{cor:substitution}]
For each $j$, apply the real construction of Proposition~\ref{prop:angles} to $g_j$ and $H_j$. For nonconstant $g_j$, the unitary $V_j$ encodes $g_j(H_j)$ in $\deg g_j$ alternating calls to $U_j$ and $U_j^\dagger$. Constants, including zero, require only known gates. The first call can be forward for every $j$ since $U_j$ and $U_j^\dagger$ encode the same Hermitian block. The two alternating choices exchange the two side labels in Eq.~\eqref{eq:return}.

For example, if two degrees are two and three, the first circuit can run forward, inverse, skip, while the second runs forward, inverse, forward. Both branches use the same three calls. In the inverse operation the order of these three positions reverses and every call changes direction.

In general, pad the work registers to the largest required dimension. Use the outer index $j$ to control all known gates. At position $t$ of a length-$n$ alternating word, route index $j$ to the original oracle if its circuit calls for a query there, and route zero otherwise. Reverse the routing after the query. The same rule handles internal skips and the outer zero label. This realizes the indexed unitary for $(V_1,\ldots,V_m)$ with $n$ queries. Its inverse costs the same by reversal.

On a joint eigenvector each $g_j(H_j)$ has eigenvalue $g_j(x_j)\in[-1,1]$. Thus these blocks are commuting Hermitian contractions. All the work registers of the inner circuits become part of a single enlarged block encoding for the outer circuit. In particular the outer circuit may query this encoding even when its ancillas are away from the all-zero subspace. The outer circuit accepts arbitrary completions, so replacing every call by the indexed construction preserves the uniform error $\epsilon$. A circuit with $q$ outer calls therefore costs at most $nq$ original queries, including when the outer circuit coherently skips a call. If each $g_j$ is onto, every $\mathbf y\in B$ has a preimage obtained by choosing $x_j$ independently so that $g_j(x_j)=y_j$. This proves $\|f\circ\mathbf g\|_{\infty,B}=\|f\|_{\infty,B}$.

For $g_1=g_2=T_n$ and $n\ge1$, taking $x=\cos(\arccos(y)/n)$ gives $T_n(x)=y$ for every $y\in[-1,1]$. The recurrence $T_{k+1}=2xT_k-T_{k-1}$ gives leading coefficient $2^{n-1}$. Proposition~\ref{prop:quartic} gives the upper bound $4n$. The homogeneous term of degree $4n$ is
\[
 2(2^{n-1})^4 x^{2n}(ax^n+by^n)^2 .
\]
It is nonzero whenever $(a,b)\ne(0,0)$. The degree bound in Theorem~\ref{thm:main} proves equality.
\end{proof}

\clearpage

\section{Certificates and query lower bounds}\label{app:limits}

\subsection{Sharp query bounds at twice the optimal normalization}
\label{app:md-sharp}

We prove Theorem~\ref{thm:md-sharp} and the lower bound in Eq.~\eqref{eq:md-unrestricted} of Theorem~\ref{thm:slack}; the matching exact $\mathcal{O}(md)$ upper bound for unrestricted coefficients was proved in Appendix~\ref{app:synthesis}. The core ingredient of the lower bound is a random 3-XOR cubic $\Phi$ on Boolean signs whose true maximum modulus is small, yet which a linear functional nonnegative on all low-degree squares evaluates to one. We show that any circuit with too few queries violates this positivity constraint, and we control nonzero block errors via polynomial interpolation over satisfiable constraint subsets.

\subsubsection{Direct synthesis and amplification}

Write $c_\alpha$ for the coefficient of $\prod_i T_{\alpha_i}(x_i)$ in $f$. We first explain why every corresponding operator product fits the same alternating schedule of $d$ indexed queries, including when the factors have different parities.

For one factor, let $\psi$ be a unit eigenvector of $H$ with eigenvalue $x$, let $J$ append the input ancillas, and set $s=\sqrt{1-x^2}$. For $s>0$, the vectors
\[
 \eta_\pm=\frac{U^{\pm1}J\psi-xJ\psi}{s}
\]
have unit norm and are orthogonal to the range of $J$. This uses $J^\dagger UJ=J^\dagger U^\dagger J=H$. From $U\eta_-=sJ\psi-x\eta_+$, the matrix of $U$ from the ordered pair $(J\psi,\eta_-)$ to $(J\psi,\eta_+)$ is
\[
 \begin{pmatrix}x&s\\s&-x\end{pmatrix}.
\]
The adjoint has the same matrix between the reversed pairs. Applying the known reflection $2JJ^\dagger-I$ immediately before each call changes this matrix to a rotation by $\arccos x$. Thus $k$ alternating calls, starting in either direction, have selected block $T_k(H)$. At $x=\pm1$ this follows directly from $U^{\pm1}J\psi=xJ\psi$.

For a product, use fresh signal ancillas for each factor and choose its starting direction to continue the alternation. Projecting all these ancillas onto their initial states selects the product of the blocks. Each branch uses $|\alpha|\le d$ calls and skips any remaining slots using label zero in Eq.~\eqref{eq:select}. For $C\ge\Lambda(f)$, prepare the branch label $\alpha$ with amplitude $\sqrt{|c_\alpha|/C}$, apply the phase of $c_\alpha$ and the corresponding product, then undo the label preparation. Assign any unused weight to a branch that flips a fresh output flag. This linear combination gives $f(\mathbf H)/C$~\cite{GSLW,BWS}. Taking $C=2$ proves the upper bound for $K\le2$.

For $K>2$ and $\epsilon>0$, set
\[
 A=\frac{f(\mathbf H)}K,\qquad
 \gamma=\frac{3K}{4},\qquad
 \tau=\frac{K/2-1}{\gamma-1}=\frac{2(K-2)}{3K-4}.
\]
Then $0<\tau\le K-2\le1$, $\|\gamma A\|\le3/4$, and
\begin{equation}
 (1-\tau)A+\tau\gamma A=f(\mathbf H)/2 .
 \label{eq:md-mixture}
\end{equation}
Only the second branch needs amplification. It suffices to implement that branch within $\eta=\min\{1/4,\epsilon/\tau\}$, since its contribution to the error is at most $\tau\eta$. Uniform singular value amplification~\cite[Theorem~30]{GSLW} applies with fixed margin $1/4$ and $3/2<\gamma\le9/4$. It uses $\mathcal{O}(1+\log(1/\eta))$ calls to the block encoding of $A$ and its adjoint.

One explicit choice of the real odd amplification polynomial is
\[
 p_N(t)=\gamma t
    \sum_{k=0}^{\lfloor Nu\rfloor}\binom Nk t^{2k}(1-t^2)^{N-k},
 \qquad u=\frac{25}{18K^2}.
\]
The sum is the probability of at most $\lfloor Nu\rfloor$ successes in $N$ independent trials with success probability $t^2$. The threshold $u$ is at distance $7/(18K^2)\ge7/162$ from both $1/K^2$ and $1/\gamma^2$. The two binomial tail bounds give
\[
 \max\left\{
   \max_{|t|\le1/K}|p_N(t)-\gamma t|,
   \max_{1/\gamma\le |t|\le1}|p_N(t)|
 \right\}\le\gamma\exp[-2N(7/162)^2].
\]
On $|t|\le1/\gamma$ the probability is at most one, so $|p_N(t)|\le1$ there as well. Choose $N=\mathcal{O}(1+\log(1/\eta))$ so that the displayed bound is at most $\eta$. For $A=V\Sigma W^\dagger$, odd singular value transformation gives $Vp_N(\Sigma)W^\dagger$~\cite{GSLW}. This approximates $\gamma A$ within $\eta$ even for complex coefficients.

Combining the two branches in Eq.~\eqref{eq:md-mixture} therefore costs
\[
 \mathcal{O}\!\left(d\left[1+\log_+\!\left(\frac{K-2}{\epsilon}\right)\right]\right)
\]
original queries. Taking the smaller of this cost and the exact $\mathcal{O}(md)$ bound gives the upper estimate in Eq.~\eqref{eq:md-budget}. For $\epsilon=0$ we use the exact construction directly.

\subsubsection{Scalar inputs and the degree bound}

Every admissible circuit must work at a fixed system size for $H_i=x_iI$ and the completions
\[
 U_i=\begin{pmatrix}\cos\theta_i&-\sin\theta_i\\
                      \sin\theta_i&\cos\theta_i\end{pmatrix}\otimes I,
 \qquad x_i=\cos\theta_i,\qquad w_i=\ee^{\ii\theta_i}.
\]
All angles are allowed. Every entry of a $q$-query circuit $W(w)$ is a Laurent polynomial in $w$. Its exponents $k$ satisfy $\|k\|_1=\sum_i|k_i|\le q$ because one indexed query or its adjoint shifts each term by at most one unit in a single coordinate. Known gates introduce no frequencies, even when they act on the system.

Fix a unit system vector and append the input and output ancilla states to obtain unit vectors $v$ and $u$, respectively. The amplitude $g(w)=u^\dagger W(w)v$ differs from $f(\bx)/2$ by at most $\epsilon$. For $f=T_d(x_m)$, the real part of $g$ must alternate in sign at the $2d$ points $\theta_m=j\pi/d$, $0\le j<2d$, with the other angles fixed. This requires at least $2d$ distinct zeros around the circle. A nonzero trigonometric polynomial of degree at most $q$ has at most $2q$ zeros in one period, since multiplication by $\ee^{\ii q\theta_m}$ gives an ordinary polynomial of degree at most $2q$ in $w_m$. Thus $q\ge d$, proving equality for $K\le2$. The strictly positive polynomial $(2+T_d(x_m))/3$ also has $\Lambda(f)=1$. Subtracting $1/3$ from the real part of its output leaves alternating target values $\pm1/6$, so the same lower bound applies for $\epsilon\le1/8$. This suffices for any bounded range of $m$ after adjusting the absolute constant in Eq.~\eqref{eq:md-budget}.

\subsubsection{A cubic on signs and its low-degree moments}

Fix $2<K\le3$ and take $n=m-1$ sufficiently large. We use the construction behind the sum-of-squares lower bound for random three-variable parity constraints~\cite{Schoenebeck2008}. We give the details to track the dependence of the approximation bound on degree.

Write $[n]=\{1,\ldots,n\}$ and $z^S=\prod_{i\in S}z_i$ for $z\in\{-1,1\}^n$. Choose $L=1024n$ independent uniform triples $E_j$ of distinct indices in $[n]$, and assign them independent uniform signs $\sigma_j$. Define
\[
 \Phi(z)=\frac1L\sum_{j=1}^L\sigma_j z^{E_j},
 \qquad M_0=\max_{z\in\{-1,1\}^n}|\Phi(z)|.
\]
For fixed $z$, the summands before division by $L$ are independent uniform signs, so Hoeffding's inequality and a union bound over all $2^n$ vertices give
\[
 \Pr\{M_0>1/16\}\le 2^{n+1}\exp(-L/512)=o(1).
\]

For $F\subseteq[L]$, let $\partial F$ be the set of vertices occurring an odd number of times among the triples indexed by $F$, and write $\sigma^F=\prod_{j\in F}\sigma_j$. We claim that for some absolute constant $c>0$, with probability tending to one,
\begin{equation}
 |\partial F|\ge |F|/2\qquad (|F|\le cn).
 \label{eq:md-expansion}
\end{equation}
Indeed, put $v_s=\lfloor 7s/4\rfloor$ for $1\le s\le cn$. A uniform $3$-subset of $[n]$ lies inside a fixed set of $v_s$ vertices with probability $\binom{v_s}{3}/\binom{n}{3}\le (v_s/n)^3$ (since $(v_s-k)/(n-k)\le v_s/n$ for $k=1,2$). Taking a union bound over all $\binom{L}{s}$ choices of $s$ triples and $\binom{n}{v_s}$ vertex subsets, and using $\binom{a}{b}\le (\ee a/b)^b$ together with $s\le v_s\le 7s/4$ (so that $2s-v_s\ge s/4$), the probability that some $s$ triples cover at most $v_s$ vertices is bounded by
\begin{align*}
 \binom{L}{s}\binom{n}{v_s}\left(\frac{v_s}{n}\right)^{3s}
 &\le (1024\ee)^s \ee^{v_s}\left(\frac{v_s}{s}\right)^s\left(\frac{v_s}{n}\right)^{2s-v_s} \\
 &\le \bigl[C_1(s/n)^{1/4}\bigr]^s
\end{align*}
for an absolute constant $C_1>0$. Choose $0<c<1/2$ so that $C_1 c^{1/4}<1/2$. Splitting the sum over $1\le s\le cn$ at $s_0=\lfloor\log_2 n\rfloor$, each term with $s\le s_0$ is at most $[C_1(\log_2 n/n)^{1/4}]^s$ while each term with $s>s_0$ is at most $2^{-s}$, so the total failure probability vanishes as $n\to\infty$. Whenever $s$ triples cover $v'\ge 7s/4$ vertices, counting their $3s$ incidences shows that at least $2v'-3s\ge s/2$ vertices appear exactly once, establishing Eq.~\eqref{eq:md-expansion}.

Fix a realization with both properties and set $R=\lfloor cn/8\rfloor$, taking $n$ large enough that $R\ge\max\{1,cn/16\}$. Any set $S\subseteq[n]$ admits at most one representation $S=\partial F$ with $|F|\le 4R$: two distinct representations $F,F'$ would have symmetric difference $F\triangle F'$ of size at most $8R\le cn$ and empty boundary $\partial(F\triangle F')=\varnothing$, contradicting Eq.~\eqref{eq:md-expansion}. In particular, all $L$ triples $E_j$ are distinct.

On Boolean signs, $z_i^2=1$, so the multilinear monomials $z^S$ form a basis for all functions on $\{-1,1\}^n$. Define a linear functional $\mathcal L$ by
\begin{equation}
 \mathcal L(z^S)=
 \begin{cases}
   \sigma^F & S=\partial F\ \text{for some }|F|\le4R,\\
   0 & \text{otherwise}.
 \end{cases}
 \label{eq:md-moments}
\end{equation}
In particular, $\mathcal L(1)=1$ and $\mathcal L(\Phi)=1$, which exceeds $M_0\le 1/16$ and therefore cannot arise from any true probability distribution over Boolean assignments.

Nevertheless, $\mathcal L(|p|^2)\ge0$ for every complex polynomial $p$ of degree at most $R$. To see this, index the moment matrix by subsets $S,T$ of size at most $R$ and write $\Gamma_{ST}=\mathcal L(z^{S\triangle T})$. If $\Gamma_{ST}$ and $\Gamma_{TU}$ are nonzero, let $F,G$ be the sets in Eq.~\eqref{eq:md-moments} that give these entries. Then $|F\triangle G|\le8R$ and $\partial(F\triangle G)=S\triangle U$ has size at most $2R$. Equation~\eqref{eq:md-expansion} gives $|F\triangle G|\le4R$, hence
\[
 \Gamma_{SU}=\sigma^{F\triangle G}=\Gamma_{ST}\Gamma_{TU}.
\]
The relation $\Gamma_{ST}\ne0$ is therefore transitive. It is also reflexive and symmetric. Within each equivalence class, choosing a representative $T$ expresses the entire block as the outer product of column $T$ with itself. The matrix is positive semidefinite, and its quadratic form on the coefficients of $p$ is $\mathcal L(|p|^2)$.

\subsubsection{Controlling a uniform error by interpolation}

We need an estimate for $\mathcal L$ on polynomials that are uniformly small on the Boolean cube. For each polynomial $e_0$ of degree at most $s$, we claim
\begin{equation}
 |\mathcal L(e_0)|\le
      \bigl(\ee L/R\bigr)^{\min\{2s,4R\}}\max_z|e_0(z)|.
 \label{eq:md-error}
\end{equation}
The base $\ee L/R$ is bounded by an absolute constant.

Fix an integer $0\le j\le4R$. First choose a uniform $j$-element subset $J$ of the $L$ constraints. Then choose a uniform solution to
\[
 z^{E_i}=\sigma_i\qquad(i\in J).
\]
To see that a solution exists, write $z_k=(-1)^{y_k}$. The equations become linear in the bits $y_k$ over the field with two elements. Any nonempty dependence among the rows would give a nonempty subset of $J$ with empty boundary, contradicting Eq.~\eqref{eq:md-expansion}. Thus the system has full row rank for every $J$.

Conditional on $J$, if $S=\partial F$ for some $F\subseteq J$, multiplying the corresponding equations gives $z^S=\sigma^F$. Otherwise the indicator vector of $S$ lies outside the row span. Some vector in the null space then has odd inner product with this indicator. Adding that vector pairs solutions with opposite values of $z^S$, giving conditional mean zero.

By uniqueness in Eq.~\eqref{eq:md-moments}, averaging also over $J$ gives
\[
 \mathbb E_j z^S=\sigma^F\Pr\{F\subseteq J\}
       =\sigma^F\frac{\binom{j}{|F|}}{\binom{L}{|F|}}
\]
when such an $F$ of size at most $4R$ exists, and zero otherwise. If $|S|\le s$, then $|F|\le2s$ by Eq.~\eqref{eq:md-expansion}. Since $\binom{j}{r}$ is a polynomial of degree $r$ in $j$, the means $\mathbb E_j e_0$ extend to a polynomial $p_0$ of degree at most $h=\min\{2s,4R\}$ satisfying
\[
 |p_0(j)|\le\max_z|e_0(z)|\quad(0\le j\le4R,\ j\in\mathbb Z),
 \qquad p_0(L)=\mathcal L(e_0).
\]
The last equality is polynomial evaluation. It requires no assignment satisfying all $L$ constraints.

For $h=0$ the claim follows immediately. Otherwise take $k=\lfloor4R/h\rfloor\ge2R/h$ and use Lagrange interpolation at $0,k,\ldots,hk$. At $L$ each numerator is a product of $h$ factors of magnitude at most $L$. Summing the absolute interpolation weights therefore gives at most
\[
 \sum_{j=0}^{h}\frac{L^h}{k^h j!(h-j)!}
 =\frac{(2L/k)^h}{h!}
 \le\left(\frac{\ee L}{R}\right)^h ,
\]
where $h!\ge(h/\ee)^h$. This proves Eq.~\eqref{eq:md-error}.

\subsubsection{The same polynomial for every error tolerance}

Use the cubic $\Phi$ just constructed in Eq.~\eqref{eq:hard-family}. With $D=\lfloor d/3\rfloor$, $b=(K-1)/(1-M_0)$, and $a=1-bM_0$, we have $b\le 32/15$, $bM_0\le 2/15$, and $a+b=K$. Since $\Phi$ is multilinear and odd, its extrema on $[-1,1]^n$ occur at Boolean vertices and equal $\pm M_0$. Each $T_D$ maps $[-1,1]$ onto $[-1,1]$, and $x_m$ is independent of the first $n$ variables, so the extrema of $f$ are
\[
 a+bM_0=1,\qquad a-2/3-bM_0=1/3-2bM_0\ge 1/15 .
\]
The term $T_d(x_m)/3$ fixes $\deg f=d$ because it is the unique term depending on $x_m$ and $3D\le d$. Since $a>1/3$ and the triples $E_j$ are distinct, all Chebyshev terms are distinct and $\Lambda(f)=(a-1/3)+1/3+b=K$.

With the first $n$ angles fixed, the target $f/2$ is a constant plus $\cos(d\theta_m)/6$. Since $\epsilon\le 1/8<1/6$, subtracting the constant and applying the sign-alternation argument above yields $q\ge d$ for this same polynomial.

Now fix $\theta_m=0$. For each sign vector $z\in\{-1,1\}^n$, choose each $w_i$ independently and uniformly among the $D$ roots of $w_i^D=z_i$ ($1\le i\le n$), so that $T_D(x_i)=\cos(D\theta_i)=z_i$. Denote the conditional mean of $\operatorname{Re}g(w)$ by $G(z)$. For any integer exponent vector $k$,
\[
 \mathbb E_{w^D=z} w^k=
 \begin{cases}
 z^{k/D} & \text{if every }k_i\text{ is divisible by }D,\\
 0 & \text{otherwise},
 \end{cases}
\]
by summing a geometric progression in each coordinate. Reducing powers via $z_i^2=1$ shows that $G$ has Boolean degree at most $s=\lfloor q/D\rfloor$. Since $q\ge d\ge 3D$, the discrepancy
\begin{equation}
 e_0(z)=G(z)-\frac{a+b\Phi(z)}{2}
 \label{eq:md-mean-error}
\end{equation}
also has degree at most $s$ and satisfies $\max_z|e_0(z)|\le\epsilon$.

We next apply the same root average to the squared amplitudes of the circuit, paralleling the sum-of-squares characterization of Boolean query complexity in expectation~\cite{KLW}. Unitarity and unit norm of $u,v$ give
\begin{equation}
 1-\operatorname{Re}g(w)=\tfrac12\|W(w)v-u\|_2^2 .
 \label{eq:md-norm}
\end{equation}
For each coordinate $\sum_k c_k w^k$ of $W(w)v-u$, partition its exponents into residue classes modulo $D$ in every coordinate, and pick one exponent $k_A$ present in each nonempty class $A$. Cross terms between distinct classes average to zero because at least one coordinate difference is not divisible by $D$, while within class $A$ the common factor $w^{k_A}$ has unit modulus. Hence
\begin{equation}
 \mathbb E_{w^D=z}\left|\sum_k c_k w^k\right|^2
 =\sum_A\left|\sum_{k\in A}c_k z^{(k-k_A)/D}\right|^2 ,
 \label{eq:md-residues}
\end{equation}
a symmetry-adapted translation of Fourier support within each square~\cite{GP,FSP}. Because $z_i^{-1}=z_i$ and $\|k-k_A\|_1\le 2q$ for every $k,k_A\in A$, every polynomial inside a square has Boolean degree at most $\lfloor 2q/D\rfloor$, independently of $m$.

If $2q/D>R$, then $q>DR/2=\Omega(md)$, using $D=\lfloor d/3\rfloor\ge d/5$ for all $d\ge 3$ and $R=\Omega(m)$. Otherwise $2q/D\le R$, so every square in Eq.~\eqref{eq:md-residues} has degree at most $R$, and positivity of $\mathcal L$ together with Eq.~\eqref{eq:md-norm} enforces $\mathcal L(1-G)\ge 0$. Substituting $\mathcal L(\Phi)=1$ and $a+b=K$ into Eq.~\eqref{eq:md-mean-error} gives
\[
 0\le\mathcal L(1-G)=1-K/2-\mathcal L(e_0).
\]
Since $2s\le 2q/D\le R<4R$, we have $\min\{2s,4R\}=2s\le 2q/D$, and Eq.~\eqref{eq:md-error} yields
\begin{equation}
 \frac{K-2}{2}\le -\mathcal L(e_0)
 \le\left(\frac{\ee L}{R}\right)^{2q/D}\epsilon .
 \label{eq:md-gap}
\end{equation}
At $\epsilon=0$ this is impossible. For $\epsilon>0$, taking logarithms and using $q\ge d$ yields
\[
 \log_+\!\left(\frac{K-2}{\epsilon}\right)
 \le \log 2+\frac{2q}{D}\log(\ee L/R)=\mathcal{O}(q/d).
\]
Combining the two cases proves the lower bound in Eq.~\eqref{eq:md-budget} with a single polynomial independent of $\epsilon$. Setting $K=3$ and $\epsilon=0$ establishes the lower bound in Eq.~\eqref{eq:md-unrestricted} even for strictly positive real polynomials.

\paragraph{Certificate order of the same example.}
The proof also gives a classical degree obstruction. Fix $K>2$ and consider a representation of $1-f/2$ of the form
\[
  1-f/2=\sum_{S\subseteq[m]}\sum_j |p_{S,j}(\bx)|^2
                   \prod_{i\in S}(1-x_i^2),\qquad
  \deg p_{S,j}+|S|\le r .
\]
This allows even products of different weights. Set $x_m=1$ and $x_i=\cos\theta_i$ for $i\le n$. Each nonzero summand becomes $\big|p_{S,j}(\bx)\prod_{i\in S}\sin\theta_i\big|^2$. The total frequency of this amplitude is at most $r$. Applying Eq.~\eqref{eq:md-residues} and the positive moment matrix again forces $2r>RD$, since the functional on the left gives $1-K/2<0$. In particular, an order-$r$ certificate for $f/2$ would give such a representation via
\[
 1-f/2=\tfrac12\big[(1-f/2)^2+1-(f/2)^2\big].
\]
Together with Eqs.~\eqref{eq:twice} and~\eqref{eq:main}, this proves $D_0(f/2)=\Theta(md)$ for this family. Appendix~\ref{app:cubic} treats a different obstruction, where the certificate order stays at three.

\subsubsection{A randomized construction with a known maximum}
\label{app:md-known}

The preceding existence proof depends on the value of $M_0$. We now give an explicit randomized sampling procedure for which $M_0=1/16$ and the all-ones vector $\mathbf{1}$ is a known maximizing vertex, both with probability tending to one as $n\to\infty$, yielding explicit rational Chebyshev coefficients for rational $K$ directly from the sampled triples.

Use $n=3\lfloor(m-1)/3\rfloor$ in this construction, leaving at most two of the first $m-1$ variables unused. Set $C=2^{20}$. In each of $C$ independent rounds, uniformly permute $[n]$ and partition the permutation into consecutive triples. Give every triple in the first $17C/32$ rounds sign $+1$ and all remaining triples sign $-1$. There are $L=Cn/3$ triples, each vertex has incident sign sum $C/16$, and $\Phi(\mathbf{1})=1/16$.

The proof of Eq.~\eqref{eq:md-expansion} applies with a new absolute $c$. For $s$ prescribed triple positions and a prescribed set of $v$ vertices, the probability that all these triples lie in the set is at most $(v/n)^{3s}$, since sampling without replacement within a round only decreases successive conditional probabilities and distinct rounds are independent. Thus the same union bound holds with $C/3$ in place of $1024$.

For a sign vector $z$, let $S$ be its set of negative coordinates and $s=|S|$. Let $Y_S$ be the sum of the signs $\sigma_j$ over the triples meeting $S$ in an odd number of vertices. Then
\[
 \Phi(\mathbf{1})-\Phi(z)=2Y_S/L.
\]
We prove that with probability tending to one, $Y_S>0$ for every nonempty $S$.

Put $\delta=1/1024$ and $\kappa=C/64$. For $1\le s\le\delta n$, let $N_2(S)$ count triples containing at least two vertices of $S$. If $N_2(S)\ge\kappa s$, we can choose $\kappa s$ triple positions and a pair of entries from $S$ in each. A union bound gives
\[
 \Pr\{\exists S,\ |S|=s,\ N_2(S)\ge\kappa s\}
 \le\binom ns\binom L{\kappa s}3^{\kappa s}(s/n)^{2\kappa s}
 \le\left[\frac{\ee n}{s}
          \left(\frac{64\ee s}{n}\right)^\kappa\right]^s .
\]
The quantity in brackets is below $1/2$ throughout this range and tends to zero for each fixed $s$. Summing over $s$ gives $o(1)$. The incident sign sum counts each triple with multiplicity $|E_j\cap S|$. Subtracting two copies of its sign when this multiplicity is two or three leaves exactly the odd contributions. Hence, on the complementary event,
\[
 Y_S=Cs/16-2\sum_{j:\,|E_j\cap S|\ge2}\sigma_j
 \ge Cs/16-2N_2(S)>0.
\]

For $s\ge\delta n$, a uniform triple meets $S$ in one or three vertices with probability
\[
 \frac{s}{n}\frac{3(n-s)(n-s-1)+(s-1)(s-2)}{(n-1)(n-2)}
 \ge\frac{s}{2n}\qquad(n\ge6).
\]
Indeed, the numerator of the second fraction equals $4(s-3n/4)^2+3n^2/4-3n+2$. Multiplying this probability by the total sign sum $L/16$ gives $\mathbb E Y_S\ge Cs/96$.

Reveal the positions of the $s$ vertices of $S$ one by one in each round. For two possible values of the next position, a transposition within the round pairs the remaining permutations. At most two triple contributions change, each by at most one. Thus the successive conditional expectations of $Y_S$ form a martingale with $Cs$ increments of magnitude at most two. Azuma's inequality and a union bound give
\[
 \Pr\{\exists S,\ |S|\ge\delta n,\ Y_S\le0\}
 \le\sum_{s\ge\delta n}
       \left[(\ee/\delta)\exp(-C/(8\cdot96^2))\right]^s=o(1).
\]
The base is less than one for the stated $C$ and $\delta$. This proves maximality of $\mathbf1$ with high probability. Oddness then gives $M_0=1/16$. The preceding lower bound applies with $a=(16-K)/15$ and $b=16(K-1)/15$. For rational $K$ all Chebyshev coefficients are rational and can be written down from the sampled triples. The event guaranteeing hardness is independent of $K$, $d$, and the requested error.

For instance, when $K=3$, Eq.~\eqref{eq:hard-family} for the sampled family becomes
\[
 f(\bx)=\frac8{15}+\frac{T_d(x_m)}3+
       \frac{32}{15L}\sum_{j=1}^L\sigma_j\prod_{i\in E_j}T_D(x_i).
\]
On the stated event the all-positive vertex attains one. The coefficients are rational and their absolute values sum to three.

\subsection{Precision at fixed dimension and degree}\label{sec:precision}

The degree of a target, the order of a sum-of-squares certificate, and the query count describe three different requirements. For any nonzero polynomial $f$, Theorems~\ref{thm:main} and~\ref{thm:budget} give
\[
 \deg f\le D_0(f)\le Q_0(f).
\]
The first inequality can be far from equality even in two variables. The second can be far from equality even for cubic polynomials. Table~\ref{tab:limits-guide} lists the main proof techniques. The last two rows also explain how changing the available input operations affects the bounds.

\begin{table}[htbp]
\caption{\label{tab:limits-guide}Quantities used to derive the bounds in Appendix~\ref{app:limits}. Except in the last two rows the circuit has indexed access to the original blocks. In the last two rows it has access only to the indicated blocks.}
\centering
\begin{tabular}{@{}p{.27\linewidth}p{.31\linewidth}p{.33\linewidth}@{}}
\toprule
Problem & Quantity to examine & Main step in the proof\\
\midrule
\raggedright Factor-two normalization (\ref{app:md-sharp})
 & \raggedright Frequency classes and Boolean moments
 & \raggedright Average squared amplitudes over roots and interpolate over sets of constraints.\tabularnewline
\raggedright Fixed $m,d$ (\ref{sec:precision}, \ref{app:quartic})
 & \raggedright Residual probability on two edges
 & \raggedright Subtract edge values and extrapolate to their intersection.\tabularnewline
\raggedright Real quadratics (\ref{app:geometry})
 & \raggedright Derivatives at zeros of $1\pm f$
 & \raggedright Remove directions of zero segments before testing isolated zeros.\tabularnewline
\raggedright Normal matrices (\ref{app:rectangle})
 & \raggedright Order of the first nonzero derivative at a maximum
 & \raggedright Compare the sector of a Taylor term with the interior angle at a corner.\tabularnewline
\raggedright Order-three certificates (\ref{app:cubic})
 & \raggedright Coefficients of $x_i y_j z_k$
 & \raggedright Bound a weighted sum over triples for every query circuit.\tabularnewline
\raggedright One block of $A$ (\ref{app:packed})
 & \raggedright Equality on a scalar interval
 & \raggedright Extend a trigonometric identity to every angle.\tabularnewline
\raggedright Processed inputs (\ref{app:amp}, \ref{app:library})
 & \raggedright Behavior beyond the physical interval
 & \raggedright Bound the degree required for a response to approach one.\tabularnewline
\bottomrule
\end{tabular}
\end{table}

We begin with Theorem~\ref{thm:worst}. Consider two ways of approaching the maximum possible output amplitude. A larger normalization gives a smaller target, while a positive error tolerance permits a nearby output. For the worst-case cost at fixed dimension and degree their effects combine.

Let $\rho=\delta+\epsilon$. For $\rho>0$, the fixed-$m,d$ estimate in Theorem~\ref{thm:slack} gives an exact circuit for $f/(1+\rho)$ using $\mathcal{O}_{m,d}(\rho^{-1/4})$ queries. Its uniform error with respect to the specified block is
\[
 \left\|\frac{f}{1+\delta}-\frac{f}{1+\rho}\right\|_{\infty,B}
 =\frac{\epsilon\|f\|_{\infty,B}}{(1+\delta)(1+\rho)}\le\epsilon .
\]
For $u$ in Eq.~\eqref{eq:opening}, only two variables and degree two enter the construction, so the implicit constant is absolute.

For a matching lower bound it is enough to treat
\[
 b(x,y)=(1-x)(1-y)/4,\qquad u(x,y)=1-b(x,y).
\]
These polynomials have degree two, and any extra input block can be fixed to the identity. By the triangle inequality, an approximation to $u/(1+\delta)$ with error $\epsilon$ has error at most $\epsilon+\delta/(1+\delta)\le\rho$ with respect to $u$. Since $u$ has range $[0,1]$ and $\rho\le1/4$, the query budget $q$ is at least one. By Theorem~\ref{thm:budget} there is a polynomial $g$ of degree at most $q$ with $\|g-u\|_{\infty,B}\le\rho$ and $1-|g|^2\in\mathcal Q_q$. Thus
\begin{equation}
 H=1-\operatorname{Re}g
 =\tfrac12\bigl(|1-g|^2+1-|g|^2\bigr)\in\mathcal Q_q .
 \label{eq:real-gap}
\end{equation}
This step allows complex approximants. The physical residual $1-|g|^2$ is a sum of weighted squares, and adding the single square $|1-g|^2$ converts the residual to the real quantity we want to compare with $b$. Indeed,
\[
 |H-b|=|\operatorname{Re}(u-g)|\le\rho .
\]
Write $H=\|V\|^2$, with
\[
 V(x,y)=\col\big(a,\sqrt{1-x^2}\,c,\sqrt{1-y^2}\,e\big),
\]
where $a,c,e$ are polynomial columns of degrees at most $q,q-1,q-1$. The target $b$ vanishes on both edges through $(1,1)$, so all values of $V$ on either edge $x=1$ or $y=1$ have norm at most $\sqrt\rho$. On the diagonal $\sqrt{b(t,t)}=(1-t)/2$. We want a function that vanishes exactly at the corner even when the approximation has nonzero error. Subtracting the edge values achieves this while keeping the change in norm small. More precisely, for $-1\le t\le1$,
\begin{equation}
 \begin{gathered}
 D(t)=V(t,t)-V(1,t)-V(t,1)+V(1,1),\\
 \left|\|D(t)\|-\tfrac12(1-t)\right|\le4\sqrt\rho .
 \end{gathered}
 \label{eq:diagonal}
\end{equation}
To obtain the estimate, the reverse triangle inequality bounds the change from $V(t,t)$ to $D(t)$ by the sum of three edge norms, at most $3\sqrt\rho$. A further $\sqrt\rho$ accounts for the difference between $\sqrt{H(t,t)}$ and $\sqrt{b(t,t)}$, since $|\sqrt v-\sqrt w|\le\sqrt{|v-w|}$ for $v,w\ge0$.

To track the degree, apply the subtraction to the three groups of entries separately. The first group is the restriction to $x=y=t$ of
\[
 a(x,y)-a(1,y)-a(x,1)+a(1,1).
\]
Every monomial $x^i y^j$ contributes $(x^i-1)(y^j-1)$, which has both $x-1$ and $y-1$ as factors. The second group is $\sqrt{1-t^2}\,[c(t,t)-c(t,1)]$ and the third is $\sqrt{1-t^2}\,[e(t,t)-e(1,t)]$. Thus there are polynomial columns $A,C,E$ of degrees at most $q-2$ such that
\[
 D(t)=\col\big((1-t)^2 A(t),\,
             (1-t)\sqrt{1-t^2}\,C(t),\,
             (1-t)\sqrt{1-t^2}\,E(t)\big).
\]
For $q=1$ the columns are zero. Squaring removes the square roots, and the orthogonal groups introduce no cross terms. Consequently
\begin{equation}
 R(t)=\frac{4\|D(t)\|^2}{(1-t)^2}
 \label{eq:diagonal-poly}
\end{equation}
extends to the real polynomial
\[
 R(t)=4(1-t)^2\|A(t)\|^2+4(1-t^2)\big(\|C(t)\|^2+\|E(t)\|^2\big)
\]
of degree at most $2q-2$ with $R(1)=0$. At zero error Eq.~\eqref{eq:diagonal} forces $R(t)=1$ for every $t<1$ in the interval. Continuity then contradicts $R(1)=0$.

For $0<h=32\sqrt{\rho}\le 1$, Eq.~\eqref{eq:diagonal} gives $|\sqrt{R}-1|\le 1/4$ on $[-1,1-h]$, and therefore $|1-R|=|1-\sqrt{R}|(1+\sqrt{R})\le 9/16$ there. The affine change of variable $s=(2t+h)/(2-h)$ maps $[-1,1-h]$ onto $[-1,1]$ and sends $t=1$ to $(2+h)/(2-h)=1+2h/(2-h)\le 1+2h$ (using $h\le 1$). Since $\operatorname{arcosh}(1+y)\le\sqrt{2y}$ for $y\ge 0$, we have $\operatorname{arcosh}\bigl((2+h)/(2-h)\bigr)\le 2\sqrt{h}$. Applying the Chebyshev extrapolation bound Eq.~\eqref{eq:syn-extrap} to $1-R$ (which takes value $1$ at $t=1$) yields
\[
 1 \le \frac{9}{16} T_{2q-2}\!\left(\frac{2+h}{2-h}\right)
   \le \frac{9}{16}\cosh(4q\sqrt{h}).
\]
Since $\cosh$ increases on $[0,\infty)$, inverting gives
\[
 q \ge \frac{\operatorname{arcosh}(16/9)}{4\sqrt{h}}
   = \frac{\operatorname{arcosh}(16/9)}{4\sqrt{32}}\,\rho^{-1/4}.
\]
Two successive square roots govern the exponent $1/4$: the probability error $\rho$ relaxes the vector norm by $\mathcal{O}(\sqrt{\rho})$ on the boundary edges, and Chebyshev extrapolation across the resulting boundary layer of width $h=\Theta(\sqrt{\rho})$ demands degree $\Omega(h^{-1/2})=\Omega(\rho^{-1/4})$. For $1/1024<\rho\le 1/4$, the same scaling holds from $q\ge 1$ after adjusting the absolute constant.

Finally a coherent choice between the identity and the negative of each query encodes $(I-X)/2$ and $(I-Y)/2$, respectively. Their product with independent flags encodes $b(X,Y)$ in two queries~\cite{ChildsWiebe,GSLW}. Using a fresh register for each factor ensures that a component which fails the first zero-ancilla test cannot return to the desired output during the second call. The degree bound proves optimality. Together these estimates give, for $0<\epsilon\le1/4$,
\begin{equation}
 Q_0(b)=2,\quad Q_0(u)=\infty,\quad
 Q_\epsilon(u)=\Theta(\epsilon^{-1/4}).
 \label{eq:complement}
\end{equation}

\subsection{Endpoint gaps and explicit certificates}\label{app:quartic}

For real $f$ with $|f|\le1$ on $B$, the two nonnegative polynomials $1-f$ and $1+f$ measure the distance to the endpoints of $[-1,1]$. The set $\mathcal Q=\bigcup_{r\ge0}\mathcal Q_r$ is closed under addition and multiplication by a square. Indeed, multiplying a representation by $p^2$ replaces every square factor $b_j$ by $p b_j$ and keeps its weight. Multiplication by a sum of squares follows by adding these representations. Multiplying two members of $\mathcal Q$ can introduce a product of two different weights, so that step needs a separate argument. We will use the identities
\begin{align}
 1\pm f&=\tfrac12[(1\pm f)^2+1-f^2],\nonumber\\
 1-f^2&=\tfrac12(1-f)(1+f)^2
         +\tfrac12(1+f)(1-f)^2
 \label{eq:gaps}
\end{align}
to show that $1-f^2\in\mathcal Q$ if and only if $1\pm f\in\mathcal Q$. If $\deg f=d$, a certificate of order $r$ for $1-f^2$ gives certificates of order $\max\{r,d\}$ for the two gaps. Conversely, multiplying gap certificates of order $r$ by the indicated squares gives a certificate of order $r+d$ for $1-f^2$.

For the product $(1-x^2)(1-y^2)$, the order needed to certify a positive shift has been studied in polynomial optimization~\cite{BaldiSlot,OptSOS}. Taveira Blomenhofer \emph{et al.} obtained the sharp exponent $1/4$~\cite[Example~2.11 and Theorems~2.10 and 2.12]{OptSOS}. The following bounds allow arbitrary uniform perturbations of the output polynomial.

\begin{theorem}[Quadratic and quartic families]\label{thm:quartic}
For $0\le t\le1$, let
\begin{equation}
 w=(1-x^2)(1-y^2),\qquad p_t=1-\frac{2(1-w)}{1+t}.
 \label{eq:quartic}
\end{equation}
Each $p_t$ has uniform norm one and is even in each variable. At unit normalization, $Q_0(p_0)=+\infty$ and
\begin{equation}
 Q_0(p_t)=\Theta(t^{-1/4})\qquad(0<t\le1).
 \label{eq:quartic-exact}
\end{equation}
More generally, for $0\le\epsilon\le1/4$ and $t+\epsilon>0$,
\begin{equation}
 Q_\epsilon(p_t)=\Theta\bigl((t+\epsilon)^{-1/4}\bigr).
 \label{eq:quartic-robust}
\end{equation}
The quadratic $\widetilde p_t=1-2(1-w')/(1+t)$, where $w'=b$, also has norm one. It obeys both query bounds and $Q_0(\widetilde p_0)=+\infty$.
\end{theorem}

\begin{figure}[htbp]
\centering
\includegraphics[page=12,width=.95\textwidth]{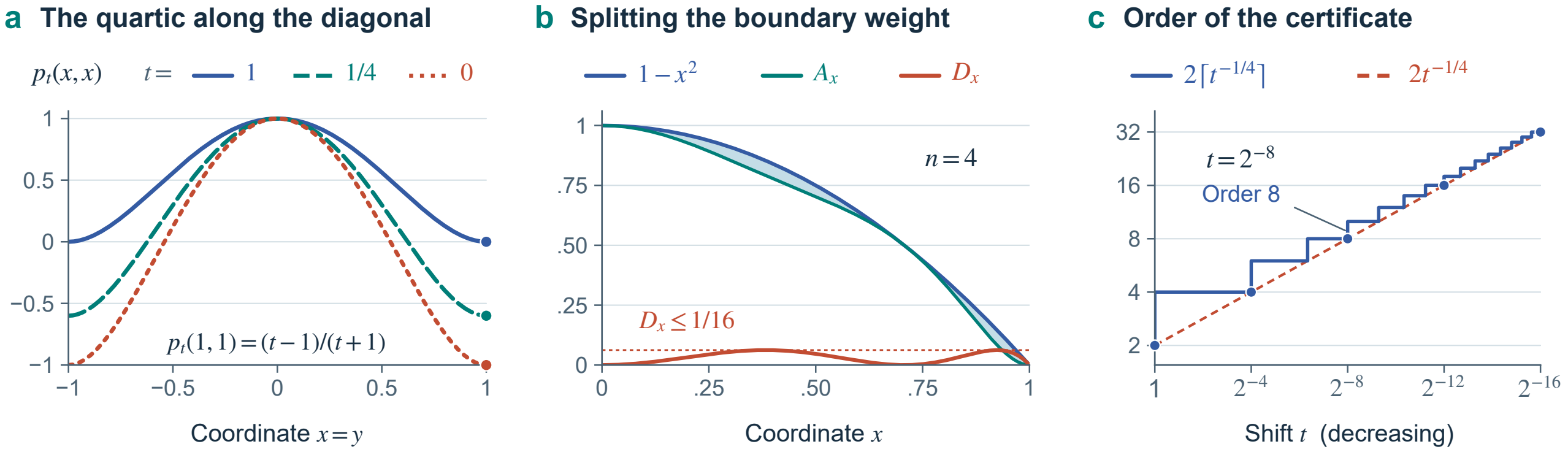}
\caption{\label{fig:quartic}A family of fixed degree with increasing certificate order.
(a) The value at the origin stays at one while the boundary value approaches $-1$.
(b) The identity $1-x^2=A_x+D_x$ leaves a small term $D_x\le n^{-2}$, shown for $n=4$. The product $D_xD_y$ is the only part requiring both weights.
(c) Equation~\eqref{eq:splitquartic} certifies $w+t$ at order $2\lceil t^{-1/4}\rceil$. The dashed line omits rounding. The exact query count for $p_t$ has the same asymptotic order by Theorem~\ref{thm:quartic}.}
\end{figure}

To prove Theorem~\ref{thm:quartic}, we first determine which endpoint creates a difficulty at $t=0$. For the lower bound at positive $t$ we allow the circuit to approximate the polynomial by any admissible response. For the upper bound we construct a certificate for an explicit response.

Both $w$ and $w'$ have range $[0,1]$, so the two families have range $[(t-1)/(t+1),1]$. The endpoint gaps for the quartic are
\[
 1-p_t=\frac{2}{1+t}\bigl[x^2+(1-x^2)y^2\bigr],
 \qquad
 1+p_t=\frac{2}{1+t}(w+t).
\]
The first has an order-two certificate. At $t=0$ the second has no certificate of any order. In coordinates $\xi=1-x$, $\zeta=1-y$, the lowest nonzero homogeneous term of $w$ is $4\xi\zeta$. In a certificate, each unweighted square must vanish at the origin. The linear terms from the weights $2\xi-\xi^2$ and $2\zeta-\zeta^2$ then force the factors in both weighted groups to vanish there. Weighted terms have degree at least three at the origin, and the quadratic part of the unweighted sum must be positive semidefinite on the plane. This contradicts the sign change of $4\xi\zeta$. The same argument applies to $w'=\xi\zeta/4$.

\subsubsection{Lower bounds for arbitrary uniform perturbations}
For $w'=b$, Eqs.~\eqref{eq:diagonal} and~\eqref{eq:diagonal-poly} already show that $H\in\mathcal Q_r$ and $\|H-w'\|_{\infty,B}\le\rho$ require $r=\Omega(\rho^{-1/4})$ as $\rho\downarrow0$. The proof only used the factorization of $H$ and the uniform distance to $w'$.

For $w$, assume $H\in\mathcal Q_r$ and $\|H-w\|_{\infty,B}\le\rho$. Form the difference $D$ of Eq.~\eqref{eq:diagonal} from a certificate for $H$. Here $\sqrt{w(z,z)}=1-z^2$. The polynomial $S(z)=\|D(z)\|^2/[4(1-z)^2]$ again has degree at most $2r-2$ and $S(1)=0$. For $h=16\sqrt\rho\le1/2$ we have
\[
 \left|\sqrt{S(z)}-\frac{1+z}{2}\right|
 \le\frac{2\sqrt\rho}{1-z}\le\frac18,\qquad 0\le z\le1-h .
\]
Consequently $3/8\le\sqrt S\le9/8$ on that interval. Squaring gives $9/64\le S\le81/64$ and hence $|1-S|\le55/64$. Under the change of variable $z\mapsto 2z/(1-h)-1$, the point $1$ lies at $(1+h)/(1-h)$ in the rescaled coordinates. Extrapolating the polynomial $1-S$ there gives
\[
 1\le\frac{55}{64}T_{2r-2}\left(\frac{1+h}{1-h}\right)
 \le\frac{55}{64}\cosh(2r\sqrt{8h}).
\]
This proves the same lower bound for $w$.

We next relate these estimates for $H$ to the cost of a quantum circuit. Any circuit family approximating $p_t$ with budget $q$ gives, by Theorem~\ref{thm:budget}, a possibly complex $g$ with $\deg g\le q$, $1-|g|^2\in\mathcal Q_q$, and $\|g-p_t\|_\infty\le\epsilon$. The range of $p_t$ has length $2/(1+t)\ge1$, whereas a constant approximant could cover an interval of length at most $2\epsilon\le1/2$. Thus $q\ge1$. The identity
\[
 H=\frac{1+t}{2}(1+\operatorname{Re}g)
   =\frac{1+t}{4}(|1+g|^2+1-|g|^2)\in\mathcal Q_q
\]
uses only the real part of the approximant. Since $(1+t)(1+p_t)/2=w+t$, we have
\[
 \|H-w\|_{\infty,B}\le t+\frac{1+t}{2}\|\operatorname{Re}g-p_t\|_{\infty,B}\le t+\epsilon.
\]
For sufficiently small $t+\epsilon$ the preceding estimates apply directly. Otherwise $q\ge1$ suffices after adjusting the constant. Hence $q^2\sqrt{t+\epsilon}\ge c$.

For the quadratic alternative replace $w$ by $w'$ and apply the estimate for $b$. At $t=\epsilon=0$ the corner obstruction applies.

\subsubsection{A certificate with the matching order}

The term $w$ is a product of two weights. The idea is to separate each weight into an ordinary sum of squares and a smaller remainder. Only the product of the remainders contains both weights. Making each remainder at most $1/n^2$ leaves an error of at most $1/n^4$, which we can cover exactly with the shift $t$.

Figure~\ref{fig:quartic} illustrates the construction. For $t>0$ let $n=\lceil t^{-1/4}\rceil$, and use Chebyshev polynomials $T_n(\cos\theta)=\cos(n\theta)$ and $U_{n-1}(\cos\theta)\sin\theta=\sin(n\theta)$ to set
\begin{align}
 D_x&=(1-x^2)\left[U_{n-1}(x)/n\right]^2=(1-T_n(x)^2)/n^2,\nonumber\\
 A_x&=1-x^2-D_x=\frac4{n^2}\sum_{j=1}^{n-1}(n-j)
       \left[\frac{T_{j-1}(x)-T_{j+1}(x)}2\right]^2 .
\end{align}
For $x=\cos\theta$, the first identity follows from $1-\cos^2(n\theta)=\sin^2(n\theta)$, with the values at $\theta=0,\pi$ fixed by continuity. In particular $0\le D_x\le 1/n^2$ on the interval. For the second identity, the geometric sum has modulus $|\sin(n\theta)/\sin\theta|$. Expanding its squared modulus and grouping terms by their index difference gives
\[
 n^2-\left|\sum_{j=0}^{n-1} \ee^{2\ii j\theta}\right|^2
 =2\sum_{j=1}^{n-1}(n-j)(1-\cos 2j\theta)
 =4\sum_{j=1}^{n-1}(n-j)\sin^2(j\theta).
\]
Multiply by $\sin^2\theta/n^2$ and use $2\sin\theta\sin(j\theta)=T_{j-1}(x)-T_{j+1}(x)$. This also covers $n=1$, when $A_x=0$. Define $D_y,A_y$ in the same way. The only product involving both weights in $w=(A_x+D_x)(A_y+D_y)$ is $D_xD_y$. Use $2D_xD_y=(D_x+D_y)^2-D_x^2-D_y^2$ and split the constant $n^{-4}$ equally between the two subtracted squares. This gives
\begin{align}
 w+n^{-4}&=A_xA_y+A_xD_y+D_xA_y+\tfrac12(D_x+D_y)^2\nonumber\\
 &\quad+\tfrac12(n^{-4}-D_x^2)+\tfrac12(n^{-4}-D_y^2) .
 \label{eq:splitquartic}
\end{align}
Here $n^{-4}-D_x^2=n^{-4}T_n(x)^2[1+(1-x^2)U_{n-1}(x)^2]$. Each term therefore uses at most one weight. All unweighted squares have factors of degree at most $2n$ and all weighted squares have factors of degree at most $2n-1$. Adding $t-n^{-4}$ gives $w+t\in\mathcal Q_{2n}$. Combining the two gaps by Eq.~\eqref{eq:gaps} now certifies $1-p_t^2$ at order at most $2n+4$.

For the quadratic alternative write
\[
 \frac{1-x}{2}=\frac{(1-x)^2+A_x}{4}+\frac{D_x}{4}.
\]
The first summand is a sum of squares. Use these two summands in place of $A_x,D_x$ and do the same for $y$. The expansion in Eq.~\eqref{eq:splitquartic} then certifies $w'+1/(16n^4)$ at order $2n$, since $1/(16n^4)-(D_x/4)^2=(n^{-4}-D_x^2)/16$. Add the nonnegative constant $t-1/(16n^4)$. For the other gap, $4(1-w')=(1+x)+(1+y)+(1-xy)$ has an order-one certificate by $2(1+x)=(1+x)^2+1-x^2$ and $2(1-xy)=(x-y)^2+(1-x^2)+(1-y^2)$. The certificate for $1-\widetilde p_t^2$ therefore has order at most $2n+2$. In both examples $m=2$ and $n=\lceil t^{-1/4}\rceil$, so Theorem~\ref{thm:main} gives exact circuits with $\mathcal{O}(t^{-1/4})$ queries.

Finally put $t'=\min\{1,t+\epsilon/2\}$. For either family $t'\ge(t+\epsilon)/2$ and $\|p_t-p_{t'}\|_\infty\le2|t-t'|\le\epsilon$. Exact synthesis at $t'$ proves the upper bound of Eq.~\eqref{eq:quartic-robust}.
\hfill$\square$

For the same families one can instead increase the normalization. For $0<\delta\le1/4$ and $0\le t\le1$,
\begin{equation}
 Q_0\bigl(p_t/(1+\delta)\bigr)=
 \Theta\bigl((t+\delta)^{-1/4}\bigr) .
 \label{eq:quartic-slack}
\end{equation}
Indeed, implementing $p_t/(1+\delta)$ exactly approximates $p_t$ to error $\delta/(1+\delta)$, giving the lower bound by Eq.~\eqref{eq:quartic-robust}. For the upper bound let $q=Q_{\delta/2}(p_t)$. Equation~\eqref{eq:exact-transfer} converts this approximation to an exact encoding at normalization $1+\delta$ in at most $q+C_0m\max\{q,d\}$ calls. By Eq.~\eqref{eq:quartic-robust}, $q=\mathcal{O}((t+\delta)^{-1/4})$. Here $m=2$ and $d\le4$, so the additive degree cost changes only the constant. The same reasoning applies to $\widetilde p_t$. Equation~\eqref{eq:quartic-slack} has zero implementation error. Its $\delta$ changes the requested block, while $t$ changes the shape of the polynomial.

\subsection{Geometry of quadratic transformations}\label{app:geometry}

For Theorem~\ref{thm:geometry} it suffices to solve one problem twice, once for $h=1-f$ and once for $h=1+f$. Equation~\eqref{eq:gaps} makes an exact circuit equivalent to $h\in\mathcal Q$ for both gaps. In this subsection $h$ denotes one such real quadratic, nonnegative on the cube. We refer to the first condition of the theorem as the point condition and to the second as the segment condition.

The necessity argument only uses derivatives. For sufficiency, we first remove all directions along which zeros form line segments. The resulting quadratic has finitely many zeros on a polytope. We construct a representation near each zero and use a local-global theorem to obtain a polynomial identity on the whole space. This last step matters because an identity involving power series near a point does not by itself supply finite-degree polynomials for a circuit.

\subsubsection{Derivatives forced by a certificate}
Suppose that
\[
 h(x)=\sigma_0(x)+\sum_{i=1}^m (1-x_i^2)\sigma_i(x)
\]
with sums of squares $\sigma_i$. Let $z$ be a zero of $h$ in the cube. Nonnegativity of every summand implies $\sigma_0(z)=0$ and $\sigma_i(z)=0$ whenever $|z_i|<1$. In each vanishing sum of squares, all the individual square factors vanish. For a vanishing sum $\sigma=\sum_k p_k^2$, this means
\[
 \nabla\sigma(z)=2\sum_k p_k(z)\nabla p_k(z)=0,\qquad
 \nabla^2\sigma(z)=2\sum_k \nabla p_k(z)\nabla p_k(z)^{\mathsf T}\succeq0.
\]
For a term $(1-x_i^2)\sigma_i$ with $|z_i|<1$, the constant factor $1-z_i^2>0$ multiplies this same Hessian. All other second-derivative contributions vanish because they contain $\sigma_i(z)$ or its gradient. Differentiating now gives $\partial_i h(z)=0$ if $|z_i|<1$. If $|z_i|=1$, the only possible contribution is
\begin{equation}
 \partial_i h(z)=-2z_i\sigma_i(z).
 \label{eq:normal}
\end{equation}
When this derivative vanishes, the weight has a simple zero and the sum of squares has order at least two. Their product has order at least three. When the derivative is nonzero, restrict to variations with that coordinate fixed at $z_i$. Its weighted term then vanishes identically. Thus the quadratic part along the coordinates where $\partial_i h(z)=0$ is a sum of positive semidefinite forms. This proves the first condition.

For the second condition, take a nontrivial segment of zeros and parametrize its line by $z(\tau)=z_0+\tau v$. On the relative interior of the segment each coordinate is either fixed at an endpoint or strictly interior. In the latter case the corresponding derivative vanishes. In the former case Eq.~\eqref{eq:normal} extends as a polynomial identity to the entire affine line. There $z_i$ is fixed at $1$ or $-1$, and $\sigma_i$ remains nonnegative even outside the cube. The function $\partial_i h(z(\tau))$ is affine in $\tau$ because $h$ has degree at most two. Equation~\eqref{eq:normal} fixes its sign for every real $\tau$. An affine function with nonzero slope would change sign somewhere on that full line, so the slope is zero. This proves the segment condition, including the endpoints by continuity. Vargas used a related comparison along a segment of minimizers in a quadratic program on the standard simplex~\cite[proof of Theorem~3.1]{Vargas}.

\subsubsection{Removing directions of zero segments}
Assume both conditions. Let $L$ be the span of all directions of zero segments. For each such direction $v$, the segment condition gives $(\nabla^2 h)v=0$, so the function $x\mapsto v^{\mathsf T}\nabla h(x)$ has vanishing gradient and is therefore constant; since $h$ is constant along the segment, this constant is zero, whence $h(x+\tau v)=h(x)$ for all $\tau\in\R$ and all $x\in\R^m$. By linearity, $h$ is invariant along $L$. Letting $\pi$ be the orthogonal projection onto $L^\perp$, we write
\begin{equation}
 h(x)=\bar h(\pi x),\qquad \mathcal{K}=\pi B .
\end{equation}
If $L^\perp=\{0\}$, then $h$ is a nonnegative constant (a square). Otherwise choose orthonormal coordinates on $L^\perp$. Because $B$ is a full-dimensional compact polytope, so is $\mathcal{K}$. Every zero of $\bar h$ in $\mathcal{K}$ lifts to a zero of $h$ in $B$, and any two distinct zeros lying in the relative interior of the same cube face are connected by a zero segment (since a nonnegative quadratic vanishing at two interior points with zero directional derivative vanishes identically on the connecting segment), so their projections under $\pi$ coincide. Since $B$ has finitely many faces, $\bar h$ has only finitely many zeros in $\mathcal{K}$.

We next lift a certificate on $\mathcal{K}$ back to $B$. Express each facet of $\mathcal{K}$ by an affine inequality $\ell_i(y)\ge 0$ and define the associated quadratic module
\[
 \mathcal M=\Big\{\sigma_0+\sum_i\ell_i\sigma_i:
             \text{each $\sigma_i$ is a sum of squares of real polynomials}\Big\},
\]
which is closed under addition and multiplication by sums of squares. By linear programming duality, every affine function nonnegative on $\mathcal{K}$ is a nonnegative linear combination of $1$ and the facet forms $\ell_i$. Picking $R$ large enough that $R\pm y_j\ge 0$ on $\mathcal{K}$ yields $R\pm y_j\in\mathcal M$, and the identity
\[
 2R(R^2-y_j^2)=(R+y_j)^2(R-y_j)+(R-y_j)^2(R+y_j)
\]
shows after dividing by $2R$ and summing over $j$ that $R_0-\|y\|^2\in\mathcal M$ for $R_0=R^2\dim L^\perp$, verifying that $\mathcal M$ is Archimedean. Moreover, pulling back any facet form $\ell_i\circ\pi$ gives an affine form $\beta+b^{\mathsf T}x\ge 0$ on $B$, which satisfies $\beta\ge\sum_i |b_i|$ and decomposes as $(\beta-\sum_i|b_i|)+\sum_i |b_i|(1+\operatorname{sgn}(b_i)x_i)$. Because $2(1\pm x_i)=(1\pm x_i)^2+1-x_i^2\in\mathcal Q$, every pulled-back inequality belongs to $\mathcal Q$, so establishing $\bar h\in\mathcal M$ implies $h\in\mathcal Q$.

\subsubsection{A representation near each zero}

We apply Scheiderer's local-global principle~\cite[Proposition~3.4]{Sch} in the form of Ref.~\cite[Theorem~1.2]{Le}. If $\bar h$ has no zeros on $\mathcal{K}$, Putinar's theorem~\cite{Putinar} yields $\bar h\in\mathcal M$ immediately. Having established the Archimedean property, nonnegativity, and finiteness of the zero set on $\mathcal{K}$, it remains to verify formal power-series membership at every zero $z\in\mathcal{K}$ and the exterior-zero separation condition.

Take a zero $z\in\mathcal{K}$ and set $g=\nabla\bar h(z)\in L^\perp$, identified with an $m$-vector via $L^\perp\subset\R^m$. By orthogonality of $\pi$, every $x\in B$ with $\pi x=z$ satisfies $\nabla h(x)=g$. If $g=0$, the point condition guarantees $\nabla^2 h\succeq 0$, so its restriction $\nabla^2\bar h$ is positive semidefinite and $\bar h$ is globally a sum of squares, settling the proof immediately. Assume therefore that $g\ne 0$. By first-order optimality, $z$ lies on the minimizing face $F$ of $g^{\mathsf T}y$ over $\mathcal{K}$. Lifting this linear objective to $B$ gives
\begin{equation}
 T=\operatorname{span}(F-F)
   =\pi\operatorname{span}\{e_i:g_i=0\}.
\end{equation}
Expand $\bar h(z+u)=g^{\mathsf T}u+q(u)$ with $q$ homogeneous quadratic. The minimizing face on $B$ fixes the coordinates with $g_i\ne 0$ and leaves the remaining coordinates free, so every $t\in T$ lifts to a vector $v$ supported on $\{i:g_i=0\}$. By $h=\bar h\circ\pi$ and the point condition, $2q(t)=v^{\mathsf T}(\nabla^2 h)v\ge 0$ for all $t\in T$.

In translated coordinates, write the facets containing $F$ as $\ell_i(u)\ge 0$ ($i\in S$) and the remaining facets active at $z$ as $\ell_j(u)\ge 0$ ($j\in J_0$). Then $T=\bigcap_{i\in S}\ker\ell_i$, and $g^{\mathsf T}u=\sum_{i\in S}c_i\ell_i(u)$ with strictly positive coefficients $c_i>0$: subtracting a sufficiently small positive multiple of $\sum_{i\in S}\ell_i$ from $g^{\mathsf T}u$ preserves strict positivity on all vertices of $\mathcal{K}-z$ outside $F-z$ while vanishing on $F-z$, so its nonnegative facet decomposition uses only facets in $S$, and adding back the subtracted multiple renders every $c_i>0$.

Let $u_T$ be the orthogonal projection of $u$ onto $T$, and extend $q|_T$ to a positive semidefinite quadratic form on $L^\perp$ by
\[
 Q(u)=q(u_T)+\|u-u_T\|^2 .
\]
Because $q-Q$ vanishes on $T$, every term of $q-Q$ in adapted coordinates contains a normal linear factor spanned by $\{\ell_i : i\in S\}$, giving
\begin{equation}
 \bar h(z+u)=Q(u)+\sum_{i\in S}\ell_i(u)(c_i+b_i^{\mathsf T}u).
 \label{eq:local}
\end{equation}
Here $Q$ is a sum of squares, and since $c_i>0$, the binomial series $\sqrt{c_i}\,(1+b_i^{\mathsf T}u/c_i)^{1/2}$ provides a real formal square root of $c_i+b_i^{\mathsf T}u$. Equation~\eqref{eq:local} thus proves membership in the quadratic module over $\R[[u]]$ generated by the translated facet forms.

\subsubsection{Controlling nearby zeros outside the polytope}

It remains to verify condition $(4')$ of Ref.~\cite[Theorem~1.2]{Le}, which controls zeros of $\bar h$ in the ambient space outside $\mathcal{K}$: at each zero $z\in\mathcal{K}$, we construct $a\in\mathcal M$ and a neighborhood $U$ of $z$ such that
\[
 \{y\in U:\ \bar h(y)=0,\ a(y)\ge0\}\subseteq \mathcal{K} .
\]
In fact, we build $a\in\mathcal M$ so that it is strictly negative on every nearby zero $y\ne z$. Truncating the binomial series of each square root in Eq.~\eqref{eq:local} at degree three, set $t_i=b_i^{\mathsf T}u/c_i$ and define
\[
 p_i(u)=\sqrt{c_i}\,(1+t_i/2-t_i^2/8+t_i^3/16),\qquad
 a_0(z+u)=\sum_{i\in S}\ell_i(u)p_i(u)^2 .
\]
Each $p_i(u)^2$ matches $c_i+b_i^{\mathsf T}u$ through degree three, and multiplying by the linear form $\ell_i(u)$ raises the remainder to fifth order, yielding $a_0\in\mathcal M$ and
\[
 a_0(z+u)=\bar h(z+u)-Q(u)+\mathcal{O}(\|u\|^5).
\]
If $Q$ is positive definite, $a_0$ already satisfies the required strict negativity at all nearby zeros $y\ne z$.

When $W=\ker Q\subseteq T$ is nontrivial, no nonzero $v\in W$ can obey $\ell_j(v)\ge 0$ for all $j\in J_0$: since $\ell_i(v)=0$ for all $i\in S$ and all inactive facets have positive slack at $z$, such a $v$ would yield $z+tv\in\mathcal{K}$ with $\bar h(z+tv)=0$ for small $t>0$ by Eq.~\eqref{eq:local}, contradicting finiteness of the zero set on $\mathcal{K}$.

The cone generated by the restrictions $\ell_j|_W$, $j\in J_0$, is closed because it is finitely generated. It must equal $W^*$, since separation from a point outside this cone would give just such a nonzero $v$. Express each $-\ell_j|_W$ as a nonnegative combination of the restrictions. Adding the relations gives weights $\lambda_j>0$ for which
\[
 \sum_{j\in J_0}\lambda_j\ell_j(v)=0\quad(v\in W).
\]
These restrictions span $W^*$. Consequently, for constants $c,C>0$ and all $u\in L^\perp$,
\begin{equation}
 \left|\sum_{j\in J_0}\lambda_j\ell_j(u)\right|\le C\sqrt{Q(u)},
 \qquad
 Q(u)+\sum_{j\in J_0}\lambda_j\ell_j(u)^2\ge c\|u\|^2 .
 \label{eq:geom-coercive}
\end{equation}
The first bound follows by restriction to $W^\perp$ within $L^\perp$, where $Q$ is positive definite. In the second bound the two nonnegative forms have only the origin as a common zero.

For a fixed $\eta>0$, put
\begin{equation}
 a(z+u)=a_0(z+u)+\eta\|u\|^2
       \sum_{j\in J_0}\lambda_j\ell_j(u)(1-\ell_j(u))^2 .
\end{equation}
Each added term is a facet function times a sum of squares, so $a\in\mathcal M$. The factor $(1-\ell_j)^2$ is chosen because $\ell_j(1-\ell_j)^2=\ell_j-2\ell_j^2+\ell_j^3$. The linear contributions cancel on $W$, the negative quadratic contributions control the remaining directions in $W$, and the cubic contributions acquire total degree five after multiplication by $\|u\|^2$. On $\bar h(z+u)=0$, write $r=\|u\|$. Expanding the correction and applying the first inequality of Eq.~\eqref{eq:geom-coercive} gives
\begin{align*}
 a(z+u)
 &\le -Q(u)+C\eta r^2\sqrt{Q(u)}
             -2\eta r^2\sum_{j\in J_0}\lambda_j\ell_j(u)^2+\mathcal{O}_\eta(r^5)\\
 &\le -\tfrac12 Q(u)+\tfrac12 C^2\eta^2r^4
             -2\eta r^2\sum_{j\in J_0}\lambda_j\ell_j(u)^2+\mathcal{O}_\eta(r^5).
\end{align*}
The second line uses $2C\eta r^2\sqrt{Q(u)}\le Q(u)+C^2\eta^2r^4$. For $2\eta r^2\le1/2$ we have $-Q(u)/2\le-2\eta r^2Q(u)$. Using the second inequality of Eq.~\eqref{eq:geom-coercive} therefore bounds the last line by
\[
 a(z+u)\le \bigl(C^2\eta^2/2-2c\eta\bigr)r^4+\mathcal{O}_\eta(r^5).
\]
Choose $0<\eta<4c/C^2$ and then take $r>0$ sufficiently small. This proves strict negativity and the extra local hypothesis. The local-global principle yields $\bar h\in\mathcal M$. If there are no zeros, strict positivity suffices \cite{Putinar}. Pullback gives $h\in\mathcal Q$ in either case. Applying this argument to both gaps and using Theorem~\ref{thm:main} completes the proof of Theorem~\ref{thm:geometry}.

\subsubsection{Examples and a finite test on the cube}
For a convex $f$, the Hessian of $1+f$ is positive semidefinite. At a zero of $1-f$, the polynomial $f$ attains its maximum on $B$. If $\partial_i f$ vanishes there, taking a feasible step in coordinate $i$ shows that $\partial_i^2 f\le0$. Convexity forces equality. Positive semidefiniteness of $\nabla^2 f$ then makes the entire $i$th row vanish, proving the first condition for $1-f$. On any segment of direction $v$ along which $f$ is constant, $v^{\mathsf T}(\nabla^2 f)v=0$. Hence $(\nabla^2 f)v=0$ and the gradient is constant there. Replacing $f$ by $-f$ proves the concave case.

To distinguish the two conditions, consider the polynomials
\begin{equation}
 u=1-\frac{(1-x)(1-y)}4,\qquad v=1-\frac{(1-x)(2+y)}6 .
 \label{eq:uv}
\end{equation}
Both have range $[0,1]$ on the square. For $1-u$, both first derivatives vanish at $(1,1)$ and the Hessian has eigenvalues $\pm1/4$. For $1-v$, only the derivative in $y$ vanishes on the zero edge $x=1$. The corresponding second derivative vanishes, so the point condition holds. The inward derivative $(2+y)/6$ varies along that edge, violating the segment condition. Thus neither polynomial admits an exact circuit. The third polynomial $1-(x-y)^2/4$ is concave and passes both tests. Figure~\ref{fig:geometry} shows the three zero sets.

For a finite procedure, assign each coordinate one of the three possibilities $x_i=-1$, $x_i=1$, or $-1<x_i<1$. The resulting $3^m$ sets are precisely the relative interiors of the cube faces, including the whole cube as a face. On each one, zeros have zero gradient in the free coordinates. Solve these linear equations. The restricted quadratic is constant on the affine solution set, since its directional derivative vanishes along every line joining two solutions. Testing that constant and intersection with the open face therefore identifies its zeros. Since every partial derivative is affine, one can split the solution set by requiring each derivative to be negative, zero, or positive. To test the strict inequalities by linear programming, impose a shared slack variable and test whether its maximum, capped at one, is positive. We test the corresponding principal submatrices for positive semidefiniteness. For each nonempty zero set in the relative interior of a face, we also check that the full Hessian annihilates its direction space, since every zero segment has its relative interior in one such face. Together, these checks yield a finite decision algorithm over the $3^m$ faces of the hypercube.

\subsection{Exact normalization on a rectangle}\label{app:rectangle}

The four-corner criterion of Proposition~\ref{prop:rectangle} exploits the rigidity of holomorphic Taylor expansions: the leading nonzero term of $1-|P(z)/M|^2$ at a boundary maximum can remain nonnegative only over tightly constrained angular sectors. We compare these sector widths against the interior angles of the rectangle $\mathcal{R}$ and test the resulting local expansions against Eq.~\eqref{eq:certificate}.

Write $z=z_c+sx+\ii ty$ with $s,t>0$ and $(x,y)\in[-1,1]^2$. Set
\[
 f(x,y)=\frac{P(z)}{M},\qquad h(x,y)=1-|f(x,y)|^2,\qquad M=\max_{z\in\mathcal{R}}|P(z)|.
\]
The two input blocks give separate access to the coordinates $x$ and $y$ on each joint eigenvector. By Theorem~\ref{thm:main}, exact implementation of $f$ is equivalent to a polynomial identity
\[
 h=\sigma_0+(1-x^2)\sigma_1+(1-y^2)\sigma_2
\]
with each $\sigma_j$ a sum of squares of real polynomials (splitting each complex squared modulus into two real squares gives the same condition). We denote the set of such expressions by $\mathcal Q$.

\subsubsection{The first nonzero term at a maximum}
Since $P$ is nonconstant, the maximum modulus principle places every zero of $h$ on the boundary of the square. On each edge, $|P(z)|^2$ is a real polynomial of degree $2\deg P$ in the edge coordinate with positive leading coefficient, so $h$ has only finitely many zeros on the square.

At any such boundary maximum $z_0\in\partial\mathcal{R}$, expand
$P(z_0+w)=P(z_0)+a w^k+\mathcal{O}(|w|^{k+1})$ with $a\ne0$ and $k\ge1$.
In the complex plane, the lowest nonzero term of $h$ is
\[
 -\frac{2}{M^2}\operatorname{Re}\!\left(\overline{P(z_0)}\,a w^k\right),
\]
because the squared order-$k$ term has order $2k>k$. Since $|P(z_0)|=M>0$, this leading term is nonzero; in polar coordinates $w=r\ee^{\ii\theta}$, it is a positive constant times $r^k\cos(k\theta+\phi)$ for a fixed phase $\phi$. Consecutive zeros of this cosine are separated by $\pi/k$, so any connected angular sector of one sign has width at most $\pi/k$. Because the leading term must remain nonnegative along every inward direction into $\mathcal{R}$, which spans an angle $\pi$ at an open-edge point and $\pi/2$ at a corner, we necessarily have $k=1$ on every open edge and $k\le 2$ at every corner.

If $P'(z_0)=0$, the point $z_0$ must therefore be a corner with $k=2$. Because the full right angle $\pi/2$ exhausts the positive sector of $\cos(2\theta+\phi)$, the quadratic term vanishes along both incident edges. Writing $(x_0,y_0)$ for the corner in $[-1,1]^2$ and $u=1-x_0x$, $v=1-y_0y$ for the inward distances from the two edges, the unique nonnegativity-preserving quadratic form is a positive multiple of $uv$:
\begin{equation}
 h(u,v)=\lambda uv+\mathcal{O}\big((u+v)^3\big),\qquad \lambda>0,\quad u,v\ge0 .
 \label{eq:rect-mixed}
\end{equation}
Here and below we express functions in local coordinates when their arguments are $u,v$.

Suppose $h\in\mathcal Q$. In corner coordinates the weights are $u(2-u)$ and $v(2-v)$. Vanishing of the constant term forces every square in $\sigma_0$ to vanish at $(0,0)$, and vanishing of the linear terms then forces $\sigma_1(0,0)=\sigma_2(0,0)=0$. Both weighted terms therefore begin at degree at least three, leaving the quadratic part $\lambda uv$ to be a sum of squares of real linear forms. Every such sum is nonnegative on all of $\R^2$, contradicting $\lambda uv<0$ at $(u,v)=(1,-1)$. Because a polynomial identity on $[-1,1]^2$ extends to all of $\R^2$, this proves necessity.

\subsubsection{From a nonzero derivative to a certificate}
Suppose $P'(z_0)\ne 0$ at every corner $z_0$ where $|P(z_0)|=M$. Then $k=1$ at every zero of $h$. At an open-edge zero the tangential derivative vanishes, so the inward derivative is strictly positive; at a corner both inward derivatives are nonnegative and at least one is strictly positive.

Choose an inward coordinate $u$ with positive derivative and let $v$ measure displacement along the corresponding edge from the zero (choosing $v\ge 0$ into the edge at a corner). Dividing $h(u,v)-h(0,v)$ by $u$ and factoring the leading power of $v$ on the edge yields
\[
 h(u,v)=u B(u,v)+v^\ell D(v),\qquad B(0,0)>0,\quad D(0)>0 ,
\]
where $B(0,0)$ is the inward derivative along $u$ and $\ell$ is finite because the edge contains only finitely many zeros. Inside an edge, nonnegativity on both sides forces $\ell$ to be even; at a corner, $\ell$ may be odd. Since $2(1\pm x)=(1\pm x)^2+1-x^2\in\mathcal Q$ (and likewise in $y$), the distance $u$ belongs to $\mathcal Q$, and at a corner so does $v$. Hence $v^\ell$ is either a square or an edge distance times a square. For any formal power series $R$ with constant term $R_0>0$, the binomial series $\sqrt{R_0}\sum_{n\ge0}\binom{1/2}{n}(R/R_0-1)^n$ defines a real formal square root because $R/R_0-1$ has zero constant term. Applying this separately to $B$ and $D$ establishes membership of $h$ in the quadratic module over formal power series at every zero.

Scheiderer's local-global principle~\cite[Proposition~3.4]{Sch}, in the form of Ref.~\cite[Theorem~1.2, condition~(4)]{Le}, now applies: $\mathcal Q$ is Archimedean ($2-x^2-y^2\in\mathcal Q$), $h$ is nonnegative on $[-1,1]^2$ with finitely many zeros there and local power-series certificates at each zero, and the global real zero set of the nonzero bivariate polynomial $h$ has dimension at most one. We conclude that $h\in\mathcal Q$, proving finite-query exact implementability for every fixed $P$ obeying Eq.~\eqref{eq:corner}.

\subsubsection{Query cost near a stationary corner}
Assume Eq.~\eqref{eq:rect-mixed} holds and put $\rho=\epsilon+\delta>0$. For the upper bound, writing
\[
 1-\left|\frac{f}{1+\rho}\right|^2
 =\frac{h+2\rho+\rho^2}{(1+\rho)^2}
\]
adds the positive constant $2\rho+\rho^2$ to the nonnegative polynomial $h$. Theorem~2.10 of Ref.~\cite{OptSOS} therefore yields a certificate of order $\mathcal{O}_{P,\mathcal{R}}(\rho^{-1/4})$ (absorbing the positive denominator into the square factors), and Theorem~\ref{thm:main} implements $f/(1+\rho)$ exactly at this query order, within error $\epsilon$ of $f/(1+\delta)$.

For the lower bound, a $q$-query circuit at the stated accuracy yields by Theorem~\ref{thm:main} a polynomial $g$ with $\|g-f\|_\infty\le\rho$ and an order-$q$ certificate. For sufficiently small $\rho$ we have $q\ge 1$ because $f$ is nonconstant. In corner coordinates write
\[
 1-|g|^2=\|V\|^2,\qquad
 V(u,v)=\col\big(b_0,\sqrt{u(2-u)}\,b_1,\sqrt{v(2-v)}\,b_2\big),
\]
with $\deg b_0\le q$ and $\deg b_1,\deg b_2\le q-1$. Both $f$ and $g$ are bounded by one, so $|\|V\|^2-h|=\big||f|^2-|g|^2\big|\le 2\rho$. Along either edge $h=\mathcal{O}(r^3)$ at distance $r$ from the corner, while $h(r,r)=\lambda r^2+\mathcal{O}(r^3)$. Taking square roots and applying the reverse triangle inequality gives
\begin{align*}
 D(r)&=V(r,r)-V(r,0)-V(0,r)+V(0,0),\\
 \big|\|D(r)\|-\sqrt{\lambda}\,r\big|
 &\le C\big(r^{3/2}+\sqrt{\rho}\big)
\end{align*}
for all sufficiently small $r>0$, with $C$ independent of $q$ and $\rho$. Specifically, $\|V(r,0)\|$ and $\|V(0,r)\|$ are each at most $\sqrt{2\rho}+\mathcal{O}(r^{3/2})$, $\|V(0,0)\|\le\sqrt{2\rho}$, and $|\|V(r,r)\|-\sqrt{\lambda}\,r|\le\sqrt{2\rho+\mathcal{O}(r^3)}$.

In the first group of $D$, only monomials containing both $u$ and $v$ survive, so each entry is divisible by $r^2$; each of the remaining groups is $r\sqrt{r(2-r)}$ times a polynomial column. Consequently
\[
 R(r)=\frac{\|D(r)\|^2}{\lambda r^2}
\]
extends to a real polynomial of degree at most $2q-2$ with $R(0)=0$. On $[a,r_0]$ with $a=L\sqrt{\rho}$, choosing fixed small $r_0>0$ and large $L$ ensures $|\sqrt{R}-1|\le 1/4$ and hence $|1-R|\le 9/16$. For sufficiently small $\rho$ we have $a<r_0/2$, and applying Chebyshev extrapolation [Eq.~\eqref{eq:syn-extrap}] to $1-R$ on $[a,r_0]$ gives
\[
 1\le\frac9{16}T_{2q-2}\!\left(\frac{r_0+a}{r_0-a}\right)
 \le\frac9{16}\cosh\!\left(2q\sqrt{8a/r_0}\right),
\]
using $\operatorname{arcosh}(1+b)\le\sqrt{2b}$ for $b\ge 0$. Thus $q=\Omega_{P,\mathcal{R}}(\rho^{-1/4})$, proving Proposition~\ref{prop:rectangle}.

A cubic already exhibits this obstruction. Take $\mathcal{R}=[0,1]+\ii[0,1]$ and
\begin{equation}
 P(z)=1-\frac{(1+\ii)z^3-3\ii z^2}{50}.
 \label{eq:rect-cubic}
\end{equation}
For $z=u+\ii v$ write $W=(1+\ii)z^3-3\ii z^2$. On this square,
\begin{align*}
 \operatorname{Re} W&=u^3+v^3+3uv(2-u-v)\ge u^3+v^3,\\
 |W|^2&\le25|z|^4\le50(u^3+v^3).
\end{align*}
The second line follows from $|z|\le\sqrt2$ and $(u^2+v^2)^2\le2(u^4+v^4)$. Hence $|P|^2\le1-(u^3+v^3)/50$. Only $z=0$ attains $M=1$, and $P'(0)=0$.
Degree three is minimal for this obstruction. A linear polynomial has nonzero derivative. A quadratic at a stationary corner has the form $P(z_0+w)=P(z_0)+aw^2$ with $a\ne0$. At a maximum the quadratic term of the gap would vanish along each incident edge, leaving $-|a|^2|w|^4/M^2<0$ there for $w\ne0$.

\subsection{Exact normalization and the input assumptions}\label{app:packed}

\subsubsection{Separate coordinates and a single input block}

The same matrix polynomial can have two different optimal exact normalizations when the input operations differ. In Eq.~\eqref{eq:transport} we have
\[
 A=\frac{I}{2}-\frac{H_1+\ii H_2}{2\sqrt2},
 \qquad P(A)=(I-2A)^d .
\]
The eigenvalues of $A$ lie in a square of center $1/2$ and half-width $1/(2\sqrt2)$ in each direction. Its vertices attain $|1-2z|=1$. With separate inputs the first row in Eq.~\eqref{eq:small-column} equals $I-2A$. Using fresh ancillas for each copy, the product rule for block encodings~\cite{GSLW} gives $P(A)$ with $3d$ indexed queries. This reaches the norm bound. Moreover, the factor $I-2A=(H_1+\ii H_2)/\sqrt2$ already has unit normalization, so repeated multiplication causes no additional attenuation.

Now suppose the only input is a unitary with selected block $A$, together with controlled and inverse calls. The same family contains every scalar $x$ in the real interval $[1/2-1/(2\sqrt2),1/2+1/(2\sqrt2)]$. Put $x=\cos\theta$ and choose a legal completion
\[
 U(\theta)=\begin{pmatrix}\cos\theta&-\sin\theta\\ \sin\theta&\cos\theta\end{pmatrix}.
\]
For real $\theta$, every entry of $U(\theta)$ and its inverse is a linear combination of $\ee^{\ii\theta}$ and $\ee^{-\ii\theta}$. A skip contributes a constant. Multiplying by the fixed intervening gates increases no frequency. Induction therefore shows that a circuit with $q$ calls has entries that are trigonometric polynomials of degree at most $q$. The selected entry must equal $(1-2\cos\theta)^d/C$ on a nonempty interval. Multiplying the difference by $\ee^{\ii\max\{d,q\}\theta}$ gives an ordinary polynomial in $\ee^{\ii\theta}$ with infinitely many roots. All of its coefficients vanish, extending the equality to every real angle. At $\theta=\pi$ the supplied block equals $-1$, outside the original square. The full circuit at this angle is nevertheless unitary. Its selected entry has modulus at most one, so $3^d/C\le1$. This argument uses the promise only on the original interval. A direct LCU of $I$ and $-2A$ gives $(I-2A)/3$ in one query. Multiplying $d$ copies attains $C=3^d$. The continuation argument requires exact equality and yields no such bound at positive error.

\subsubsection{A bound on the commutators}\label{app:near-commute}

Consider the ordered product in Eq.~\eqref{eq:intro-product} on Hermitian contractions satisfying $\|[H_i,H_j]\|\le\eta$ for all pairs, where $0\le\eta\le2$. For two such contractions $A,B$,
\[
 \|A+\ii B\|^2=\|A^2+B^2+\ii[A,B]\|\le2+\eta .
\]
Submultiplicativity gives $C_\star\le(2+\eta)^{k/2}$. To see that the bound is sharp, use $k$ qubits. On qubit $\ell$ take
\[
 H_{2\ell-1}=X_\ell,\qquad
 H_{2\ell}=\cos\phi\, X_\ell+\sin\phi\, Y_\ell .
\]
Inputs on distinct qubits commute. Within each pair the commutator is $2\ii\sin\phi\, Z_\ell$, and the squared singular values of the factor are the eigenvalues of $2I-2\sin\phi\, Z_\ell$. Choosing $\sin\phi=\eta/2$ attains $\sqrt{2+\eta}$ in each factor. The product is a tensor product, so its norm is $(2+\eta)^{k/2}$.

Now fix $\eta>0$ and suppose a finite circuit achieves an exact block with normalization $C$ for the entire class and all unitary completions. Both matrices in each pair above are themselves unitary. We may use $U_j=I\otimes H_j$, with the identity on the input ancillas. Each oracle entry is a trigonometric polynomial in $\phi$. The same holds after any finite sequence of indexed queries, inverse queries, and gates independent of $\phi$.

The inputs satisfy the promise throughout an open interval around $\phi=0$, since $2|\sin\phi|<\eta$ there. On qubit $\ell$ the upper-right entry of $H_{2\ell}$ is $\ee^{-\ii\phi}$. Hence throughout this interval the matrix element of the selected block from $\ket{1}^{\otimes k}$ to $\ket{0}^{\otimes k}$ must equal
\[
 \frac{(1+\ii \ee^{-\ii\phi})^k}{C}.
\]
The trigonometric polynomial identity used above extends this equality to every real $\phi$. At $\phi=\pi/2$ the circuit is still unitary, forcing $2^k/C\le1$. Direct LCU attains $2^k$. Thus for fixed $0<\eta<2$ the least exact normalization exceeds $C_\star$ by a factor of $(4/(2+\eta))^{k/2}$. At $\eta=0$ the interval disappears, and the three-query construction for each pair attains $C_\star$. The continuation argument also requires zero block error.

\subsection{Query complexity at certificate order three}\label{app:cubic}

The quartic family in Theorem~\ref{thm:quartic} requires certificates of increasing order in two variables. In Eq.~\eqref{eq:hard-family} the order grows with the number of variables even for $d=3$. Here we keep the order fixed and show that the circuit can still require more and more queries.

\begin{theorem}[A growing cost at order three]\label{thm:cubic}
For every odd prime $n$ there is an explicit real cubic $F_n$ on $m=3n$ variables with $\|F_n\|_{\infty,B}=1$ and $D_0(F_n)=3$ such that
\begin{equation}
 Q_\epsilon(F_n)+1\ \ge\
 c\left(\frac{n^{1/4}}{1+\sqrt n\,\epsilon}\right)^{1/3}
\end{equation}
for an absolute $c>0$. In particular $Q_\epsilon(F_n)=\Omega(m^{1/12})$ for $\epsilon\le n^{-1/2}$.
\end{theorem}

We will write an explicit order-three certificate and then prove that the circuits themselves must grow. The key is to use a weighted sum of the coefficients of the monomials $x_i y_j z_k$. For our target the sum is of order $n^{1/4}$. In any circuit there are only $\binom q3$ ways to choose the three queries supplying those variables. We show that each choice contributes at most one to the sum, even though many coefficients enter it. Finally we bound the change in this sum when a circuit has a small uniform error. The test uses auxiliary commuting contractions of the type introduced by Varopoulos~\cite{BP,BEG,CB}. The query lower bound itself uses only scalar Hermitian inputs.

\subsubsection{A cubic with an order-three certificate}
Let $n$ be an odd prime. Split the $m=3n$ real variables into three
vectors $x,y,z$ indexed by $\mathbb F_n$. All arithmetic on indices
is modulo $n$. Let $\omega=\ee^{2\pi\ii/n}$. Use the real columns $X,L$ and their scalar product $f$ defined by
\begin{equation}
 X_i=\frac{x_i}{\sqrt n},\qquad
 L_i=\frac{\operatorname{Re}\sum_j\omega^{ij^2}y_j z_{i+j}}{n\sqrt{1+\sqrt n}},
 \qquad f=X^{\mathsf T}L .
\end{equation}
For $u=x,y,z$ let $A_u=\|u\|_2^2/n$. Our polynomial is
\begin{equation}
 F_n=1-\frac{T-f}{8},\qquad T=A_x+A_y+A_z .
 \label{eq:cubic-family}
\end{equation}
We first prove that $(A_y+A_z)/2-\|L\|_2^2$ has an order-two certificate. This will control the cubic term $f$ without increasing the order beyond three.

The denominator in $L_i$ reflects cancellation between distinct terms of the sum over $j$. Bounding their moduli separately would lose that cancellation. To retain it when squaring the modulus, group the cross terms by the difference $h$ of the two indices. For each $h\in\mathbb F_n$ define $Y_h(j)=y_j y_{j+h}$ and $Z_h(k)=z_k z_{k+h}$. In the squared modulus of $\sum_j\omega^{ij^2}y_jz_{i+j}$, write $j+h$ for the summation index in the conjugate and substitute $k=i+j$. The terms with $h=0$ sum to $\|y\|_2^2\|z\|_2^2$. For $h\ne0$ put $M_h(j,k)=\omega^{(k-j)(j^2-(j+h)^2)}$. Taking real parts gives
\begin{equation}
 \sum_i\left|\sum_j\omega^{ij^2}y_jz_{i+j}\right|^2
 =\|y\|_2^2\|z\|_2^2+
       \sum_{h\ne0}\operatorname{Re}\big(Y_h^{\mathsf T}M_h Z_h\big).
 \label{eq:cubic-slices}
\end{equation}
For $h\ne0$, row $j$ of $M_h$ is the Fourier character of frequency $-2hj-h^2$ multiplied by a phase. Since $n$ is an odd prime, these frequencies are distinct as $j$ varies. The inner product between rows $j$ and $j'$ is a phase times $\sum_k\omega^{2h(j-j')k}$. It vanishes when $j\ne j'$ because the ratio in this geometric sum is a nontrivial $n$th root of unity. Each row has squared norm $n$, so $M_h M_h^\dagger=nI$ and likewise $M_h^\dagger M_h=nI$. The next identity expresses each difference as a sum of squares of real quadratic polynomials upon separating the real and imaginary parts.
\[
 \frac{\sqrt n}{2}\bigl(\|Y_h\|_2^2+\|Z_h\|_2^2\bigr)-\operatorname{Re}(Y_h^{\mathsf T}M_h Z_h)
 =\frac{\sqrt n}{2}\left\|Y_h-\frac{M_h Z_h}{\sqrt n}\right\|_2^2 .
\]
Keep the $h=0$ term in Eq.~\eqref{eq:cubic-slices} unchanged. Sum the displayed differences over $h\ne0$ and add $\sqrt n(\|Y_0\|_2^2+\|Z_0\|_2^2)/2$. Since $\sum_h\|Y_h\|_2^2=\|y\|_2^4$ and $\sum_h\|Z_h\|_2^2=\|z\|_2^4$, the resulting sum of squares is
\[
 \|y\|_2^2\|z\|_2^2+\tfrac{\sqrt n}{2}(\|y\|_2^4+\|z\|_2^4)
 -\sum_i\left|\sum_j\omega^{ij^2}y_jz_{i+j}\right|^2 .
\]
Now add the squares of the imaginary parts of the inner sums, and divide by $n^2(1+\sqrt n)$. This proves that
\[
 \frac{A_y A_z+\sqrt n(A_y^2+A_z^2)/2}{1+\sqrt n}-\|L\|_2^2
\]
is a sum of squares of degree at most four. Adding $(A_y-A_z)^2/[2(1+\sqrt n)]$ replaces the fraction by $(A_y^2+A_z^2)/2$. For the last step use
\[
 A_y(1-A_y)=\frac{1}{n^2}\sum_{j,k}y_j^2(1-y_k^2)\in\mathcal Q_2 ,
\]
and the same identity for $z$. Adding half the sum of these two certificates gives
\begin{equation}
 \frac{A_y+A_z}{2}-\|L\|_2^2\in\mathcal Q_2 .
 \label{eq:cubic-column-bound}
\end{equation}

Both $A_y+A_z$ and $2-A_y-A_z$ belong to $\mathcal Q_1$. Adding half of either to Eq.~\eqref{eq:cubic-column-bound} gives, respectively, $A_y+A_z-\|L\|_2^2\in\mathcal Q_2$ and $1-\|L\|_2^2\in\mathcal Q_2$. Complete the square in $f$ and use Lagrange's identity to obtain
\begin{align}
 T-2f &= \|X-L\|_2^2+A_y+A_z-\|L\|_2^2\in\mathcal Q_2,\nonumber\\
 A_x-f^2 &= A_x(1-\|L\|_2^2)+\sum_{i<j}(X_iL_j-X_jL_i)^2\in\mathcal Q_3 .
\end{align}
Here $i<j$ refers to any fixed ordering of $\mathbb F_n$. In the second line $A_x$ is a sum of squares of linear forms, so the multiplication raises the order by at most one. Adding $A_y+A_z$ gives $T-f^2\in\mathcal Q_3$. It remains to include both the linear term in $f$ and its square in $1-F_n^2$. The coefficient $1/8$ in Eq.~\eqref{eq:cubic-family} lets us write the remainder using factors already controlled above. Since $T$ is a sum of squares and $3-T$ is a sum of weighted generators, we have
\begin{equation}
 8T-(T-f)^2=2T(3-T)+2(T-f^2)+(T+f)^2\in\mathcal Q_3 .
\end{equation}
Finally, expansion of Eq.~\eqref{eq:cubic-family} yields
\begin{equation}
 1-F_n^2=\frac{T-2f}{8}+\frac{8T-(T-f)^2}{64}\in\mathcal Q_3 .
 \label{eq:cubic-cert}
\end{equation}
In these identities, each multiplier of an element of the quadratic module is a sum of squares. Equation~\eqref{eq:cubic-cert} gives
$|F_n|\le1$ on the cube, and $F_n(0)=1$. For instance the coefficient of $x_0y_0z_0$ is $1/(8n^{3/2}\sqrt{1+\sqrt n})>0$, so the total degree is three.
Thus $\|F_n\|_{\infty,B}=1$ and $D_0(F_n)=3$.

\subsubsection{A coefficient bound for every query circuit}
For a polynomial $p$ write $c_{ijk}(p)$ for the coefficient of the
monomial $x_i y_j z_k$, and define
\begin{equation}
 \mathcal L(p)=\sum_{i,j}\omega^{-ij^2}c_{ij,i+j}(p).
 \label{eq:cubic-test}
\end{equation}
The coefficient of $x_i y_j z_{i+j}$ in $F_n$ is $\operatorname{Re}(\omega^{ij^2})/[8n^{3/2}\sqrt{1+\sqrt n}]$. Multiplying by $\omega^{-ij^2}$ uses the identity $2\omega^{-ij^2}\operatorname{Re}(\omega^{ij^2})=1+\omega^{-2ij^2}$. For fixed $j$, the sum of $\omega^{-2ij^2}$ over $i$ is $n$ if $j=0$ and zero otherwise. Hence
\begin{equation}
 \mathcal L(F_n)=\frac{n^2+n}{16n^{3/2}\sqrt{1+\sqrt n}}
        \ge\frac{n^{1/4}}{16\sqrt2}.
 \label{eq:cubic-target}
\end{equation}

We now need a bound on $\mathcal L$ that applies to any circuit, without paying separately for every pair $(i,j)$. The following construction stores the weight of a triple as a matrix element of a product of three contractions. Multiplication by each contraction moves the state forward by one of four levels. The first step records a label, the second uses the tensor of weights, and the third reads the resulting entry.

Let $a,b,c$ denote labels in the union
of the three variable groups. Define the symmetric tensor $S$ by
assigning the value $\omega^{-ij^2}$ to $(x_i,y_j,z_{i+j})$ and
every permutation of this triple, and zero to all other entries.
Each matrix $S_a=(S_{abc})_{b,c}$ is zero on the group containing
$a$ and exchanges the two other groups by permutations with phases.
Indeed, fixing any two labels from distinct groups determines the
third one. Hence $\|S_a\|=1$. On
$\C\oplus\C^{3n}\oplus\C^{3n}\oplus\C$ define
\begin{equation}
 R_a(u,v,w,t)=(0,u\mathbf e_a,S_av,\mathbf e_a^{\mathsf T}w),
 \label{eq:cubic-shifts}
\end{equation}
where $\mathbf e_a$ is a standard basis vector. Each input summand maps contractively into a different summand, so $\|R_a\|\le1$. Furthermore,
\[
 R_aR_b(u,v,w,t)=(0,0,uS_a\mathbf e_b,\mathbf e_a^{\mathsf T}S_bv).
\]
Symmetry of the tensor gives $S_a\mathbf e_b=S_b\mathbf e_a$ and $\mathbf e_a^{\mathsf T}S_b=\mathbf e_b^{\mathsf T}S_a$. Thus the $R_a$ commute, and the entry of $R_aR_bR_c$ from the first to the last summand is $\mathbf e_a^{\mathsf T}S_b\mathbf e_c=S_{abc}$. These auxiliary contractions are used solely to evaluate polynomial coefficients. The actual oracle inputs below are scalar blocks, so they satisfy the required commutation and Hermiticity assumptions.

The same algebraic test bounds circuits built from unitary queries. Choose system dimension one and two input ancilla levels, as permitted by the uniform model.
For each scalar coordinate $u_a$ and sign $\sigma_a\in\{-1,1\}$ use the unitary completion
\begin{equation}
 U_a(u_a)=
 \begin{pmatrix}
 u_a&\sigma_a\sqrt{1-u_a^2}\\
 \sigma_a\sqrt{1-u_a^2}&-u_a
 \end{pmatrix}.
 \label{eq:cubic-input}
\end{equation}
Average the selected amplitude of a $q$-query circuit over independent
uniform signs. In each term from expanding the query product, a factor of $\sqrt{1-u_a^2}$ carries one sign $\sigma_a$. The same sign is used every time a given input is queried. Its expectation in the product is zero for an odd number of appearances and one for an even number. Thus averaging removes every term with an odd exponent at any input. Replacing $(\sqrt{1-u_a^2})^{2r}$ by $(1-u_a^2)^r$ contributes degree at most $2r$ for the $2r$ query factors consumed. All other factors are constant or linear. The result is a polynomial $g$ of total degree at most $q$. If the circuit
has worst-case error at most $\epsilon$, then
$\|g-F_n\|_{\infty,B}\le\epsilon$.

Fix the signs temporarily and expand the queries at the origin.
The constant part of each query is unitary. Its first-order part
on label $a$ is $u_a\diag(1,-1)$ and vanishes on the skip label.
Every higher Taylor term comes from $\sqrt{1-u_a^2}=1-u_a^2/2+\mathcal{O}(u_a^4)$ and contains an even power of a single variable. Such terms
cannot contribute to $x_i y_j z_k$. These statements apply to
both directions because Eq.~\eqref{eq:cubic-input} is Hermitian.
Thus each contribution to Eq.~\eqref{eq:cubic-test} takes a
first-order term at exactly three different query positions and
the constant term at all others.

For a fixed choice of the three positions, adjoin one copy of the
space in Eq.~\eqref{eq:cubic-shifts}. Replace $u_a$ in each
first-order term by $R_a$ on this same copy. All known gates and
all constant parts act trivially on the added space. Each replaced
query is a contraction because it is a direct sum of contractions
over the query labels. Taking the entry from the first to the last
summand evaluates precisely the contribution of the chosen positions
to $\mathcal L$. Reordered triples receive the same weight, and
triples outside the support of $S$ vanish. In particular there is no extra factor of $3!$. The coefficient $c_{ijk}$ already sums all chronological orderings of the three distinct variables, and the functional gives each ordering the same weight. The modulus of this
entry, including the input and output compression of the original
circuit, is at most one. Summing over positions and averaging the
signs gives
\begin{equation}
 |\mathcal L(g)|\le\binom q3 .
 \label{eq:cubic-query}
\end{equation}
This bound does not impose any upper restriction on the degree
of the unaveraged circuit's Taylor expansion.

\subsubsection{The effect of uniform error on the coefficient bound}
Put $E=g-F_n$ and $s=\max\{q,3\}$. The trilinear form
\begin{equation}
 B_E(u,v,w)=\sum_{i,j,k}c_{ijk}(E)u_iv_jw_k
\end{equation}
equals the mixed derivative of $E(au,bv,cw)$ with respect to $a,b,c$
at the origin. Indeed, substituting $x=au$, $y=bv$, and $z=cw$ multiplies a monomial by $a^{d_x}b^{d_y}c^{d_z}$, with $d_x,d_y,d_z$ its degrees in the respective groups. Differentiating once in each parameter and evaluating at zero retains exactly the monomials of degrees $(1,1,1)$. For real directions in $[-1,1]^n$, the polynomial
being differentiated is bounded by $\epsilon$ on $[-1,1]^3$.
The derivative estimate we need is $|p'(0)|\le \ee s\|p\|_{\infty,[-1,1]}$ for every polynomial $p$ of degree at most $s$. To see this, let $P(\theta)=p(\cos\theta)$. For $\operatorname{Im}\theta\ge0$, $\ee^{\ii s\theta}P(\theta)$ is a polynomial in $\ee^{\ii\theta}$, bounded on the unit disk by its boundary maximum. For the lower half-plane use $\ee^{-\ii s\theta}P(\theta)$ as a polynomial in $\ee^{-\ii\theta}$. Hence $|P(\theta)|\le \ee^{s|\operatorname{Im}\theta|}\|p\|_{\infty,[-1,1]}$. Cauchy's estimate on the circle of radius $1/s$ about $\pi/2$ gives the claim since $P'(\pi/2)=-p'(0)$.

Apply the estimate successively in $a,b,c$, keeping the other real parameters in $[-1,1]$ at each step. The bound for real directions is $\ee^3s^3\epsilon$. Each complex direction is a sum of its real part and $\ii$ times its imaginary part, so trilinearity gives eight terms. Therefore
\begin{equation}
 |B_E(u,v,w)|\le8\ee^3s^3\epsilon
 \qquad\text{for}\qquad
 \max\{\|u\|_\infty,\|v\|_\infty,\|w\|_\infty\}\le1 .
 \label{eq:cubic-derivative}
\end{equation}

We can evaluate the weighted sum of coefficients by averaging this
form, which avoids a factor $n^2$ from bounding coefficients separately.
We construct the correlated phases in two stages. The first reproduces the weights $\omega^{-ij^2}$ up to a factor of order $n^{-1/2}$. The second enforces the index constraint $k=i+j$ exactly. Choose $u_i$ independently and uniformly on the unit circle. Define
\begin{equation}
 v_j=\operatorname{phase}\!\left(\sum_i\omega^{-ij^2}\bar u_i\right),
\end{equation}
where $\operatorname{phase}(z)=z/|z|$ for $z\ne0$ and $\operatorname{phase}(0)=1$. For each fixed $j$, the variables
$b_i=\omega^{-ij^2}\bar u_i$ are independent uniform phases.
Since the joint distribution of the $b_i$ is invariant under permutations, the expected value of $\bar b_i\operatorname{phase}(\sum_l b_l)$ is the same for every $i$. Summing over $i$ gives $\mathbb E|\sum_i b_i|=\mathbb E|\sum_i u_i|$. Substituting $\bar b_i=\omega^{ij^2}u_i$ gives
\begin{equation}
 \mathbb E\,u_i v_j=\mu\omega^{-ij^2},\qquad
 \mu=\mathbb E\left|\sum_i u_i\right|/n .
\end{equation}
For $Z=\sum_i u_i$ we have $\mathbb E|Z|^2=n$. In the fourth moment the surviving terms have the same multiset of indices in the two conjugated factors as in the two unconjugated factors. There are $n$ equal pairs and $2n(n-1)$ ordered matchings of unequal pairs. Hence $\mathbb E|Z|^4=2n^2-n$. By H\"older's inequality,
\[
 n=\mathbb E\big(|Z|^{2/3}|Z|^{4/3}\big)\le(\mathbb E|Z|)^{2/3}(\mathbb E|Z|^4)^{1/3},
 \qquad
 \mu=\frac{\mathbb E|Z|}{n}\ge\frac{1}{\sqrt{2n}} .
\]
Choose $t$ independently and uniformly in $\mathbb F_n$, and put
$u'_i=u_i\omega^{ti}$, $v'_j=v_j\omega^{tj}$, $w'_k=\omega^{-tk}$.
The character average $\mathbb E_t\omega^{t(i+j-k)}$ is one for $k=i+j$ and zero otherwise. Thus
\[
 \mathbb E B_E(u',v',w')
 =\sum_{i,j}c_{ij,i+j}(E)\,\mathbb E(u_iv_j)
 =\mu\mathcal L(E).
\]
Equation~\eqref{eq:cubic-derivative} now gives $|\mathcal L(E)|\le8\sqrt{2n}\,\ee^3s^3\epsilon$. By linearity, $F_n=g-E$. Using Eqs.~\eqref{eq:cubic-target} and \eqref{eq:cubic-query} yields
\begin{equation}
 \frac{n^{1/4}}{16\sqrt2}\le|\mathcal L(g)|+|\mathcal L(E)|
 \le\binom q3+8\sqrt{2n}\,\ee^3s^3\epsilon .
\end{equation}
Since $s\le3(q+1)$, the right-hand side is at most an absolute constant times $(q+1)^3(1+\sqrt n\,\epsilon)$. Taking the least feasible budget proves
\begin{equation}
 Q_\epsilon(F_n)+1\ge c\left(\frac{n^{1/4}}{1+\sqrt n\,\epsilon}\right)^{1/3}
\end{equation}
for an absolute $c>0$.
In particular, $Q_\epsilon(F_n)=\Omega(m^{1/12})$ for $0\le\epsilon\le n^{-1/2}$, whereas $D_\epsilon(F_n)\le 3$ by Eq.~\eqref{eq:cubic-cert}; determining whether a dimension-dependent gap persists at fixed positive error $\epsilon>0$ remains an open question.

\subsection{Amplification from a single scaled block}\label{app:amp}\label{sec:amplification}

Consider a separate oracle model in which only a block encoding of $u(X,Y)/\alpha$ is supplied, for fixed $\alpha>1$ and the quadratic $u$ of Eq.~\eqref{eq:opening}. A call may be forward, inverse, or coherently skipped. The circuit must tolerate every unitary completion and has no access to the original oracles or to the implementation of the scaled block. Let $\mathcal A_\epsilon(\alpha)$ be the minimum number of calls to recover $u(X,Y)$ to operator error $\epsilon$.

Uniform singular value amplification has logarithmic precision dependence when the largest requested amplitude stays a fixed distance below one~\cite{Uniform,GSLW}. For instance, the response in Ref.~\cite[Sec.~3.4]{Rule} reaches $1/2$ at the edge of its prescribed interval. Here the requested amplitude reaches one.

\begin{theorem}[Amplification up to unit amplitude]\label{thm:amp}
For every fixed $\alpha>1$, as $\epsilon\downarrow0$,
\begin{equation}
 \mathcal A_\epsilon(\alpha)
 =\Theta_\alpha\!\left(\frac{1}{\epsilon\log(1/\epsilon)}\right).
 \label{eq:amp}
\end{equation}
The upper bound also holds for relative error on signed scalar inputs $t\in[-1,1]$ with supplied amplitude $t/\alpha$.
\end{theorem}

We first turn this circuit problem into an exact minimization over ordinary polynomials. We then prove a lower bound by examining a small neighborhood of $t=1$. For the matching upper bound, we modify the linear function only as much as needed to keep the polynomial bounded past that point.

\subsubsection{Reduction to a bounded real polynomial}
Write $t=u(x,y)$.
Setting $x=-1$ gives $t=(1+y)/2$, which fills $[0,1]$.
For a scalar system, consider the completions
\[
 U(\theta)=
 \begin{pmatrix}
 \cos\theta&\sin\theta\\
 \sin\theta&-\cos\theta
 \end{pmatrix},\qquad t=\alpha\cos\theta .
\]
For each $t\in[0,1]$ both signs of $\theta$ are legal. At every
real angle the matrix is unitary. With $D$ calls, the selected
amplitude is a trigonometric polynomial of degree at most $D$,
including for inverse and controlled calls with arbitrary known
gates. Averaging its real part at $\theta$ and $-\theta$ leaves
a sum of cosines $\sum_{j=0}^D c_j\cos(j\theta)$ with real coefficients. Because $\cos(j\theta)=T_j(t/\alpha)$, this sum defines a real polynomial $P(t)$ of degree at most $D$. Averaging preserves the error bound since the target is real and identical for both signs. We obtain
\begin{equation}
 |P(t)|\le1\quad(-\alpha\le t\le\alpha),\qquad
 |P(t)-t|\le\epsilon\quad(0\le t\le1).
 \label{eq:amp-minimax}
\end{equation}
The first bound holds even at angles outside the promise because
the circuit remains unitary. Conversely, given any real $P$ satisfying
Eq.~\eqref{eq:amp-minimax}, apply Proposition~\ref{prop:angles}
to $z\mapsto P(\alpha z)$ with the single supplied signal $z=t/\alpha$.
This uses at most $\deg P$ calls even when both parities occur.
Thus the minimum degree in Eq.~\eqref{eq:amp-minimax} equals the
optimal query count for the supplied block.

\begin{figure}[htbp]
\centering
\includegraphics[page=13,width=.95\textwidth]{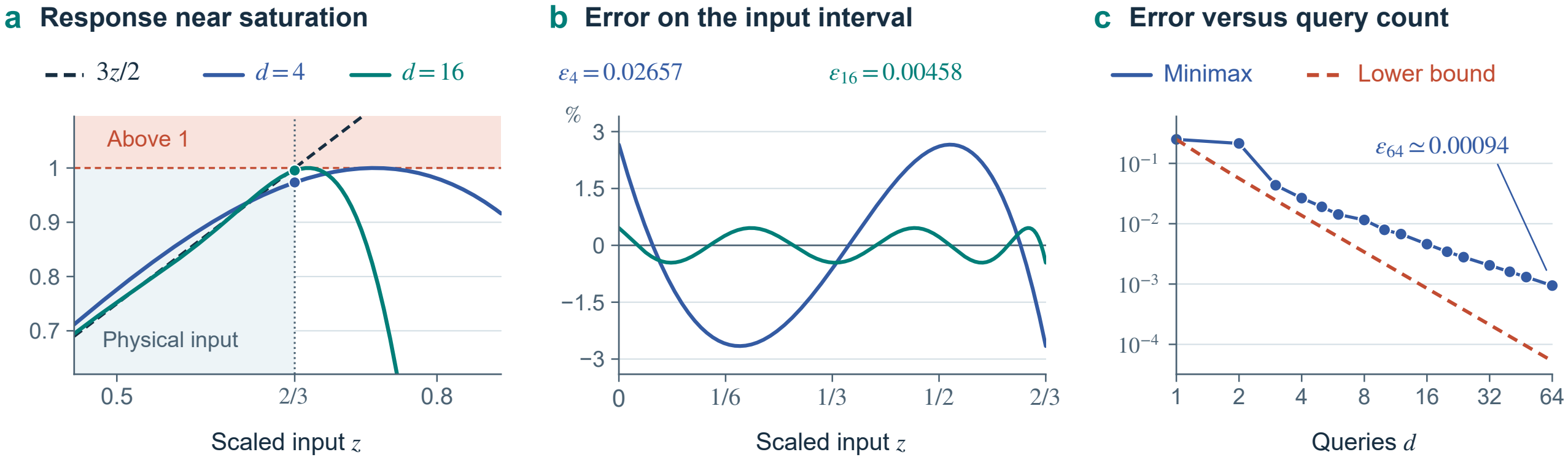}
\caption{\label{fig:amp}Approximating the linear response from a block of $2u/3$.
(a) Near the endpoint $z=2/3$ the desired response $3z/2$ reaches one. The degree-four and degree-sixteen approximations must stay bounded on the entire interval $[-1,1]$.
(b) Signed residuals $100[P(3z/2)-3z/2]$ on the physical interval, in percent of unit amplitude.
(c) Estimates of the minimax error at 16 degrees and the lower bound in Eq.~\eqref{eq:amp-elementary}. Theorem~\ref{thm:amp} gives the sharp asymptotic result independently of the numerical estimates.}
\end{figure}

For $\alpha=3/2$ as in Fig.~\ref{fig:amp}, denote the minimum error at degree at most $d$ by $\epsilon_d$. The minimum is attained since the unit ball in a finite-dimensional polynomial space is compact. If $0<\epsilon_d\le1/4$, the point $1+2\epsilon_d$ lies in $[1,3/2]$. At this point $P(t)\le1$, so the residual $P(t)-t$ has modulus at least $2\epsilon_d$. Chebyshev extrapolation from $[0,1]$ gives $2\le T_d(1+4\epsilon_d)$, whence for $d\ge1$
\begin{equation}
 \epsilon_d\ge \frac{\cosh[(\operatorname{arcosh}2)/d]-1}{4}.
 \label{eq:amp-elementary}
\end{equation}
The right-hand side is at most $1/4$, so the inequality also holds for larger errors. Zero error would force $P(t)=t$ on the extended interval by the polynomial identity theorem, violating Eq.~\eqref{eq:amp-minimax}.

\subsubsection{A lower bound from the behavior near unit amplitude}
Equation~\eqref{eq:amp-elementary} gives a lower bound of order $d^{-2}$ on the error. It uses the extended bound $|P|\le1$ at only one point. To obtain the sharp dependence on $\epsilon$, we use the full interval beyond $1$. For the asymptotic estimate it suffices to control the polynomial on an interval extending past $t=1$ on one side. The next lemma applies to Eq.~\eqref{eq:amp-minimax} with $\eta=\alpha-1$.

\begin{lemma}[Bounded extension of a linear response]\label{lem:amp-local}
Fix $\eta>0$. Suppose a polynomial $P$ of degree $d$ satisfies
\[
 |P(t)|\le1\quad(0\le t\le1+\eta),\qquad
 |P(t)-t|\le\epsilon\quad(0\le t\le1).
\]
Then $d=\Omega_\eta(1/[\epsilon\log(1/\epsilon)])$ as
$\epsilon\downarrow0$. Complex coefficients are allowed.
\end{lemma}

\begin{proof}
For $\epsilon<1/2$ we have $d\ge1$. Write
$a=(1+\eta)/2$ and choose $\theta_0\in(0,\pi)$ so that
$a(1+\cos\theta_0)=1$. Set
\[
 t(s)=a[1+\cos(\theta_0+s)],\qquad
 F(s)=P(t(s))-t(s).
\]
The trigonometric polynomial $F$ has degree at most $d$ and
$\|F\|_{\infty,\R}\le 2+\eta$. Since $t'(0)=-\sqrt{\eta}$,
there is a constant $s_0>0$ depending only on $\eta$ such that
for $0\le s\le s_0$,
\begin{equation}
 |F(s)|\le\epsilon,\qquad
 |F(-s)|\ge t(-s)-1\ge s\sqrt{\eta}/2 .
 \label{eq:amp-two-sides}
\end{equation}

Thus $F$ is small on the positive side, whereas its modulus on the negative side must grow at least linearly with distance from the origin. To quantify how quickly a trigonometric polynomial can make this transition, we approximate $F$ on a short interval by a Taylor polynomial of degree $\mathcal{O}_\eta(\log(1/\epsilon))$. The interval is chosen so that this approximation suffices on both sides. Choose
\[
 k=\left\lceil6\log\frac{2(2+\eta)}{\epsilon}\right\rceil,
 \qquad L=\min\{s_0,k/(4d)\}.
\]
The Laurent polynomial in $\ee^{\ii s}$ representing $F$ gives
$|F(s)|\le(2+\eta)\ee^{d|\operatorname{Im}s|}$ by the maximum
modulus principle, applied inside and outside the unit circle
after removing the pole at zero or infinity. Hence on $|s|\le2L$
the bound is $(2+\eta)\ee^{k/2}$. Cauchy's coefficient estimate bounds the coefficient of $s^j$ by $(2+\eta)\ee^{k/2}/(2L)^j$ in modulus. Truncating at degree $k-1$ gives a polynomial $H$ satisfying
\[
 \max_{|s|\le L}|F(s)-H(s)|
 \le(2+\eta)\ee^{k/2}\sum_{j=k}^\infty2^{-j}
 =2(2+\eta)\ee^{k/2}2^{-k}\le\epsilon .
\]
The last step uses $\log2-1/2>1/6$ and the definition of $k$. In particular, $\|H\|_{\infty,[0,L]}\le2\epsilon$.
The distance $L/k^2$ is small enough that the Chebyshev extrapolation factor remains bounded independently of $k$. Indeed, the affine variable $1-2s/L$ is in $[-1,1]$ on $[0,L]$ and equals $1+2/k^2$ at $-L/k^2$. Extrapolating by
Eq.~\eqref{eq:syn-extrap} yields
\[
 |H(-L/k^2)|\le2\epsilon\, T_{k-1}(1+2/k^2)
 \le2\epsilon\cosh 2 ,
\]
where $\operatorname{arcosh}(1+x)\le\sqrt{2x}$ for $x\ge0$.
Equation~\eqref{eq:amp-two-sides} now implies
\[
 \frac{L\sqrt\eta}{2k^2}\le(1+2\cosh 2)\epsilon.
\]
As $\epsilon k^2\to0$, we must have $L=k/(4d)$ for sufficiently
small $\epsilon$. Substitution gives $d\ge\sqrt\eta/[8(1+2\cosh2)\epsilon k]$. Since $k=\mathcal{O}_\eta(\log(1/\epsilon))$, this proves the claim.
\end{proof}

\subsubsection{A polynomial with the matching accuracy}
We give a polynomial that also achieves relative error $\epsilon$
on $[-1,1]$ in the variable $t$. Take $0<\epsilon\le1/4$ and set
\[
 \delta=\epsilon/4,\qquad
 k=\left\lfloor\tfrac12\log(1/\delta)\right\rfloor,\qquad
 \Delta=\frac{\delta k^2}{16},\qquad C(x)=T_k(1-x/\Delta).
\]
The choice of $k$ gives $k\ge1$ and $2k\le\log(1/\delta)<2k+2$. The width $\Delta$ of the correction satisfies $\Delta\le k^2\ee^{-2k}/16<1$. For $|t|\le\alpha$ the variable $x=1-t^2$ lies in $I=[1-\alpha^2,1]$. The two points $t=\pm1$ now correspond to the single point $x=0$. An expression of the form $t$ times a polynomial in $x$ is odd in $t$ and automatically vanishes at zero, as a relative error bound requires.
On the physical interval $x\ge0$ we retain the signal $t$ up to
a small correction. On $x<0$ the rapid growth of $C$ compensates
for the excess of $|t|$ above one. Two polynomial factors $A,B$
with values in $[0,1]$ on $I$ will control this growth. We require
\begin{equation}
 \begin{aligned}
 x\ge0:\quad & A(x)\ge1-\delta,\qquad |B(x)C(x)|\le1,\\
 x\le0:\quad & B(x)\ge1/2,\\
 x\le-\Delta/2:\quad & A(x)(1+|C(x)|)\le 1/\alpha .
 \end{aligned}
 \label{eq:amp-cutoffs}
\end{equation}
All three conditions are restricted to $I$. Define
\begin{equation}
 P(t)=t A(1-t^2)
 \big[1-\delta-\delta B(1-t^2)C(1-t^2)\big].
 \label{eq:amp-polynomial}
\end{equation}
For $|t|\le1$, the multiplier of $t$ belongs to
$[(1-\delta)(1-2\delta),1]$. Thus $|P(t)-t|\le3\delta|t|$
and $|P(t)|\le1$. For $x\le-\Delta/2$ the last inequality of
Eq.~\eqref{eq:amp-cutoffs} gives the desired bound.

It remains to check the interval $x=-s$ with $0\le s\le \Delta/2$.
The hyperbolic cosine formula gives
\[
 1+k^2s/\Delta\le C(-s)\le \ee^k .
\]
Indeed $\sinh(kr)\ge k\sinh r$ for $r\ge0$ gives the lower
bound by taking $2r=\operatorname{arcosh}(1+s/\Delta)$,
and $2r\le1$ gives the upper bound. Since $B(-s)\ge1/2$ and $k\le\log(1/\delta)/2$, the subtracted correction obeys
\[
 8s=\frac{\delta k^2 s}{2\Delta}
 \ \le\ \delta B(-s) C(-s)
 \ \le\ \delta \ee^k\ \le\ \sqrt\delta .
\]
The bracket in Eq.~\eqref{eq:amp-polynomial} is therefore
nonnegative and at most $1-8s$. Since $|t|=\sqrt{1+s}$,
the output modulus is at most $\sqrt{1+s}(1-8s)\le1$.

\subsubsection{Construction and degree of the two cutoff factors}
For two subintervals at opposite ends of $I$ separated by a
gap of width $r>0$, one can approximate zero on one subinterval
and one on the other to error $\rho\le1/4$, with values in $[0,1]$
on all of $I$, using degree $\mathcal{O}_\alpha(r^{-1}\log(1/\rho))$.
Join the two constants by a linear ramp and substitute the affine image of $\cos\theta$ that covers $I$. This even periodic function has Lipschitz
constant at most $\alpha^2/(2r)$. Convolve it on the circle
with the nonnegative kernel proportional to
\[
 \left(\frac{\sin(l\theta/2)}{\sin(\theta/2)}\right)^4 ,
\]
normalized to integral one. Its degree is $2(l-1)$ and its first
absolute moment on $[-\pi,\pi]$ is $\mathcal{O}(1/l)$. In fact the
unnormalized kernel has integral $\Omega(l^3)$ on
$|\theta|\le1/l$ and is bounded by
$\mathcal{O}(\min\{l^4,|\theta|^{-4}\})$ everywhere.
For the moment estimate, the unnormalized integral with an extra factor $|\theta|$ is bounded by a constant times
\[
 l^4\int_0^{1/l}\theta\,\dd\theta
 +\int_{1/l}^{\pi}\theta^{-3}\,\dd\theta=\mathcal{O}(l^2).
\]
Division by the integral of the kernel gives $\mathcal{O}(1/l)$. The change under convolution is bounded by the Lipschitz constant times this normalized first moment. Taking $l=\lceil C_\alpha/r\rceil$ for a sufficiently large
constant gives uniform error at most $1/4$. The convolution
is even, so it is a polynomial in $\cos\theta$ and hence in $x$.
Its range lies in $[0,1]$. Compose it with the probability
of a strict majority of successes in $n$ independent trials
of success probability $p$. This is a polynomial of degree
at most $n$ in $p$. For odd $n$ and $p\le1/4$, the probability is bounded by
\[
 \sum_{j>n/2}\binom nj p^j(1-p)^{n-j}
 \le [p(1-p)]^{n/2}\sum_{j>n/2}\binom nj
 \le \big(2\sqrt{p(1-p)}\big)^n \le (\sqrt3/2)^n .
\]
The first inequality uses $p/(1-p)\le1$. Symmetry controls $p\ge3/4$. Thus $n=\mathcal{O}(\log(1/\rho))$
suffices.

Outside $[0,2\Delta]$, the modulus of $C(x)$ grows with the distance from this interval. We can afford a more accurate cutoff farther from zero because the allowed transition width also increases. We use intervals of doubling width. Let $r_j=2^j \Delta/2$, starting at $j=0$ and ending at the first
$j$ with $r_j\ge\max\{1,\alpha^2-1\}$. Put
\[
 \rho_j=\exp\{-[8+\log(4\alpha)](j+1)k\}.
\]
Choose $A_j$ within $\rho_j$ of one on $x\ge0$ and of zero on
$x\le-r_j$. Choose $B_j$ within $\rho_j$ of one on $x\le0$
and of zero on $x\ge4r_j$. Use the constant one whenever the
interval requiring zero misses $I$. Put $A=\prod_j A_j$ and
$B=\prod_j B_j$. The estimate
$\sum_j\rho_j\le2\ee^{-8k}\le\delta$ gives the lower bounds on
$A$ and $B$ in Eq.~\eqref{eq:amp-cutoffs}.

For $|x|\le8r_j$ we have $|C(x)|\le(10\cdot2^j)^k$ by
$|T_k(v)|\le\max\{1,(2|v|)^k\}$ for real $v$.
Consequently $\rho_j(1+|C(x)|)\le1/\alpha$ there.
Every $x\in I$ with $x\le-\Delta/2$ has $-x\in[r_j,2r_j]$
for some $j$, so $A(x)\le\rho_j$. For $0\le x\le2\Delta$ we
have $|C(x)|\le1$. Every larger positive $x\in I$ lies in
some $[4r_j,8r_j]$, where $B(x)\le\rho_j$. This proves
Eq.~\eqref{eq:amp-cutoffs}. Each pair of factors has total degree $\mathcal{O}_\alpha((j+1)k/r_j)$ because $\log(1/\rho_j)=[8+\log(4\alpha)](j+1)k$. Since $\sum_{j\ge0}(j+1)2^{-j}=4$, we conclude
\[
 \deg P\le1+2(k+\deg A+\deg B)
 =\mathcal{O}_\alpha\!\left(k+\sum_j\frac{(j+1)k}{r_j}\right)
 =\mathcal{O}_\alpha\!\left(\frac{k}{\Delta}\right)
 =\mathcal{O}_\alpha\!\left(\frac{1}{\epsilon\log(1/\epsilon)}\right).
\]
This proves the upper bound and completes the proof of
Theorem~\ref{thm:amp}.\hfill$\square$

\subsubsection{Approximation error at finite degree}
Figure~\ref{fig:amp} shows how well a polynomial of degree $d$ can amplify a supplied block of $2u/3$ under the bound in Eq.~\eqref{eq:amp-minimax}. The error $\epsilon_d$ measures the difference between the polynomial and the desired linear response. Proposition~\ref{prop:angles} gives an exact circuit for any polynomial satisfying the bound.

We set $\alpha=3/2$ and use $z=t/\alpha$ as in Fig.~\ref{fig:amp}(a). We expand $P(\alpha z)$ in $T_0(z),\ldots,T_d(z)$ and minimize $e$ subject to $|P(\alpha z)|\le1$ on $[-1,1]$ and $|P(\alpha z)-\alpha z|\le e$ on $[0,1/\alpha]$. We used NumPy for the Chebyshev expansions and the HiGHS dual simplex solver in SciPy for the linear programs. Each interval initially contains $4d+9$ mapped Chebyshev extrema. After each solve we locate the extrema of the response and the residual from their derivatives and the interval endpoints, then add any points that violate the constraints. Finally we divide the response by the larger of one and its estimated norm on $[-1,1]$ and recompute the error.

To estimate the accuracy of the plotted values, write the sampled constraints as $Gc-ve\le b$, where $c$ contains the coefficients and $v$ marks the error constraints. For any nonnegative weights $w$ with $w^{\mathsf T}v=1$, we have
\[
 e\ge w^{\mathsf T}Gc-w^{\mathsf T}b\ge -2\|G^{\mathsf T}w\|_1-w^{\mathsf T}b .
\]
The first inequality follows by multiplying the constraints by $w^{\mathsf T}$, and the second uses $|c_j|\le 2$ for every polynomial bounded by one on $[-1,1]$ (by the cosine integral for Chebyshev coefficients). Across all $16$ plotted degrees, the primal-dual gap between the dual lower bound and the rescaled polynomial error stays below $2\times 10^{-8}$ in double precision, supporting the plotted minimax estimates while complementing our purely analytic proof of Theorem~\ref{thm:amp}.

\subsection{Indexed access to functions of the target}\label{app:library}

Let $t=u(x,y)$. A preprocessing stage specifies a finite collection of matrix functions $A_j(t)$ independently of the unknown input. Each $A_j$ must admit an exact implementation using at most $s$ original queries, uniformly in the system dimension. In the operator setting the entries of $A_j$ act by the corresponding functions of $u(X,Y)$.

The subsequent circuit receives only an indexed selector for fresh block encodings of these functions. Each use of the selector or its inverse counts as one call. The circuit must work for every simultaneous choice of unitary completions, including arbitrary padding of the auxiliary registers. The following costs refer solely to this stage.

\begin{theorem}[Processing functions of the target]\label{thm:library}
For recovery of $u$ to error $\epsilon$ under this access, the following bounds hold as $\epsilon\downarrow0$.
\begin{enumerate}
\item For $s=2,3$, optimizing over all collections of matrix blocks, the cost is $\Theta(1/[\epsilon\log(1/\epsilon)])$.
\item For any fixed finite collection of scalar blocks of finite cost the lower bound is $\Omega(1/[\epsilon\log(1/\epsilon)])$, with a constant depending on the collection.
\item For scalar blocks of any fixed cost at most $s$, even if the collection and its size depend on $\epsilon$, the lower bound is $\Omega_s(\epsilon^{-1/2})$.
\end{enumerate}
\end{theorem}

These bounds isolate the query power of black-box post-processing of the intermediate blocks $A_j(t)$ without access to the original oracles or the internal circuits generating $A_j$, and the lower bounds already hold on a scalar system with arbitrary finite block sizes and workspace.

All three lower bounds use completions chosen adversarially. For the first two bounds we extend the functions just beyond $t=1$ while keeping the blocks contractive. This lets us apply the same scalar approximation result as in Appendix~\ref{app:amp}. When the functions vary with precision we instead compare the final states at two nearby values of $t$.

\subsubsection{A common extension for blocks prepared with two or three queries}
For an exactly realizable matrix block $A(t)$ and any fixed unit vectors $v,w$ of the appropriate sizes, the scalar compression $p(t)=v^\dagger A(t)w$ has the same query upper bound. Continuity follows by evaluating the exact circuit on continuous scalar reflection completions along $x=-1$, $y=2t-1$. Theorem~\ref{thm:budget} makes $p(u(x,y))$ a polynomial of total degree at most $s$. Setting $x=-1$ first shows that $p$ agrees with a polynomial throughout $[0,1]$. If this polynomial is nonconstant of degree $d$ with leading coefficient $c_d$, substituting $u=(3+x+y-xy)/4$ gives a term $c_d(-1/4)^d x^dy^d$. No lower power of $u$ can contribute to this monomial. Hence $2d\le s$. In particular, when $s=2$ or $3$ each scalar compression is affine. Taking $v,w$ to be coordinate vectors shows that $A(t)=A(0)+t[A(1)-A(0)]$. It remains to prove that all such matrices stay contractive on one common interval, independently of their sizes.

The cone $\mathcal Q_3$ is closed in the space of real polynomials of degree at most six. Indeed, for a convergent sequence in the cone the integrals over the square stay bounded. As in Appendix~\ref{app:budget}, positive definite weighted moment matrices bound the traces of the positive semidefinite Gram matrices of all three groups. Passing to a convergent subsequence gives a representation of the limit. By Eq.~\eqref{eq:diagonal-poly} applied at zero error, $b\notin\mathcal Q_3$. A linear functional separating $b$ from this cone can act on an affine function of $u$ as evaluation at a point beyond $1$. To see this, recall that $u=1-b$. Strict separation gives a real linear functional $\mathcal L$ nonnegative on $\mathcal Q_3$ with $\mathcal L(b)<0$. Since $1\in\mathcal Q_3$, we have $\mathcal L(1)\ge0$. Adding evaluation at $(1,1)$ preserves nonnegativity on the cone, leaves $\mathcal L(b)$ unchanged because $b(1,1)=0$, and makes the value on $1$ positive. Rescale so that $\mathcal L(1)=1$ and put $\eta=-\mathcal L(b)>0$. Then $\mathcal L(u)=1+\eta$, so $\mathcal L(c_0+c_1u)=c_0+c_1(1+\eta)$ for real $c_0,c_1$.

By Eq.~\eqref{eq:real-gap}, $1-\operatorname{Re}p(u)$ belongs to $\mathcal Q_3$. This holds for every choice of $v,w$, including arbitrary phases. Affinity gives
\[
 0\le\mathcal L(1-\operatorname{Re}p(u))
   =1-\operatorname{Re}p(1+\eta).
\]
Multiplying $v$ by a phase makes the compression real and nonnegative at $1+\eta$. Taking the supremum over unit $v,w$ therefore proves $\|A(1+\eta)\|\le1$. Convexity extends contractivity to $[0,1+\eta]$. The same $\eta$ works for every block and every precision.

To use this extension, set $t=(1+\eta)(1+\cos\theta)/2$. For each $A$, dilate $A(0)$ and $A(1+\eta)$ to known unitaries, padding the matrices as necessary. Call the two dilations $U_0,U_1$, respectively, and let $R$ denote a real plane rotation. The unitary
\[
 (R(-\theta/2)\otimes I)\diag(U_1,U_0)(R(\theta/2)\otimes I)
\]
has selected block $\cos^2(\theta/2)A(1+\eta)+\sin^2(\theta/2)A(0)=A(t)$. Every entry of this unitary and its inverse is a linear combination of $1,\sin\theta,\cos\theta$, since the two rotations contribute products of two half-angle functions. Choose these completions simultaneously at every port. Averaging the real part of the final amplitude at $\theta$ and $-\theta$ yields a polynomial in $t$ of degree at most the number of calls and modulus at most one on the extended interval. The error bound holds on $[0,1]$, so Lemma~\ref{lem:amp-local} applies. The matching upper bound follows from Theorem~\ref{thm:amp} by including the block $2u/3$. Indeed, $2u/3=(3+x+y-xy)/6$. Prepare a label with probabilities $(3,1,1,1)/6$, compute the four monomials with a minus sign on the last branch, and reverse the preparation. The constant branch skips both calls, each linear branch uses one, and the product uses both with separate ancillas. This supplies a legal scalar block at cost two.

\subsubsection{A fixed finite family of scalar functions}
Let $p$ be any one of its complex polynomials. The gap
\[
 h(z)=1-|p(1-z)|^2
\]
satisfies $h(b)\in\mathcal Q_s$. If $h(0)>0$ or $h$ vanishes identically, $|p|$ stays at most one on a right neighborhood of $1$. Otherwise write $h(z)=c z^k+\mathcal{O}(z^{k+1})$ with $c>0$ and $k\ge1$. In coordinates $\xi=1-x$, $\zeta=1-y$, the lowest homogeneous term of $h(b)$ is $c(\xi\zeta/4)^k$.

In a certificate, the lowest nonzero homogeneous term of an unweighted squared modulus has even degree. For a weighted square the first nonzero term has odd degree, since the weight starts with $2\xi$ or $2\zeta$. Terms of the least degree present cannot cancel, since each is nonnegative on the open positive quadrant and at least one is nonzero there. The first term of $h(b)$ has even degree, so it is a sum of unweighted squared moduli and is nonnegative on the entire plane. This forces $k$ to be even. Thus $h$ is nonnegative also for sufficiently small negative arguments.

Finiteness now gives a single interval $[0,1+\eta]$ on which every $p$ is contractive. With the same angular variable as above, write $a=p(t)$. Fej\'er--Riesz factorization as in Appendix~\ref{app:angles} gives a Laurent polynomial $c$ with $|c|^2=1-|a|^2$ of trigonometric degree at most $\deg p$. More explicitly, with $d=\deg p$ the nonnegative function $1-|a|^2$ has frequencies in $[-2d,2d]$. An analytic factor of degree at most $2d$ multiplied by $\ee^{-\ii d\theta}$ has frequencies in $[-d,d]$ and the same modulus, which gives $c$. For constant signals choose a constant completion. Otherwise the unitary
\[
  \begin{pmatrix} a&-\overline c\\ c&\overline a\end{pmatrix}
\]
has trigonometric degree at most $\deg p$. With $D$ queries the same averaging produces a polynomial of degree at most $D\max_j\deg p_j$. Lemma~\ref{lem:amp-local} gives the second lower bound. If all signals are constant the task is impossible for $\epsilon<1/2$.

\subsubsection{Families chosen as a function of precision}
The common interval in the previous argument may shrink as new functions are chosen. We will instead show that suitable unitary completions change by at most a constant times $z$ when $t$ moves from $1$ to $1-z$. Near a response of modulus one, the square root of the unused probability could in principle change by order $\sqrt z$. The certificate controls its derivative strongly enough to avoid that loss. Fix a bound $s$ on the number of original calls. In the following estimates $C_s$ denotes a positive constant depending only on $s$ and may change from line to line. For one response $p$, put $h(z)=1-|p(1-z)|^2$ and $\lambda=\sqrt{h(0)}$. We claim
\begin{equation}
 |h'(0)|\le C_s\lambda .
 \label{eq:library-slope}
\end{equation}
Write $h(b)=\|a\|^2+(1-x^2)\|c\|^2+(1-y^2)\|e\|^2$ using the certificate for $p(u)$. On $[-1/2,1/2]^2$ all three polynomial columns have norms at most two. Consequently their values and derivatives through order two at $(1,1)$ are bounded by $C_s$. For example, let $t_0,\ldots,t_s$ be distinct fixed nodes in $[-1/2,1/2]$ and $L_i$ their Lagrange polynomials. Entrywise interpolation gives
\[
 a(x,y)=\sum_{i,j=0}^s L_i(x)L_j(y)a(t_i,t_j).
\]
Differentiate at $(1,1)$ and take the vector norm. Only the fixed scalar factors and bounds on the norms of the sampled columns enter, so the number of rows has no effect. The same argument applies to $c,e$.

On the two edges the left side equals $\lambda^2$. Thus $\|a(x,1)\|,\|a(1,y)\|\le\lambda$. Also $\|c(x,1)\|\le2\lambda$ for $|x|\le1/2$, and $\|e(1,y)\|\le2\lambda$ for $|y|\le1/2$. Interpolation on the edges bounds $a,a_x,a_y,c,e$ at the corner by $C_s\lambda$. At $(1,1)$, $b_x=b_y=0$ and $b_{xy}=1/4$. The chain rule thus gives $\partial_{xy}h(b)=h'(0)/4$. On the right-hand side, $\partial_x(1-x^2)=-2$ at this point and $\partial_y\|c\|^2=2\operatorname{Re}\langle c,c_y\rangle$. Differentiating all three terms in the certificate gives
\[
 \frac{h'(0)}4 =
 2\operatorname{Re}\big(\langle a,a_{xy}\rangle+\langle a_x,a_y\rangle
       -2\langle c,c_y\rangle-2\langle e,e_x\rangle\big).
\]
This proves Eq.~\eqref{eq:library-slope}. Both $p$ and $h$ have bounded degree and modulus at most one on $[0,1]$. Interpolation bounds their first two derivatives there. Taylor's formula yields
\[
 |h(z)-\lambda^2|\le C_s(\lambda z+z^2),\qquad
 |\sqrt{h(z)}-\lambda|\le C_s z\quad(0\le z\le1).
\]
For the second inequality divide by $\sqrt{h(z)}+\lambda$ if $\lambda\ge z>0$. If $\lambda<z$, both square roots are $\mathcal{O}_s(z)$.

Choose the two-dimensional completion above with $a=p(1-z)$ and $c=\sqrt{h(z)}$. Its distance from its value at $z=0$ is at most $C_s z$. The same bound holds for an indexed direct sum, its inverse, or a controlled call, regardless of the number of signals. To compare two circuits with $D$ calls, replace the calls one at a time. Each replacement changes the final state in Euclidean norm by at most $C_s z$, since every factor before and after it is unitary. The triangle inequality therefore bounds the distance of the two final states by $DC_s z$.

Let $\psi_z$ denote the final state and $v$ the fixed unit readout vector. Both $\psi_z$ and $v$ are unit vectors, so $\|\psi_z-v\|^2=2-2\operatorname{Re}\langle v,\psi_z\rangle$. The error condition $|\langle v,\psi_z\rangle-(1-z)|\le\epsilon$ gives
\[
 \|\psi_0-v\|\le\sqrt{2\epsilon},\qquad
 \|\psi_{4\epsilon}-v\|\ge\sqrt{6\epsilon}.
\]
For $0<\epsilon\le1/4$ the value $z=4\epsilon$ lies in the allowed interval. Comparing the preceding two distances via the reverse triangle inequality gives $4DC_s\epsilon\ge(\sqrt6-\sqrt2)\sqrt\epsilon$, the third claim. The constants do not depend on which admissible collection is used at a given precision.
\hfill$\square$

\FloatBarrier
\clearpage

\section{Spin energies and lattice circuits}\label{app:applications}

The four-query upper bound and the matching lower bound use different features of the lattice. The circuit uses the variance on each face. The lower bound follows by setting all inputs of each color equal and analyzing three spins. We first give this lower-bound argument for complete graphs of any size. Readers interested in implementing the gates can start with Appendix~\ref{app:gr-tri}. Appendix~\ref{app:gr-moments} derives the spectral moments. The subsequent sections establish the normalization bounds and the extension to planar graphs.

\subsection{Signed graph energies and complete graphs}\label{app:graphs}

For a simple graph $G$ on $m$ vertices with weights $w_{ij}\ge0$ (at least one positive) and signs $\tau_{ij}=\pm1$, define
\begin{align}
 E_G(\bx)&=\sum_{ij\in E(G)}w_{ij}(x_i-\tau_{ij}x_j)^2,\nonumber\\
 R_G&=\max_{s\in\{\pm1\}^m}E_G(s),\qquad f_G=1-2E_G/R_G.
 \label{eq:gr-signed}
\end{align}
For signs, $(s_i-\tau_{ij}s_j)^2=2-2\tau_{ij}s_i s_j$. A bond is satisfied when $s_i=-\tau_{ij}s_j$. It then contributes $4w_{ij}$ to $E_G$, and otherwise contributes zero. Maximizing $E_G$ on signs minimizes the Ising energy $\sum_{ij}w_{ij}\tau_{ij}s_i s_j$. Because every point of the cube is a convex combination of sign vectors and each summand of $E_G$ is convex, $\max_B E_G=R_G$. Given $G$ and its normalization constant $R_G>0$, we analyze the quantum query complexity of encoding $f_G$ uniformly on the hypercube (separately from the classical preprocessing cost of determining $R_G$ on arbitrary graphs~\cite{GraphBarahona}). Encoding $f_G$ on the full cube retains the quadratic $H_i^2$ terms for general nonreflecting inputs.

The polynomial in Eq.~\eqref{eq:tri-lattice} is the case of unit positive couplings on the periodic triangular lattice.
Each triangular face contributes at most eight to the sum of squared differences on signs.
Summing over $2n$ faces counts each edge twice, so $R_G\le8n$.
Giving one color spin $-1$ and the other two spin $+1$ saturates every face.
Thus $R_G=8n$.
Since $E_G(s)=6n-2\sum_{\langle i,j\rangle}s_i s_j$, this pattern gives the energy $-nJ_{\rm ex}$ in Eq.~\eqref{eq:tri-ising}.
Aligned spins give the maximum $3nJ_{\rm ex}$.
For any commuting inputs the coordination number six gives
\[
 F(\mathbf H)=I-\frac{3}{2n}\sum_i H_i^2
             +\frac{1}{2n}\sum_{\langle i,j\rangle}H_i H_j .
\]
This proves the spin-one identity in Eq.~\eqref{eq:tri-spin-one}.
It also proves $-1\le F\le1$ by applying the scalar bound to each joint eigenvector.

\begin{figure}[htbp]
\centering
\includegraphics[page=14,width=.98\textwidth]{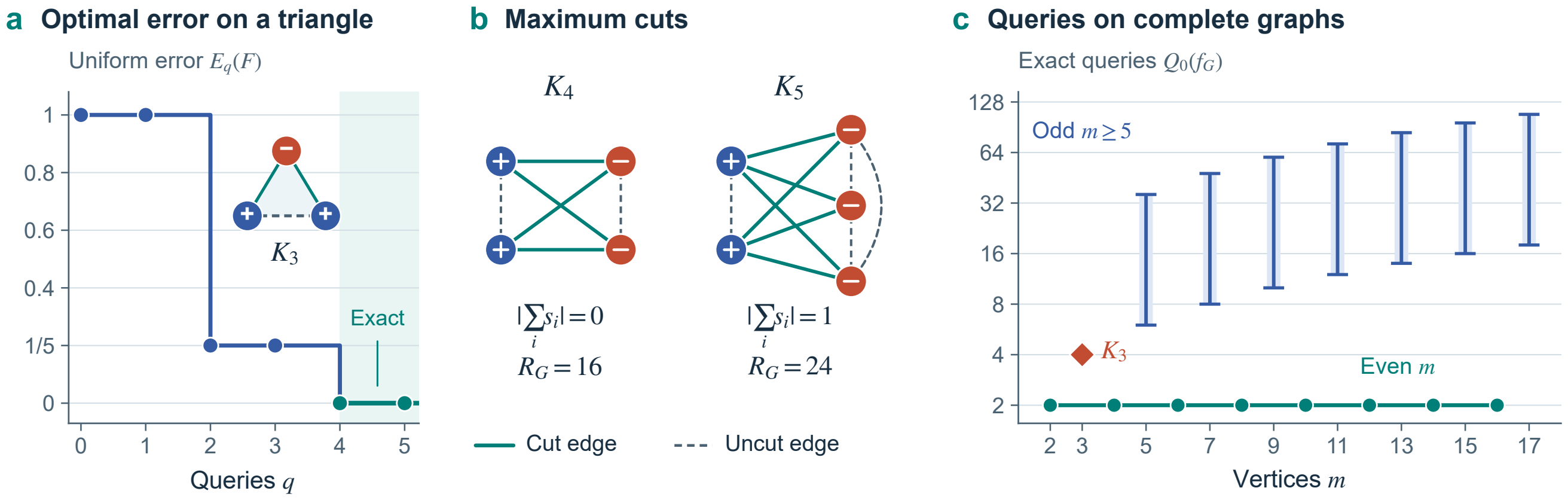}
\caption{\label{fig:graphs}Spin configurations and query complexity for positive unit couplings.
(a) The optimal uniform error on a triangle is $1/5$ at two and three queries and vanishes at four. The same values hold for three-colorable collections of weighted faces as in Proposition~\ref{thm:gr-triangle}.
(b) Maximum cuts of $K_4$ and $K_5$. Solid edges join opposite spins and contribute four each to $E_G$. Dashed edges join equal spins. Only the even graph allows zero total spin.
(c) Exact query counts on a logarithmic scale. Even complete graphs require two queries and the triangle requires four. For odd $m\ge5$, the bars give the interval $[m+1,6(m+1)]$ in Eq.~\eqref{eq:gr-complete}.}
\end{figure}

Figure~\ref{fig:graphs} compares triangular and complete graphs.
For a complete graph the key distinction is whether the spins can sum to zero. If there are three spins, their sum can be $\pm1$ or $\pm3$. Three unit vectors in the plane, in contrast, can sum to zero by forming angles of $120^\circ$. The next argument turns the gap between these two maxima into a lower bound on the number of queries.

\begin{theorem}[Complete graphs]\label{thm:gr-complete}
Let $G=K_m$, $m\ge2$, with all $w_{ij}=\tau_{ij}=1$.
For even $m$, $Q_0(f_G)=2$. For odd $m$,
\begin{align}
 m+1&\le Q_0(f_G)\le 6(m+1),\nonumber\\
 \nu_q(f_G)&=\frac{m^2+1}{m^2-1}\quad(2\le q\le m),\nonumber\\
 E_2(f_G)&=E_3(f_G)=\frac{2}{m^2+1}.
 \label{eq:gr-complete}
\end{align}
\end{theorem}

\subsubsection{A bound from low-degree moments of the spins}

For $A=A^{\mathsf T}\succeq0$, $A\ne0$, set $E(\bx)=\bx^{\mathsf T}A\bx$ and
\begin{equation}
 R=\max_{s\in\{\pm1\}^m} E(s),\quad f_A=1-2E/R.
 \label{eq:gr-energy}
\end{equation}
A uniform random sign vector satisfies $\mathbb E_s[E(s)]=\tr A>0$, so $R>0$. Convexity, $E\ge0$ and $E(0)=0$ give $\|f_A\|_{\infty,B}=1$.

An ordinary average over signs has two properties that we will need. It assigns one to the constant polynomial $1$, and it assigns a nonnegative number to every square. We relax the second property by requiring it only for squares of polynomials up to a specified degree. Such a functional may give the energy a larger value than any physical assignment. A short circuit still has to obey its positivity constraints.

Let $M_d$ be the maximum of $\mathcal L(E)$ over real linear functionals on multilinear polynomials of degree at most $2d$, with $\mathcal L(1)=1$ and $\mathcal L(p^2)\ge0$ for $\deg p\le d$. All products are reduced modulo $s_i^2=1$. These are the Boolean sum-of-squares relaxations of the sign problem~\cite{GraphSDP}. Indeed, for $s_S=\prod_{i\in S}s_i$ the quadratic form associated with $\mathcal L(p^2)$ has matrix
\[
 \big[\mathcal L(s_Ss_T)\big]_{|S|,|T|\le d}
 =\big[\mathcal L(s_{S\triangle T})\big]_{|S|,|T|\le d}\succeq0 .
\]
Its diagonal is one, so every entry has modulus at most one. Splitting a set of size at most $2d$ into two parts of size at most $d$ shows that every required moment occurs. The feasible set is therefore compact. Point evaluations and restriction to lower degrees give $R\le M_{d+1}\le M_d$. At the first level the feasible pair moments are precisely the real correlation matrices, as in the vector relaxation of Max-Cut~\cite{GW}. Any such matrix extends to a feasible moment matrix by setting all first moments to zero.

The role of $d$ in this construction is set by the position at which we split a circuit of $2d+1$ queries. There are $d$ queries on each side of the middle call. The following estimate uses the fact that at a queried index the middle call multiplies the incoming state by just one sign.

\begin{proposition}\label{prop:gr-mid}
For $d\ge1$,
\begin{align}
 \nu_{2d+1}(f_A)&\ge 2M_d/R-1,\nonumber\\
 \nu_2(f_A)=\nu_3(f_A)&=2M_1/R-1 .
 \label{eq:gr-mid}
\end{align}
\end{proposition}

\begin{proof}
Average a maximizing $\mathcal L$ under simultaneous sign reversal, which preserves $\mathcal L(E)$. Set its values on multilinear monomials of degree $2d+1$ to zero and extend complex linearly. We use positivity only on squared norms of degree-$d$ columns, where it follows by separating real and imaginary parts.

Take $U_i=s_i I$ and fix a unit system vector for both input and readout. Pad the circuit with skips to $2d+1$ queries and cut it at the middle call. Both query directions act by the same signs. The forward input and backward readout vectors $a,b$ are pointwise unit vector polynomials of degree at most $d$, since each of the other calls contributes at most one sign. The selected amplitude is
\[
 g=\langle b_0,a_0\rangle+\sum_i\langle b_i,s_i a_i\rangle ,
\]
where port zero skips. Write $a_i=a_i^{\ee}+a_i^{\mathrm o}$ for the even and odd parts under simultaneous sign reversal, and likewise for $b_i$. The average under reversal removes equal-parity terms at a queried port, giving
\[
 \mathcal L(\langle b_i,s_i a_i\rangle)
 =\mathcal L(\langle b_i^{\ee},s_i a_i^{\mathrm o}\rangle)
 +\mathcal L(\langle b_i^{\mathrm o},s_i a_i^{\ee}\rangle).
\]
Each summand pairs a vector of degree at most $d$ with one of degree at most $d-1$ before multiplication by $s_i$. The latter vector is the one of parity opposite to $d$. Move $s_i$ onto that vector, using that $s_i$ is real. Its squared norm remains unchanged modulo $s_i^2=1$, and both arguments now have degree at most $d$. On the skip port only equal parities pair and there is no multiplication. Cauchy--Schwarz in the positive semidefinite moment form therefore bounds every pairing by the product of the two moment seminorms.

For example, if $d=2$ then the odd components have degree at most one. In the first pairing we absorb $s_i$ into $a_i^{\mathrm o}$ and in the second we absorb it into $b_i^{\mathrm o}$. For $d=1$ we instead multiply the constant components by $s_i$. In both cases the moment functional can evaluate the needed squared norms.

Each part occurs exactly once on its side. Since even and odd parts are orthogonal in the moment form, a second Cauchy--Schwarz inequality over ports and parities gives
\[
 |\mathcal L(g)|\le
 \sqrt{\mathcal L(\norm a^2)\mathcal L(\norm b^2)}=1.
\]
The squared norms equal one in the quotient because multilinear representatives are unique on the sign cube. Thus any exact $g=f_A/\nu$ satisfies $\nu\ge |1-2M_d/R|=2M_d/R-1$. The same estimate $|\mathcal L(g)|\le1$ applies to arbitrary output amplitudes on signs.

For the matching upper bound at two queries we use the first relaxation to find a probability that can be prepared with just one call. The goal is the event of probability $E/M_1$. For a joint eigenstate input, the event is a projection on an auxiliary register. The Lagrange multipliers for the equations $Z_{ii}=1$ form the diagonal of $D$. Semidefinite duality gives
\[
 M_1=\max_{Z\succeq0,\ Z_{ii}=1}\tr(AZ)
     =\min_{D\ \text{diagonal},\ D\succeq A}\tr D .
\]
The choices $Z=I$ and $D=(1+\|A\|)I$ show strict feasibility on both sides. A zero diagonal entry of $A$ forces its row and column to vanish by positivity. Such an index contributes nothing to the maximum and can have $D_{ii}=0$ at the minimum. Delete these indices and take a minimizing $D$. Positivity gives $D_{ii}\ge A_{ii}>0$ on the remaining indices. Prepare index amplitudes $\sqrt{D_{ii}/M_1}$, query once, and retain the central output with its index. Ignoring the known signal embedding, this column is
\[
 C=\sum_i\sqrt{D_{ii}/M_1}\,\ket i\otimes H_i .
\]
On this output apply the known contraction $K=(D^{-1/2}AD^{-1/2})^{1/2}$ to the index by unitary dilation. Requiring success of both selections gives the probability operator
\[
 C^\dagger(K^\dagger K\otimes I)C
 =\frac{1}{M_1}\sum_{i,j}\sqrt{D_{ii}D_{jj}}\,(K^\dagger K)_{ij}H_iH_j
 =\frac{E(\mathbf H)}{M_1}.
\]
Reflecting on the joint event and undoing the preparation gives the block $I-2E(\mathbf H)/M_1$. The linear combination of this block and the identity with coefficients $M_1/R$ and $1-M_1/R$ equals $f_A(\mathbf H)$. The sum of the absolute coefficients is $2M_1/R-1$, achieved in two queries by skipping both calls on the identity branch. The lower bound with $d=1$ and monotonicity in the budget give equality for both budgets.
\end{proof}

\subsubsection{Encoding a probability by a reflection}
We will use known projectors to encode nonnegative quantities. An event of probability $h/c$, for $c>0$ and $h\ge0$ on $B$, is implemented by a circuit $V$ with input embedding $J_*$ and a known projector $Q$ satisfying
\begin{equation}
 J_*^\dagger V^\dagger QVJ_*=h(\mathbf H)/c .
 \label{eq:gr-event}
\end{equation}
For an input $\psi$, the squared norm of $QVJ_*\psi$ is the probability of the event. Replacing $Q$ by $I-2Q$ in Eq.~\eqref{eq:gr-event} gives the selected block $I-2h(\mathbf H)/c$. This operation acts coherently throughout. For $\sum_j w_j h_j$ with known $w_j\ge0$ and events of probability $h_j/c_j$, prepare branch $j$ with amplitude $\sqrt{w_j c_j/c}$ where $c\ge\sum_j w_jc_j$. Retain orthogonal branch labels and place any excess weight on a branch that never accepts. The event then has probability $\sum_j w_j h_j/c$. We call $c$ its normalization. A linear combination of \emph{amplitude blocks} instead uses the absolute weights and unprepares the branch label. Any known contraction $K$ can be used as a block by completing the columns $\col(K,\sqrt{I-K^\dagger K})$ to a unitary. Products of selected blocks use separate flags for each selection. In particular, a rejected amplitude cannot reenter a subsequent selected block.

Suppose the normalizations of the events for $h$ and $1-h$ sum to at most four. Use the preceding combination with $c=4$. Let $Z$ prepare the combined events, $Q$ select both and $Q_h\le Q$ select the first. Put $\mathcal R(L)=I-2L$. Since $J_*^\dagger Z^\dagger QZJ_*=I/4$, direct expansion gives the exact amplification identity~\cite{GSLW}
\begin{equation}
 Z'=-Z\mathcal R(J_*J_*^\dagger) Z^\dagger\mathcal R(Q)Z,
 \qquad Z'J_*=2QZJ_* .
 \label{eq:gr-amplify}
\end{equation}
Indeed $Z'J_*=-ZJ_*+2QZJ_*+2ZJ_*-4ZJ_*(I/4)$, so all terms outside $Q$ cancel. In particular $J_*^\dagger Z'^\dagger Q_h Z'J_*=h(\mathbf H)$.
Hence $Z'^\dagger\mathcal R(Q_h) Z'$ has block $I-2h(\mathbf H)$ and uses six calls to $Z$ or its inverse.

The other ingredient is a way to use the part of a query outside the all-zero ancilla subspace. On a common eigenvector $\psi$ let $H_i\psi=x_i\psi$, $d_i=1-x_i^2$ and $G_i^\pm=(I-P)U_i^{\pm1}J$. Then
\begin{equation}
 \begin{aligned}
 (G_i^\pm)^\dagger G_i^\pm &=I-H_i^2,\\
 U_i^\dagger(Ju+G_i^+v)&=J[H_i u+(I-H_i^2)v]+G_i^-(u-H_i v)
 \end{aligned}
 \label{eq:gr-port}
\end{equation}
for system vectors $u,v$. To verify the second line, use $U_i^\dagger J=JH_i+G_i^-$ and
\[
 U_i^\dagger G_i^+
 = U_i^\dagger(U_i J-JH_i)
 = J(I-H_i^2)-G_i^-H_i .
\]
These equalities hold for any number of input ancillas. We call the image of $J$ the central subspace. Scalar probability identities below imply Eq.~\eqref{eq:gr-event} because central branches are polynomials of the common inputs, and terminal failure branches keep distinct port labels. For each fixed port the first identity in Eq.~\eqref{eq:gr-port} gives orthogonality on distinct vectors of the joint eigenbasis. Any further query on an unknown failure vector uses the same index.

\subsubsection{Why odd and even complete graphs have different costs}

On $K_m$ with unit positive couplings, expanding the energy gives $E=m\sum_i x_i^2-(\sum_i x_i)^2$. Its maximum on signs is $R=m^2$ for even $m$ and $R=m^2-1$ for odd $m$. For any unit vectors $v_i$ the relaxed objective is $m^2-\|\sum_i v_i\|^2$. Its maximum is $m^2$ since the $m$th roots of unity give planar unit vectors summing to zero. Proposition~\ref{prop:gr-mid} gives the exact two-query upper bound for even $m$. A single query cannot realize a nonconstant even function on signs, since the sign-reversal average of an affine function is constant.

For odd $m$, we construct a low-degree functional that acts as if exactly half the spins were negative. On the true layer with $t$ negative spins, the probability that all sites of a prescribed set $A$ are negative is $\binom{m-|A|}{t-|A|}/\binom mt$. Rewriting this as a polynomial in $t$ gives a formula that we can also evaluate at the noninteger $t=m/2$. This is the fractional middle layer~\cite{Grigoriev,Laurent,LPWY}. Let $m=2d+1$, $t=m/2$, $z_i=(1-s_i)/2$ and $Z=\sum_i z_i$. Use the functional
\[
 \mathcal L(z_A)=\frac{(t)_{\underline{|A|}}}{(m)_{\underline{|A|}}},
 \qquad z_A=\prod_{i\in A} z_i,\qquad
 (v)_{\underline k}=\prod_{j=0}^{k-1}(v-j).
\]
Here $z_i^2=z_i$. For $a=|A|\le m-1$ we have
\[
 \mathcal L(Zz_A)=a\mathcal L(z_A)+(m-a)\frac{(t)_{\underline{a+1}}}{(m)_{\underline{a+1}}}
 =t\mathcal L(z_A).
\]
Thus $\mathcal L((Z-t)p)=0$ for $\deg p\le m-1$ and $\mathcal L(E)=m^2$, since $\sum_i s_i=m-2Z$ and $\mathcal L((Z-t)^2)=0$. The functional is invariant under permutations and global sign reversal. In fact
$\mathcal L(\prod_{i\in A}(1-z_i))=(m-t)_{\underline a}/(m)_{\underline a}$.
This follows for each integer $t\in[0,m]$ by averaging on the layer of weight $t$, and for all real $t$ by interpolation of degree at most $a$. In particular the two moments agree at $t=m/2$. Thus the formula for $\mathcal L$ through degree $m$ agrees with the odd-degree extension used in Proposition~\ref{prop:gr-mid}.

We include the positivity argument to specify the truncation order. For homogeneous multilinear $h=\sum_{|A|=k}h_A z_A$, impose $\sum_{A\supseteq B}h_A=0$ for $|B|=k-1$. Summing over all $(k-1)$-subsets containing a fixed $B$ of size less than $k-1$ counts each $A\supseteq B$ exactly $k-|B|$ times. Thus the same cancellation holds for every $|B|<k$. The orthogonal complement of this coefficient space is spanned by the constraint rows, represented by $(Z-k+1)z_B$. In a pairing against any $p$ of degree at most $d$, for $k\le d$ these rows can be reduced to degree $k-1$ since
\[
 \mathcal L\big((Z-k+1)z_B p\big)=(t-k+1)\mathcal L(z_B p),
 \qquad \deg(z_Bp)\le(k-1)+d\le m-1 .
\]
Successively lowering the degree thus reduces any polynomial of degree at most $d$ to a sum of homogeneous terms satisfying the cancellations, without changing its pairings.

For $|A|=k$ and $|B|=j\le k$, the value $\mathcal L(z_Az_B)$ depends only on $|A\cap B|$ because $z_Az_B=z_{A\cup B}$. The functions $\binom{\ell}{i}$ for $0\le i\le j$ form a basis for functions on $\ell=0,\ldots,j$, as the matrix of their values is triangular with unit diagonal. Expand $\mathcal L(z_Az_B)$ in this basis at $\ell=|A\cap B|$. Every term with $i<k$ vanishes upon summing against $\overline h_A$, by counting $i$-subsets of $B$ contained in $A$. Distinct degrees are therefore orthogonal. For $j=k$ the only surviving basis function is $\binom{|A\cap B|}{k}=\mathbf 1_{\{A=B\}}$. Taking the $k$th finite difference at zero in the variable $|A\cap B|$ gives its coefficient
\[
 \sum_{u=0}^k(-1)^{k-u}\binom{k}{u}
 \frac{(t)_{\underline{2k-u}}}{(m)_{\underline{2k-u}}}
 =\frac{(t)_{\underline k}(m-t)_{\underline k}}{(m)_{\underline{2k}}}>0 .
\]
At integer $t=0,\ldots,m$ the identity follows by inclusion and exclusion for $k$ prescribed ones and $k$ prescribed zeros on the uniform layer. Both sides have degree at most $2k\le m$. At $t=m/2$ each factor of the numerator and denominator is positive for $0\le k\le d$. Hence $\mathcal L(|h|^2)$ equals a positive multiple of $\sum_A |h_A|^2$ for each reduced homogeneous term $h$. The degree reduction and orthogonality prove positivity for all polynomials of degree at most $d$. Thus $M_d=M_1=m^2$, giving the entire scaling interval and the lower bound $m+1$ by Eq.~\eqref{eq:gr-mid}.

For any amplitude $g$ using at most three queries, average over permutations and simultaneous reversal. The result on signs has just a constant and a multiple of $\sum_{i<j}s_i s_j$, hence is affine in $v=(\sum_i s_i)^2$. Denote this affine function by $p$. The averaging preserves $\mathcal L(g)$ and cannot increase the error on signs. Since $\mathcal L(v)=0$,
\[
 \mathcal L(g)=p(0)=\frac{m^2p(1)-p(m^2)}{m^2-1}.
\]
Both interpolation nodes occur on signs. The target values are $-1$ and $1$, so $\mathcal L(f_G)=-c$, with $c=(m^2+1)/R$ the sum of the absolute interpolation weights. Consequently $c-1\le |\mathcal L(g-f_G)|\le c\epsilon$, using the amplitude bound of Proposition~\ref{prop:gr-mid}. The two-query block $f_G/c$ attains error $1-1/c=2/(m^2+1)$ on the whole cube.

\subsubsection{An explicit circuit for odd complete graphs}

We build two events corresponding to $E$ and $R-E$. The first needs only one query. The difficulty for odd $m$ is the constant $-1$ in $R-E$. To keep every probability nonnegative, we first use that the sum of an odd number of signs has magnitude at least one. We then account separately for the components outside the all-zero ancilla subspace. Equation~\eqref{eq:gr-amplify} combines the two events at the end.
Write $S=\sum_i x_i$. Continue with odd $m$, so $R=m^2-1$. One query on the uniform index state prepares a column whose central component has entries $x_i/\sqrt m$. Selecting the index subspace orthogonal to the uniform vector gives probability
\[
 \frac{1}{m}\sum_i x_i^2-\frac{S^2}{m^2}=\frac{E}{m^2}.
\]
To complete the event we split $R-E=S^2-1+m\sum_i d_i$ into two nonnegative parts.
Put
\begin{align*}
 e_i(\sigma)&=\frac{1+\sigma x_i}{2},&
 w_i(s_{<i})&=\prod_{a<i}e_a(s_a)^2,\\
 R_i&=\prod_{a<i}(1-d_a/2),&
 b_i&=\sum_{a<i}s_a+\sum_{a>i}x_a .
\end{align*}
Here $e_i(\sigma)$ is the probability of a sign $\sigma=\pm1$ of mean $x_i$. The factor $w_i$ is the squared amplitude associated with the first $i-1$ successful sign preparations. Their total weight is $R_i$ because $e_a(+1)^2+e_a(-1)^2=1-d_a/2$. The factor $b_i$ adds the signs already obtained to the means of the sites yet to be visited. With $g(s)=(\sum_i s_i)^2-1\ge0$ one has
\begin{align}
 B_1&=\sum_s w_{m+1}(s)g(s)
     +\sum_i\frac{d_i}{2}\sum_{s_{<i}}w_i(s_{<i})b_i^2,\nonumber\\
 B_2&=m\sum_i d_i-2(1-R_{m+1}),\nonumber\\
 R-E&=B_1+B_2 .
 \label{eq:gr-first}
\end{align}
Indeed, under independent signs of probabilities $e_i(\sigma)$ the mean of $g$ is $S^2-1+\sum_i d_i$. Expand $e_i(\sigma)=e_i(\sigma)^2+d_i/4$ up to the first use of $d_i/4$. At that position the sign is uniform. It contributes variance one, which cancels the constant $-1$ in $g$, leaving conditional mean $b_i^2+\sum_{a>i}d_a$. To compute the contribution from the remaining variances, sum over all prefixes. Since $\sum_{s_{<i}}w_i(s_{<i})=R_i$ and $R_i d_i/2=R_i-R_{i+1}$, this contribution is
\[
 \sum_i R_i\frac{d_i}{2}\sum_{a>i}d_a
 =\sum_a(1-R_a)d_a=\sum_a d_a-2(1-R_{m+1}).
\]
Subtracting this expression from the mean of $g$ gives $B_1=S^2-1+2(1-R_{m+1})$ and proves Eq.~\eqref{eq:gr-first}.

For $B_1$ set $L=R+(m-1)^2$. Prepare the state
\[
 L^{-1/2}\left(\sqrt R\ket0+\sqrt{m-1}\sum_{j=2}^m\ket j\right).
\]
Use one indexed query on the nonzero labels and retain only central outputs. Next generate signs in order by Hadamard tests of $U_i$ or its inverse. The central branch for $s_i$ has amplitude $e_i(s_i)$. For a given query direction, the two failure branches have columns $s_iG_i^\pm/2$ and combine into one flag with column $G_i^\pm/\sqrt2$ by a Hadamard transform on the sign register. Store the earlier signs and the position of this failure in orthogonal labels. Stop at the first failure. If all tests return to the center, select label zero and attenuate by $\sqrt{g(s)/R}$. On failure at $i$, project the labels of the initial query onto the row
\[
 u_0=\frac{\sum_{a<i}s_a}{\sqrt R},\qquad
 u_j=\frac{\mathbf 1_{\{j>i\}}}{\sqrt{m-1}}\quad(j\ge2).
\]
Its squared norm is at most $(i-1)^2/R+(m-i)/(m-1)\le1$. After the projection the selected column at this prefix is
\[
 \frac{b_i}{\sqrt{2L}}\left(\prod_{a<i}e_a(s_a)\right)G_i^\pm\psi .
\]
The all-success amplitude at signs $s$ is $\sqrt{g(s)/L}\prod_i e_i(s_i)$. Squaring it and the displayed failure columns, using $\|G_i^\pm\psi\|^2=d_i$ and summing over orthogonal labels gives probability $B_1/L$. The initial query evaluates the suffix before the unknown failure column is produced.

For $B_2$ choose a subset $T$ by including each index independently with probability $1/2$. Define $v=|T|$, $X_T=\prod_{i\in T}x_i$, $p_T=1-X_T^2$, $K_T=v\sum_{i\in T}d_i-p_T$. Then
\[
 B_2=2\mathbb E_T\left[(m-v)\sum_{i\in T}d_i+K_T\right]
\]
since $\mathbb E_T X_T^2=R_{m+1}$. The quantity $p_T$ is the probability that at least one of a collection of independent events with probabilities $d_i$ occurs. In particular $p_T\le\sum_{i\in T}d_i$ and $K_T\ge0$. To realize $K_T$ coherently we need an expression with only positive weights. For $v\le1$, $K_T=0$. Otherwise split $T=A\sqcup D$ into parts of sizes $a,b$ differing by at most one. Expanding $p_T=p_A+p_D-p_Ap_D$ gives
\begin{align}
 K_T&=\frac va K_A+\frac vb K_D+
 \frac{v^2}{2ab}\left(\frac{b p_A+a p_D}{v}\right)^2
 +\frac{b}{2a}(1-X_A^4)+\frac{a}{2b}(1-X_D^4).
 \label{eq:gr-bisect}
\end{align}
For example, substituting $1-X_A^4=2p_A-p_A^2$ and its counterpart for $D$ shows that the last three terms add up to $(b/a)p_A+(a/b)p_D+p_Ap_D$. Each of these three terms in Eq.~\eqref{eq:gr-bisect}, without its scalar weight, can be realized as a probability. To see this, take the product circuit $V_A$ with fresh ancillas and central block $X_A$. A flag records the all-zero ancilla outcome. We then undo $V_A$ and select zero ancillas again. If $J_*$ embeds the zero ancillas and $P_*=J_*J_*^\dagger$, the two flag blocks on a joint eigenvector are
\[
 J_*^\dagger V_A^\dagger P_* V_AJ_*=X_A^2,\qquad
 J_*^\dagger V_A^\dagger(I-P_*) V_AJ_*=1-X_A^2=p_A ,
\]
where we read both sides as scalars on that eigenvector. The complement of the first event gives $1-X_A^4$. Combining the second blocks for $A,D$ coherently with weights $b/v,a/v$ gives the displayed convex combination as an amplitude. Its squared modulus is the probability used in the recursion.

For $v=1$ the zero term $K_T=0$ needs no branch. For $v\ge2$ an induction realizes $K_T/(v^2-1)$ as a probability, because the normalization at any nontrivial split is
\[
 \frac va(a^2-1)+\frac vb(b^2-1)
 +\frac{v^2}{2ab}+\frac b{2a}+\frac a{2b}=v^2-1 .
\]
For each $T$ with $v>0$ add $(m-v)v$ for the direct $d_i$ events. Including the empty set gives $2\mathbb E_T[mv-\mathbf 1_{\{v>0\}}]=m^2-2+2^{1-m}\le R$.

In implementing Eq.~\eqref{eq:gr-bisect}, each branch chooses a single summand and descends the recursion only if that summand contains a smaller $K_A$ or $K_D$. Thus each branch executes just one terminal circuit. Products use at most $\lceil m/2\rceil$ factors and their inverses. We may alternate query directions starting with $+$ because both central blocks are $H_i$, and the reversed inverse word continues this alternation. In the coherent combination of $p_A$ and $p_D$ the shorter word is padded at its end, and all ancillary selections are mapped to a common output before unpreparing the branch label. The initial query and sign tests also fit in $m+1$ alternating slots. For $h=E/R$ and $1-h=(B_1+B_2)/R$, the normalizations sum to at most
\[
 \frac{m^2+L+R}{R}=4-\frac{2m-3}{R}\le4 .
\]
One amplification iteration and the final reflection cost at most $6(m+1)$ queries. This proves Theorem~\ref{thm:gr-complete}.

\subsection{Optimal circuit for a triangular face}\label{app:gr-tri}

Identify all variables of the same color. Each triple becomes a copy of the same triangle polynomial. A query in this restricted problem is simulated by one query to the three oracles, by computing the color of the requested index, querying that color, and undoing the index computation. Thus the $m=3$ lower bounds from the preceding proof apply to Proposition~\ref{thm:gr-triangle}. At most one query gives a constant after sign-reversal averaging, so the two attained values $\pm1$ force error one. The zero block attains this error. At two or three queries Theorem~\ref{thm:gr-complete} gives the lower bound $1/5$ and the scale $\nu_2(f_T)=5/4$.
A coherent average of the blocks $4f_T/5$, with weights $\omega_T$, realizes $4F/5$ and attains this error on the whole cube. It remains to realize one triangle with four queries. All triangles will use the same direction sequence.

\subsubsection{The two-query state preparation}
Here we derive the controls and angles of Fig.~\ref{fig:triangle}. For a vector of three entries write $\langle a\rangle=(a_1+a_2+a_3)/3$ and take products componentwise. Use lower-case $i$ for the vertex register and $r,h$ for the row and the flag. In this proof $\bx=(x_1,x_2,x_3)^{\mathsf T}$ is the triple of joint eigenvalues. Define
\[
 P_0=\mathbf1\mathbf1^{\mathsf T}/3,\qquad P_\perp=I-P_0,\qquad
 K=\frac{1}{\sqrt3}\begin{pmatrix}0&1&-1\\-1&0&1\\1&-1&0\end{pmatrix}.
\]
These projections act on the vertex label. The signal projection $P=JJ^\dagger$ acts on the oracle register. The convention $R(\phi)e_1=(\cos\phi,\sin\phi)^{\mathsf T}$ gives
\[
 L=\begin{pmatrix}
 1/\sqrt3&-\sqrt{2/3}&0\\
 1/\sqrt3&1/\sqrt6&-1/\sqrt2\\
 1/\sqrt3&1/\sqrt6&1/\sqrt2
 \end{pmatrix},
 \qquad L V L^\dagger=P_0+K,\qquad K^\dagger K=P_\perp .
\]
Thus $L^\dagger$ expresses the uniform mode as $i=1$. The other two modes span the plane on which $V$ is a rotation through $-\pi/2$. The sign of this rotation is tied to the displayed order of the vertices.

Let $\mu=\langle\bx\rangle$, $a=\bx-\mu\mathbf1$, $b=Ka$ and $v=\langle a^2\rangle$. We have $\langle b^2\rangle=v$, $\langle\bx b\rangle=0$ and
\begin{equation}
 \frac{1-f_T}{2}=\frac18\sum_{i<j}(x_i-x_j)^2=\frac98 v .
 \label{eq:tri-prob}
\end{equation}
The factor $9/8$ follows directly from $\sum_{i<j}(x_i-x_j)^2=3\sum_i(x_i-\mu)^2$. The table illustrates the probability needed before reflection, including the case of a zero spin in the spin-one model.
\[
 \begin{array}{c|ccc}
 (x_1,x_2,x_3)& v & (1-f_T)/2 & f_T\\ \hline
 (1,1,1) & 0 & 0 & 1\\
 (1,0,-1) & 2/3 & 3/4 & -1/2\\
 (1,1,-1) & 8/9 & 1 & -1
 \end{array}
\]
The first two gates $L,S$ prepare a uniform superposition and query the three vertices. In the following amplitude formulas we omit the common $1/\sqrt3$. For input in row zero, the gate $\mathsf M$ acts on the central index column by the isometry
\[
 \begin{pmatrix}-P_0+\cos\theta\,P_\perp\\ \sin\theta\,K\end{pmatrix}.
\]
Indeed $L^\dagger$ exposes the three modes, $Z_1$ changes the sign of the first, and $R(\theta)$ splits the other two between rows. Row one undergoes $V$ before returning to the vertex basis with $L$. The gates on the signal space leave the exterior untouched. There $Z_P=2P-I$ gives the needed minus sign in row zero, and all port labels are retained. This prescription defines a unitary on both rows, including inputs outside the prepared column.

Immediately before $S^\dagger$, the central coefficients on the two rows are $-\mu\mathbf1+\cos\theta\,a$ and $\sin\theta\,b$. Applying Eq.~\eqref{eq:gr-port} to each port gives the following amplitudes after this inverse query.
\begin{equation}
 \begin{array}{c|cc}
 &\text{central coefficient at }i& \text{coefficient of } G_i^-\\ \hline
 r=0&-1+(1+\cos\theta)x_i a_i &(1+\cos\theta)a_i\\
 r=1&\sin\theta\, x_i b_i &\sin\theta\, b_i
 \end{array}
 \label{eq:tri-rows}
\end{equation}
To check row zero, the two arguments of the second line in Eq.~\eqref{eq:gr-port} are $(-\mu+\cos\theta\,a_i)\psi$ and $-\psi$. The central coefficient is
\[
 x_i(-\mu+\cos\theta\,a_i)-(1-x_i^2)
 =-1+(1+\cos\theta)x_i a_i ,
\]
using $x_i-\mu=a_i$. The exterior coefficient is $-\mu+\cos\theta\,a_i+x_i=(1+\cos\theta)a_i$. For row one the second argument is zero, so both outputs follow by multiplying the first argument by $x_i$ and $G_i^-$, respectively. No gate needs to identify the unknown vector $G_i^-\psi$ within its port.

We now determine $\theta$. We discard the uniform central mode in each row. Row one has zero mean. In row zero the uniform amplitude is $-1+(1+\cos\theta)v$ since $\langle\bx a\rangle=v$. On $(1,1,-1)$ the event probability in Eq.~\eqref{eq:tri-prob} is one. Hence no amplitude may be discarded at $v=8/9$. This fixes $1+\cos\theta=9/8$. Choosing the positive sine gives $\sin\theta=\sqrt{63}/8$.

\subsubsection{Allocating the probability between the two rows}
Applying $L^\dagger$ on the signal space and then $V^\dagger$ on row one aligns the two nonuniform parts. In the original vertex basis they are proportional to
\[
 u=P_\perp(\bx a),\qquad w=K^\dagger(\bx b).
\]
The actual circuit stores their last two coordinates in the $L$ basis. The scale factors are the entries of $D_0=\diag(9/8,\sqrt{63}/8)$. To compare their norms put $z=a^2-v\mathbf1$. Two elementary identities for a centered triple simplify the calculation. First, $a_1(a_2-a_3)=a_3^2-a_2^2$ because $a_1=-(a_2+a_3)$. Cycling the indices gives $ab=-Kz$. Second,
\[
 \sum_{i<j}a_i^2a_j^2
 = (a_1a_2+a_2a_3+a_3a_1)^2
 =\frac14\left(\sum_i a_i^2\right)^2 .
\]
The cross terms in the first square sum to $2a_1a_2a_3\sum_i a_i=0$. Therefore $\sum_i a_i^4=(\sum_i a_i^2)^2/2$ and $\langle z^2\rangle=\langle a^4\rangle-v^2=v^2/2$. Using $K^\dagger K=P_\perp$ and $\langle z\rangle=0$ gives
\begin{align}
 u&=\mu a+z,\qquad w=\mu a-z,\qquad
 \langle(u-w)^2\rangle=2v^2,\nonumber\\
 \langle u^2\rangle&=\langle\bx^2 a^2\rangle-v^2,\qquad
 \langle w^2\rangle=\langle\bx^2 b^2\rangle .
 \label{eq:tri-loss}
\end{align}
The last line follows by subtracting the squared means. In particular, the difference between the rows recovers precisely the information needed to compensate for removing the uniform mode.

Let $p$ and $q$ be the two nonnegative weights of the accepted exterior probability
\[
 p\langle(\mathbf1-\bx^2)a^2\rangle+
 q\langle(\mathbf1-\bx^2)b^2\rangle,\qquad p+q=9/8 .
\]
The event must have total probability $(p+q)v$. Subtract the exterior expression from this value and use $\langle a^2\rangle=\langle b^2\rangle=v$. The required central contribution is
\[
 p\langle\bx^2 a^2\rangle+q\langle\bx^2 b^2\rangle
 =p\langle u^2\rangle+q\langle w^2\rangle+pv^2 .
\]
Equation~\eqref{eq:tri-loss} lets us express the last term using the same two rows. The result is
\[
 p\langle u^2\rangle+q\langle w^2\rangle
       +\tfrac p2\langle(u-w)^2\rangle .
\]
Its matrix on each pair of unscaled coordinates is
\[
 B=\begin{pmatrix}3p/2 &-p/2\\ -p/2&q+p/2\end{pmatrix}.
\]
For this choice of a common quadratic form to be implementable we need $B\preceq D_0^2$, since the available central column is scaled by $D_0$. Substituting $q=9/8-p$ yields
\begin{equation}
 \det(D_0^2-B)=-\left(p-\frac{27}{64}\right)^2 .
 \label{eq:tri-weight}
\end{equation}
A positive semidefinite matrix has nonnegative determinant. The only possible choice here is $p=27/64$, $q=45/64$. Substitution gives
\[
 D_0^2-B=\frac9{128}
 \begin{pmatrix}9&3\\3&1\end{pmatrix}\succeq0.
\]
This determines the weights for the proposed two rows. The optimality of the query count follows separately from the complete-graph bound.

\subsubsection{From the probability weights to the rotation angles}
On the central nonuniform modes the acceptance matrix on the two rows is
\[
 D_0^{-1}BD_0^{-1}= I-\frac47 e e^{\mathsf T},
 \qquad e=\frac{1}{\sqrt8}\begin{pmatrix}\sqrt7\\1\end{pmatrix}.
\]
The two eigenvalues are $3/7$ along $e$ and one along its orthogonal complement. Thus only one rotated row needs attenuation. The rotation $R(-\gamma)$, with $\tan\gamma=1/\sqrt7$ and $\gamma$ in the first quadrant, sends $e$ to row zero. Rotate the flag on that row by $\eta$ with $\cos\eta=\sqrt{3/7}$, leaving row one unchanged. Retaining $h=0$ implements the displayed probability matrix. The uniform vertex mode remains excluded even though the row rotation is applied there too.

On $I-P$, keep the vertex and row labels and rotate the flag independently on each row. The respective cosines are
\[
 \frac{\sqrt{27/64}}{9/8}=\frac1{\sqrt3}=\cos\xi,\qquad
 \frac{\sqrt{45/64}}{\sqrt{63}/8}=\sqrt{\frac57}=\cos\zeta.
\]
All flag angles lie in $[0,\pi/2]$. These are exactly the controls of $\mathsf N$. On the event $h=0$ with the uniform central mode excluded, the central and exterior terms now sum to $(p+q)v=9v/8$. Different joint eigenvectors remain orthogonal in the accepted column by Eq.~\eqref{eq:gr-port}, including at $x_i=\pm1$ where the corresponding exterior vector is zero.

For the reflection, change the sign at $h=0$, then change it back at $h=0,i=1$ inside $P$. This implements $I-2\Pi$ of Eq.~\eqref{eq:tri-ops}. The selected block after reversing the preparation is $1-2(9v/8)=f_T$ on each eigenvector. Each half uses $S$ followed by $S^\dagger$, giving the order $+,-,+,-$. A two-qubit implementation of $i$ may encode the three vertices by $00,01,11$ and reserve $10$ for a bypass. In that order both adjacent two-level rotations in Eq.~\eqref{eq:tri-basis} reduce to controlled $R_y$ gates. The bypass is never populated.

\subsubsection{Using a superposition of faces}
For a periodic lattice take the two faces of the cell anchored at $(u,v)$ to be
\[
 \big((u,v),(u+1,v),(u,v+1)\big),\qquad
 \big((u+1,v+1),(u,v+1),(u+1,v)\big)
\]
with coordinates reduced modulo the periods. Prepare the anchor uniformly and the orientation with a Hadamard gate. For general weights $\omega_T$, use a known preparation with amplitudes $\sqrt{\omega_T}$. Each binary split of a prefix with positive weight $w$ and child weights $w_0,w_1$ uses the plane angle $\arccos\sqrt{w_0/w}$, with zero-weight prefixes skipped. This supplies arbitrary face weights without changing the five angles of Table~\ref{tab:tri-angles}.

At each local query compute the global site of vertex $i$ of the selected face into a fresh index, apply the corresponding indexed call, then erase the global index by reversing the classical lookup. The face label remains coherent and distinct throughout. More explicitly, let $B$ prepare the face state from $\ket0$, and let $V_T=W_T^\dagger(I-2\Pi)W_T$ denote the face reflection, including all its ancillas. Then
\[
 V_F=(B^\dagger\otimes I)\left(\sum_T\ket T\bra T\otimes V_T\right)(B\otimes I)
\]
is a reflection because its middle factor squares to the identity. Selecting the zero face label gives $\sum_T\omega_T V_T$, and selecting the remaining initial ancillas yields $\sum_T\omega_T f_T(\mathbf H)$. Each edge of the periodic lattice is counted twice, yielding Eq.~\eqref{eq:tri-lattice} for the uniform average. A common three-coloring is needed for the matching lower bound above. The upper construction uses only an ordering of the vertices of each face.

For example, the $3\times3$ torus has $18$ faces and $27$ edges. The block for the uniform face state is
\[
 I-\frac1{36}\sum_{\langle i,j\rangle}(H_i-H_j)^2 .
\]
On signs the interaction sum $\sum_{\langle i,j\rangle}s_i s_j$ ranges from $-9$ to $27$. Giving one color a minus sign and the other two a plus sign attains the lower endpoint, since each face then has two unlike pairs. Aligned spins attain the upper endpoint. These configurations map to $-1$ and $1$, respectively. For general commuting contractions the same circuit retains the $H_i^2$ terms.

\subsection{Spectral transformations and trace moments}\label{app:gr-moments}

\subsubsection{The Chebyshev recurrence and the approximate lower bound}
For the reflection $V_F$ of Sec.~\ref{sec:tri-circuit} and the embedding $J_0$ of Sec.~\ref{sec:wave}, we have $J_0^\dagger V_FJ_0=F$ and $V_F^2=I$.
If $F\psi=s\psi$ and $v=J_0\psi$, then
\[
 (RV_F)v=2sv-V_Fv,\qquad (RV_F)V_Fv=v.
\]
Consequently $(RV_F)^2v=2s(RV_F)v-v$.
Multiplying by $(RV_F)^{t-1}$ and projecting with $J_0^\dagger$ shows that $u_t=J_0^\dagger(RV_F)^t v$ obeys
\[
 u_0=\psi,\qquad u_1=s\psi,\qquad u_{t+1}=2s u_t-u_{t-1}.
\]
Thus $u_t=T_t(s)\psi$.
This proves Eq.~\eqref{eq:wave-walk} on a joint eigenbasis, including $s=\pm1$, at four queries per step.

Give the three colors the values $x,x,-x$.
Every triangle then has $f_T=1-2x^2$, so the target restricts to
\[
 T_t(1-2x^2)=(-1)^t T_{2t}(x).
\]
By Theorem~\ref{thm:budget}, a uniform implementation within error $\epsilon$ gives a polynomial of degree at most the query count with the same error on this line.
For $\epsilon<1$, its real part has alternating signs at the $2t+1$ extrema $x_j=\cos(j\pi/(2t))$, $0\le j\le 2t$.
It therefore has at least $2t$ distinct zeros.
This gives the approximate lower bound in Eq.~\eqref{eq:wave-bounds}.

\subsubsection{A stronger lower bound at zero error}
We prove that $2t+1$ queries cannot give $G_t=T_t(F)$ exactly. Identifying variables by color reduces the problem to a single face. Write $f$ for its polynomial. It suffices to prove the claim on the scalar reflection family
\[
 U_j=\begin{pmatrix}x_j&y_j\\y_j&-x_j\end{pmatrix},
 \qquad x_j^2+y_j^2=1,\qquad j=1,2,3 .
\]
Both signs of each $y_j$ are allowed. We work only with this restricted family throughout the induction, so all calls are self-adjoint. A designated scalar amplitude may use arbitrary fixed input and output vectors.

The proof uses the extrema where the response equals $-1$. At these points every component of a vector with squared norm $(1+T_t(f))/2$ must vanish. We construct such a vector of degree at most $t$ from the two halves of the circuit. Its zeros then force factors of degree two in every component. For odd $t$ this leaves too few degrees of freedom to represent a triangle. For even $t$ it gives a shorter circuit for order $t/2$.

Pad a putative circuit to $2t+1$ calls. Cut it at the middle call as in Proposition~\ref{prop:gr-mid}. The columns $a$ propagated from the input and $b$ propagated backward from the output are unit vectors whose entries have total degree at most $t$ in $(x,y)$. Including the skip port, we have
\[
 T_t(f)=\langle b_0,a_0\rangle+\sum_{j=1}^3\langle b_j,U_j a_j\rangle .
\]
Let $p$ denote the parity of $t$ and $r$ the opposite parity, under simultaneous negation of all six variables. The $r$ components have degree at most $t-1$. At the skip port set $A_0=(a_0^p,a_0^r)$ and $B_0=(b_0^p,b_0^r)$. At each nonzero port set
\[
 A_j=(a_j^p,U_j a_j^r),\qquad B_j=(U_j b_j^r,b_j^p).
\]
The superscripts denote the even and odd parts formed by half the sum and half the difference of the values at $(x,y)$ and $(-x,-y)$. Since $U_j$ is unitary on the circle and only multiplies terms of degree at most $t-1$, the concatenated columns $A,B$ have degree at most $t$. Their norms are one. For example, $\|A\|^2=(\|a(x,y)\|^2+\|a(-x,-y)\|^2)/2=1$. Their inner product is the even part of the original amplitude, which equals $T_t(f)$. In particular
\begin{equation}
 h=(A+B)/2,\qquad \|h\|^2=(1+T_t(f))/2 .
 \label{eq:wave-mid}
\end{equation}
The column $h$ is itself an attainable selected output in at most $t+1$ calls. To separate parities, coherently run a half circuit with and without a minus sign at each nonempty query port and apply a Hadamard to the control. This sign uses only a known label phase. Route the components as displayed and apply one further controlled query. The two halves can share this schedule because the inputs are reflections. A Hadamard on the branch selecting the two columns gives their half sum as its zero component.

Reduce even powers of $y_j$ using the circle equations. This gives
\[
 h(x,y)=\sum_{S\subseteq\{1,2,3\}}
       \left(\prod_{j\in S}y_j\right) h_S(x),\qquad \deg h_S\le t-|S|.
\]
For each $c\in(-1,1)$ with $T_t(c)=-1$, all the $h_S$ vanish on the part of $f=c$ in the open cube. Indeed, for fixed $x$ put $y_j=\sigma_j\sqrt{1-x_j^2}$ with independent uniform signs $\sigma_j$. Equation~\eqref{eq:wave-mid} implies $h(x,y)=0$ for every such choice. Multiplying by $\prod_{j\in S}\sigma_j$ and averaging leaves just $\big(\prod_{j\in S}\sqrt{1-x_j^2}\big)h_S(x)=0$. The prefactor is nonzero in the open cube.

Each entry of $h_S$ is therefore divisible by $f-c$. To see this explicitly, use orthonormal coordinates $u,v$ orthogonal to $(1,1,1)$ and $w$ parallel to it. The surface is the cylinder $u^2+v^2=4(1-c)/3$. It contains a relatively open patch in the cube through $(a,a,-a)$ in the original coordinates, with $a=\sqrt{(1-c)/2}<1$. For an interval of $w$, vanishing on an arc implies vanishing on the full circle by trigonometric polynomial uniqueness. Division by the cylinder equation leaves a remainder linear in $u$. Evaluating at both roots for an open set of $(v,w)$ makes that remainder zero. Distinct levels give relatively prime factors.

If $t=2k+1$, let $P_k=U_k^{\rm Ch}-U_{k-1}^{\rm Ch}$, where $U_j^{\rm Ch}(\cos\theta)=\sin((j+1)\theta)/\sin\theta$ and $U_{-1}^{\rm Ch}=0$. Then
\[
 \frac{1+T_{2k+1}(s)}2=\frac{1+s}{2}P_k(s)^2 .
\]
For $s=\cos\theta$ this follows from $P_k(\cos\theta)=\cos((2k+1)\theta/2)/\cos(\theta/2)$. Its $k$ roots have $\theta=(2j+1)\pi/(2k+1)$ for $0\le j<k$ and are distinct interior levels of the indicated type. Dividing $h$ by $P_k(f)$ leaves a column of degree at most one with squared norm $(1+f)/2$, by continuity also at the removed levels. On signs, where $y=0$, this column would have the form $v_0+\sum_i x_i v_i$ and satisfy
\[
 \Big\|v_0+\sum_i x_i v_i\Big\|^2
 =\tfrac14\big(1+x_1x_2+x_2x_3+x_3x_1\big).
\]
Comparison of sign coefficients gives $\sum_{i=1}^3\|v_i\|^2\le1/4$ and $\operatorname{Re}\langle v_i,v_j\rangle=1/8$ for each $i\ne j$. Expanding the squared distances would therefore give the contradiction
\[
 0\le\sum_{i<j}\|v_i-v_j\|^2
 =2\sum_i\|v_i\|^2-2\sum_{i<j}\operatorname{Re}\langle v_i,v_j\rangle
 \le \frac12-\frac34 .
\]

If $t=2k$, the right side of Eq.~\eqref{eq:wave-mid} is $T_k(f)^2$. Its $k$ distinct interior zero levels force $h=T_k(f)v$ for a constant unit vector $v$, since $T_k(f)$ has total degree $2k$. Selecting $v$ gives a circuit for $T_k(f)$ in at most $t+1=2k+1$ calls on the same family. Repeated halving reaches the odd case. This proves the exact lower bound in Eq.~\eqref{eq:wave-bounds}.

\subsubsection{Moments at infinite temperature}
For the system dimension $N$ the maximally entangled state in Sec.~\ref{sec:wave} gives
\[
 \bra{\Omega}(G_t\otimes I)\ket{\Omega}
 =\frac{1}{N}\sum_a\bra a G_t\ket a
 =\frac{1}{N}\sum_{a=1}^N T_t(\lambda_a),
\]
where $\lambda_a$ are the eigenvalues of $F$, counted with multiplicity.
The final expression is the Chebyshev moment of the normalized density of states.

For the uniform lattice, put $\mu_k=\langle H_i^k\rangle$. In the normalized trace, the site variables are independent and uniform over the spin levels. Write the centered operator as
\[
 F-\langle F\rangle I
 =\frac{1}{2n}\left[-3\sum_i (H_i^2-\mu_2 I)
                 +\sum_{\langle i,j\rangle}H_iH_j\right].
\]
The variance of a single $H_i^2$ is $\mu_4-\mu_2^2$. A single bond has second moment $\mu_2^2$.
Both spin models have $\mu_1=0$, and traces factor over sites.
Distinct edges have zero covariance since at least one site
occurs just once. The same argument removes the cross terms
between edges and single-site squares. Summing the variances
of $n$ site terms and $3n$ edge terms in Eq.~\eqref{eq:tri-lattice}
gives
\begin{align}
 \langle F\rangle&=1-\tfrac32\mu_2,\nonumber\\
 4n\big(\langle F^2\rangle-\langle F\rangle^2\big)
 &=9(\mu_4-\mu_2^2)+3\mu_2^2 .
 \label{eq:spin-variance}
\end{align}
In the Ising model $\mu_4=\mu_2=1$, and for spin one $\mu_4=\mu_2=2/3$.
With $T_1(F)=F$ and $T_2(F)=2F^2-I$, these values give Eq.~\eqref{eq:spin-moments}.

\paragraph{An exact count on nine sites.}
In a $3\times3$ periodic lattice each color class contains three sites. The six neighbors of any site are all six sites of the other two colors. Label the three classes by $a,b,c$, write $s_a,s_b,s_c$ for their spin sums, and put $r=\sum_{i=1}^9 z_i^2$ for a configuration of spin eigenvalues $z_i$. Each square occurs in six bonds and the sum of all bond products is $s_a s_b+s_b s_c+s_c s_a$. Thus Eq.~\eqref{eq:tri-lattice} gives the rescaled eigenvalue
\[
 s=1-\frac{r}{6}+\frac{s_a s_b+s_b s_c+s_c s_a}{18}.
\]
For a single color, the coefficient of $X^uY^v$ in $(XY+X^{-1}Y)^3$ counts Ising assignments with spin sum $u$ and sum of squares $v$. For spin one the polynomial becomes $(1+XY+X^{-1}Y)^3$. Choose one term for each color, multiply their coefficients and add this multiplicity to the bin for $s$. This yields Fig.~\ref{fig:small-torus}(a). For example, the Ising counts are
\[
\begin{array}{c|rrrrrrr}
 18s&-18&-14&-10&-6&-2&6&18\\ \hline
 \text{Multiplicity}&42&54&270&72&54&18&2
\end{array}
\]
and sum to $512$. The spin-one counts sum to $19\,683$, with $2\,484$ states at $-1/18$. Divide each multiplicity by the corresponding total to obtain $p_s$. For panel (b), use $T_0(s)=1$, $T_1(s)=s$, and $T_{t+1}(s)=2sT_t(s)-T_{t-1}(s)$ before averaging with weights $p_s$. All these values are rational.

\subsection{Exact and approximate Pauli expansions}\label{app:gr-pauli}

\subsubsection{Proof of Proposition~\ref{prop:spin-lcu}}
On the uniform periodic Ising lattice, Eq.~\eqref{eq:tri-lattice} becomes $F=-I/2+\sum_{\langle i,j\rangle}Z_i Z_j/(2n)$. The normalization factor of its direct Pauli expansion is $1/2+3n/(2n)=2$.

Now restrict the computational basis to configurations with two colors of spins fixed at $+1$. Denote the $N_c=n/3$ remaining spins by $z_1,\ldots,z_{N_c}\in\{\pm1\}$. A face with spins $1,1,z_i$ has value $f_T=z_i$. Each free spin belongs to six faces, so the restricted diagonal of $F$ is $\bar z=N_c^{-1}\sum_{i=1}^{N_c}z_i$. The corresponding diagonal of $G_t$ is $T_t(\bar z)$.

Any function $g$ of these signs has a unique expansion
\[
 g(z)=\sum_{S\subseteq\{1,\ldots,N_c\}}\widehat g(S)\prod_{i\in S}z_i ,
\]
since the products are orthonormal under uniform independent signs. Taking the diagonal removes every Pauli string containing $X$ or $Y$. Restricting the surviving strings to the fixed spins can only merge products, so $\sum_S|\widehat g(S)|\le\sum_j |c_j|$ for the restricted diagonal $g$ of any $\sum_j c_jP_j$.

This inequality also holds for each expansion in bounded real functions of single spins. Combine factors on each site first. On a free spin $z$, the resulting function is $a+bz$ with $|a|+|b|=\max\{|a+b|,|a-b|\}\le1$ for real $a,b$. Multiplying across sites gives a coefficient sum of at most one for each term before the outer weight. The triangle inequality then gives the claimed bound even for complex outer weights.

For $g=T_t(\bar z)$ the leading term is $2^{t-1}\bar z^t$. A product of $t$ distinct spins comes only from this term and has coefficient $2^{t-1}t!/N_c^t$. All repetitions lower the degree after using $z_i^2=1$. Summing over the $\binom{N_c}{t}$ choices gives the first inequality of Eq.~\eqref{eq:spin-lcu}. The second follows from
\[
 \frac{t!\binom{N_c}{t}}{N_c^t}
 =\prod_{j=0}^{t-1}\left(1-\frac{j}{N_c}\right)
 \ge 1-\frac{t(t-1)}{2N_c}\ge\frac12 .
\]

\subsubsection{Stability under a fixed operator error}
Let $t\ge5$ and $N_c\ge2\pi^2t^2$. For either kind of expansion in Proposition~\ref{prop:spin-lcu}, write $B$ for its sum before applying the LCU normalization. Then
\begin{equation}
 \|B-G_t\|\le\frac14
 \quad\Longrightarrow\quad
 \sum_j|c_j|\ge 2^{k-1},
 \qquad k=\lfloor 2t/3\rfloor-\lceil t/3\rceil .
 \label{eq:spin-robust}
\end{equation}
Individual coefficients of the exact expansion may change under approximation. We test the approximation on families of independent spin distributions whose means pass through consecutive extrema of $T_t$. A small absolute coefficient sum would make the high-degree terms negligible near the center, leaving a polynomial of too low a degree to follow the sign changes.

The restricted diagonal $g$ of $B$ satisfies $|g(z)-T_t(\bar z)|\le1/4$ pointwise. Take independent signs of common mean $x$ and let
\[
 r(x)=\mathbb E_x g(z)=\sum_S\widehat g(S)x^{|S|}.
\]
At the $k+1$ points $x_j=\cos(j\pi/t)$ with $\lceil t/3\rceil\le j\le\lfloor 2t/3\rfloor$ we have $|x_j|\le1/2$. For any $u\in[-1,1]$,
\[
 |\arccos u-\arccos x_j|\le\pi |u-x_j|.
\]
To see this, set $\theta=\arccos u$ and $\phi=\arccos x_j$. The identity $|u-x_j|=2\sin((\theta+\phi)/2)\sin(|\theta-\phi|/2)$ gives the bound since the first sine is at least $1/2$ and the second at least $|\theta-\phi|/\pi$. Using $\cos y\ge1-y^2/2$ and $\mathbb E_{x_j}(\bar z-x_j)^2\le1/N_c$, we find
\[
 (-1)^j\operatorname{Re} r(x_j)
 \ge 1-\frac{\pi^2t^2}{2N_c}-\frac14\ge\frac12 .
\]
If $\sum_j|c_j|<2^{k-1}$, deleting all terms of degree at least $k$ from $r$ changes each of these values by at most $2^{-k}\sum_S|\widehat g(S)|<1/2$. The real part of the remaining polynomial still alternates in sign at $k+1$ points. It would have at least $k$ distinct zeros despite having degree below $k$, proving Eq.~\eqref{eq:spin-robust}.

\subsection{Extension to weighted planar graphs}\label{app:gr-planar}

\begin{theorem}[Planar graphs]\label{thm:gr-structure}
For every planar graph with weights and signs as in
Eq.~\eqref{eq:gr-signed} and $R_G>0$, $Q_0(f_G)\le10$.
\end{theorem}

The normalized energy of a single bond is easy to encode. However, minimizing each bond separately can give mutually inconsistent spin assignments around a cycle. We first construct a block for a cycle where one bond has to remain unsatisfied, with this loss already included in its normalization. We then use planarity to distribute the weights among such cycles and the remaining single bonds while preserving $R_G$. Planarity is used only in this last step. Throughout we use
$d_i=1-x_i^2$ and the central and exterior columns of
Eq.~\eqref{eq:gr-port}.

\subsubsection{Frustrated cycles}

Call a cycle frustrated if an odd number of its edges have $\tau_e=1$. Satisfying edge $ij$ means $s_j=-\tau_{ij}s_i$. The product of these sign changes around a frustrated cycle is $-1$, so enforcing all bonds would send the initial spin to its negative. For a cycle of length $n$ with unit weights one can satisfy $n-1$ edges by propagating signs along a path. It follows that $R_G=4(n-1)$. Choose $\sigma_1=1$ and $\sigma_{i+1}=-\tau_{i,i+1}\sigma_i$ for $i<n$. Write $z_i=\sigma_i x_i$, $z_{n+1}=-z_1$, and $c=1/[2(n-1)]$. The event required is
\[
 p=E_G/[4(n-1)]=\tfrac c2\sum_i(z_i+z_{i+1})^2 .
\]

The quantity $p$ is already a sum of squares of linear forms. To complete the circuit we also need a decomposition of $1-p$ compatible with Eq.~\eqref{eq:gr-port}. The following triangulation expresses the correlations on the cycle in terms of only three sites at a time.

Triangulate a convex $n$-gon and average its $n$ cyclic translates. Give every occurrence of a triangle $T=(i,j,k)$, $i<j<k$, weight $\lambda_T=1/n$. The total weight is $n-2$ and the weight at any vertex is $\rho=3(n-2)/n$. Let $E_T$ restrict a column to these three indices. Define
\[
 D=\begin{pmatrix}0&1&-1\\1&0&1\\-1&1&0\end{pmatrix},\quad
 z_T=E_T z,\quad h_T=Dz_T .
\]
Set $S_T=1-z_i z_j-z_j z_k+z_i z_k$. In each triangulation an interior chord joins the extreme indices of one incident triangle and adjacent indices of the other, so its contributions cancel. Therefore $\sum_T\lambda_T E_T^{\mathsf T}D E_T=A_c$, the signed adjacency matrix with a minus sign on the closing edge only. In particular,
\[
 \sum_T\lambda_T S_T=(n-2)-\sum_i z_i z_{i+1},\qquad
 p=c\left(\sum_i z_i^2+\sum_i z_i z_{i+1}\right).
\]
Because $d_i=1-z_i^2$ and $1/c=2n-2$, these two equations give
\[
 1-p=c\left(\sum_i d_i+\sum_T\lambda_T S_T\right).
\]
The identity
\[
 4S_T=S_T^2+\sum_{\ell=1}^3 d_{T_\ell}(h_T)_\ell^2
      +\sum_{\{a,b\}\subset T}d_a d_b
\]
follows by expansion. The last sum runs over unordered pairs.
Using $d_i=d_i z_i^2+d_i^2$ yields
\begin{align}
 \frac{1-p}{c}
 &=\sum_i\big[d_i z_i^2+(1-\rho/8)d_i^2\big]
 +\sum_T\frac{\lambda_T}{8}\left(\sum_{i\in T}d_i\right)^2\nonumber\\
 &\quad+\sum_T\frac{\lambda_T}{4}\left[
 S_T^2+\sum_{\ell=1}^3d_{T_\ell}(h_T)_\ell^2\right].
 \label{eq:gr-ring}
\end{align}
Here the identity $2\sum_{a<b}d_a d_b=(\sum_i d_i)^2-\sum_i d_i^2$ on each triangle combines the different defects into one square. The subtraction contributes $-\rho d_i^2/8$ at vertex $i$. This avoids accessing two unknown failure directions in succession.

\subsubsection{Preparing both events with two queries}
We will prepare the event of probability $p/4$ and a disjoint event of probability $(1-p)/4$ in separate rows. Their sum has the constant probability $1/4$ needed for Eq.~\eqref{eq:gr-amplify}. Use $\sigma_iU_i$ in place of $U_i$, including in $G_i^\pm$. After a forward query with uniform index the two input columns are $z/\sqrt n$ and $G^+/\sqrt n$. Split them by known maps $\sqrt n M_c/2$ and $\sqrt n M_f/2$, respectively. The rows of $M_c z$ and $M_f G^+$ are given below, with a common multiplier for each pair. A vector subscript $T$ retains three distinct ports.
\[
\begin{array}{c|cc}
 \text{multiplier}&\text{central}&\text{failure}\\ \hline
 \sqrt{c/2} & z_i+z_{i+1}&0\\
 \sqrt{c\lambda_T}&z_T/3-h_T/2&G_T^+/3\\
 \sqrt c & z_i & 0\\
 \sqrt{c(1-\rho/8)}&0&G_i^+\\
 \sqrt{3c\lambda_T/8}&0&G_T^+
\end{array}
\]
The first row denotes one output per cycle edge, including the closing edge with $z_{n+1}=-z_1$. The second and fifth rows each have three outputs per triangle, and the third and fourth each have one output per vertex.

The first row skips the inverse query. Apply it on the indicated ports in the other four rows. The second row yields central entries $1/3-z_{T_\ell}(h_T)_\ell/2$ and failure columns $-G^-_{T_\ell}(h_T)_\ell/2$. For example, at vertex $T_\ell$ in this row, the central component in Eq.~\eqref{eq:gr-port} is $z_{T_\ell}\big(z_{T_\ell}/3-(h_T)_\ell/2\big)+d_{T_\ell}/3$. The two terms with factor $1/3$ add to $1/3$. The sum over all three vertices is $1-z_T^{\mathsf T}D z_T/2=S_T$. Combining the central entries with the contraction $(1,1,1)/2$ therefore yields $S_T/2$, and we retain the three failures. Select only the failure in row three, only the central output in row four, and in row five project the central output on the uniform triple. These give $G_i^-z_i$, $d_i$, and $\sum_{i\in T}d_i/\sqrt3$, respectively, before multipliers and the common factor $1/2$.

To check the splits, use $D^2=2I-D$ to obtain
\begin{align*}
 M_c^\dagger M_c&=c[(2+11\rho/18)I-A_c/12],\\
 M_f^\dagger M_f&=c(1+13\rho/36)I .
\end{align*}
For example, $(I/3-D/2)^2=(11/18)I-(7/12)D$ accounts for the triangle terms in the first equality, and the first table row contributes $c(I+A_c/2)$. Since $\|A_c\|\le2$,
\[
 n\|M_c\|^2\le 2+\frac{1}{6(n-1)},\qquad
 n\|M_f\|^2=\frac{25n-26}{24(n-1)} .
\]
Both are strictly below four. The two maps can therefore be dilated separately on the orthogonal subspaces $P$ and $I-P$. Each failure input is routed only within its own port. The selected images of these dilations must use the same row and port labels on the central and failure components so that Eq.~\eqref{eq:gr-port} applies to their sum. Unused components are flagged and bypass the inverse query. A direct check of the probabilities now gives
\[
 \Pr(\text{selected row 1})=\frac{c}{8}\sum_i(z_i+z_{i+1})^2=\frac p4,\qquad
 \Pr(\text{selected rows 2--5})=\frac{1-p}4.
\]
Indeed the second row produces the last sum in Eq.~\eqref{eq:gr-ring}, the third and fourth give the vertex terms, and the fifth gives the square of the sum of the three $d_i$. The common factor $1/2$ in the amplitude multiplies all probabilities by $1/4$.

Write the preparation as $W=V_2 V_1$, where $V_1$ includes the splits and $V_2$ includes the inverse query and final projections implemented by dilations. Choose all of $V_2$ controlled off the first row, so that $V_2^\dagger Q_p V_2=Q_p$ for the first-row projector $Q_p$. Equation~\eqref{eq:gr-amplify} with $Z=W$ gives first-row probability $p$ after one iteration. In the amplified circuit $W'=-W\mathcal R(J_*J_*^\dagger)W^\dagger\mathcal R(Q)W$ the last operation is the leftmost $V_2$. The identity $V_2^\dagger Q_p V_2=Q_p$ shows that deleting this operation leaves the probability of $Q_p$ unchanged. This leaves the query word $+,-,+,-,+$. Reflection and reversal cost ten queries in all.

\subsubsection{Combining the cycles on a planar graph}
Put $W_{\rm sat}=R_G/4$ and $W_0=\sum_e w_e$. The minimum weight of unsatisfied edges is $W_0-W_{\rm sat}$. Take $\Sigma=\{e:\tau_e=1\}$ as the odd edges of the signed graph. Its odd circuits are precisely the frustrated cycles. Guenin's characterization~\cite{GraphGuenin}, in the form proved by Schrijver~\cite{Guenin}, states that the polyhedron $y_e\ge0$, $\sum_{e\in D}y_e\ge1$ for every odd circuit $D$, is integral if there is no odd $K_5$ signed minor. Forgetting the signs of such a minor gives an ordinary $K_5$ minor, which a planar graph excludes. Minimizing $\sum_e w_e y_e$ therefore gives the minimum weight of a hitting set of frustrated cycles, since an integral optimum may be capped at one on each edge. This weight equals $W_0-W_{\rm sat}$. Every assignment leaves an unsatisfied edge on each frustrated cycle. Conversely, after a hitting set is deleted, signs can be propagated consistently in each component. In this minimization, assign a nonnegative multiplier $\gamma_D$ to the constraint for cycle $D$. The coefficient of $y_e$ in the Lagrangian becomes $w_e-\sum_{D\ni e}\gamma_D$. Finiteness of the minimum over $y_e\ge0$ requires this coefficient to be nonnegative. The remaining constant term is $\sum_D\gamma_D$. Linear programming duality therefore gives multipliers satisfying
\[
 \rho_e=w_e-\sum_{D\ni e}\gamma_D\ge0,\qquad
 \sum_D\gamma_D=W_0-W_{\rm sat} .
\]
Summing the edge equalities gives $W_0=\sum_e\rho_e+\sum_D|D|\gamma_D$. Subtracting the second equality yields $W_{\rm sat}=\sum_e\rho_e+\sum_D(|D|-1)\gamma_D$. Mix the edge and cycle blocks with weights $\rho_e/W_{\rm sat}$ and $(|D|-1)\gamma_D/W_{\rm sat}$, respectively. The weights sum to one. The coefficient of each edge energy $(x_i-\tau_e x_j)^2$ is $-2(\rho_e+\sum_{D\ni e}\gamma_D)/(4W_{\rm sat})=-2w_e/R_G$, as required. An edge uses a query for $(H_i-\tau_e H_j)/2$ and its inverse around a reflection. All branches fit the same ten alternating calls, proving Theorem~\ref{thm:gr-structure}.

\subsection{A lower bound for sums of products across two spin groups}
\label{app:spin-split}

We prove Eq.~\eqref{eq:split-bound} by choosing $s$ bonds whose endpoints belong to different groups. Each endpoint can take two values. On these configurations the moment operator closely follows a table of signs with orthogonal rows.

\subsubsection{A sign matrix with orthogonal rows}
For bit strings $x,y\in\{0,1\}^s$ set
\[
 D_{xy}=(-1)^{\sum_i x_i y_i}.
\]
For $s=1$ the sign is negative only when both endpoint bits equal one. Contributions from disjoint pairs multiply. Consequently $D$ is the $s$-fold tensor power of $\left(\begin{smallmatrix}1&1\\1&-1\end{smallmatrix}\right)$, and $DD^{\mathsf T}=2^s I$. Thus $\|D\|=2^{s/2}$. Write $\mathbb E$ for the uniform average over independent $x$ and $y$. Any complex functions with $|g(x)|,|h(y)|\le1$ obey
\[
 \left|\mathbb E\, D_{xy} g(x)h(y)\right|
 =2^{-2s}|g^{\mathsf T} D h|
 \le 2^{-2s}\|g\|_2\|D\|\|h\|_2
 \le 2^{-s/2}.
\]
Thus a single product can have only a small average correlation with this table.

A two-variable example illustrates the argument before introducing the lattice. Evaluate the quartic in Eq.~\eqref{eq:bi-target} on rows $x=1,1/2$ and columns $y=-1/2,1$. The factor $1-x^2$ vanishes in the first row, and $x+y$ vanishes in the lower left entry. At the remaining point the value is $1-(32/27)(3/4)(9/4)=-1$. Thus these four values give the one-bit sign matrix. The product of $s$ copies on separate pairs of variables therefore produces $D$ on a grid. Its direct circuit takes exactly $4s$ queries by block multiplication and the degree lower bound. For any expansion $\sum_j c_j g_j(x)h_j(y)$ with $|g_j|,|h_j|\le1$ separating these coordinate groups, we have $\sum_j|c_j|\ge2^{s/2}$.

\subsubsection{Choosing bonds across the two groups}
Tile the torus by $s$ cells of size $6\times6$. In each cell $i$, assign spins $2x_i-1$ and $2y_i-1$ to the sites of relative coordinates $(0,0)$ and $(1,0)$. Their colors are $0$ and $1$, respectively. They share a bond, and no variable spin is adjacent to a variable spin in another cell. Initially set all other spins to $+1$.

We choose the other spins to cancel the constant $-1/2$ in $F$. There are $3n-11s$ bonds between fixed spins, since each variable pair touches $6+6-1=11$ bonds. The required sum of products on fixed bonds is $n$. Starting with every fixed spin positive, we must lower the bond sum by $2n-11s=61s$.

Of the $12s$ sites of color $2$, at most $6s$ touch a variable spin since each endpoint has three neighbors of this color. Among the remaining sites choose $61s/12$ and change their spins to $-1$. This is an integer since $24$ divides $s$. The chosen sites have no bonds to each other. Each change therefore reduces the sum of spin products on bonds between fixed spins by $12$.

The fixed bonds now contribute $3n-11s-12(61s/12)=n$, as required. Each variable endpoint has five fixed neighbors, all with spin $+1$. The contribution of pair $i$ and the ten bonds to its fixed neighbors is
\[
 b_i=(2x_i-1)(2y_i-1)+5(2x_i-1)+5(2y_i-1)
     =4x_i y_i+8x_i+8y_i-9 .
\]
Hence the eigenvalue of $F$ on this configuration is $u=\sum_i b_i/(2n)$.

\subsubsection{Approximating the signs by a Chebyshev polynomial}
Put $\tau=\pi n/2$. Since $s$ is divisible by $8$,
\[
 \tau u=\pi\left(\sum_i x_i y_i+2\sum_i(x_i+y_i)-9s/4\right),
 \qquad \cos(\tau u)=D_{xy}.
\]
Here $9s/4$ is even and the terms linear in the bits are even integers. Only the products $x_i y_i$ affect the sign. For the multiple $t$ of four nearest to $\tau$, $|t-\tau|\le2$. The identity $\arccos u=\pi/2-\arcsin u$ now gives $T_t(u)=\cos(t\arcsin u)$.

There are two sources of error. Rounding $\tau$ to $t$ changes the phase by $(t-\tau)u$. Replacing $u$ by $\arcsin u$ contributes $t(\arcsin u-u)$. Their mean absolute values can be bounded using just the second and fourth moments of $u$. The four equally likely pairs $(x_i,y_i)$ in the order $(0,0),(0,1),(1,0),(1,1)$ give $b_i=-9,-1,-1,11$. These independent variables have mean zero, second moment $51$ and fourth moment $5301<3\cdot51^2$. Consequently
\[
 \sigma^2=\mathbb E\,u^2=\frac{51}{72^2s},\qquad
 \mathbb E\,u^4
 =\frac{5301s+3\cdot51^2s(s-1)}{(72s)^4}\le3\sigma^4,
 \qquad \mathbb E|u|^3\le\sqrt3\,\sigma^3.
\]
In the fourth moment only terms containing four copies of a single $b_i$ or two copies each of two different variables survive, since $\mathbb E b_i=0$. The mixed terms have multiplicity $6\binom{s}{2}=3s(s-1)$. The third absolute moment bound follows by Cauchy--Schwarz applied to $|u|$ and $u^2$.

For $|u|\le11/72<1/6$ we have $|\arcsin u-u|\le|u|^3/3$, by integrating $(1-v^2)^{-1/2}-1\le v^2$ on this interval. Since $t\le59s$ and $\sigma<1/(10\sqrt s)$,
\[
 \mathbb E\,|T_t(u)-D_{xy}|
 \le |t-\tau|\,\mathbb E|u| + \frac{t}{3}\mathbb E|u|^3
 \le 2\sigma+\frac{59s}{3}\sqrt3\,\sigma^3
 \le \frac1{4\sqrt s}.
\]

\subsubsection{From the approximation error to the normalization bound}

Let $\delta_s=\mathbb E\,|T_t(u)-D_{xy}|$. The estimate above compares two functions on the chosen spin configurations. The circuit in Eq.~\eqref{eq:wave-walk} implements $G_t$ exactly.

For a finite lattice we can also evaluate $\delta_s$ by a sum of rational numbers. Since $D_{xy}=\pm1$ and $|T_t(u)|\le1$, we have $|T_t(u)-D_{xy}|=1-D_{xy}T_t(u)$. For each pair of bits, the integer $(b_i+9)/4$ takes the values $0,2,2,5$. Only the last choice carries a minus sign in $D_{xy}$. Multiplying the contributions of the $s$ independent pairs gives
\[
 (1+2z^2-z^5)^s=\sum_{j=0}^{5s}a_j z^j,\qquad
 \delta_s=1-\frac{1}{4^s}\sum_{j=0}^{5s}a_j\,T_t\!\left(\frac{4j-9s}{72s}\right).
\]
Indeed, $a_j$ counts configurations with $\sum_i(b_i+9)/4=j$, weighted by their signs. For $s=24,72,144$ the respective orders are $1356,4072,8144$. In all three cases $\delta_s<1.74\times10^{-4}$. To check this bound with integers, take $r=4j-9s$, $q=72s$, and use $R_\ell=q^\ell T_\ell(r/q)$, where
\[
 R_0=1,\qquad R_1=r,\qquad R_{\ell+1}=2rR_\ell-q^2R_{\ell-1}.
\]

On each chosen basis state the diagonal entry of $A_j\otimes B_j$ factors as $g_j(x)h_j(y)$ with $|g_j|,|h_j|\le1$, even when the operators have off-diagonal entries. If $\sum_j c_j A_j\otimes B_j$ approximates $G_t$ to operator norm error $\eta$, the error on each diagonal entry is at most $\eta$. Write $S(x,y)=\sum_j c_j g_j(x)h_j(y)$. Since $D_{xy}^2=1$, the triangle inequality and the correlation bound give
\[
 1-\delta_s-\eta \le 1-\mathbb E\,|D_{xy}-S(x,y)|
 \le \big|\mathbb E\,D_{xy} S(x,y)\big| \le 2^{-s/2}\sum_j|c_j|.
\]
Substituting the uniform bound $\delta_s\le1/(4\sqrt s)$ proves Eq.~\eqref{eq:split-bound} for all allowed lattice sizes.

\clearpage
\section{Nested Fourier windows and exact gate complexity}\label{app:windows}

The construction in Appendix~\ref{app:synthesis} solves two separate problems. The Fourier grid reproduces the required trigonometric polynomial. The return and correction circuits then implement its trigonometric factors using the input block encodings. Only the first step needs to change to evaluate the polynomial directly on the grid. We give the replacement for the full column in Eq.~\eqref{eq:syn-grid-function}, then prove the gate bound of Sec.~\ref{sec:general-synthesis} for a scalar target.

\subsection{A common Fourier identity for two frequency states}\label{app:window-pair}

In Eq.~\eqref{eq:syn-grid} we prepared and selected the same frequency state. The resulting smoothing requires a correction for each Fourier mode, analogous to the correction by homogeneous degree in Ref.~\cite[Lemma~4.2]{Shen}. We now allow the input and output frequency states to differ.

Let $a^{\rm in}_{\mathbf l}$ and $a^{\rm out}_{\mathbf j}$ be two real, finitely supported, unit vectors on $\mathbb Z^m$, invariant under independent coordinate sign changes. For an even scalar target the product of the two amplitudes suffices. To cover all rows with one formula we use the symmetrized weight
\begin{equation}
 \Gamma_{\mathbf j\mathbf l}
 =\tfrac12\left(a^{\rm out}_{\mathbf j}a^{\rm in}_{\mathbf l}
                +a^{\rm in}_{\mathbf j}a^{\rm out}_{\mathbf l}\right),
 \qquad
 w(\mathbf p)=\sum_{\mathbf l}\Gamma_{\mathbf l+\mathbf p,\mathbf l}.
 \label{eq:window-pair}
\end{equation}
Prepare a qubit in $\ket{+}$. Use the first orientation on its zero branch and exchange the two preparations on its one branch. Projecting the qubit back onto $\ket{+}$ gives the two terms with equal weight. The qubit is kept through the complete circuit, including the corrections for stopped histories. This makes $\Gamma_{-\mathbf l,-\mathbf j}=\Gamma_{\mathbf j\mathbf l}$, a symmetry used for the odd rows below.

Write $F_\alpha(\bm\phi)=\sum_{\|\mathbf p\|_1\le r}\widehat F_\alpha(\mathbf p)\ee^{-\ii\mathbf p\cdot\bm\phi}$. Suppose $w(\mathbf p)$ is nonzero on this frequency set. Define $\widetilde F_\alpha$ by dividing each coefficient by $w(\mathbf p)$, with all other coefficients zero. This definition is useful for the proof. The uniform windows below give $\widetilde F_\alpha$ without computing the coefficients.

Use $N_g$ equispaced angles on each circle and let $\mathbb E_{\bm\phi}$ be the uniform average on this product grid. Choose $N_g$ so that all labels in each support are distinct modulo $N_g$ and $|j_i-l_i-p_i|<N_g$ for every contributing pair and target frequency. Then
\begin{equation}
 F_\alpha(\bm\theta)
 =\sum_{\mathbf j,\mathbf l}\Gamma_{\mathbf j\mathbf l}
 \ee^{-\ii(\mathbf j-\mathbf l)\cdot\bm\theta}
 \mathbb E_{\bm\phi}\!\left[\ee^{\ii(\mathbf j-\mathbf l)\cdot\bm\phi}
                         \widetilde F_\alpha(\bm\phi)\right].
 \label{eq:pair-grid}
\end{equation}
Indeed, the average of $\ee^{\ii h\phi_i}$ is one if $h$ is a multiple of $N_g$ and zero otherwise. Applied to a single mode, it requires $\mathbf j-\mathbf l=\mathbf p$ as an equality of integer vectors. The remaining weights sum to $w(\mathbf p)$, exactly canceling the divisor. Summing the modes proves Eq.~\eqref{eq:pair-grid} with no quadrature error. Taking $a^{\rm in}=a^{\rm out}=a$ as in Appendix~\ref{app:synthesis} recovers Eq.~\eqref{eq:syn-grid}, since $w(\mathbf p)$ is then the eigenvalue of $\mathcal A$ on that mode.

For either choice of windows, it remains to prove two estimates. The norm of the loaded column $\widetilde F_\alpha$ must be at most $\sqrt2$ at every grid point. Also, if $J_{\max}$ bounds both $\|\mathbf j\|_1$ and $\|\mathbf l\|_1$ on the respective supports, we need $J_{\max}=\mathcal{O}(mr)$ to bound the number of walk steps. A lower bound on individual $w(\mathbf p)$ alone would not suffice for the first estimate, since distinct modes can interfere.

\subsubsection{Uniform states on nested integer balls}\label{app:nested}

For $r\ge1$ set
\begin{equation}
 \mathcal B_s=\{\mathbf l\in\mathbb Z^m:\|\mathbf l\|_1\le s\},
 \qquad L_0=4mr .
 \label{eq:body-balls}
\end{equation}
The counting argument below is the discrete form of the indicator-function construction in Ref.~\cite[Lemma~3.2]{Eymard}. In one variable, unequal intervals underlie the interpolation circuit of Ref.~\cite[Lemmas~8 and~9]{Alase}. Taking a separate copy of a fixed-ratio interval pair on each coordinate would multiply its normalization penalty $m$ times. Here we enlarge a single ball by the \emph{total} degree.

\begin{figure}[htbp]
\centering
\includegraphics[page=15,width=.62\textwidth]{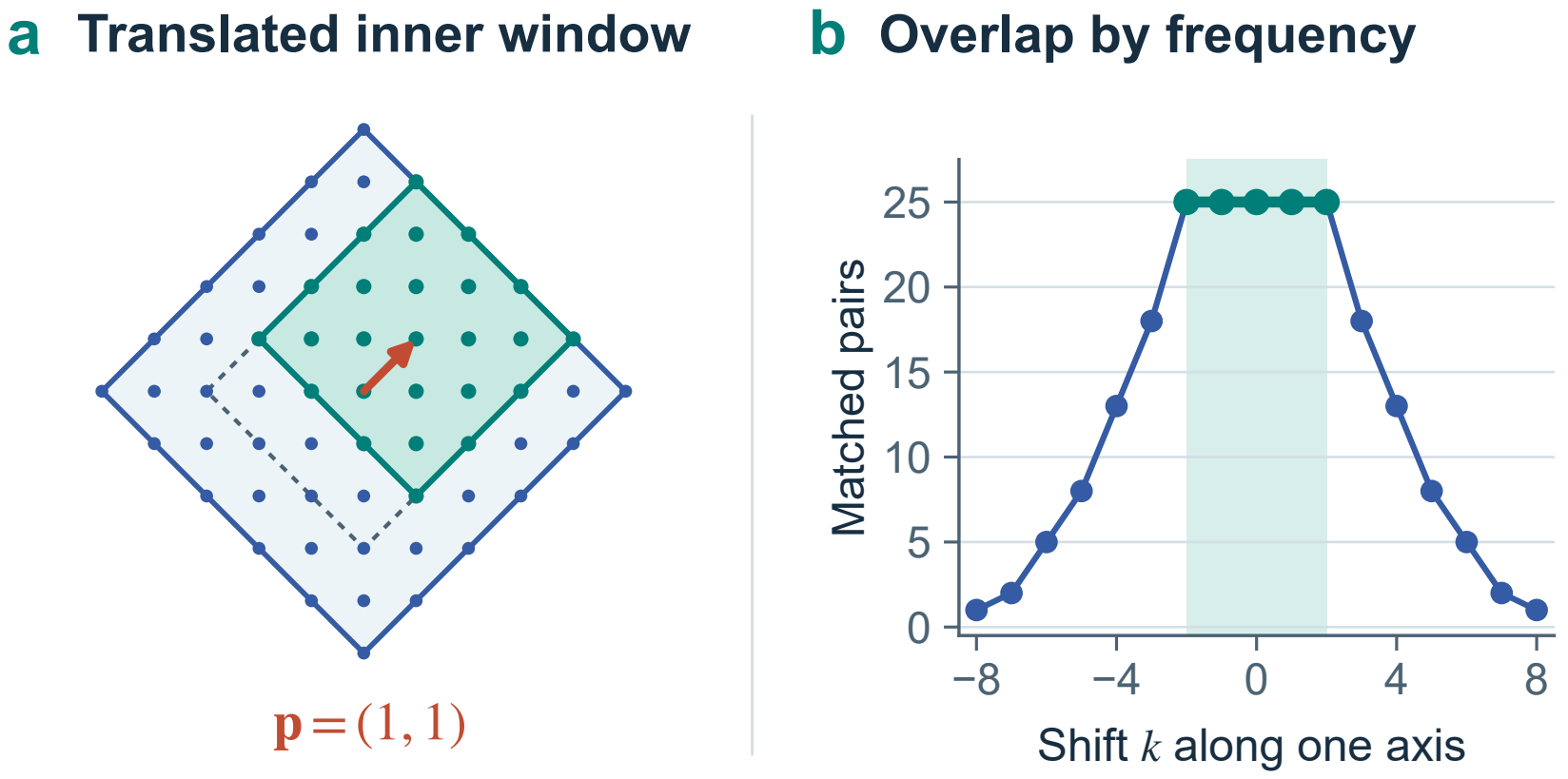}
\caption{\label{fig:windows}Why the two windows give a common factor. (a) For illustration, the inner and outer radii are $3$ and $5$. The dashed diamond moves by $(1,1)$ to the shaded diamond. All $25$ inner points remain inside the outer window of $61$ points. (b) The number of pairs with $\mathbf j-\mathbf l=(k,0)$ stays at $25$ for $|k|\le2$. The same count holds for every shift of total length at most $2$. The larger radii in Eq.~\eqref{eq:body-balls} keep the normalized overlap bounded below as $m$ grows.}
\end{figure}

Let $N_q(s)$ count the integer vectors in $q$ dimensions with $\ell_1$ norm at most $s$. Take
\begin{equation}
 a^{\rm in}_{\mathbf l}=\frac{\mathbf 1_{\{\mathbf l\in\mathcal B_{L_0}\}}}{\sqrt{N_m(L_0)}},
 \qquad
 a^{\rm out}_{\mathbf j}=\frac{\mathbf 1_{\{\mathbf j\in\mathcal B_{L_0+r}\}}}{\sqrt{N_m(L_0+r)}} .
 \label{eq:window-uniform}
\end{equation}
Whenever $\|\mathbf p\|_1\le r$, every point of the inner ball shifts into the outer ball by $\mathbf p$ (Fig.~\ref{fig:windows}). For the reversed pair of windows use the shift $-\mathbf p$ instead. Thus either orientation gives $N_m(L_0)$ matched pairs, and
\begin{equation}
 w(\mathbf p)=\kappa=\sqrt{\frac{N_m(L_0)}{N_m(L_0+r)}},
 \qquad \widetilde F_\alpha=F_\alpha/\kappa .
 \label{eq:flat-weight}
\end{equation}
In particular the same pointwise division applies to every output row. For these supports $J_{\max}=L_0+r\le5mr$. We take $N_g$ to be the smallest power of two strictly greater than $2(L_0+r)$. The choice works because $|j_i-l_i-p_i|\le (L_0+r)+L_0+r$ in either orientation.

To count the points, choose the $k$ nonzero coordinates and their signs. Their positive magnitudes have sum at most $s$. The successive partial sums form a strictly increasing $k$-subset of $\{1,\ldots,s\}$, and conversely the successive differences recover the magnitudes. Therefore
\begin{equation}
 N_q(s)=\sum_{k=0}^{\min(q,s)}2^k\binom qk\binom sk .
 \label{eq:ball-count}
\end{equation}
For each $k\le m$, the ratio of the last binomial factors satisfies
\begin{equation}
 \frac{\binom{L_0+r}{k}}{\binom{L_0}{k}}
 =\prod_{j=0}^{k-1}\left(1+\frac{r}{L_0-j}\right)
 \le\exp\!\left(\frac{mr}{L_0-m+1}\right)\le \ee^{1/3}.
\end{equation}
The remaining factors in Eq.~\eqref{eq:ball-count} are positive and common to both sums. Taking square roots and using Eq.~\eqref{eq:syn-col-ext} gives
\begin{equation}
 \kappa^{-1}\le\ee^{1/6},\qquad
 \|\widetilde F_\alpha\|_\infty
 \le \ee^{1/6}\cosh(1/4)<1.219<\sqrt2 .
 \label{eq:flat-scale}
\end{equation}

Both states can be prepared by conditional rotations~\cite{GroverRudolph}. If $q$ coordinates remain with budget $s$, the probability assigned to the next integer $t$ is
\begin{equation}
 \Pr(t\mid q,s)=\frac{N_{q-1}(s-|t|)}{N_q(s)},\qquad -s\le t\le s,\qquad N_0(s)=1 .
 \label{eq:ball-prepare}
\end{equation}
The numerator counts all continuations. These probabilities sum to one, and their product along any complete path is $1/N_m(s_{\rm initial})$. Implement their positive square roots coherently, subtract $|t|$ from the budget, and continue. The output coordinates determine all partial sums, so the temporary counters can be erased by reversible arithmetic. No history of this preparation should accompany the frequency into the Fourier transform.

\subsubsection{From grid values to the circuit}\label{app:grid-load}

Prepare the input frequency state and apply the discrete Fourier transform with entries $N_g^{-m/2}\ee^{-\ii\mathbf l\cdot\bm\phi}$. Load the known column $\widetilde F_\alpha(\bm\phi)/\sqrt2$ on selected output labels, placing the remaining norm in an orthogonal subspace. After the inverse transform the selected coefficient from $\mathbf l$ to $\mathbf j$, before weighting the two frequency states, is
\[
 \frac{1}{\sqrt2\,N_g^m}\sum_{\bm\phi}
 \ee^{\ii\mathbf j\cdot\bm\phi}\widetilde F_\alpha(\bm\phi)
 \ee^{-\ii\mathbf l\cdot\bm\phi}.
\]
Mark any frequency outside the output support for the current orientation as unselected. Only valid labels trigger the output walks. At the end undo the output state preparation and project onto its initial label. The two factors of $N_g^{-m/2}$ give exactly the average in Eq.~\eqref{eq:pair-grid}. The eigenvalue-dependent phase in that equation is supplied by the row parities and the walks of Appendix~\ref{app:synthesis}.

In detail, independent coordinate sign changes preserve both balls and give the even kernel in Eq.~\eqref{eq:syn-even-kernel}. In an odd row the map $(\mathbf j,\mathbf l)\mapsto(-\mathbf l,-\mathbf j)$ exchanges the two orientations and preserves their average. This gives Eq.~\eqref{eq:syn-odd-kernel} after summing all histories, including the correction groups. Thus the return and correction formulas of Appendix~\ref{app:synthesis} apply unchanged. For the scalar case one orientation suffices.

In Eqs.~\eqref{eq:syn-return-cost} and~\eqref{eq:syn-correction-cost} replace the bound $D\sqrt m$ on total frequency length and the bound $D$ on a single frequency by $J_{\max}\le5mr$. The two costs are at most $[8(5+33\cdot16)+6\cdot5]mr=4294mr$ and $6[2\cdot16\cdot32+6\cdot8+2\cdot16+2\cdot5]mr=6684mr$. This proves Lemma~\ref{lem:syn-constant} with the same $C_0$ and the same loading scale $\sqrt2$. The gate construction below uses a different loading scale for the scalar case and counts its queries separately.

\subsection{Gate complexity for compact scalar inputs}\label{app:compact}

We prove the corollary in Sec.~\ref{sec:general-synthesis}. Set $r=d$ and consider the scalar block $f(\mathbf H)/2$. For this proof we use the uniform windows of Eq.~\eqref{eq:window-uniform}. The grid still has $N_g^m$ points. The gate bound follows from implementing a single reversible rule on the address register. A separate rule describes the return histories and their corrections. Neither rule requires an oracle for a table of exponential size.

\subsubsection{Input and cost model}

The input gives the normalized polynomial $f=p/M$ as a product of known matrices with affine entries,
\begin{equation}
 f(\bx)=A_1(\bx)\cdots A_h(\bx),\qquad
 A_j(\bx)=A_{j0}+\sum_{i=1}^m x_i A_{ji}.
 \label{eq:compact-product}
\end{equation}
The first and last dimensions are one. These matrices describe a scalar polynomial and are independent of the input block encodings. Let $S$ count the input bits, with all dimensions and layers explicitly specified. In the rational case each real and imaginary part is specified in binary by a numerator and a nonzero denominator. More generally, the data may include constants specified by expressions provided that their absolute values have known bounds with polynomial bit length and that a deterministic algorithm approximates each to absolute error $2^{-t}$ in time polynomial in the input length and $t$. In the ideal model we allow one-qubit unitaries whose entries are specified by the resulting exact expressions, together with controlled NOT gates. The classical construction must generate these expressions and all discrete control data in polynomial time. We discuss compilation to a finite gate set separately below.

All polynomial bounds in this appendix are in $m,d$, the description length $S$, and the register size of the input oracle. In particular the bounds are polynomial in the degree itself. The cost of implementing calls to $\SEL$ and $\SEL^\dagger$ is counted separately from the gates surrounding them. We assume the promised bound $\|f\|_{\infty,B}\le1$. Verifying that bound or computing the exact maximum of an unnormalized polynomial is a separate problem.

A short expression can be useful even for a polynomial with many terms. For example, suppose the coefficient of each ordered word $i_1\cdots i_k$ of length $k\le d$ is $u^\dagger T_{i_1}\cdots T_{i_k}v$, as in Ref.~\cite[Eq.~(2.10)]{Shen}. On commuting scalar inputs put $A(\bx)=\sum_i x_i T_i$. Summing all words gives
\begin{equation}
 f(\bx)=u^\dagger\sum_{k=0}^{d}A(\bx)^k v
 =\begin{pmatrix}u^\dagger&0\end{pmatrix}
   \begin{pmatrix}A(\bx)&v\\0&1\end{pmatrix}^{d}
   \begin{pmatrix}v\\1\end{pmatrix}.
 \label{eq:compact-words}
\end{equation}
The second equality follows by iterating $y\mapsto A(\bx)y+v$ from $y=v$. The commuting scalar evaluation accounts for all word orders. Equation~\eqref{eq:compact-words} uses the coefficient representation alone and does not require a bound on $f$ over noncommuting tuples.

For a sparse Chebyshev list, write $T_0(x_i)=1$, $T_1(x_i)=x_i$, and use
\[
 \begin{pmatrix}T_{k+1}(x_i)\\T_k(x_i)\end{pmatrix}
 =\begin{pmatrix}2x_i&-1\\1&0\end{pmatrix}
   \begin{pmatrix}T_k(x_i)\\T_{k-1}(x_i)\end{pmatrix}.
\]
Selecting the first component gives a scalar product of affine matrices for each factor. Concatenate these products for a monomial, pad shorter paths by identities, and take direct sums of corresponding layers. The first and last layers insert the coefficients and add the paths. The description size is polynomial in the list length, $d$, $m$, and the coefficient bit lengths.

\subsubsection{The frequency registers}

Equation~\eqref{eq:ball-prepare} uses at most $(m+1)(L_0+d+1)$ integer counts. Each is bounded by $(2L_0+2d+1)^m$. The counts can be generated by summing over the next coordinate, using $\mathcal{O}(m(L_0+d)^2)$ additions of polynomial-bit integers. For each pair $(q,s)$ one can prepare the next coordinate by successively rotating amplitude out of a remaining label into the possible $t$ labels, with squared amplitudes proportional to their counts. The conditional ratios use only these integers and partial sums. Branches with zero remaining count are omitted. The controls and temporary budgets can be computed and uncomputed with polynomially many gates. In particular this preparation needs no enumeration of $\mathcal B_{L_0}$.

Each Fourier transform acts on $m$ registers of $\log_2 N_g$ qubits. Hadamard gates, controlled phase rotations and bit reversals implement it with $\mathcal{O}(m\log^2 N_g)$ known gates. A negative frequency is stored modulo $N_g$. Before the output walks we decode the signed integer and check membership in the appropriate ball. The inverse transform can populate frequencies outside that ball. They are marked unselected and skip subsequent calls.

\subsubsection{Exact grid values from a reversible calculation}

For an explicitly listed diagonal, controlled rotations give a direct implementation~\cite{Alase,Ko}. Our diagonal is specified implicitly. Write
\[
 Z(\bm\phi)=F_\alpha(\bm\phi)/\kappa
     =A_1(\bm\phi)\cdots A_h(\bm\phi)
\]
for the supplied matrix product evaluated at $\mathbf u=\cos\bm\phi/\alpha$, including $1/\kappa$ as an extra layer and counting it in $h$. Here $A_j(\bm\phi)$ denotes the evaluated layer only in this argument. Equation~\eqref{eq:flat-scale} gives $\max_{\bm\phi}|Z(\bm\phi)|<1.219$. We show how to implement the diagonal $Z/s$ exactly with
\begin{equation}
 s=\frac{15}{8}+\frac{1}{32}=\frac{61}{32}.
 \label{eq:load-s}
\end{equation}
The larger scale used here in place of $\sqrt2$ will fit the scalar budget, as checked in Eq.~\eqref{eq:gate-scale}. The proof of the certificate-column result continues to use $\sqrt2$.

Expand each evaluated layer in at most $P$ terms $z\ket u\bra v$, using a separate term for each coordinate of each affine entry. Thus $z$ is constant or depends on just one of the $m$ grid addresses. In the latter case it has at most $N_g$ possible values. Take a common power-of-two bound $U\ge1$ on their moduli and those of the original affine coefficients and write $B_0=P(U+1)$. Both $P$ and $\log_2 U$ are polynomially bounded. Pad the intermediate spaces to a common dimension using zeros. Select the first and last scalar components at the ends.

Choose a dyadic tolerance $\eta=2^{-t}\le1$ with
\begin{equation}
 hP\eta B_0^{h-1}\le1/32 .
 \label{eq:load-eta}
\end{equation}
It suffices to take $t=\lceil\log_2(32hP B_0^{h-1})\rceil$. One may determine this integer directly from the binary length, increasing it by one if desired. Compute a dyadic $\widetilde z$ within $\eta$ of each local coefficient. For a term $z=c\cos\phi_i/\alpha$, approximate $c$ and $\cos\phi_i/\alpha$ to absolute error $\eta/[8(U+1)]$ before multiplying. Since $|c|\le U$ and $1/\alpha<2$, the product error is less than $\eta/2$, leaving $\eta/2$ for rounding. This only requires tables over one coordinate at a time. Let $\widetilde A_j$ and $\widetilde Z$ denote the resulting layers and product. Each original or approximating layer has norm at most $B_0$, and their differences have norm at most $P\eta$. The identity
\begin{equation}
 Z-\widetilde Z=\sum_{j=1}^h
 \widetilde A_1\cdots\widetilde A_{j-1}
 (A_j-\widetilde A_j) A_{j+1}\cdots A_h
 \label{eq:load-identity}
\end{equation}
follows by replacing one layer at a time. Its right side has norm at most $1/32$. We implement both sides of the decomposition $Z=\widetilde Z+(Z-\widetilde Z)$.

\emph{The dyadic part.}
A reversible matrix-vector calculation evaluates $\widetilde Z$ exactly, retaining all low bits of every product. If the local data have $b_0$ fractional bits, at most $hb_0$ fractional bits are needed. The bit length of the integer part is polynomial since each partial product has norm at most $B_0^h$ and a partial sum within a layer has the same bound up to a polynomial factor. Intermediate records can be retained, the result copied to a clean register, and the calculation reversed.

Since $|\operatorname{Re}\widetilde Z|+|\operatorname{Im}\widetilde Z|
 \le\sqrt2(1.219+1/32)<15/8$, write $\widetilde Z/(15/8)$ as a convex combination of $1,-1,\ii,-\ii,0$. More explicitly, if $\widetilde Z=(a+\ii b)/2^v$ with integer $a,b$, prepare a uniform integer in $[0,15\cdot2^v)$. On the first $8|a|$ labels apply the sign of $a$, on the next $8|b|$ apply $\ii$ times the sign of $b$, and on the remainder flip a fresh flag to give a zero selected block. The integer is a product of a uniform 15-level register and $v$ Hadamard qubits. Uncompute the comparisons, undo the uniform preparation, and erase the arithmetic result before changing the grid address. The zero-to-zero block on the work registers is exactly the desired dyadic part at scale $15/8$.

\emph{The difference.}
For any ordinary layer, select its at most $P$ matrix units with uniform weights, padding missing terms by zeros. A selected matrix unit maps the specified input label to the output label and sends every other input to a flagged space. It can be implemented by equality tests and permutations. Multiply its selected amplitude by $z/(U+1)$ or $\widetilde z/(U+1)$ using the corresponding one-coordinate rotation. Undoing the uniform selection gives the layer at scale $B_0$. For the difference layer use $(z-\widetilde z)/\eta$, whose modulus is at most one, giving scale $P\eta$. In particular the difference uses the original coefficient, including its exact dependence on the angle.

Concatenating layers with fresh selection flags gives each summand of Eq.~\eqref{eq:load-identity} at scale $P\eta B_0^{h-1}$. The flags prevent discarded components from returning. A uniform sum over $j$ has total scale at most $1/32$ by Eq.~\eqref{eq:load-eta}. Pad to that scale with a zero block and combine with the dyadic part at weights proportional to $1/32$ and $15/8$. The result is $Z/s$ for every address. All work registers have the same prescribed input and selected output states, so linearity gives the diagonal on a superposition of addresses as well. The procedure avoids both an exponentially long grid table and any need for a gate that rotates by an arbitrary real number held in a register.

\subsubsection{Preparing and summing the stopping records}

In the main branch each frequency vector has length at most $L_0+d$, and the random return lengths are between 1 and $R=16d$. The simulation of Appendix~\ref{app:synthesis} needs at most $b+m$ attempts per side, with $b=32m$. Counters for the active coordinate, choice and elapsed steps, along with the choice and outcome registers of the reversible schedule, have polynomial size. Updating them requires comparisons, additions, and controlled permutations on polynomially many registers. Even scanning the whole record at each slot has polynomial cost. Retain the completed-history flag across the two Fourier transforms and erase temporary timing information before the frequency changes.

All correction groups in Eq.~\eqref{eq:syn-common} have equal scale. There is a bijection between their vectors $\mathbf t$ and strings of $b$ stars separated by $m-1$ bars. If $k$ bars remain among $n$ free positions, rotate the next bit to amplitudes $\sqrt{k/n}$ for a bar and $\sqrt{1-k/n}$ for a star. Conditional probabilities telescope to $1/\binom{b+m-1}{m-1}$ for every complete word. There are only $\mathcal{O}(m^2)$ different pairs $(n,k)$. Counting stars between bars recovers all $t_i$ and the last occupied coordinate. These controls are classical functions of the word, so we can uncompute them before undoing the word preparation. No separate circuit description for every word is required.

The channel states in Eq.~\eqref{eq:syn-channel} are prepared independently at each coordinate. In the scalar case all output rows are even. Use the notation $v_a,w_a,c_a,d_a$ of the three-channel construction there. On channel $a$, combine the common power with the input polynomial and use two local polynomials
\begin{equation}
 P_{\rm in}(x_i)=\left(\frac{4\lambda_i(x_i)}3\right)^{t_i}
                          \frac{v_a(x_i)}{c_a},
 \qquad
 P_{\rm out}(x_i)=\frac{w_a(x_i)}{d_a}.
 \label{eq:local-pair}
\end{equation}
The zero and $1-\lambda_i$ multipliers of Eq.~\eqref{eq:syn-leftover} are included in $w_a$. Both polynomials are bounded in modulus by one on $[-1,1]$. Combining the two input factors is valid because a successfully selected scalar factor acts in the signal space as a function of $H_i$. It saves one interpolation per coordinate.

\subsubsection{Local interpolation and total cost}

We give an explicit implementation that avoids a separate phase-finding problem for every local polynomial. For $P$ equal to either factor in Eq.~\eqref{eq:local-pair}, let $n$ be a declared degree bound and put $p(z)=P((z+z^{-1})/2)$. On the unit circle $|p|\le1$. Use the original $W_i$ of Eq.~\eqref{eq:syn-walk}, since the rescaling by $\alpha$ is already inside $P$. In particular $p(W_i)J_+=J_+P(H_i)$.

For $n\ge1$, take the two integer intervals $I_{\rm in}=\{0,\ldots,20n-1\}$ and $I_{\rm out}=\{-n,\ldots,21n-1\}$. Use a one-dimensional power-of-two grid of length strictly greater than $22n$. The single-mode calculation of Eq.~\eqref{eq:pair-grid} gives
\begin{equation}
 \frac{1}{\sqrt{|I_{\rm in}||I_{\rm out}|}}\sum_{\ell\in I_{\rm in},\,j\in I_{\rm out}}
 W_i^{j-\ell}\,\mathbb E_\phi\!\left[
    \ee^{\ii(j-\ell)\phi} p(\ee^{-\ii\phi})\right]
 =\sqrt{\frac{10}{11}}\,p(W_i).
 \label{eq:local-fourier}
\end{equation}
Indeed, for each exponent $|k|\le n$ and every $\ell\in I_{\rm in}$, the unique matching label $j=\ell+k$ lies in $I_{\rm out}$. First apply $W_i^{-\ell}$, the Fourier transform, the diagonal loading, and the inverse transform. Decode a label in $I_{\rm out}$ modulo the local grid size as its unique signed representative $j\in I_{\rm out}$. Flag every other label as unselected and skip the output walk there. Apply $W_i^j$ on the valid labels before projecting onto the uniform output state. The input and output walks cost at most $41n$ steps together. For a constant or skipped factor use the same attenuation $\sqrt{10/11}$. A fresh success flag for each local block prevents leakage between products.

For each coordinate, valid degree bounds for the two factors are
\[
 n_i^{\rm in}=2Rt_i+2L+|l_i|,\qquad
 n_i^{\rm out}=4L+2R+|j_i|,\qquad L=8d .
\]
These bounds do not require testing for cancellation of leading coefficients. Using the two frequency budgets and $\sum_i t_i=b$ gives
\begin{equation}
 \sum_i(n_i^{\rm in}+n_i^{\rm out})
 \le 2Rb+6mL+2mR+2(L_0+d)\le1114md .
 \label{eq:gate-walks}
\end{equation}
Schedule the input and output separately, with their respective total bounds. In each stage the prefix sums of the declared lengths specify the active coordinate in each walk slot. The one-dimensional frequency label controls whether a given slot applies a walk or the skip branch. As in the earlier reversible schedule, clear these temporary controls before any transform that mixes the corresponding labels. The index $i$, the local channel, $t_i$, the position relative to the stop, and one local frequency determine the polynomial at that step. These controls have polynomially many possible local tuples. Equation~\eqref{eq:local-fourier} needs only $\mathcal{O}(n)$ values for each such tuple. All tables can be implemented by controlled rotations with equality tests, even if each lookup scans its table.

There are two extra factors of $\sqrt{11/10}$ per coordinate in the correction circuit. The main branch uses only the rescaled walks and the grid loading. The total scale in the linear combination, including all groups, is therefore bounded by
\begin{equation}
 s\left[1+\binom{33m-1}{m-1}4^m(3/4)^{32m}(11/10)^m\right]
 \le\frac{61}{32}\left[1+\left(\frac{11}{240}\right)^m\right]<2 .
 \label{eq:gate-scale}
\end{equation}
Here we used $132\ee(3/4)^{32}<1/24$ from Appendix~\ref{app:synthesis}. A final zero branch gives exactly $f(\mathbf H)/2$. Each step of $W_i$ or its inverse needs at most two indexed calls. Thus the local interpolations cost at most $2\cdot41\cdot1114md$ calls before any extra padding. Adding the main circuit preserves the $\mathcal{O}(md)$ query bound. This implementation can have a larger numerical prefactor than the factorization used for the query bound. The number of address bits, gates for computing controls, tabulated one-coordinate rotations, and work qubits are all polynomial. This proves the corollary with zero block error. In particular, the dyadic data in Eq.~\eqref{eq:load-identity} do not introduce a precision parameter in the exact query or gate count.

\subsubsection{Compilation into a finite gate set}

For completeness, we now consider a different gate model. Suppose the oracle calls are still exact but each known local gate must be compiled into a fixed, inverse-closed universal gate set with efficiently computable entries, dense in the special unitary group on each fixed local register. For $0<\epsilon<1/2$ the same query order suffices for normalized block error at most $\epsilon$, with compilation time and gate count polynomial also in $\log(1/\epsilon)$.

The symbolic gate list includes exact local values and square roots of known probabilities. To generate it one must also produce the dyadic data in Eq.~\eqref{eq:load-identity}. The bit bound in Eq.~\eqref{eq:load-eta} and the assumed evaluation algorithms suffice. Use any deterministic dyadic approximations meeting the tolerance, without deciding the side of a rounding tie for an arbitrary real number. The exact difference terms always use the same stored approximations.

The additional constants of the circuit admit polynomial-time evaluation to the precision required. Counts in Eq.~\eqref{eq:ball-count} and the stopping weights use polynomial-bit integers. Grid angles are rational multiples of $\pi$, and $\alpha$ uses $\cosh$ at a bounded rational argument. In the local tables use the polynomial recurrences for $T_j$ and $S_j$ instead of dividing by a small sine. Each recurrence has polynomial length and increases a crude absolute bound on values or propagated errors by at most a constant factor per step on the required interval. The remaining products in $\lambda_i$, $p_L$, $\rho$ and Eq.~\eqref{eq:local-pair} have polynomially many factors of polynomial bit length, with $t_i\le32m$. Thus polynomially many guard bits suffice even if the intermediate error magnification is exponential in a polynomial of the input size.

For clarity, a complex amplitude $z$ can be loaded by the special unitary
\[
 U(z)=\begin{pmatrix}
 z&-\sqrt{1-|z|^2}\\
 \sqrt{1-|z|^2}&\overline z
 \end{pmatrix}.
\]
For $z,z'$ in the disk, $\|U(z)-U(z')\|\le |z-z'|+\sqrt{2|z-z'|}$. One can project an approximate $z'$ back into the disk. Hence a gate tolerance $\xi$ requires only $\mathcal{O}(\xi^2)$ absolute error in a normalized entry, including at $|z|=1$. In the difference layers one evaluates the original entry to accuracy $\mathcal{O}(\eta\xi^2)$ before dividing by $\eta$. This costs only $\log_2(1/\eta)+2\log_2(1/\xi)+\mathcal{O}(1)$ bits. The small difference amplitude introduces no inverse power of $\eta$ in the number of gates.

Decompose controls into elementary gates, preserving the relative phases on controlled branches. Let $G$ count the resulting known gates before finite-set compilation. For each local gate allocate error at most $\epsilon/(2G)$ to evaluating its entries and the same amount to its synthesis. Standard compilation~\cite{DawsonNielsen} incurs polynomial overhead in $\log(G/\epsilon)$. Telescoping the unitary products bounds the error by $\epsilon$, uniformly in the exact oracle calls. If needed, the special-unitary extension $V\oplus V^\dagger$ of a local gate $V$ on an extra qubit initialized to $\ket0$ preserves the phase of the selected block. Compression to a block cannot increase the error. In the convention of Eq.~\eqref{eq:be-def} this gives unnormalized error $2M\epsilon$ at scale $2M$.

\subsubsection{Positive normalization slack}

The same input model also suffices for the construction of Appendix~\ref{app:syn-slack}. For $\delta=1$ the corollary applies directly. Suppose $0<\delta<1$ is rational and put $L=\lceil1/\sqrt\delta\rceil$. Work with the polynomial representation of $f$, so it can be evaluated at each of the different grids used for the higher-degree terms. On real arguments, entrywise conjugation of every layer represents $\overline f$. Products concatenate layers, and sums use direct sums after padding to equal length. Since $p_L$ is even, $p_L(|f|)$ is a polynomial of degree $L$ in $f\overline f$. Writing out these $L+1$ powers takes only $\mathcal{O}(L^2)$ copies of the original description. The coefficients follow from the Chebyshev recurrence and Eq.~\eqref{eq:syn-cosine}. The scalar function $S$ and the polynomial $h(S)$ defined locally in Eqs.~\eqref{eq:syn-slack-u} and~\eqref{eq:syn-slack-h} then require a constant number of additional sums and products.

Consequently the three contractions $f$, $2p_L(|f|)/\sqrt5$, and $2L^2 f[1-h(S)]$ all have polynomial descriptions in the original data and $L$. Their respective degree bounds are $d,2Ld,(8L+1)d$. Applying the scalar construction and the linear combination of Appendix~\ref{app:syn-slack} gives the same $\mathcal{O}(md/\sqrt\delta)$ query order with gate count polynomial also in $L$ and the bit length of $\delta$. This extension concerns the general slack bound. It does not give a gate bound for finding a certificate at the optimal scale.

\end{document}